\PassOptionsToPackage{unicode}{hyperref}
\PassOptionsToPackage{hyphens}{url}
\PassOptionsToPackage{dvipsnames,svgnames,x11names}{xcolor}
\documentclass[
  australian,
  11pt,
  a4paper,
]{article}
\usepackage{xcolor}
\usepackage[margin=24mm]{geometry}
\usepackage{amsmath,amssymb}
\usepackage{iftex}
\ifPDFTeX
  \usepackage[T1]{fontenc}
  \usepackage[utf8]{inputenc}
  \usepackage{textcomp} 
\else 
  \usepackage{unicode-math} 
  \defaultfontfeatures{Scale=MatchLowercase}
  \defaultfontfeatures[\rmfamily]{Ligatures=TeX,Scale=1}
\fi
\usepackage{lmodern}
\ifPDFTeX\else
\fi
\IfFileExists{upquote.sty}{\usepackage{upquote}}{}
\IfFileExists{microtype.sty}{
  \usepackage[]{microtype}
  \UseMicrotypeSet[protrusion]{basicmath} 
}{}
\makeatletter
\@ifundefined{KOMAClassName}{
  \IfFileExists{parskip.sty}{%
    \usepackage{parskip}
  }{
    \setlength{\parindent}{0pt}
    \setlength{\parskip}{6pt plus 2pt minus 1pt}}
}{
  \KOMAoptions{parskip=half}}
\makeatother
\usepackage{color}
\usepackage{fancyvrb}

\DefineVerbatimEnvironment{Highlighting}{Verbatim}{commandchars=\\\{\}}
\newenvironment{Shaded}{}{}

\newcommand{\NormalTok}[1]{#1}

\usepackage{longtable,booktabs,array}
\usepackage{calc} 
\usepackage{etoolbox}
\makeatletter
\patchcmd\longtable{\par}{\if@noskipsec\mbox{}\fi\par}{}{}
\makeatother
\IfFileExists{footnotehyper.sty}{\usepackage{footnotehyper}}{\usepackage{footnote}}
\makesavenoteenv{longtable}
\usepackage{graphicx}
\makeatletter
\newsavebox\pandoc@box
\newcommand*\pandocbounded[1]{
  \sbox\pandoc@box{#1}%
  \Gscale@div\@tempa{\textheight}{\dimexpr\ht\pandoc@box+\dp\pandoc@box\relax}%
  \Gscale@div\@tempb{\linewidth}{\wd\pandoc@box}%
  \ifdim\@tempb\p@<\@tempa\p@\let\@tempa\@tempb\fi
  \ifdim\@tempa\p@<\p@\scalebox{\@tempa}{\usebox\pandoc@box}%
  \else\usebox{\pandoc@box}%
  \fi%
}
\def\fps@figure{htbp}
\makeatother
\ifLuaTeX
\usepackage[bidi=basic,shorthands=off]{babel}
\else
\usepackage[bidi=default,shorthands=off]{babel}
\fi
\ifLuaTeX
  \usepackage{selnolig} 
\fi
\providecommand{\tightlist}{%
  \setlength{\itemsep}{0pt}\setlength{\parskip}{0pt}}
\usepackage{etoolbox}
\usepackage{needspace}
\ifPDFTeX
  \PackageError{paper}{Compile this source with XeLaTeX}{Select xelatex as the processor.}
  \expandafter\stop
\fi
\AtBeginDocument{}
\usepackage{caption}
\makeatletter
\renewcommand{\maketitle}{%
  \noindent{\LARGE\bfseries\raggedright\@title\par}%
  \vspace{6pt}%
}
\makeatother

\AtBeginEnvironment{longtable}{%
  \small
  \setlength{\tabcolsep}{4pt}%
}

\usepackage{newunicodechar}
\newunicodechar{₀}{\textsubscript{0}}
\newunicodechar{ₘ}{\textsubscript{m}}
\newunicodechar{α}{\ensuremath{\alpha}}
\newunicodechar{β}{\ensuremath{\beta}}
\newunicodechar{≥}{\ensuremath{\geq}}
\newunicodechar{≤}{\ensuremath{\leq}}

\usepackage{float}
\usepackage{bookmark}
\IfFileExists{xurl.sty}{\usepackage{xurl}}{} 
\hypersetup{
  pdftitle={Testing Security Conditions for Bitcoin\textquotesingle s Post-Quantum Migration: Spending Paths{,} Adoption and Residual Access},
  pdfauthor={Nazmus Salehin Sammo},
  pdflang={en-AU},
  colorlinks=true,
  linkcolor={MidnightBlue},
  filecolor={Maroon},
  citecolor={Blue},
  urlcolor={MidnightBlue},
  pdfcreator={LaTeX via pandoc}}

\title{Testing Security Conditions for Bitcoin\textquotesingle s
Post-Quantum Migration: Spending Paths, Adoption and Residual Access}
\author{Nazmus Salehin Sammo}
\date{}

\begin{document}
\maketitle

Nazmus Salehin Sammo\\
Melbourne Institute of Technology, Melbourne, Australia\\
\href{mailto:MIT252100@stud.mit.edu.au}{\nolinkurl{MIT252100@stud.mit.edu.au}},
ORCID \href{https://orcid.org/0009-0009-7245-6596}{0009-0009-7245-6596}

\vspace{2pt}\noindent\rule{\linewidth}{0.45pt}\par

\section{Abstract}\label{abstract}

Bitcoin\textquotesingle s transition to post-quantum (PQ) signatures can
expose coins during coexistence and strand owners when older spending
paths retire. We define six consensus states with separate authorisation
and continued-access conditions. In Tamarin models, a hybrid spend can
disclose a curve key that still unlocks a live curve-only leaf,
including in outputs built on the Waystone proposal if a wallet shares
one P-521 key across both paths. In the enumerated leaf language, no
fixed policy both resists a joint break of the curves and leaves a
usable signing set after loss of its sole PQ credential. We replay 3,393
days of historical fees on 169.86 million outputs at height 900,000.
With assumed 18 per cent dormancy, 109 virtual bytes (vB) per migrated
input and a 10 per cent fee budget, 45.20 per cent of original outputs
move. Outputs of exactly 546 satoshis make up 29 per cent of that
population. A 25 per cent budget reaches an illustrative target of 80
per cent of value and 60 per cent of outputs on day 3,244. It misses
that target when the fee record is reversed and within the 550 days of
fees after the snapshot. At that crossing, only 38.252 per cent of
originals can individually fund a later 2,136-vB PQ spend at 0.5 sat/vB.
We also test our own experimental rules in patched Bitcoin Core on
regtest. A cutoff that checked only the witness version accepted a
migration into an output that could no longer be spent. A holder of the
compromised legacy key registered a rival recovery claim and recovered
the coins. A transaction admitted under our relaxed relay policy broke
block-template construction at activation. Later test rules fixed the
destination and template faults, but the ownership conflict remained.
The findings apply to the stated symbolic models, adoption and fee
assumptions and isolated regtest chains.

\textbf{Keywords:} Bitcoin; post-quantum cryptography; migration; formal
verification; consensus; UTXO model.

\section{1. Introduction}\label{introduction}

Bitcoin\textquotesingle s Elliptic Curve Digital Signature Algorithm
(ECDSA) and Schnorr spending rules rely on the hardness of the discrete
logarithm problem on secp256k1. Shor\textquotesingle s algorithm makes
that assumption untenable given a sufficiently capable quantum computer
{[}Shor 1997; Babbush et al. 2026{]}. Resource estimates depend on the
circuit and hardware assumptions and do not establish when such a
computer will exist {[}Roetteler et al. 2017; Babbush et al. 2026{]}.
For Bitcoin, the consequences depend on when a public key becomes
available and which spending paths remain valid.

The transition changes spending validity when a post-quantum (PQ) path
activates, when a curve-only path retires and when legacy outputs face
restrictions. During coexistence, a wallet may reveal a key that unlocks
another, weaker path to the same coins. A later restriction may leave an
owner with no usable path even while the signature schemes remain
secure. We ask what evidence of authorisation and continued access
should precede each change of rules.

Current proposals address different parts of that question. Bitcoin
Improvement Proposal (BIP) 360 specifies a script-tree commitment
without a Taproot-style key path {[}Beast et al. 2026{]}. BIP 361
proposes restrictions on payments to legacy output types and then on
their signature spends, with its rescue rule still open {[}Lopp et al.
2026{]}. A December 2026 design sketch proposes separate disableable
elliptic-curve leaves and post-quantum leaves supporting the hash-based
scheme SHRINCS alone or with P-521 and, optionally, secp256k1 {[}Poinsot
et al. 2026{]}. P-521 is a NIST elliptic curve larger than secp256k1
that Bitcoin does not use today. The authors give a claimed
cryptanalytic advance and falling confidence in secp256k1, as well as
quantum computers, as their reasons. We do not assess that claim. On 17
December 2026 the same group revised that sketch as Waystone, which uses
one leaf type with typed public keys and no longer expects curve-only
spending to be disabled later {[}Wuille 2026c{]}. Our models and Section
8.1 address the earlier text, and Section 8.1.1 repeats the affected
checks against the revision. Disabling a leaf in an upgraded output and
restricting a legacy output are distinct decisions.

Fukuda and Matsuo give a sufficient liveness condition for the on-spend
race between an honest migration and a competing forgery under backbone
assumptions {[}Fukuda and Matsuo 2026{]}. Our focus is the authorisation
and access conditions at changes in accepted spending paths. The paper
contributes:

\begin{itemize}
\tightlist
\item
  A six-state transition framework with explicit checks before rule
  changes (Section 4).
\item
  Symbolic checks of spending-path risks raised in the design
  discussions and a finite comparison of leaf-disabling policies. In the
  models a hybrid broadcast can expose a key that unlocks a live
  curve-only leaf, and no fixed policy in the enumerated language meets
  both goals under the stated failure envelope (Sections 5 and 6).
\item
  A migration replay on observed balances and historical fees. A 10 per
  cent fee budget moves 45.20 per cent of original outputs, and many
  outputs that can move cannot pay individually for a later post-quantum
  spend (Section 7).
\item
  A proposal scorecard and regtest results. Our own first cutoff and
  recovery rules admitted an unspendable migration and a rival recovery
  claim, and the later tests separate selected repairs from the
  deployment checks that remain (Section 8).
\end{itemize}

\subsection{1.1 Reading the results}\label{reading-the-results}

The three methods have different units. Tamarin verifies properties of
symbolic rules. The migration replay projects stipulated owner and fee
behaviour. Regtest records acceptance by a patched implementation. Table
1 states each principal result with its evidence boundary.

States S0--S5 describe accepted spending paths, not calendar periods or
a claim that the Bitcoin network has entered those states. Conditions
E1--E7 are checks proposed for the state transitions. Configurations
C1--C5 are the two-leaf examples defined in Table 3. The policy
comparison also uses S, K and Q for P-521, secp256k1 and the
post-quantum signature family respectively. These symbols are local to
the models; they do not name Bitcoin output types or standardised
transaction formats.

\begin{longtable}[]{@{}
  >{\raggedright\arraybackslash}p{(\linewidth - 4\tabcolsep) * \real{0.3333}}
  >{\raggedright\arraybackslash}p{(\linewidth - 4\tabcolsep) * \real{0.3333}}
  >{\raggedright\arraybackslash}p{(\linewidth - 4\tabcolsep) * \real{0.3333}}@{}}
\caption{Table 1. Principal results, methods and limits. The final row
records the separate activation decision boundary.}\tabularnewline
\toprule\noalign{}
\begin{minipage}[b]{\linewidth}\raggedright
Finding
\end{minipage} & \begin{minipage}[b]{\linewidth}\raggedright
Evidence in this report
\end{minipage} & \begin{minipage}[b]{\linewidth}\raggedright
Limit
\end{minipage} \\
\midrule\noalign{}
\endfirsthead
\toprule\noalign{}
\begin{minipage}[b]{\linewidth}\raggedright
Finding
\end{minipage} & \begin{minipage}[b]{\linewidth}\raggedright
Evidence in this report
\end{minipage} & \begin{minipage}[b]{\linewidth}\raggedright
Limit
\end{minipage} \\
\midrule\noalign{}
\endhead
\bottomrule\noalign{}
\endlastfoot
A hybrid spend can disclose a curve key that also unlocks a live
curve-only leaf. & Tamarin trace for the shared-key configuration (C2)
and an added time-ordering check in Sections 5--6. & Symbolic signing
and key exposure; no Bitcoin Script or network timing. \\
Distinct leaf keys do not ensure independent secrets under a disclosed
common derivation ancestor. & Bounded Tamarin ancestor trace and BIP 32
vector check in Section 6. & Derivation is a public function in the
model, so the shared exposure is an input. One tree and pattern, not all
hierarchical deterministic (HD) wallets. \\
No enumerated policy preserves both authorisation and access when both
curves may fail together, Q may fail alone and one owner credential may
be unavailable. & Two-step argument confirmed by finite policy
enumeration in Section 6.1. & A selected leaf language with one
credential per signature family. Loss and breaks are assumed, not
measured. \\
Across 378 threshold policies, none of the three within-leaf disabling
rules matches the intended policy in every case. & Bounded enumeration
in Sections 5.2 and 6. & At most six signers. The intended policy is
this study\textquotesingle s interpretation, not a specified consensus
rule. \\
With a 10 per cent budget 45.20 per cent of original outputs move, so
the baseline replay misses the illustrative target of 80 per cent of
bitcoin (BTC) value and 60 per cent of outputs. & Height-900,000 balance
reconstruction and historical-fee simulation in Section 7.1. & Adoption,
dormancy, fee budgets, block demand and the fee series are scenario
inputs. In the 550-day window a lower-fee series raises coverage from
39.95 to 57.73 per cent. \\
When a 25 per cent budget reaches that target on day 3,244, only 38.252
per cent of originals can individually fund a later 2,136-vB spend at
0.5 sat/vB. & Same replay, Section 7.2. & The crossing depends on the
order of the fee record (Table 6a). Payment is individual, at the
prototype\textquotesingle s transaction size and with no key-possession
record. \\
Our first cutoff and recovery rules admit unspendable receipts or rival
claims under specified conditions. & Saved patched-Core regtest
counterexamples in Sections 8.2--8.3. & Synthetic outputs and isolated
chains; the patches are not Bitcoin proposals. \\
Larger PQ witnesses increase the measured validation and transfer work.
& Three-node experiments, including one 485-spend block at 3,996,378
weight units, in Section 8.4. & One host and one verifier build; no full
network or initial-sync bound. \\
Under the Waystone revision, a hybrid spend still discloses a P-521 key
shared with a curve-only path, and an explicit hybrid fixes the witness
against a P-521 break where a script-level hybrid does not. & Tamarin
theory of typed keys in Section 8.1.1. & The model takes from the
proposal which signature covers which. It has no timing, omits the
secp256k1 variants and involves no Waystone verifier. \\
No present result authorises an activation height or the retirement of
all curve verification. & Conditions E1--E7 compared with measured and
missing evidence in Sections 4 and 8.6. & A policy decision requires
independent implementation, owner-access and current-chain evidence. \\
\end{longtable}

\section{2. Background}\label{background}

Bitcoin records spendable balances as unspent transaction outputs
(UTXOs). Pay-to-public-key (P2PK) outputs expose their public key
directly. Taproot (P2TR) outputs expose the tweaked output key as a
32-byte witness program. Pay-to-public-key-hash (P2PKH),
pay-to-script-hash (P2SH), pay-to-witness-public-key-hash (P2WPKH) and
pay-to-witness-script-hash (P2WSH) outputs commit to a key or script by
hash. A corresponding key or script can already be public through reuse
or separate disclosure {[}Wuille et al. 2020; Milton and Shikhelman
2025; Beast et al. 2026{]}.

Taproot permits a key-path spend under the output key or a script-path
spend that reveals a leaf and its Merkle proof. The draft
Pay-to-Merkle-Root (P2MR) specification in BIP 360 commits directly to a
script-tree root and omits the key path. This removes direct exposure of
an output key in the witness program. The security of a script-path
spend still depends on the leaf\textquotesingle s signature scheme and
whether its keys have been disclosed {[}Wuille et al. 2020; Beast et al.
2026{]}. Ruffing bounds the binding and hiding of
Taproot\textquotesingle s tweaked-key commitment against bounded
quantum-oracle queries; the result supports an existing script path
after Schnorr key-path retirement but supplies neither a missing leaf
nor the owner\textquotesingle s opening {[}Ruffing 2025{]}.

NIST standardises the Module-Lattice-Based Digital Signature Algorithm
(ML-DSA) and Stateless Hash-Based Digital Signature Algorithm (SLH-DSA)
{[}NIST 2024a; NIST 2024b{]}. The December design proposes SHRINCS, now
assigned draft BIP 363, with stateless and stateful signing options. Its
stateless component uses a non-standard parameter set, while its smaller
stateful signatures depend on reliable management of signing state
{[}conduition et al. 2026; Poinsot et al. 2026{]}. Kudinov has posted a
first draft security analysis reducing forgery security to properties of
the underlying hash functions; its author labels the analysis unaudited
and open to correction {[}Kudinov 2026; Bitcoin Optech 2026{]}.
Signature size, parameter choice and signing state are distinct
deployment considerations, and the spending-path models abstract away
all three.

A wallet\textquotesingle s choice of post-quantum scheme also determines
which existing operations it can preserve. MuSig2 combines Schnorr
signers under a group key {[}Nick et al. 2022{]}. Replacing a Schnorr
verifier with a hash-based verifier does not carry that signing protocol
or its key aggregation across. A custodian may instead require distinct
PQ signatures from several devices. That choice changes the witness size
and recovery procedure. Section 5.2 evaluates the resulting threshold
policy at the level of signers and checks. Condition E1 (Table 2)
requires direct review of the SHRINCS analysis, parameters and verifier
before activation.

\section{3. Threat model}\label{threat-model}

We model a signature break as the ability to recover the signing key
corresponding to a public key already known to the adversary. A curve
break can be used at rest if the public key is already exposed, or on
spend if the key first becomes available during a transaction broadcast.
On-spend risk depends on the interval available before confirmation
{[}Babbush et al. 2026; Fukuda and Matsuo 2026{]}. The symbolic models
grant immediate key recovery upon exposure for a scheme the adversary
can break. They assign no probability or date to that capability. The
same capability represents a hypothetical classical break. Akshima et
al. propose an asymptotically faster classical elliptic-curve
discrete-logarithm algorithm, but estimate its crossover with
Pollard\textquotesingle s rho far beyond deployed curve sizes {[}Akshima
et al. 2026{]}. The December 2026 joint disclosure leaves the affected
primitives unspecified, so it cannot establish a practical secp256k1
break {[}Anthropic and OpenAI 2026{]}. A further preprint of 16 December
2026 claims classical algorithms with \(L_q[1/2]\) running time, and its
repository says that the work awaits independent review {[}Zhang
2026{]}. Our results do not depend on either claim.

Khattar et al. describe a pre-key phase that can be prepared before a
target public key appears, followed by a shorter post-key phase. Their
estimated on-spend success probabilities depend on a fleet of
fault-tolerant quantum machines and fast-clock hardware assumptions
{[}Khattar et al. 2026{]}. These are resource estimates, not observed
attack capability. Our immediate-recovery abstraction represents a
strong attacker after the relevant key is exposed; the migration replay
does not turn that abstraction into a calendar date or a probability of
theft. The controlled regtest handoff in Section 8.2.3 tests spending
policy after a private key is supplied, not the time required to recover
it.

The spending-path models consider breaks of curve and post-quantum
signatures separately and in combination. In the two-curve model, the
capability is specified separately for P-521 and secp256k1 without
assigning relative costs. The threshold check instead assumes a curve
break and allows a subset of co-signers to be corrupt. Key recovery in
these models describes an abstract capability. Wallet implementation
faults, key-derivation failures and other mechanisms that may expose
keys are outside the symbolic analysis.

Within the symbolic model, an accepted spend should have a prior
owner-authorisation event for the same output and destination, unless a
stated compromise exception applies; this event is an assumption about
the wallet, not a proof of real-world consent. The threshold check
instead compares accepted spends with the intended post-disable policy.
The spendability goal is that compliant owners retain an available
spending path after a restriction. In the symbolic model, availability
concerns which paths remain valid. Confirmation, access to signing keys
in deployed wallets and rescue for legacy outputs require separate
evidence.

These goals do not include witness non-malleability. In a simple
both-required hybrid, compromise of one signature scheme may allow
another valid signature on the same message while the uncompromised
signature remains {[}Wuille 2026b{]}. The destination can remain
authorised even though the witness and its \texttt{wtxid} change;
SegWit\textquotesingle s \texttt{txid} excludes witness data {[}Lombrozo
et al. 2015{]}. The symbolic models do not check this distinction or
instantiate a particular hybrid combiner. Any proposal relying on a
stable witness identifier or pre-signed package needs a separate
analysis.

Signature recovery and proof-of-work search pose different questions.
Quantum search can change the relative cost of mining {[}Aggarwal et al.
2018{]}. Our results assume an agreed chain and sufficient confirmation
of the transactions being evaluated. They also depend on hash
commitments retaining their binding and concealment properties where
used. If an output commitment ceases to bind, changing its signature
verifier alone cannot restore its intended spending policy.

\subsection{3.1 Hash assumptions and failure
domains}\label{hash-assumptions-and-failure-domains}

The symbolic models treat hashes as ideal functions. That abstraction is
load bearing for more than the replacement signature. A P2MR output
commits to a script tree, so the intended policy depends on the root
binding the leaves the owner created {[}Beast et al. 2026{]}. A
hash-committed legacy output depends on its commitment remaining
meaningful until the key or script is revealed. The
prototype\textquotesingle s flat-policy output, a test format that
commits to the whole list of branches and reveals it when spent, and its
recovery ticket use SHA-256 directly to bind policy bytes or an
enrolment transcript. A second preimage against an already funded
commitment, or a collision arranged by its creator at funding time,
could permit a different opening while every signature verifier behaved
as specified. The Tamarin authorisation lemmas would then no longer
describe the implemented acceptance relation.

The failure modes are not interchangeable. Weakening a hash commitment
does not by itself give an attacker a secp256k1 signing secret, and
breaking a curve does not imply that a Merkle root can be opened in two
ways. A quantum search speedup for proof-of-work nonces is also distinct
from a forged output commitment or signature {[}Aggarwal et al. 2018;
Ruffing 2025{]}. The study assigns no time or probability to any of
these capabilities. Its E1 and E2 claims are conditional on the relevant
hash functions and domain separations retaining their stated security
properties under the attacker\textquotesingle s query model. The tested
signature-message rule adds a regtest domain tag, while a fork-specific
tag and a security reduction remain open.

If a deployed hash primitive weakened materially, a response would need
to identify which outputs, signatures, transaction identifiers, Merkle
proofs and historical validation rules depend on it. This report does
not design that response. A later change of signature scheme cannot
retroactively alter the commitments in already-funded outputs, and a
proposal to change their treatment must confront the same owner-access
and compatibility questions as S4. This is why `post-quantum signature'
is a narrower claim than `post-quantum Bitcoin'.

\section{4. The staged framework}\label{the-staged-framework}

The framework describes six states, distinguished by which spending
paths the consensus rules accept.

\begin{itemize}
\tightlist
\item
  \textbf{S0.} The signature-based paths in scope use existing secp256k1
  rules.
\item
  \textbf{S1.} A soft fork activates an output type with a specified
  post-quantum signature verifier. BIP 360 alone supplies a script-tree
  commitment, not that verifier {[}Beast et al. 2026{]}.
\item
  \textbf{S2.} Coexistence and migration, when upgraded outputs may
  carry both curve-only and post-quantum leaves.
\item
  \textbf{S3.} Curve-only leaves in the new output type are disabled.
\item
  \textbf{S4.} Spending from legacy output types is restricted, with an
  explicit rule for owners who have not moved. The December design
  treats the decisions for new and legacy outputs separately {[}Poinsot
  et al. 2026{]}.
\item
  \textbf{S5.} Elliptic-curve signature verification retires from every
  permitted spending path.
\end{itemize}

S4 cannot imply S5 because a surviving both-required hybrid leaf or a
rescue route that verifies a legacy signature still depends on the
curve. A rule can satisfy this narrow signature criterion by freezing
curve-dependent outputs, yet fail the continued-access criterion for
their owners. Even when Q-only spending remains available, a break of
that sole PQ scheme leaves the funds forgeable under the model.
S5\textquotesingle s signature criterion leaves proof of work, hash
commitments, wallets and the network outside its security claim. The
study models selected S2--S4 paths. It proposes S5 as an explicit later
checkpoint whose feasibility and consequences for the outstanding output
population remain to be established.

Figure 1 maps the proposed state sequence to the checks required before
each change in accepted spending paths. It shows obligations, not
completed activation gates.

\begin{figure}
\centering
\pandocbounded{\includegraphics[keepaspectratio,alt={Figure 1. Proposed Bitcoin post-quantum transition states S0--S5 and checks E1--E7. The diagram distinguishes disabling curve-only leaves in new outputs, restricting old-output spending and retiring curve-signature verification. No gate is shown as passed.}]{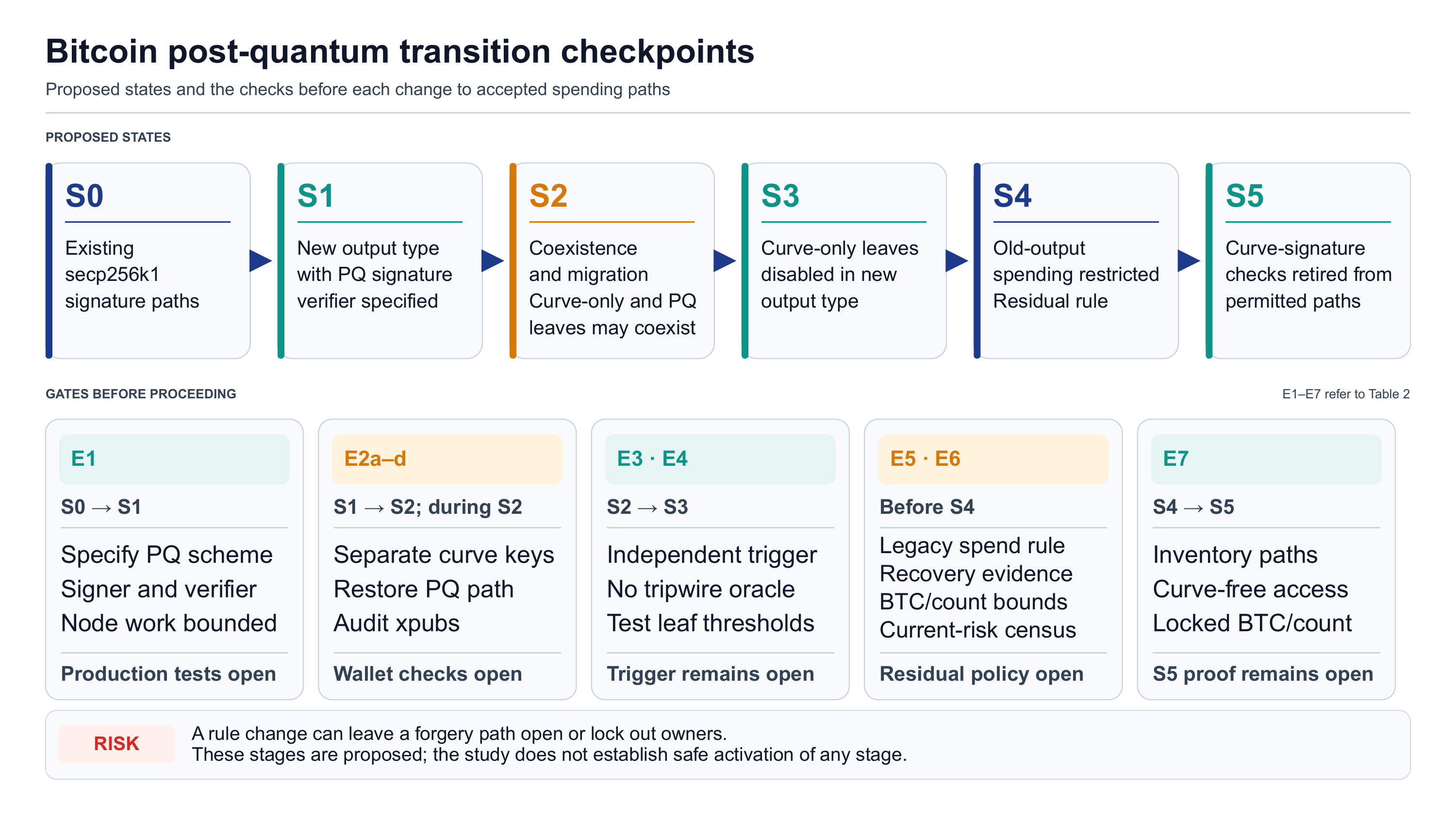}}
\caption{Figure 1. Proposed Bitcoin post-quantum transition states
S0--S5 and checks E1--E7. The diagram distinguishes disabling curve-only
leaves in new outputs, restricting old-output spending and retiring
curve-signature verification. No gate is shown as passed.}
\end{figure}

A change in accepted spending rules raises separate authorisation and
continued-access questions (Table 2). An authorisation failure allows
someone to spend without the owner\textquotesingle s consent. A failure
of continued access can freeze an honest owner\textquotesingle s coins
even in the absence of an adversary. Reviewers assess the proposed
consensus rules. Wallet developers check locally held descriptors and
signing material. Network participants must judge the residual risk
before adopting a restriction. A node seeing only a script commitment
cannot inspect every unspent output\textquotesingle s private recovery
branch.

\begin{longtable}[]{@{}
  >{\raggedright\arraybackslash}p{(\linewidth - 8\tabcolsep) * \real{0.2000}}
  >{\raggedright\arraybackslash}p{(\linewidth - 8\tabcolsep) * \real{0.2000}}
  >{\raggedright\arraybackslash}p{(\linewidth - 8\tabcolsep) * \real{0.2000}}
  >{\raggedright\arraybackslash}p{(\linewidth - 8\tabcolsep) * \real{0.2000}}
  >{\raggedright\arraybackslash}p{(\linewidth - 8\tabcolsep) * \real{0.2000}}@{}}
\caption{Table 2. Transition checkpoints, with the failure each check is
intended to prevent.}\tabularnewline
\toprule\noalign{}
\begin{minipage}[b]{\linewidth}\raggedright
Condition
\end{minipage} & \begin{minipage}[b]{\linewidth}\raggedright
Stage and risk
\end{minipage} & \begin{minipage}[b]{\linewidth}\raggedright
Relevant actor
\end{minipage} & \begin{minipage}[b]{\linewidth}\raggedright
Check before proceeding
\end{minipage} & \begin{minipage}[b]{\linewidth}\raggedright
Evidence or open decision
\end{minipage} \\
\midrule\noalign{}
\endfirsthead
\toprule\noalign{}
\begin{minipage}[b]{\linewidth}\raggedright
Condition
\end{minipage} & \begin{minipage}[b]{\linewidth}\raggedright
Stage and risk
\end{minipage} & \begin{minipage}[b]{\linewidth}\raggedright
Relevant actor
\end{minipage} & \begin{minipage}[b]{\linewidth}\raggedright
Check before proceeding
\end{minipage} & \begin{minipage}[b]{\linewidth}\raggedright
Evidence or open decision
\end{minipage} \\
\midrule\noalign{}
\endhead
\bottomrule\noalign{}
\endlastfoot
E1 & S0--S1. Forged spends under a replacement scheme & Signature
forger, malformed-witness sender or faulty signer & Specify assumptions,
signer-state or nonce handling and how a node verifies a spend. &
Cryptographic design review; production signer, verifier and resource
bounds untested. \\
E2a,b & S1--S2 and throughout S2. Exposure of a key unlocks another path
if the curve breaks & Adversary with a recovered curve key & Wallet
checks for distinct keys across outputs and between curve-only and
hybrid branches, including shared derivation ancestors. & Symbolic
results for independently generated keys; BIP 32 public derivation
requires a separate wallet check (Section 6). \\
E2c,d & S2. Loss of access after disabling or disclosure through public
derivation & Owner restoring a wallet; observer of public derivation
data & Restore a wallet backup and exercise its surviving post-quantum
branch. Check extended public key exposure and derivation policy. &
Symbolic path availability. Backup and derivation need wallet-level
checks {[}Towns and Wuille 2026{]}. \\
E3 & S2--S3. A curve break can remain undisclosed & Breaker who
withholds a tripwire signature, one under a published key that no party
holds & Specify the activation decision independently of voluntary
tripwire disclosure. & Model permits non-disclosure. The trigger remains
open. \\
E4 & S3. A changed rule can freeze an owner or lower a signing threshold
& Under-threshold claimant; honest owner with a disabled path & Check
which complete leaves survive. Test authorised and under-threshold
signing sets under the new rules. & Bounded enumeration for up to six
signers (Section 6). \\
E5 & Before S4. Legacy owners face theft or loss of access &
Recovered-key claimant; honest legacy owner & State which legacy spends
remain valid and what evidence an owner needs for recovery. & Recovery
eligibility and the acceptable residual risk remain policy decisions. \\
E6 & Before S4. Owners may still be waiting to migrate & Fee-constrained
or offline owner; observer classifying outputs & Check historical
movement in BTC and count, costed onward-spend capacity and the
current-risk census separately. Publish classification bounds and do not
treat an ambiguous threshold as met. & The replay cannot observe
private-key possession, exact destination scripts or a real
wallet\textquotesingle s ability to spend (Sections 7 and 8.5). \\
E7 & S4--S5. Classical verification remains in hybrid and recovery paths
& Owner of a curve-dependent output; claimant using a legacy rescue &
Inventory each accepted path by output class. Establish a usable
curve-free route for each class claimed to retain access; report the
value and count that would instead be locked. & Symbolic S5
counterexamples in Section 6.1; no end-to-end S5 implementation or
chain-wide spendability proof. Removing a curve check from a
both-required leaf changes its policy. \\
\end{longtable}

To apply E6, fix the affected population at a specified block height.
Let V₀ be the face value of its original outputs and N₀ their count. The
simulation puts each original output in one of two states: unspent or
moved to a stipulated qualifying destination. Within that model alone,
V₀ − Vₘ(t) and N₀ − Nₘ(t) equal the original value and count still
outstanding, where Vₘ and Nₘ count each moved original output once.

A live-chain report needs more classes. At the decision height, classify
each original output as unspent, spent to a demonstrably qualifying
destination, spent to a known non-qualifying destination or spent with
unresolved destination attribution. A transaction that merges inputs or
divides value among differently secured outputs needs an explicit
attribution rule; otherwise its affected inputs remain unresolved. The
lower bound on historically qualifying movement credits only the second
class. An upper bound may additionally credit the unresolved class.
Neither bound measures current PQ-protected value. A qualified receipt
may later be spent into a vulnerable policy, and gross original input
value includes fees.

Publish a separate census of current outputs and their exposure classes,
including outputs created after the cohort height. Draft BIP 362
specifies a chain-derived classification of secp256k1 public-key
exposure, including an \texttt{UNDETERMINED} result when history is
insufficient {[}duncan0k 2026a{]}. It supplies a possible
exposure-reporting method, but does not classify whether an owner can
satisfy a surviving spending path or whether a historical transfer is a
qualifying migration. A version number or hash commitment alone does not
prove either property.

\textbf{Limit of chain-only access evidence.} Consider two owners whose
outputs and chain histories are identical at the proposed S4 decision
height. One retains the only PQ secret that satisfies the surviving
leaf. The other loses that secret after funding, with no other
authorised path. A classifier using only the common chain history gives
the same answer in both cases, although only the first owner can spend.
A PQ proof of possession at funding does not remove the distinction if
the loss occurs later. Thus chain-only evidence cannot certify continued
owner access for every credited output. Restore tests and explicit
key-retention assumptions remain necessary. This argument concerns
access, not the cryptographic security of the PQ scheme.

For illustrative thresholds α on the value fraction and β on the count
fraction, require both conservative historical fractions to meet the
declared levels and assess the current-risk census and residual policy
separately. If either fraction is indeterminate, the threshold does not
authorise a cutoff. Condition E5 governs the original outputs still
unspent under legacy rules. Section 8.2.2 tests a synthetic script-shape
classifier; this study supplies no mainnet qualifying-movement
classifier, BIP 362 implementation or consensus rule that can enforce
the whole decision procedure.

\section{5. Models}\label{models}

\subsection{5.1 Spending paths}\label{spending-paths}

The spending-path model represents an output as a two-leaf script tree
in the style of P2MR. Only its root is published. The model abstracts
each signature scheme to a pair of functions with a verification
equation. The left leaf accepts a curve signature and is subject to
disabling. The right leaf accepts a post-quantum signature, a hybrid of
a curve and a post-quantum signature that disabling does not affect, or
a hybrid in which the curve check itself is disabled. Five
configurations combine these leaves (Table 3), following the leaf
taxonomy proposed for the December design {[}Wuille 2026b; Poinsot et
al. 2026{]}. A single honest owner holds every key and may create
several outputs from the same keys, which models key reuse. A second
model checks selected pairs of leaves from the December design as edited
on 8 December 2026. Its curve leaves use P-521 alone or with secp256k1.
Its post-quantum leaves use SHRINCS alone or in combination with the
curve signatures.

\Needspace{12\baselineskip}

\begin{longtable}[]{@{}
  >{\raggedright\arraybackslash}p{(\linewidth - 4\tabcolsep) * \real{0.2100}}
  >{\raggedright\arraybackslash}p{(\linewidth - 4\tabcolsep) * \real{0.2800}}
  >{\raggedright\arraybackslash}p{(\linewidth - 4\tabcolsep) * \real{0.5100}}@{}}
\caption{Table 3. Output configurations in the spending-path
model.}\tabularnewline
\toprule\noalign{}
\begin{minipage}[b]{\linewidth}\raggedright
Configuration
\end{minipage} & \begin{minipage}[b]{\linewidth}\raggedright
Left leaf
\end{minipage} & \begin{minipage}[b]{\linewidth}\raggedright
Right leaf
\end{minipage} \\
\midrule\noalign{}
\endfirsthead
\toprule\noalign{}
\begin{minipage}[b]{\linewidth}\raggedright
Configuration
\end{minipage} & \begin{minipage}[b]{\linewidth}\raggedright
Left leaf
\end{minipage} & \begin{minipage}[b]{\linewidth}\raggedright
Right leaf
\end{minipage} \\
\midrule\noalign{}
\endhead
\bottomrule\noalign{}
\endlastfoot
C1 & curve key e & post-quantum key q \\
C2 & curve key e & hybrid of e and q \\
C3 & curve key e1 & hybrid of a different curve key e2 and q \\
C4 & curve key e & none \\
C5 & none & hybrid of e and q, with opcode-level disabling \\
\end{longtable}

The attacker controls the network, so it observes every transaction the
owner broadcasts and can submit a competing spend that is accepted first
if it satisfies the modelled spending rules. The abstraction omits the
timing and outcome probabilities of an on-spend race. Two rules give it
the capability to break a scheme. Once it has seen an honest curve or
post-quantum public key, it may obtain the corresponding private key,
and each such event records which key was broken. A rule with no premise
disables curve leaves once, standing for a soft fork, and a second rule
disables them when anyone produces a signature under a published key
that no party holds, standing for the tripwire. Hash functions are
perfect, and the model has no fees, miners or confirmation depth. In the
C1--C5 and two-curve models a signature covers the output and the
destination but not the leaf. Section 8.1.1 uses a leaf-bound variant.
The stored Tamarin 1.12.0 runs report 25 verified lemmas for the first
model and 11 for the second, including reachability checks.

The all-traces authorisation lemmas relate an accepted
\texttt{Spend(id,d)} event to an \texttt{Auth(id,d)} event or to a
specified compromise case; keyed variants name the affected key. The
original C1--C5 authorisation formulas do not uniformly establish that
owner authorisation precedes an accepted spend. A derivative theory adds
five ordered checks for selected configurations, so temporal
correspondence for the full model family remains unproved. Under
C3\textquotesingle s coexistence premises, authorisation strictly
precedes spending. For C2, an existence trace places the
owner\textquotesingle s hybrid broadcast and the break of that
output\textquotesingle s curve key before an unauthorised spend. For C1,
an all-traces lemma requires earlier owner authorisation or key
revelation followed by compromise before spending. Two further
all-traces lemmas require, after curve-only leaves are disabled, prior
authorisation or both the output\textquotesingle s curve and PQ
key-break events before a C2 or C3 spend. Appendix I gives the proof
sizes and the order in which these checks were added. The policy-family
theory also states earlier authorisation in its own lemmas. The
existence lemmas construct at least one honest spending trace with an
enabled leaf; eventual confirmation under censorship, key loss, fees or
reorganisations remains unproved. We use `spendability' for that
conditional path existence and reserve migration liveness for a model
with mining and timing assumptions.

\subsection{5.2 Threshold scripts}\label{threshold-scripts}

The threshold check enumerates k-of-n policies for each composition of
up to six signers, each holding a curve-only key, a post-quantum-only
key or a hybrid written as a curve check followed by a post-quantum
check, for 378 policies in total. It compares three rules for disabling
curve signatures discussed in {[}Wuille 2026b{]}: failing any script
that executes a curve check, failing a script that verified a curve
signature but no post-quantum signature and failing a script that
verified fewer post-quantum than curve signatures. The enumeration
counts each composition once for each threshold. For this comparison we
define a target policy in which curve-only signers cease to count after
disabling. The target is an interpretation of Wuille\textquotesingle s
two-of-three example, not a specified consensus rule. The attacker has
broken the curve scheme and holds the keys of a corrupted set of
signers. A rule is unsafe for a policy if some corrupted set can spend
under the rule but not under the intended outcome, and it freezes a
policy if honest signers can spend under the intended outcome but not
under the rule.

\subsection{5.3 Migration time}\label{migration-time}

The main simulation tracks daily first movement from the published
mainnet UTXO reconstruction at height 900,000 {[}Baquero and Menezes
2026{]}. Equal balances up to 100,000 satoshis form exact-value cohorts;
larger intervals span at most one per cent and retain exact counts and
total satoshis. Each cohort bids at its mean balance, with lower- and
upper-edge runs testing this approximation. The vector identifies
balances, not scripts or signing material.

Newly ready outputs join a backlog. The baseline assumes 18 per cent
permanent dormancy, 109 virtual bytes (vB) per migrated input and a
maximum bid of 10 per cent of input value. The model has 144 million
virtual bytes of daily capacity, denoted \(C\). At fee rate \(f\),
ordinary demand is \(C(r_t/f)^{0.5}\), where \(r_t\) is that
day\textquotesingle s observed virtual-size-weighted median confirmed
fee rate {[}Algoros 2026{]}. The highest bids are served first each day,
the marginal cohort may be partly served and every served input pays the
same clearing rate. Bids are capped at 10,000 sat/vB. Under this demand
curve ordinary traffic fills the day\textquotesingle s capacity exactly
at \(r_t\), so migration gains space only by raising the rate above
\(r_t\) and any capacity that was unused on a historical day is not
modelled. The dormancy share, the fee budget and the exponent of 0.5 are
scenario choices without an empirical source, and Section 7.1 varies
each of them. The median is a proxy, not an observed marginal inclusion
price, so a lower-fee series based on block-level 10th percentiles is
also replayed {[}mempool.space 2026{]}. The longer replay applies 3,393
historical fee days retrospectively to the fixed population; the shorter
replay uses 550 complete days after the snapshot. Each run stops when
its observations end.

Readiness in the observed-cohort runs follows planned size-class
midpoints of 90, 180 and 365 days, an emergency schedule of 7, 30 and 90
days or the historical share of transactions spending SegWit inputs
{[}0xB10C 2026{]}. The size classes are at least 10 BTC, 0.1 to less
than 10 BTC and less than 0.1 BTC per output, in the order of the
midpoints given. Within a class, the share of active outputs ready to
move follows a logistic curve centred on the midpoint. Its rise from 10
to 90 per cent spans the same number of days as the midpoint, and the
curve is then rescaled to start at zero on day 0. The rounded comparator
adds two other SegWit proxies. A notice-response scenario starts at day
1,111; day 1,841 is an illustrative checkpoint near BIP
361\textquotesingle s draft Phase B interval {[}Lopp et al. 2026{]}.
Output size proxies holder behaviour. The model allocates capacity over
continuous cohort counts, so a partially served cohort can contribute a
fractional modelled output; aggregate counts are rounded.

The rounded-band comparator uses a transcription of Galaxy
Research\textquotesingle s block-978,754 size bands {[}Galaxy Research
2026{]}. The input has no retained primary capture. Appendix D specifies
its distinct fee-demand function, 159.6 million-output population and
paired-threshold sweep as illustrative controls outside the main-text
population estimates.

\section{6. Conditions derived from the spending-path
model}\label{conditions-derived-from-the-spending-path-model}

In C1, an unauthorised spend requires disclosure and compromise of the
output\textquotesingle s curve key or its post-quantum key. With both
keys unique to the output, the model rules out a spend without any owner
broadcast. With keys reused across outputs, a reachability result shows
that a curve break can suffice for an unauthorised spend of an output
whose owner has never broadcast a spend of it. The trace needs a second
output with the same curve and post-quantum keys that has been spent
through its curve leaf, which reveals the sibling hash. These results
support E2a for the modelled configuration and illustrate the exposure
risk described in BIP 360 {[}Beast et al. 2026{]}.

For C2, the model admits an unauthorised spend while curve leaves remain
enabled, even when the owner uses only the hybrid leaf, no key is shared
across outputs and the post-quantum scheme holds. The hybrid broadcast
exposes the curve key shared with the still-valid curve-only path. In
C3, the corresponding authorisation lemma holds when the post-quantum
scheme remains unbroken, the owner never broadcasts a curve-leaf spend
and no curve key is shared across outputs. Under the same conditions,
the C1 lemma also rules out unauthorised spends when the owner uses only
the post-quantum path. These results support E2b, a specific application
of the principles that keys should be kept distinct and that all
available spending paths matter {[}Beast et al. 2026; Wuille 2026b{]}.
After disabling curve-only leaves, the derivative keyed lemmas for C2
and C3 require a break of an output curve key and its post-quantum key
before an unauthorised accepted spend. The formulas do not name the
hybrid curve key separately from the curve-only key. The lemmas also
assume that the post-quantum secret stays secret. In the design
discussion Childs is reported as pointing out that a wallet can publish
the SHRINCS half of a hybrid key, which leaves a permanent leaf resting
on its curve key alone {[}jkczyz 2026{]}.

The C3 key-separation claim assumes independent signing secrets, not
merely different public-key bytes. Under BIP 32 hierarchical
deterministic (HD) derivation, a disclosed parent extended public key
(xpub) contains a secp256k1 public key and chain code. If the curve
discrete logarithm can be solved, the parent secret can be recovered
directly and its descendants derived. BIP 32 also notes that knowledge
of a parent xpub and one non-hardened child private key reveals the
parent secret {[}Wuille 2012{]}. Thus two distinct leaf keys under an
exposed common xpub do not satisfy the model\textquotesingle s
independence assumption. The risk of shared xpubs after a secp256k1
break was raised in discussion of the December design {[}AdamISZ
2026{]}. The wallet check must include derivation provenance and exposed
ancestor xpubs; a hardened step does not help if the disclosed
ancestor\textquotesingle s curve secret itself becomes recoverable. A
bounded check of published BIP 32 vector 1 supplied the root scalar as a
stand-in for inversion and reproduced three descendants across hardened
and ordinary steps. It checks derivation arithmetic, not quantum key
recovery or a wallet. The corresponding issue for a proposed P-521
public-derivation scheme requires its own analysis.

A separate symbolic theory extends the C3 question to two distinct child
keys derived from one exposed ancestor. It assumes public child indices,
a reconstructible two-leaf script template and unbroken PQ signatures.
Tamarin verified an honest hybrid-spend witness and an 18-step
unauthorised curve-only spend after the owner\textquotesingle s hybrid
broadcast and ancestor break. Two all-traces lemmas rule out
unauthorised spending when the ancestor remains unbroken or when the
owner has not broadcast the hybrid leaf. The hybrid broadcast provides
the hidden sibling hash needed to open the curve-only leaf; ancestor
compromise by itself does not establish at-rest theft from this output.
The no-broadcast result does not cover a leaf opening revealed through
another output reusing the tree or a descriptor disclosed off chain
{[}duncan0k 2026a{]}. The no-broadcast lemma was added after the initial
run to test that boundary. The theory abstracts derivation and Merkle
proofs. Child keys are public functions of the ancestor secret in the
model, so a broken ancestor yields both children by definition. The
verified content is the extra condition that the curve-only spend also
needs the owner\textquotesingle s hybrid broadcast. The separate BIP 32
vector check tests only the arithmetic consequence. Neither establishes
an attack on every HD wallet or every hidden script.

The two-curve model distinguishes reuse of keys from reuse of the same
signature options. In the modelled pair with both curve keys shared, an
unauthorised spend during a broadcast of the triple-hybrid leaf (both
curves and SHRINCS) is possible while curve leaves remain enabled and
SHRINCS holds. It requires compromise of both curve keys under that
assumption. After disabling, an unauthorised spend of that configuration
requires all three keys to be compromised. With distinct curve keys in
the two leaves, the authorisation lemma assumes that SHRINCS holds, the
owner never broadcasts a curve-leaf spend and no curve key is reused
across outputs. The December design proposes corresponding signature
options in both leaf types, and wallets can use distinct keys for those
options {[}Poinsot et al. 2026{]}. As in C3, distinct public keys alone
do not establish independent secrets when public derivation material is
exposed.

A gating restriction in the model stops curve-gated leaves from
accepting a spend after the disable event. C4 and C5 are therefore
unspendable from then on by definition, since C4 has only a curve leaf
and C5\textquotesingle s sole hybrid path loses a required signature
check. The surviving leaves of C1, C2 and C3 support E2c under the
model\textquotesingle s owner and key assumptions. The tripwire rules
imply that firing requires a modelled curve break and admit an
unauthorised spend without firing. The tripwire therefore supplies no
guarantee of timely disabling in the model, consistent with its stated
role in the December proposal {[}Poinsot et al. 2026{]}. E3 still
requires a separate decision rule.

Three load-bearing premises were checked by mutating the Tamarin theory
one change at a time. Forcing C3\textquotesingle s two curve keys to
coincide falsified its authorisation lemma in a 14-step trace. Removing
PQ verification from the hybrid acceptance rule falsified the same lemma
in another 14-step trace. Removing the curve gate from the curve-only
acceptance rule falsified C4\textquotesingle s post-disable freeze lemma
in a 12-step trace. The mutated theories passed wellformedness checks.

For the 378 threshold policies, opcode-level disabling freezes 126
policies and admits no spend beyond the intended rule. The end-of-script
rule admits such a spend in 195 policies and the counting rule in 116.
In 105 and 46 of those policies respectively, the intended rule would
leave no valid spend. These counts describe discrepancies from the
specified target policy at n ≤ 6. Whole-leaf disabling allows the
surviving policy to be written directly and avoids inferring it from
signature checks. Authorisation and spendability then depend on the
policy encoded in the surviving leaf {[}Wuille 2026b{]}.

\subsection{6.1 Which combinations preserve both authorisation and
access?}\label{which-combinations-preserve-both-authorisation-and-access}

A policy can reject every unauthorised spend and still freeze its owner.
We classify two outcomes separately. Let S denote P-521, K denote
secp256k1 and Q denote the PQ scheme. Each leaf requires all of its
listed signatures. An output accepts any enabled leaf. The 127 nonempty
encodings formed from seven selected signer-family leaves are enumerated
exhaustively. This finite language is a comparator for policy behaviour,
not a survey of Bitcoin scripts or distinct security functions. Within
these, 31 use exclusively the five leaf forms described in the December
design (S, SK, Q, SQ and SKQ). The count includes subsets that violate
the authors\textquotesingle{} recommendation to retain a PQ branch, as
negative controls. The other encodings are comparators. An extra
redundant leaf counts as a different encoding even if it changes no
decision.

Three phases were checked: coexistence, retirement of curve-only leaves
and a further hypothetical retirement of every leaf requiring a curve
check. In each phase, every subset of compromised schemes was enumerated
and, independently, every subset of credentials unavailable to the
owner. A policy preserves authorisation if each enabled leaf needs at
least one uncompromised scheme. The owner retains access if all
credentials for at least one enabled leaf remain available. The
enumeration gives 24,384 decisions (127 policies × 3 phases × 8
compromise sets × 8 unavailability sets). Keys are assumed exposed for
this comparison. Section 6\textquotesingle s separate models address the
protection from keeping a leaf hidden. Availability here means that an
authorised signature set exists; it excludes fees and confirmation
delay.

A separate Tamarin theory takes the installed leaves and the owner's
usable credentials as parameters at output creation. It verifies
signatures for the output, destination and signer family, then consumes
the output once through a permitted leaf. Tamarin 1.12.0 verified 32
all-traces lemmas and 15 reachability lemmas. The former cover
installation, stage eligibility and the origin of credentials. In
particular, an accepted spend on an uncompromised family requires prior
owner authorisation. The reachability checks include honest spends
through each eligible leaf in each phase with only its required keys
available. The reachability lemmas also provide one honest spending
trace for the two-of-three comparator with each single credential
unavailable. A separate all-traces lemma rules out a post-disable
accepted spend when Q is unavailable unless Q is compromised. These
lemmas check the symbolic spending semantics. The policy counts in Table
4 come from the separate finite enumeration.

No encoding passes every case. A narrower incompatibility explains the
result without assuming that all schemes break. Suppose both curves
become untrustworthy together. To resist that event, every enabled path
must require Q. Suppose instead that the owner loses the only usable Q
credential. To retain access, some path must work without Q. A fixed
output policy cannot satisfy both requirements. The enumeration confirms
this two-step argument for the 127 encodings. The language gives each
signature family one credential, so it cannot express independent keys
per leaf or a second PQ credential, and a remedy has to come from
outside it. An independently recoverable copy of the Q key can change
the availability assumption. A separate recovery key introduces a new
authorisation path with its own enrolment conditions. Section 8.3.1
tests that extension.

\begin{longtable}[]{@{}
  >{\raggedright\arraybackslash}p{(\linewidth - 6\tabcolsep) * \real{0.2500}}
  >{\raggedleft\arraybackslash}p{(\linewidth - 6\tabcolsep) * \real{0.2500}}
  >{\raggedleft\arraybackslash}p{(\linewidth - 6\tabcolsep) * \real{0.2500}}
  >{\raggedleft\arraybackslash}p{(\linewidth - 6\tabcolsep) * \real{0.2500}}@{}}
\caption{Table 4. Policy encodings satisfying both safety and
availability across every case in the specified envelope. The first two
numeric columns concern coexistence. The final column applies the same
test to the December menu after retiring curve-only leaves. Counts are
of encodings, including redundant leaves, so the 12 in the final column
reflects only three distinct sets of surviving leaves. They do not
weight failures by probability.}\tabularnewline
\toprule\noalign{}
\begin{minipage}[b]{\linewidth}\raggedright
Failure envelope
\end{minipage} & \begin{minipage}[b]{\linewidth}\raggedleft
December menu, coexistence (of 31)
\end{minipage} & \begin{minipage}[b]{\linewidth}\raggedleft
All encodings, coexistence (of 127)
\end{minipage} & \begin{minipage}[b]{\linewidth}\raggedleft
December menu, curve-only leaves retired (of 31)
\end{minipage} \\
\midrule\noalign{}
\endfirsthead
\toprule\noalign{}
\begin{minipage}[b]{\linewidth}\raggedright
Failure envelope
\end{minipage} & \begin{minipage}[b]{\linewidth}\raggedleft
December menu, coexistence (of 31)
\end{minipage} & \begin{minipage}[b]{\linewidth}\raggedleft
All encodings, coexistence (of 127)
\end{minipage} & \begin{minipage}[b]{\linewidth}\raggedleft
December menu, curve-only leaves retired (of 31)
\end{minipage} \\
\midrule\noalign{}
\endhead
\bottomrule\noalign{}
\endlastfoot
At most one scheme compromised, all owner keys available & 7 & 15 &
12 \\
Both curves may fail together, or Q may fail alone. All owner keys
available & 3 & 7 & 12 \\
At most one scheme compromised and at most one owner credential
unavailable & 0 & 2 & 0 \\
Both curves may fail together, or Q may fail alone. At most one owner
credential unavailable & 0 & 0 & 0 \\
\end{longtable}

With all owner keys available, the simplest December policy surviving
either a correlated curve break or an isolated PQ break requires S and Q
together. Requiring all three also passes, as does offering both of
those leaves together. None admits a curve-only or PQ-only alternative
during coexistence. The triple hybrid can additionally withstand
compromise of Q and one curve while the other curve holds, at the cost
of needing that extra credential. These results apply to the whole
output and depend on the owner being able to complete the chosen leaf.

Under the independent single-fault envelope, one authorisation function
survives coexistence. It accepts any two of the three families. Safety
excludes all single-signer leaves. Availability after loss of any one
credential requires each of the three possible pairs to work. The two
passing encodings differ only by inclusion of the redundant
three-signature leaf. This comparator requires a K-and-Q branch outside
the December menu. Once curve-only leaves retire, loss of Q freezes even
this policy. If all curve verification later retires, a Q-only leaf can
preserve honest access but then a Q break alone defeats authorisation. A
separate S5 theory adds three checks to the policy-family model. For a
hybrid-only S+Q output, no spend is accepted after all curve checks
retire. A Q-only output has an honest reachable spend. A compromised Q
key also gives an unauthorised spend trace. All three lemmas verified
without wellformedness warnings. Only the Q-only leaf has an acceptance
rule in that last phase, so the first result holds by construction and
the two traces confirm that the Q-only rule can fire. Sixteen of the 31
December-menu encodings contain a Q-only leaf, so those encodings retain
a syntactically available path at S5 when its Q credential is available.
The other fifteen encodings require a move, a previously committed
alternative policy or a decision to leave coins unspendable.

\section{7. When legacy spending can be
restricted}\label{when-legacy-spending-can-be-restricted}

Under the daily median series and a 10 per cent fee budget, 45.20 per
cent of original outputs move within 3,393 days and the 60 per cent
output target is missed. A 25 per cent budget reaches the illustrative
target, 80 per cent of original BTC value and 60 per cent of original
outputs, only under some fee sequences and demand elasticities (Tables 6
and 6a). The height-900,000 balance reconstruction is the population for
the main quantitative results (Section 7.1). Appendix D retains the
rounded-band scenarios as illustrative model controls; their attributed
social-media input has no retained primary capture.

SegWit's history gives three different adoption trajectories (Table 5).
On the observed cohort, the transaction share supplies the readiness
schedule for the SegWit replay, while Table 6 uses the planned
size-class schedule. Transactions spending SegWit reached half of all
transactions 757 days after activation and 90 per cent after 2,069 days.
Value sent to native SegWit outputs reached half after 1,937 days and
had not reached 90 per cent by the end of the record, 3,393 days after
activation. The native SegWit share of unspent outputs had not reached
half by then and stood at 32.7 per cent on 8 December 2026.

\Needspace{12\baselineskip}

\begin{longtable}[]{@{}
  >{\raggedright\arraybackslash}p{(\linewidth - 6\tabcolsep) * \real{0.1300}}
  >{\raggedright\arraybackslash}p{(\linewidth - 6\tabcolsep) * \real{0.2100}}
  >{\raggedright\arraybackslash}p{(\linewidth - 6\tabcolsep) * \real{0.3500}}
  >{\raggedright\arraybackslash}p{(\linewidth - 6\tabcolsep) * \real{0.3100}}@{}}
\caption{Table 5. Days after SegWit activation at which each measure of
uptake first reached a level.}\tabularnewline
\toprule\noalign{}
\begin{minipage}[b]{\linewidth}\raggedright
Level
\end{minipage} & \begin{minipage}[b]{\linewidth}\raggedright
Transactions
\end{minipage} & \begin{minipage}[b]{\linewidth}\raggedright
Value sent to native SegWit outputs
\end{minipage} & \begin{minipage}[b]{\linewidth}\raggedright
Share of unspent outputs
\end{minipage} \\
\midrule\noalign{}
\endfirsthead
\toprule\noalign{}
\begin{minipage}[b]{\linewidth}\raggedright
Level
\end{minipage} & \begin{minipage}[b]{\linewidth}\raggedright
Transactions
\end{minipage} & \begin{minipage}[b]{\linewidth}\raggedright
Value sent to native SegWit outputs
\end{minipage} & \begin{minipage}[b]{\linewidth}\raggedright
Share of unspent outputs
\end{minipage} \\
\midrule\noalign{}
\endhead
\bottomrule\noalign{}
\endlastfoot
10\% & 51 & 452 & 1,469 \\
25\% & 194 & 1,540 & 2,083 \\
50\% & 757 & 1,937 & not reached \\
75\% & 1,424 & 3,248 & not reached \\
90\% & 2,069 & not reached & not reached \\
\end{longtable}

In the simulation every migration has a known qualifying destination. A
deployment needs the cohort, attribution and census rules of Section 4,
because change and ordinary payments complicate attribution on chain and
a script commitment can conceal which spending paths exist. An output
count also gives no count of affected owners.

Both coverage measures leave owner readiness unobserved even if every
destination qualifies. In a constructed cohort of 100 outputs holding
100 BTC across ten owners, one custodian could control and move 60
outputs worth 80 BTC while the other nine owners move none. The 80/60
pair would pass with nine of ten owners still exposed to the residual
rule. Fixing a cohort height makes its denominators reproducible after
that height, but publicly announcing the height in advance leaves room
for splitting outputs before the snapshot.

\subsection{7.1 Testing the 80/60 target against observed balances and
fees}\label{testing-the-8060-target-against-observed-balances-and-fees}

The height-900,000 reconstruction contains 169,857,136 outputs worth
19,874,782.09074494 BTC. Its count denominator includes 15,196
zero-value outputs, which cannot fund a migration fee from their own
value under this model. The recovered vector matched the count, total
satoshis and sorted-vector SHA-256 of the dataset
authors\textquotesingle{} Bitcoin Core comparison {[}Baquero and Menezes
2026{]}. The replay used 3,393 consecutive daily median rates from 25
August 2017 to 8 December 2026. The model was then restarted using just
the 550 complete days from 7 June 2025 following the snapshot. The
longer series is a counterfactual stress test. In both windows the
wallet population, adoption schedule and ordinary-demand elasticity are
model inputs.

\Needspace{13\baselineskip}

\begin{longtable}[]{@{}
  >{\raggedright\arraybackslash}p{(\linewidth - 8\tabcolsep) * \real{0.2000}}
  >{\raggedleft\arraybackslash}p{(\linewidth - 8\tabcolsep) * \real{0.2000}}
  >{\raggedleft\arraybackslash}p{(\linewidth - 8\tabcolsep) * \real{0.2000}}
  >{\raggedleft\arraybackslash}p{(\linewidth - 8\tabcolsep) * \real{0.2000}}
  >{\raggedleft\arraybackslash}p{(\linewidth - 8\tabcolsep) * \real{0.2000}}@{}}
\caption{Table 6. Planned rollout on the height-900,000 cohort, 18 per
cent dormancy and 109 vB per input. Coverage uses the original
population at the end of each window. Crossing requires both 80 per cent
of original BTC and 60 per cent of original outputs. The fixed benchmark
holds the daily rate at 1.125 sat/vB, the minimum clearing rate derived
in Appendix D.}\tabularnewline
\toprule\noalign{}
\begin{minipage}[b]{\linewidth}\raggedright
Fee benchmark
\end{minipage} & \begin{minipage}[b]{\linewidth}\raggedleft
Days
\end{minipage} & \begin{minipage}[b]{\linewidth}\raggedleft
Budget
\end{minipage} & \begin{minipage}[b]{\linewidth}\raggedleft
Outputs moved
\end{minipage} & \begin{minipage}[b]{\linewidth}\raggedleft
Crossing day
\end{minipage} \\
\midrule\noalign{}
\endfirsthead
\toprule\noalign{}
\begin{minipage}[b]{\linewidth}\raggedright
Fee benchmark
\end{minipage} & \begin{minipage}[b]{\linewidth}\raggedleft
Days
\end{minipage} & \begin{minipage}[b]{\linewidth}\raggedleft
Budget
\end{minipage} & \begin{minipage}[b]{\linewidth}\raggedleft
Outputs moved
\end{minipage} & \begin{minipage}[b]{\linewidth}\raggedleft
Crossing day
\end{minipage} \\
\midrule\noalign{}
\endhead
\bottomrule\noalign{}
\endlastfoot
Fixed & 3,393 & 10\% & 38.68\% & Unreached \\
Daily median & 3,393 & 10\% & 45.20\% & Unreached \\
Daily median & 3,393 & 25\% & 70.22\% & 3,244 \\
Post-snapshot median & 550 & 10\% & 39.95\% & Unreached \\
Post-snapshot median & 550 & 25\% & 48.65\% & Unreached \\
Post-snapshot median & 550 & 50\% & 72.22\% & 469 \\
\end{longtable}

The unobserved dormancy pattern was varied by mean output balance on the
same observed snapshot and 3,393-day median-fee sequence. The high group
holds at least 10 BTC per output, the middle group holds 0.1 to less
than 10 BTC and the low group holds less than 0.1 BTC. The uniform 18
per cent control gives an 82 per cent active ceiling for both measures
and reproduces 45.20 per cent output and 81.999 per cent BTC coverage at
109 vB and a 10 per cent fee budget. The corresponding 25 per cent
budget control reproduces 70.22 per cent final output coverage, 82.0 per
cent final BTC coverage and the day 3,244 joint crossing in the earlier
replay.

Assigning 5, 18 and 40 per cent dormancy to high, middle and low groups
yields 91.904 per cent BTC coverage but 34.877 per cent output coverage;
even a 25 per cent budget raises count coverage only to 54.512 per cent.
Its active-output ceiling is 60.692 per cent, so missing the count
target within the replay reflects fee and timing assumptions as well as
dormancy. Reversing the high and low rates gives 64.691 per cent BTC and
77.193 per cent output coverage at a 25 per cent budget. Its
active-value ceiling is 64.692 per cent, making the 80 per cent value
target unreachable under that dormancy pattern regardless of fee budget.
With uniform dormancy and that higher budget, increasing the assumed
input footprint to 200 vB leaves only 45.635 per cent of outputs
migrated and no 80/60 crossing.

These dormancy rates and footprints are scenario inputs, not
observations of owners. The 80/60 pair is highly sensitive to which
balances remain inactive and to the transaction shape.

The crossing day also depends on the order of the fee record. At a 25
per cent budget a 546-satoshi input can bid at most 1.252 sat/vB. Only
339 days of the long replay have a median at or below that rate, and the
first is 15 February 2025. Day 3,244 corresponds to 12 July 2026, inside
that period. It therefore records when low fees arrived in this history,
not how long a migration takes. Table 6a repeats the replay with the
same daily rates in reverse order and, separately, with a different
elasticity of ordinary demand. The 25 per cent budget then misses the
pair under the reversed record and at an elasticity of 0.25. Two runs
added afterwards, at elasticities of 0.37 and 0.44, still reach it on
days 3,314 and 3,276. The baseline budget misses it in every row of
Table 6a, and the share of original outputs able to pay for both the
first move and a later PQ spend stays between 38.2 and 39.3 per cent.
The crossing belongs to one fee sequence and one demand curve, whereas
the baseline miss and the onward gap hold across these controls.

\Needspace{15\baselineskip}

\begin{longtable}[]{@{}
  >{\raggedright\arraybackslash}p{(\linewidth - 10\tabcolsep) * \real{0.1667}}
  >{\raggedleft\arraybackslash}p{(\linewidth - 10\tabcolsep) * \real{0.1667}}
  >{\raggedleft\arraybackslash}p{(\linewidth - 10\tabcolsep) * \real{0.1667}}
  >{\raggedleft\arraybackslash}p{(\linewidth - 10\tabcolsep) * \real{0.1667}}
  >{\raggedleft\arraybackslash}p{(\linewidth - 10\tabcolsep) * \real{0.1667}}
  >{\raggedleft\arraybackslash}p{(\linewidth - 10\tabcolsep) * \real{0.1667}}@{}}
\caption{Table 6a. Fee-order and demand-elasticity controls over 3,393
days, with the planned schedule, 18 per cent dormancy and 109 vB per
input. The last column is the share of original outputs able to pay for
the first move and a later 2,136-vB spend at 0.5 sat/vB by the final day
(Section 7.2).}\tabularnewline
\toprule\noalign{}
\begin{minipage}[b]{\linewidth}\raggedright
Fee order
\end{minipage} & \begin{minipage}[b]{\linewidth}\raggedleft
Elasticity
\end{minipage} & \begin{minipage}[b]{\linewidth}\raggedleft
Budget
\end{minipage} & \begin{minipage}[b]{\linewidth}\raggedleft
Outputs moved
\end{minipage} & \begin{minipage}[b]{\linewidth}\raggedleft
Crossing day
\end{minipage} & \begin{minipage}[b]{\linewidth}\raggedleft
Able to pay for both
\end{minipage} \\
\midrule\noalign{}
\endfirsthead
\toprule\noalign{}
\begin{minipage}[b]{\linewidth}\raggedright
Fee order
\end{minipage} & \begin{minipage}[b]{\linewidth}\raggedleft
Elasticity
\end{minipage} & \begin{minipage}[b]{\linewidth}\raggedleft
Budget
\end{minipage} & \begin{minipage}[b]{\linewidth}\raggedleft
Outputs moved
\end{minipage} & \begin{minipage}[b]{\linewidth}\raggedleft
Crossing day
\end{minipage} & \begin{minipage}[b]{\linewidth}\raggedleft
Able to pay for both
\end{minipage} \\
\midrule\noalign{}
\endhead
\bottomrule\noalign{}
\endlastfoot
Recorded & 0.5 & 10\% & 45.200\% & Unreached & 39.222\% \\
Recorded & 0.5 & 25\% & 70.221\% & 3,244 & 38.252\% \\
Reversed & 0.5 & 10\% & 41.470\% & Unreached & 38.534\% \\
Reversed & 0.5 & 25\% & 49.955\% & Unreached & 38.571\% \\
Recorded & 0.25 & 10\% & 43.243\% & Unreached & 39.236\% \\
Recorded & 0.25 & 25\% & 58.349\% & Unreached & 38.242\% \\
Recorded & 1.0 & 10\% & 47.614\% & Unreached & 39.220\% \\
Recorded & 1.0 & 25\% & 75.205\% & 3,138 & 38.269\% \\
\end{longtable}

\begin{figure}
\centering
\pandocbounded{\includegraphics[keepaspectratio,alt={Figure 2. Sensitivity of original BTC value and output-count coverage in the height-900,000 cohort. Filled markers show migration by simulated day 3,393; open markers show the active ceiling under each assumed dormancy pattern. Dashed lines mark the illustrative 80 per cent value and 60 per cent output thresholds. Fee budgets and input sizes are scenario inputs. In the BTC panel, most filled and open markers nearly coincide.}]{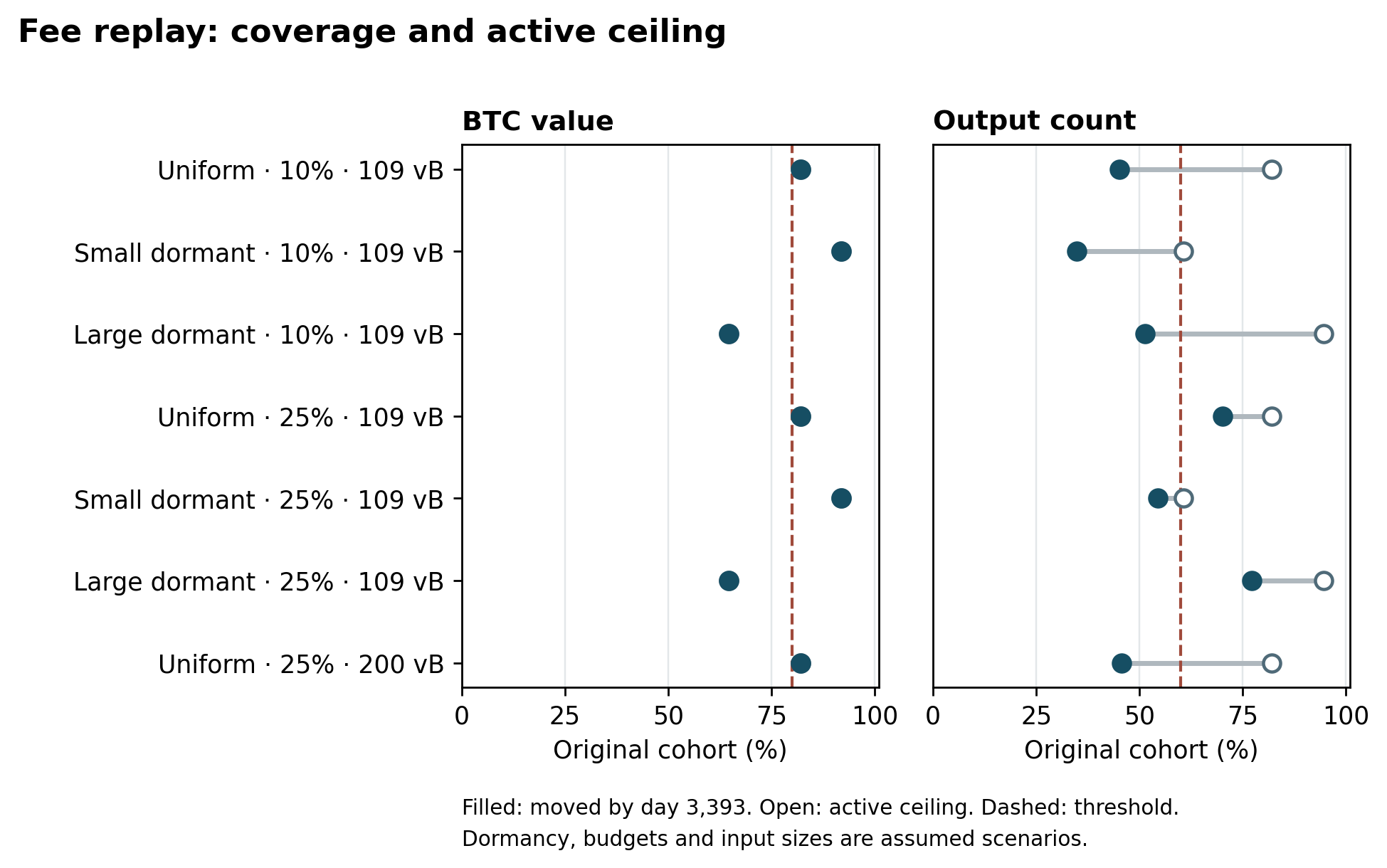}}
\caption{Figure 2. Sensitivity of original BTC value and output-count
coverage in the height-900,000 cohort. Filled markers show migration by
simulated day 3,393; open markers show the active ceiling under each
assumed dormancy pattern. Dashed lines mark the illustrative 80 per cent
value and 60 per cent output thresholds. Fee budgets and input sizes are
scenario inputs. In the BTC panel, most filled and open markers nearly
coincide.}
\end{figure}

The height-900,000 cohort contains 49,190,777 outputs worth exactly 546
satoshis each, 28.96 per cent of the count, so the count results depend
heavily on how these outputs are treated. The balance vector does not
show what they carry, and a budget proportional to satoshi value may not
describe their holders\textquotesingle{} decisions. At a 10 per cent fee
budget these inputs can bid at most 0.501 sat/vB. Only 19 daily median
rates in the long replay fall below that bid. One cheap day can make a
balance affordable without providing enough block space for every such
input to clear.

These constraints give an upper bound for the observed period under the
demand model. Suppose all active outputs worth more than 546 satoshis
spend immediately. They cover 46.09 per cent of the starting count. For
the rest, the maximum daily space available at their highest bid \(b\)
is \(C\max(0,1-\sqrt{r_t/b})\). Even allocating all this space to them
on each eligible day permits only another 7.41 million inputs over the
entire fee series. For this fixed cohort, 18 per cent uniform dormancy,
a 10 per cent budget, this historical fee series, the demand curve, a
109-vB input and the rule that each input pays its own fee, output-count
coverage by day 3,393 is bounded above by 50.45 per cent even if all
active owners are ready immediately. This bound assumes that each input
pays from its own value; a wallet that subsidises small inputs with
larger inputs lies outside it. The simulation reaches 45.20 per cent and
leaves 93.08 million outputs holding 3.578 million BTC at day 3,393. Its
near-82 per cent value coverage follows largely from the assumed uniform
18 per cent dormancy and higher bids by large active outputs, with owner
participation unmeasured. This is a bound for these fee observations and
this demand curve. It places no bound on coverage during a future
low-fee period.

The observed input file has 101,633 nonempty balance cohorts for
169,857,136 original outputs. At one fixed final time, rounding each
cohort\textquotesingle s modelled moved count down changes the total by
fewer than 101,633 outputs, or 0.059835 percentage points of the
starting count. That arithmetic observation cannot move the baseline
final count from 45.20 to the illustrative 60 per cent target. It does
not bound a crossing-day change, a BTC-value change or the error of a
feasible discrete transaction schedule; rounding the cohorts would also
alter the model\textquotesingle s exact capacity allocation.

\begin{figure}
\centering
\pandocbounded{\includegraphics[keepaspectratio,alt={Figure 3. Original output count migrated under planned adoption on the height-900,000 cohort. The horizontal line marks 60 per cent. The left panel applies historical fees retrospectively. The right panel restarts adoption on the first complete day after the snapshot. Fee floors are in sat/vB.}]{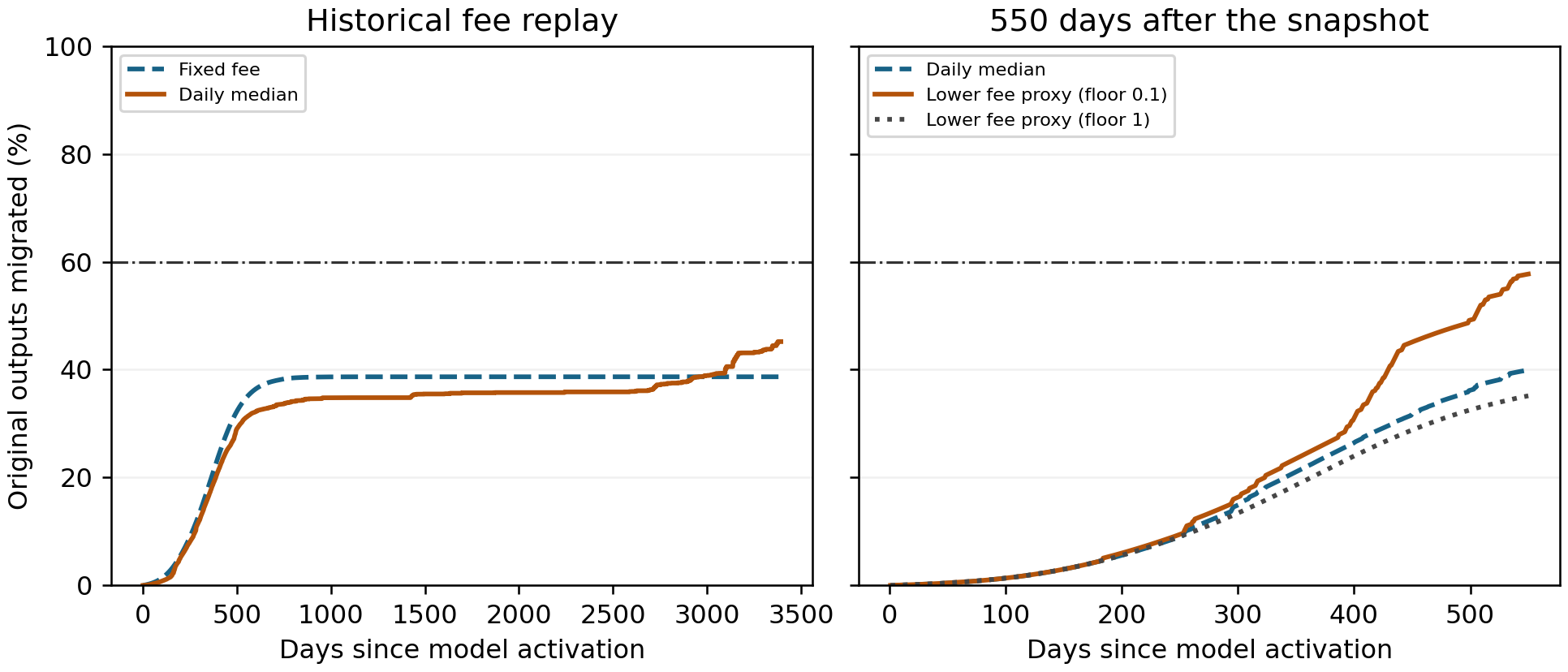}}
\caption{Figure 3. Original output count migrated under planned adoption
on the height-900,000 cohort. The horizontal line marks 60 per cent. The
left panel applies historical fees retrospectively. The right panel
restarts adoption on the first complete day after the snapshot. Fee
floors are in sat/vB.}
\end{figure}

The result also depends on which historical fee represents access to a
block. In the 550-day window, replacing the confirmed median by the
daily average of block-level 10th percentiles moves 57.73 per cent of
outputs at the baseline budget. The lower series reports whole-number
rates, including 65 days reported as zero. Applying the
model\textquotesingle s 0.1 sat/vB floor gives the 57.73 per cent
result. A floor of 1 sat/vB gives 35.15 per cent. These two treatments
illustrate the uncertainty in interpreting a rounded low-end fee.
Bitcoin Core 28.3 release notes document a 0.1 sat/vB default minimum
relay feerate while wallet fee defaults remain unchanged. They warn that
lower-rate transactions might not propagate or confirm without broad
adoption {[}Bitcoin Core release 28.3 2025{]}. An observational preprint
also finds that pool mining and default node relay of sub-1 sat/vB
transactions changed on different schedules {[}Kumar 2026{]}. A
confirmed low-rate block does not prove that a default wallet could
reliably obtain inclusion at that rate. Using the median and increasing
the budget to 50 per cent crosses 80/60 on day 469 of the same window. A
higher fee budget can change coverage while leaving an owner with less
BTC after migration. Using lower or upper balances for the grouped
inputs above 100,000 satoshis leaves the baseline count coverage
unchanged at the precision in Table 6.

Owner decisions and block access govern different parts of the sunset.
Under the transaction-share adoption replay with observed balances and
median fees, 90 per cent of active BTC moves by day 2,069, while only
44.26 per cent of original outputs move within 3,393 days. The day-2,069
result is conditional on using transaction share to approximate
readiness. At the illustrative Phase B checkpoint on day 1,841, about
53,641 legacy outputs of at least 10 BTC hold 4.93 million BTC. More
than 107.5 million outputs below 0.001 BTC hold about 3,646 BTC in
total. The middle band holds the remaining 1.23 million BTC. Adding the
assumed response to advance notice reduces the large-output residue to
31,159 and 2.86 million BTC, yet still leaves over 102 million small
outputs outstanding. That large-output residue equals the assumed 18 per
cent dormant share of outputs holding at least 10 BTC, so it restates an
input. An individual recovery procedure would face very different costs
across these groups. Output size by itself supplies no evidence of
ownership, eligibility or the cost of a claim.

These crossing days do not establish on-spend migration liveness under
Fukuda and Matsuo\textquotesingle s theorem {[}Fukuda and Matsuo
2026{]}. Their four phases track adversary capability and migration
timing, whereas S0--S5 track consensus-accepted spending paths. The
replay does not model the effective forgery delay, colluding miners or
the backbone parameters needed to apply their sufficient condition.

\subsection{7.2 Affordability of an onward PQ
spend}\label{affordability-of-an-onward-pq-spend}

The preceding percentages measure first movement; a separate replay
prices one later spend from the new output on the same height-900,000
cohort. For each modelled original input moved on day \(t\), its
continuous migration charge of 109 vB times that day\textquotesingle s
modelled clearing rate is subtracted. We then ask whether the modelled
balance stays above zero, by any fraction of a satoshi, after an
additional, integer-satoshi fee for a 2,136-vB \emph{flat-policy
PQ-branch} spend at a fixed \emph{later} rate. The 2,136-vB figure
measures the confirmed flat-policy regtest transaction in Table 12; the
proposed SHRINCS/P2MR transaction shape remains unmeasured. Section
8.1.1 repeats the calculation at sizes estimated from the Waystone
proposal. This accounting extension reproduces the original 45.200 and
70.22 per cent end-of-horizon first-movement results at 10 and 25 per
cent fee budgets, including the latter\textquotesingle s day-3,244 80/60
crossing. The expectation and two subsequent method additions were
recorded before their respective runs.

At that 25-per-cent-budget crossing, 60.183 per cent of original outputs
had moved and their gross original value was 81.999 per cent of the
cohort. Table 7 reports the stricter condition under four fixed later
fees. Its net-BTC column sums only the modelled inputs that can
individually pay both fees, after those two charges. The calculation
assumes one later PQ spend per moved original, positive but arbitrarily
small output value, the modelled daily migration fee and no
subsidisation.

\Needspace{11\baselineskip}

\begin{longtable}[]{@{}
  >{\raggedleft\arraybackslash}p{(\linewidth - 8\tabcolsep) * \real{0.2000}}
  >{\raggedleft\arraybackslash}p{(\linewidth - 8\tabcolsep) * \real{0.2000}}
  >{\raggedleft\arraybackslash}p{(\linewidth - 8\tabcolsep) * \real{0.2000}}
  >{\raggedleft\arraybackslash}p{(\linewidth - 8\tabcolsep) * \real{0.2000}}
  >{\raggedleft\arraybackslash}p{(\linewidth - 8\tabcolsep) * \real{0.2000}}@{}}
\caption{Table 7. Conditional onward-spend affordability at the
simulated day-3,244 first-movement crossing. The denominator for both
percentages is the original height-900,000 population.}\tabularnewline
\toprule\noalign{}
\begin{minipage}[b]{\linewidth}\raggedleft
Fixed later rate
\end{minipage} & \begin{minipage}[b]{\linewidth}\raggedleft
Later PQ fee
\end{minipage} & \begin{minipage}[b]{\linewidth}\raggedleft
Originals first moved
\end{minipage} & \begin{minipage}[b]{\linewidth}\raggedleft
Originals individually able to pay both spends
\end{minipage} & \begin{minipage}[b]{\linewidth}\raggedleft
Net BTC in individually able class
\end{minipage} \\
\midrule\noalign{}
\endfirsthead
\toprule\noalign{}
\begin{minipage}[b]{\linewidth}\raggedleft
Fixed later rate
\end{minipage} & \begin{minipage}[b]{\linewidth}\raggedleft
Later PQ fee
\end{minipage} & \begin{minipage}[b]{\linewidth}\raggedleft
Originals first moved
\end{minipage} & \begin{minipage}[b]{\linewidth}\raggedleft
Originals individually able to pay both spends
\end{minipage} & \begin{minipage}[b]{\linewidth}\raggedleft
Net BTC in individually able class
\end{minipage} \\
\midrule\noalign{}
\endhead
\bottomrule\noalign{}
\endlastfoot
0.1 sat/vB & 214 sats & 60.183\% & 60.183\% & 16,294,787.125601 \\
0.5 sat/vB & 1,068 sats & 60.183\% & 38.252\% & 16,294,128.297306 \\
1 sat/vB & 2,136 sats & 60.183\% & 36.184\% & 16,293,453.520104 \\
2 sat/vB & 4,272 sats & 60.183\% & 33.910\% & 16,292,185.148604 \\
\end{longtable}

The 2,136-vB cost belongs to the prototype\textquotesingle s flat-policy
PQ branch. A separate direct-key fixture weighs 8,238 units, or 2,060
vB. Changing only the later-spend size to that direct-key value reduces
the 0.5 sat/vB fee from 1,068 to 1,030 satoshis and raises the
individually fee-capable share from 38.252 to 38.339 per cent at the
same crossing day. The 0.087-percentage-point difference leaves the
count gap intact. Neither specimen measures the proposed SHRINCS and
P2MR spending path.

The 49,190,777 original outputs holding exactly 546 satoshis each cannot
individually pay a 1,068-satoshi later fee, even before their
first-movement fee is deducted. Their number can dominate the output
target while contributing little BTC value. The 10-per-cent-budget
baseline moves 45.20 per cent of original outputs by day 3,393, but only
39.222 per cent individually pass the same 0.5 sat/vB onward check. The
higher initial budget moves more outputs, including small ones, without
making an individual later spend affordable for them. It can also spend
more of an eligible input\textquotesingle s value on the first move.

Two controls expose what the individual assumption costs. In an
optimistic arithmetic case, one later PQ fee is shared equally across
100 same-balance moved originals with no additional aggregation
overhead. All 60.183 per cent of first-moved originals at the crossing
pass that 0.5 sat/vB \emph{per-input share} check. The control is a
fee-allocation calculation; construction of a Bitcoin batch and common
ownership remain untested. In a separate one-to-one case, an external
payer covers each later fee; all first-moved inputs retain a positive
modelled balance, but the payer would contribute 1,091.770298 BTC across
those inputs at 0.5 sat/vB.

The affordability calculation is still more permissive than an E6
owner-access finding. The balance vector contains no destination policy,
key-possession record or script-class join, and the calculation omits
relay dust rules and later wallet costs. Both the 60.183 per cent
first-movement crossing and the 38.252 per cent individual fee test are
modelled quantities. Neither can establish that a corresponding share of
Bitcoin outputs has a recoverable PQ authorisation path. A cutoff report
needs those three measures separately: attributable first movement,
costed onward-spend capacity under a stated construction and evidence of
actual continued access.

\section{8. Evaluation of current
proposals}\label{evaluation-of-current-proposals}

The reviewed proposals address different transition checkpoints, and a
proposed consensus mechanism may still leave wallet obligations or
activation decisions open. Table 8 compares the primary texts and
selected sketches checked through 13 December 2026, with the Waystone
row added from its text of 17 December.

\begin{longtable}[]{@{}
  >{\raggedright\arraybackslash}p{(\linewidth - 4\tabcolsep) * \real{0.3333}}
  >{\raggedright\arraybackslash}p{(\linewidth - 4\tabcolsep) * \real{0.3333}}
  >{\raggedright\arraybackslash}p{(\linewidth - 4\tabcolsep) * \real{0.3333}}@{}}
\caption{Table 8. Coverage of the transition
checkpoints.}\tabularnewline
\toprule\noalign{}
\begin{minipage}[b]{\linewidth}\raggedright
Proposal
\end{minipage} & \begin{minipage}[b]{\linewidth}\raggedright
Checkpoints addressed
\end{minipage} & \begin{minipage}[b]{\linewidth}\raggedright
Outstanding decision or test
\end{minipage} \\
\midrule\noalign{}
\endfirsthead
\toprule\noalign{}
\begin{minipage}[b]{\linewidth}\raggedright
Proposal
\end{minipage} & \begin{minipage}[b]{\linewidth}\raggedright
Checkpoints addressed
\end{minipage} & \begin{minipage}[b]{\linewidth}\raggedright
Outstanding decision or test
\end{minipage} \\
\midrule\noalign{}
\endhead
\bottomrule\noalign{}
\endlastfoot
P2TRv2 & Supports coexistence through a visible curve key path and a
post-quantum option (E2) {[}Wuille 2026a; Poinsot 2026b{]}. & At-rest
safety while the curve-only path remains valid depends on the curve
assumption. E3 requires disabling in time. \\
BIP 360 & P2MR removes the always-visible key path and identifies key
reuse as a source of exposure (E2a) {[}Beast et al. 2026{]}. & The
output format leaves the post-quantum verifier (E1), surviving wallet
policy (E2c) and disabling rule to other work. \\
December design, superseded by Waystone & Names a candidate signature
(E1), asks wallets to retain a SHRINCS path (E2c) and distinguishes leaf
types at disabling (E4) {[}Poinsot et al. 2026; Poinsot 2026a{]}. &
Specify which scripts each leaf version permits and whether every valid
script in the proposed post-quantum cryptography (PQC) leaf version must
execute a PQ signature check. Check for shared curve keys across paths
(E2b). Establish when to disable independently of voluntary tripwire
disclosure (E3). \\
Waystone & Names candidate signatures with typed keys and explicit
hybrids (E1). Removes the tripwire, the expected disabling and the
required SHRINCS path {[}Wuille 2026c{]}. & Publish the script, witness
and signature-message encoding. Decide whether curve-only key types
could later be restricted and how outputs without a post-quantum path
would then be treated (E3, E2c). Check for a P-521 secret shared between
a curve-only key and a hybrid key (E2b; Section 8.1.1). \\
Deferred-verification sketch & Proposes committing to new public-key
types while deferring PQ signature verification to a later soft fork
{[}pyth 2026{]}. & Such outputs would still depend on their active curve
checks until the new verifier is specified and enforced. The first phase
cannot satisfy this study\textquotesingle s S1 PQ-authorisation
condition. Its eventual upgrade and wallet-restoration rules need
separate analysis. \\
BIP 361 & Defines two legacy restrictions and assigns a role to recovery
(E5) {[}Lopp et al. 2026{]}. & Specify who can satisfy the rescue rule
and which output-creation cases Phase A covers, including change and
coinbase rewards. Before Phase B, measure outstanding BTC and output
count against declared thresholds (E6). \\
Prepared and unprepared recovery framework & Distinguishes earlier
enrolment from claims made only after a curve break and separates
evidence based on hidden public data from essential secrets (E5)
{[}adiabat 2026{]}. & Does not select one entitlement rule or settle the
theft-versus-lockout choice for every existing script class. \\
Pre-cutoff succession draft & Proposes outpoint-specific PQ enrolment,
role-based announcements, delays and owner cancellation for heirs and
delegates (E5) {[}Bishop 2026{]}. & Finalisation still requires the
original script. The draft leaves its interaction with a later
legacy-signature cutoff and non-SegWit txid stability open; its post
supplies no tested consensus implementation. \\
PQKB key-binding draft & Proposes an in-place ML-DSA binding for
selected existing Bitcoin key templates. A bound spend requires both the
old and bound PQ signatures; a separate optional flag day could freeze
unbound keys (E2 and E5) {[}Schreck 2026{]}. & Security assumes the
first binding was buried before the old secret became computable. A lost
PQ key cannot be replaced under its stated rule, multisig is excluded
and bound spends remain curve-dependent at S5. The reported Core and
Lean checks have not been reproduced here. \\
\end{longtable}

The scorecard can be read by the object each proposal changes. Table 9
separates an output commitment from a verifier, a rule for old-key
spending and a rule for residual coins. These components may be combined
in a future design, but none of the cited texts makes the other
components follow automatically.

\begin{longtable}[]{@{}
  >{\raggedright\arraybackslash}p{(\linewidth - 4\tabcolsep) * \real{0.3333}}
  >{\raggedright\arraybackslash}p{(\linewidth - 4\tabcolsep) * \real{0.3333}}
  >{\raggedright\arraybackslash}p{(\linewidth - 4\tabcolsep) * \real{0.3333}}@{}}
\caption{Table 9. Selected Bitcoin migration ideas by the object they
change. This is a functional taxonomy, not a list of activated rules or
an exhaustive survey.}\tabularnewline
\toprule\noalign{}
\begin{minipage}[b]{\linewidth}\raggedright
Object changed
\end{minipage} & \begin{minipage}[b]{\linewidth}\raggedright
Examples in the cited literature
\end{minipage} & \begin{minipage}[b]{\linewidth}\raggedright
What that change alone cannot establish
\end{minipage} \\
\midrule\noalign{}
\endfirsthead
\toprule\noalign{}
\begin{minipage}[b]{\linewidth}\raggedright
Object changed
\end{minipage} & \begin{minipage}[b]{\linewidth}\raggedright
Examples in the cited literature
\end{minipage} & \begin{minipage}[b]{\linewidth}\raggedright
What that change alone cannot establish
\end{minipage} \\
\midrule\noalign{}
\endhead
\bottomrule\noalign{}
\endlastfoot
Commitment to spending paths & BIP 360\textquotesingle s P2MR and the
P2TRv2 debate {[}Beast et al. 2026; Wuille 2026a{]}. & Availability,
security or restoration of a PQ signature leaf. \\
Signature and script verification & The December leaf design and the
possible Lamport use of OP\_CAT {[}Poinsot et al. 2026; Heilman and
Sabouri 2023{]}. & That every accepted path requires a PQ check or that
Taproot\textquotesingle s classical key path has retired. \\
Protection of a later old-key spend & An advance commit/reveal sketch
and signature lifting {[}Dryja 2025; Sattath and Wyborski 2024{]}. & A
universal entitlement route for outputs whose public keys were already
exposed. \\
In-place binding of an old key to a PQ key & PQKB\textquotesingle s
first-confirmed per-key binding with later both-required spends
{[}Schreck 2026{]}. & An owner claim if the old key was already
compromised, replacement of a lost bound PQ key or curve-free S5
spending. \\
Rate of release from legacy outputs & The unnumbered Hourglass V2 P2PK
draft {[}Beast and Casey, undated{]}. & Protection of the owner against
a claimant who can forge the P2PK signature. \\
Restriction of legacy outputs & Draft BIP 361 {[}Lopp et al. 2026{]}. &
A specified rescue proof or an empirically justified cutoff height. \\
Claim after an old-key restriction & Prepared-recovery framework,
succession draft and this paper\textquotesingle s ticket fixture
{[}adiabat 2026; Bishop 2026{]}. & Exclusive ownership when the old key
was compromised before enrolment. \\
\end{longtable}

Hourglass V2 would permit at most one P2PK input per block and would
require the transaction to return all but at most 1 BTC to the same P2PK
script when a larger P2PK output is spent. Its purpose is to slow net
release from the exposed-key stock. The repeated P2PK script remains
governed by the same key, so this rate constraint does not stop a
key-recovery adversary from competing for the permitted release {[}Beast
and Casey, undated{]}. The draft says that moving all P2PK coins under
its rules would take more than 32 years, which changes the capacity
assumptions in Section 7.

Dryja\textquotesingle s commit/reveal sketch requires an earlier
on-chain commitment before an elliptic-curve spend and discusses a delay
to blunt a claimant who learns a previously hidden public key from the
owner\textquotesingle s later spend. Its stated scope excludes known-key
outputs. Signature lifting instead studies selected circumstances in
which key derivation or publication of a public-key hash already
includes a PQ one-way step. It addresses owners who missed an earlier
migration, without implying that every legacy output can be recovered by
that construction {[}Dryja 2025; Sattath and Wyborski 2024{]}. Both
proposals change the evidence an old-key claimant can present while
leaving the timing of ordinary legacy-spend restrictions open.

BIP 347 specifies OP\_CAT for tapscript and lists Lamport signatures as
a possible application. Its own motivation warns that a Taproot key path
would still bypass a PQ script path under a discrete-log break. The
status of the BIP text does not imply that the opcode or a complete PQ
wallet policy is active on Bitcoin {[}Heilman and Sabouri 2023{]}. This
is why E1 and E2 ask for the verifier and all accepted output paths,
rather than crediting an opcode proposal as a migration destination.

These texts address different objects. BIP 360 changes the output
commitment and explicitly limits its protection to long-exposure
attacks. The December design specifies candidate authorisation leaves
for new outputs but takes no group position on freezing legacy outputs.
BIP 361 proposes a legacy sunset while leaving the rescue protocol to
later work. The recovery framework classifies the evidence available to
a claimant and the resulting theft-versus-lockout choice {[}Beast et al.
2026; Poinsot et al. 2026; Lopp et al. 2026; adiabat 2026{]}. Our
contribution is a conditional transition test of those separate
decisions, including counterexamples to the experimental rules; it is
not a new output format, signature construction or general recovery
principle.

The December design explicitly asks wallets to retain a SHRINCS spending
path when they use an upgradeable output with a disableable
elliptic-curve leaf. The post, as edited on 8 December 2026 to add
secp256k1 hybrid options, offers corresponding curve choices in the two
leaf types. A wallet can select those choices with independent keys, but
the choice of algorithms alone does not establish key separation. The
formal result supports a concrete descriptor check for that first gap.
The second gap is operational. Evidence that a tripwire has remained
silent cannot establish that the curve still holds. BIP 361 addresses a
different decision. Even if every upgraded wallet passes the descriptor
check, a scheduled legacy restriction still affects every owner left
behind.

\subsection{8.1 Proposed migration policy for the December
design}\label{proposed-migration-policy-for-the-december-design}

The December design\textquotesingle s new output would first need a
complete, reviewed verifier specification and activation. A subsequent,
separately activated rule could retire curve-only leaves in those
outputs. Restrictions on legacy outputs require their own proposal,
including a rule for the residual population. This division follows the
design authors' distinction between the two sets of outputs {[}Poinsot
et al. 2026{]}. The wallet defaults, reporting cadence and decision
criteria below are our policy choices. The models test specific spending
and migration assumptions within a design that still needs the verifier
and activation checks above. Section 8.1.1 records what changes under
the Waystone revision.

\textbf{Before accepting deposits (model and policy judgement).} A
wallet should offer the new output type only after activation and after
a restore test demonstrates that its supported signers can spend using
the post-quantum branch under the proposed post-disable rules. A
SHRINCS+P-521 branch suffices for the modelled S3 curve-leaf retirement
only while the P-521 co-signature remains available. It does not furnish
a curve-free S5 route. If a wallet wants the same output to remain
spendable after retirement of every curve verifier, its funding policy
must also commit to a usable Q-only branch or plan a further authorised
move before S5. A Q-only alternative forfeits the both-required hedge
against Q compromise once its key is exposed. Test the actual custody
threshold and backup procedure, including loss or replacement of a
device. Stateful SHRINCS requires a durable monotonic counter. The draft
requires persisting its increment \emph{before} computing each stateful
signature and forbids concurrent signing under one key; an abandoned
transaction, replacement or reorganisation cannot roll the counter back.
A signer restored from a static backup without verified current counter
state must refuse the stateful path and use the stateless path
{[}conduition et al. 2026{]}. A consensus-rule or signer incompatibility
should block issuance of that wallet policy. The owner should learn this
before funding the output.

The state-reuse mechanism was exercised in a separate one-time-signature
surrogate. A Lamport key used at the same index on chosen all-zero and
all-one digests disclosed enough secret values to assemble a valid
signature on a third mixed digest. Two unsynchronised signers reproduced
that result. An atomic index allocator prevented the same assembly
across two different indices, and a modelled restore guard refused stale
state before a separate SLH-DSA fallback signature verified. The
chosen-digest Lamport case illustrates why a one-time index must not
repeat. It is neither a practical forgery of SHRINCS nor a test of its
specified signer, counter persistence or fallback on a Bitcoin output.

The restore test must reconstruct the \emph{same} public key and
committed script root. SHRINCS key generation takes a 48-byte seed and a
two-byte stateful-tree structure; the draft says a pruning
implementation must repeat its pruning strategy when regenerating a key
{[}conduition et al. 2026{]}. A mnemonic-only restore is insufficient
unless the wallet fixes or backs up those choices, the PQ derivation
path and the full output policy. The signer should validate an imported
tree shape and depth before key generation, since the draft warns that
attacker-controlled choices can cause failure or excessive work. Before
first funding and after a restore, the signer should check its
regenerated PQ public key and a stateless signature against the
committed leaf, while the wallet checks the reconstructed root. The
December discussion also acknowledges that SHRINCS lacks a BIP 32-style
public derivation mechanism {[}Poinsot 2026a{]}. A watch-only
coordinator therefore needs a documented supply of per-output PQ public
keys or a deliberate key-reuse policy rather than assuming it can derive
fresh SHRINCS keys from a curve xpub. The latter choice expands
cross-output exposure and makes state-counter coordination more
consequential. No deployed wallet restore or watch-only issuance was
tested here.

Signer correctness needs its own test. If a coexistence wallet uses
P-521 ECDSA, it must review nonce generation and key handling separately
from node verification. Biased P-521 ECDSA nonces exposed private keys
in an unrelated PuTTY implementation {[}PuTTY Project 2024{]}. That
incident illustrates a failure class; it is not evidence of a flaw in
the proposed Bitcoin signer or this regtest verifier.

The December post describes `Tapscript-like Scripts' and lists signature
options for the two proposed leaf versions {[}Poinsot et al. 2026{]}. It
does not yet give full script semantics from which this study can
establish that every permitted script in the PQC leaf version executes a
PQ signature check. That is a specification question, not evidence that
a no-signature script is permitted. Before using leaf version as an
exposure label or crediting an E6 receipt, an independently checked
verifier specification must identify every accepted path and its
authorisation condition. A wallet\textquotesingle s plan to include a PQ
emergency leaf does not by itself impose that condition on all outputs
or on any optional curve-only leaf.

\textbf{During coexistence (model and policy judgement).} The default
receive policy should omit the optional curve-only leaf where wallet
functions permit. A wallet that needs the curve path should issue fresh
keys for every output and use independent curve keys for the curve-only
and hybrid leaves. It should check shared derivation ancestors as well
as key equality. A disclosed BIP 32 xpub on a common ancestor
invalidates the independence assumption once the curve can be broken
{[}Wuille 2012{]}. Under that threat, the wallet should treat all curve
descendants of the exposed ancestor as one compromise domain, including
descendants reached through hardened steps after the ancestor scalar is
recovered. This describes key recovery, while exploitability of a
particular output still depends on its committed spending paths and
disclosure. If the wallet cannot rule out that exposure, it should not
claim C3\textquotesingle s protection from distinct child keys; it
should omit the curve-only leaf or use independently generated signing
material with no common disclosed ancestor for a newly funded output.
The wallet should treat extended public keys and descriptors as
exposure-sensitive and retain the material needed to reconstruct the
surviving branch. Spending through a hybrid leaf during coexistence is
permissible under the separation, derivation and non-disclosure
conditions in Section 6. For a previously funded shared-key
configuration, using a hybrid spend while the curve path remains valid
can reveal the shared key. A wallet should identify such configurations
locally and flag them for early migration while their existing
authorisation remains trustworthy. It should avoid presenting a second
signature as a cure for an exposed alternative path.

Wallets should direct change and new receipts to the upgraded policy by
default. Offer owners a fee estimate in satoshis and as a fraction of
the migrated value. Start notifications with known public-key exposure,
then offer fee-aware batching where custody and privacy rules permit.
Exchanges and custodians can test their own signing and restoration
procedures and report aggregate coverage without publishing customer
descriptors. Wallets must distinguish an output already moved from one
merely ready or queued.

\textbf{Disabling curve-only leaves in upgraded outputs (model and
activation judgement).} Publish a readiness report at regular block
heights. The cadence and contents of readiness reports remain a policy
choice. Any proposed cadence should be tested against reporting latency,
chain reorganisations and the time needed for independent replication;
this paper supplies no basis for a 2,016-block interval. In ordinary
operation, the trigger for proposing activation is the combination of
(i) public evidence that supported wallet and custody policies still
work with curve-only leaves disabled and (ii) a documented assessment
that continuing to accept a curve-only spend presents unacceptable risk
within the time required to coordinate a fork. The readiness evidence
should include independent implementations reproducing valid recovery
spends and rejecting spends below the intended threshold, a public list
of unsupported policy classes and advance notice of the proposed
activation height. A verified cryptanalytic result applicable to the
relevant curve, with resource estimates independently evaluated against
key exposure and confirmation times, can justify the risk assessment
before theft is observed. A break of secp256k1 warrants immediate review
of legacy outputs. Its relevance to a P-521-only path requires separate
evidence.

The reports inform a public activation proposal. Nodes enforce the
adopted rule at its specified height. Neither wallet telemetry nor a
committee's risk judgement should become a consensus oracle. If a valid
tripwire event already has an effect under the activated design, nodes
apply that effect as specified. Silence supplies no evidence that the
curve remains sound {[}Poinsot et al. 2026{]}. If credible evidence of
imminent loss arrives before normal readiness, publish the affected leaf
classes and the access failures an accelerated fork would cause. Decide
the emergency restriction explicitly for the threatened class. A
surviving hybrid may continue to require its curve signature alongside
SHRINCS. Removing that verification operation would require another
policy and spendability check.

\textbf{Restricting legacy spends (migration replay, regtest and policy
judgement).} At the cohort height, fix the original population and
denominators. At each review publish lower and upper historical-movement
fractions for both measures, the genuinely unspent original BTC and
output count and the spent originals whose destination cannot be
classified. Publish a separate current-UTXO exposure census, including
later legacy outputs. Identify outputs whose existing consensus timelock
or coinbase maturity prevents an immediate move, even if the owner has
the keys; the daily migration replay does not represent those
constraints {[}Bitcoin Core consensus 2025{]}. The strict P2WSH
surrogate in Section 8.5 traps mature CHECKLOCKTIMEVERIFY (CLTV),
CHECKSEQUENCEVERIFY (CSV) and delayed-sweep spends, while its broad
grace alternative leaves classical signing available. Do not identify
the complement of credited migration with unspent legacy coins in a
live-chain report. Use the proposed BIP 361 phases as decision
checkpoints. Before restricting new legacy payments, confirm that
holders can receive to the new type and still move existing funds.
Before considering a restriction on old spends, publish the chosen
historical-movement thresholds with uncertainty bounds, assess present
output exposure separately, test a residual-owner rule for each affected
script class and disclose what public data cannot establish about
private paths or signer access. Where the lower bound on verifiably
qualifying movements misses either threshold, the proposed cutoff lacks
the stated coverage evidence. We use 80 per cent of BTC and 60 per cent
of outputs as a planning test. Passing it opens a decision on the
residual; it does not establish owner access. In the 25-per-cent-budget
replay, first movement crosses that pair while only 38.252 per cent of
original outputs can individually fund one later 2,136-vB PQ spend at an
assumed 0.5 sat/vB (Section 7.2). A readiness report should price the
actual adopted PQ witness and disclose the value and count needing
aggregation or a subsidy. It must still check key possession and the
surviving policy. A Merkle commitment conceals its private branches, so
public coverage cannot establish post-disable spendability for every
upgraded output. The threshold pair is a sensitivity test, not a
sufficient condition for activation; an indeterminate lower bound blocks
a positive threshold finding. The branch and mempool tests in Appendix
G.3.2 show that last-height confirmation may be reversed and template
validity at the rule change needs its own check.

\textbf{The final retirement of classical verification (S5 model and
deployment judgement).} S5 requires a separate transition from outputs
whose only remaining valid branch still verifies P-521 or secp256k1.
Before that transition, wallets should enumerate every unspent hybrid
policy they control, restore all PQ signing material and move its value
to a policy with a PQ-only spend that the owner can satisfy. This wallet
inventory cannot reveal the hidden policies or missing keys of other
owners. A network-level assessment must separately classify Taproot key
paths, legacy scripts, upgraded hybrids and rescue exceptions by
currently outstanding value and count, with an unclassified category.
Where the current output contains a PQ-only alternative, an owner may
instead retain the output if the adopted rule continues to accept that
branch. A consensus change must disable the both-required branch as a
whole; treating its curve check as automatically true would reduce the
threshold and change the authorisation policy. Legacy rescue routes that
still verify ECDSA or Schnorr also need a replacement proof or must be
excluded, with the locked value recorded. The symbolic test in Section
6.1 shows both hybrid-only freezing and the Q-only single-scheme risk. A
deliberate mutation removing Q verification from an S+Q branch falsified
its all-traces authorisation lemma, checking that this premise carries
the proof. The paper supplies no general conversion or proof for all
legacy scripts. S5 could eliminate curve verification while locking some
of the value held in those scripts, but such a rule would not pass E7's
continued-access test. E7 should be assessed output class by output
class, with privacy-preserving operational evidence where policy
commitments conceal the alternatives. The chain must also be able to
validate historical blocks under their original rules; retirement
concerns new spend validity, not rewriting history.

\textbf{Coins outstanding at the decision height (regtest and
entitlement judgement).} Our default while ordinary legacy authorisation
remains credible is to keep a migration spend available to a qualifying
post-quantum destination. A rescue path should enter consensus only
after its proof of entitlement, coverage by script class and
verification cost have been independently evaluated. When the legacy
signature itself can be forged, a claimant needs evidence that
distinguishes the owner from a holder of the compromised signing key.
Section 8.3 tests an outpoint-specific commitment under an exclusive-key
enrolment assumption and shows a rival registration when the legacy key
is already compromised. Legacy outputs lacking any such evidence require
a separate decision {[}Lopp et al. 2026{]}. A confirmed break would
force an explicit choice between continued forgery exposure and loss of
access for owners without independent recovery evidence. The experiments
show consequences of a narrow suspension rule; they do not establish
which emergency rule Bitcoin participants should adopt. Under such a
rule, outputs without a usable proof would remain locked pending an
adopted recovery rule, potentially indefinitely. That choice would
sacrifice access for some honest owners to prevent unauthorised
transfers. It would neither assign coins to another party nor establish
who lost a key.

Use the same entitlement rule regardless of balance or age. Large
custodians may be able to prepare individual claims, whereas small
balances may need batching or voluntary fee support for recovery to be
economically usable. The simulated residual by size in Section 7.1
motivates testing those costs. It provides no basis for labelling
dormant coins abandoned, awarding them to miners or giving a large
holder weaker proof requirements.

\subsubsection{8.1.1 The Waystone revision of 17 December
2026}\label{the-waystone-revision-of-17-december-2026}

After the analysis above was completed, the authors of the December
design replaced it with a revised proposal named Waystone {[}Wuille
2026c{]}. Waystone retains SHRINCS, P-521 and optional secp256k1 hybrids
in a P2MR output, but it has one leaf type with BIP 342 script
semantics, in which a prefix byte on each public key selects the
signature scheme or an explicit hybrid. The explicit hybrid is one key
type whose SHRINCS signature also covers the P-521 signature. Waystone
removes the tripwire and the expectation that curve-only spending will
later be disabled, no longer requires a SHRINCS backup branch, names a
Schnorr-based P-521 scheme and offers no standalone secp256k1 key. Its
authors add that a tripwire could be offered separately as an opt-in
through a further leaf type, while the first leaf type would stay
unencumbered. The post gives no byte-level encoding. A separate forum
draft of 20 December 2026, Stonehedge, would add a standalone secp256k1
key type with a tripwire to Waystone {[}shafemtol 2026{]}. It is not
evaluated here.

Three checks were repeated against that text: the Tamarin theory of
spending paths, the threshold enumeration and the later-spend size
calculation (Table 9a). Expectations were recorded before the first run.
A second automated check of that run found no incorrect result but
narrowed three of its readings and showed that the first theory omitted
the leaf from the signed message. The Tamarin results below are those of
a second theory that binds the leaf, which we assume from
Waystone\textquotesingle s adoption of BIP 342 semantics, since the post
defines no signature message {[}Wuille et al. 2020b{]}. That
run\textquotesingle s expectations were written after that check and are
not blind. The enumeration and four of the seven sizes come from the
first run. No Waystone verifier was built or run, and the regtest images
keep their own experimental formats.

\begin{longtable}[]{@{}
  >{\raggedright\arraybackslash}p{(\linewidth - 4\tabcolsep) * \real{0.1700}}
  >{\raggedright\arraybackslash}p{(\linewidth - 4\tabcolsep) * \real{0.2500}}
  >{\raggedright\arraybackslash}p{(\linewidth - 4\tabcolsep) * \real{0.5800}}@{}}
\caption{Table 9a. Checks repeated against the Waystone text. The typed
rule is this paper\textquotesingle s hypothetical and forms no part of
Waystone.}\tabularnewline
\toprule\noalign{}
\begin{minipage}[b]{\linewidth}\raggedright
Check
\end{minipage} & \begin{minipage}[b]{\linewidth}\raggedright
Method
\end{minipage} & \begin{minipage}[b]{\linewidth}\raggedright
Outcome
\end{minipage} \\
\midrule\noalign{}
\endfirsthead
\toprule\noalign{}
\begin{minipage}[b]{\linewidth}\raggedright
Check
\end{minipage} & \begin{minipage}[b]{\linewidth}\raggedright
Method
\end{minipage} & \begin{minipage}[b]{\linewidth}\raggedright
Outcome
\end{minipage} \\
\midrule\noalign{}
\endhead
\bottomrule\noalign{}
\endlastfoot
Key separation & Tamarin theory of typed keys with the leaf bound into
each signed message; 19 lemmas verified & With one P-521 key in a
curve-only path and in an explicit hybrid path, the
owner\textquotesingle s hybrid broadcast reveals the key, and an
attacker who breaks it before confirmation can confirm a competing spend
through the curve-only path. When the owner never broadcasts through the
curve-only path, no other output reuses the key and SHRINCS is unbroken,
every such theft needs the owner\textquotesingle s hybrid broadcast and
the break of that key beforehand. With distinct keys, no curve-path
broadcast and no P-521 key reuse, the hybrid spend stays the
owner\textquotesingle s while SHRINCS holds. \\
Explicit and script-level hybrids & Same theory & Stealing either needs
both keys broken. After a P-521 break alone, an authorised spend through
a script-level hybrid can confirm with a witness the owner never made,
whereas every confirmed witness of the explicit hybrid is the
owner\textquotesingle s while SHRINCS holds. A SHRINCS break alone
changes the explicit hybrid\textquotesingle s witness. \\
P-521-only outputs & Same theory & Without key reuse, theft needs an
earlier owner broadcast, after which a P-521 break suffices. \\
Disabling by key type & Definition of the typed rule, with an
enumeration of k-of-n scripts as a consistency check & By construction
the typed rule equals the intended rule for scripts built from
Waystone\textquotesingle s key types. It leaves no spend for a
P-521-only output, for a hybrid emulated in script with a curve-only key
or for a threshold that depends on curve-only signers. \\
Later-spend size & 25 per cent budget replay at seven estimated sizes &
At 0.5 sat/vB and the day-3,244 crossing, every first-moved original,
60.183 per cent of the cohort, can pay for a later spend of up to 818
vB. The share is 42.101 per cent at the largest stateful SHRINCS
signature and 39.611 per cent for stateless SHRINCS. \\
\end{longtable}

Condition E2b carries over to typed keys, because it concerns which
checks share a secret. In the typed-key theory, an output that commits
one P-521 key both alone and inside an explicit hybrid is exposed when
its owner spends through the hybrid. The broadcast reveals the key, and
an attacker who breaks it before the spend confirms can confirm a
competing spend through the curve-only path, as with C2 under the
December leaf types. The theory has no timing and grants the attacker
that race. A further lemma shows that, when the owner never broadcasts
through the curve-only path, no other output reuses the key and SHRINCS
is unbroken, every such theft needs the owner\textquotesingle s hybrid
broadcast and the break of that key beforehand. Distinct P-521 keys
restore authorisation under the conditions that applied to C3, namely no
broadcast through the curve-only path, no reuse of a P-521 key in
another output and an unbroken SHRINCS. The descriptor check proposed
for coexistence therefore applies to Waystone scripts with
\textquotesingle leaf\textquotesingle{} read as
\textquotesingle key\textquotesingle.

The theory also encodes the reason Waystone gives for explicit hybrid
key types and confirms its consequence for the witness. A hybrid
emulated in script from a P-521-type check and a SHRINCS-type check is
as hard to steal as the explicit hybrid, since each needs both keys
broken. The two differ in the witness. Once P-521 is broken, a third
party can replace the P-521 signature of a script-level hybrid and the
authorised spend still confirms, with a witness the owner never
produced. The explicit hybrid\textquotesingle s SHRINCS signature covers
the P-521 signature, so every confirmed witness is the
owner\textquotesingle s while SHRINCS holds. The protection is
one-sided, since a SHRINCS break alone lets a third party change the
explicit hybrid\textquotesingle s witness. Which signature covers which
is an input taken from the post, so the theory does not test whether a
real construction has that property. The results are symbolic and
inherit the idealised signatures of Section 5. In particular they assume
that a SHRINCS signature cannot be altered without its key, the
condition the Waystone post itself attaches to the claim, and they do
not cover the secp256k1 variants.

Binding the leaf into the signed message matters for the shared-key
output. In the first theory, which signed only the output and the
destination, the P-521 signature from the owner\textquotesingle s hybrid
broadcast confirmed the same destination through the curve-only path
with no break at all. This is the cross-leaf replay that the
signature-message repair of Section 8.2.1 removed from the regtest
image. With the leaf bound, every confirmed witness of the shared-key
output is the owner\textquotesingle s unless a key is broken, and all
earlier lemmas still verify.

Waystone has no counterpart to state S3. Its authors removed the
expectation of disabling, accept that this complicates a later migration
to stronger cryptography and intend the first leaf type to stay
unencumbered {[}Wuille 2026c{]}. The opt-in route they leave open, a
further leaf type, resembles the leaf-level retirement of the December
design, under which the surviving policy is written directly (Section
6). The typed rule is a different case. It is a forced restriction on
the first leaf type, after which a check against a curve-only key type
cannot succeed. The authors do not propose it, and we examine it only
because a later break of P-521 could prompt such a proposal. Typed keys
would let that rule name what it disables, so it would state the
intended threshold policy directly, where the three script-level rules
of Section 6 had to infer it. This follows from the
rule\textquotesingle s definition, and the enumeration in the experiment
record only confirms the bookkeeping. The cost would fall on outputs
that hold no post-quantum path. Under the typed rule a P-521-only
output, a hybrid emulated in script with a curve-only key and any
threshold that depends on curve-only signers have no valid spend. The
December design asked wallets to retain a SHRINCS path, whereas Waystone
makes that path optional. P2MR hides unrevealed scripts, so an observer
cannot distinguish such an output from a protected one before it is
spent, and movement into the new output type cannot be credited as
post-quantum protection in an E6 readiness count.

The affordability gap of Section 7.2 depends on the size of the later
spend. Virtual sizes were estimated from the byte counts in the Waystone
post under an assumed encoding of one input, one output, a one-key leaf
script with a one-byte type prefix and a two-leaf control block. The
encoding also assumes no sighash-type byte, annex or secp256k1 component
and an element-size limit raised for SHRINCS signatures, which the post
announces without figures. None of the Waystone sizes is measured. Only
the later fee changes, so first movement is the same by construction. At
0.5 sat/vB and the day-3,244 crossing, every first-moved original can
pay for a later spend of up to 818 vB. Requiring one whole satoshi to
remain lowers that size to 816 vB. Under the assumed encoding 818 vB
covers a 154-vB P-521 spend, which carries no post-quantum signature,
and SHRINCS-only spends with stateful signatures of up to 2,804 bytes.
Just above that size the share falls to 46.090 per cent. For a
SHRINCS-only spend it is 42.101 per cent at the largest stateful
signature of 4,615 bytes and 39.611 per cent for a stateless signature.
The explicit hybrid gives 42.020 and 39.526 per cent at the same two
signature sizes. The position of the drop follows from the
replay\textquotesingle s assumptions and not from SHRINCS. The 25 per
cent budget leaves a 546-satoshi output about 410 satoshis, and a later
fee at or above that amount excludes the cohort.

Three parts of the policy in Section 8.1 change under Waystone. The
restore test of a post-quantum branch remains our wallet default before
accepting deposits, but the design no longer requires that branch, and
an output without one has no post-quantum route past a failure of P-521.
A P-521 and secp256k1 hybrid without that branch would then rest on
secp256k1 alone. During coexistence, the key-separation check applies to
any P-521 secret shared between a curve-only key and a hybrid key, and
the witness result favours the explicit hybrid type over a script-level
combination. The readiness reporting described for disabling curve-only
leaves has no counterpart in Waystone, which plans no such step, and its
tripwire clause no longer applies. That reporting would matter only if a
restriction were later proposed, and it would then have to count the
outputs and policies that hold no post-quantum path. For legacy
restrictions the advice to price the adopted witness stands, and the
estimates above show how far that price depends on the signature form.

\subsection{8.2 Executing the transition on Bitcoin
regtest}\label{executing-the-transition-on-bitcoin-regtest}

The first patch confirmed PQ and both-required spends after disabling
its curve-only branch. It also rejected a spend before activation that
the old rules accept, and it admitted a migration into an output whose
only branch was already disabled. Later test images separated the
experimental output shapes. One combined image rejected a signature
reused across branches and removed a queued transaction that had become
invalid at activation. A connected old miner and two upgraded nodes also
split after a block valid only under the old rules (Section 8.5.6).
These results, including the failures, concern our own experimental
rules and not a reviewed proposal. Table 10 records the outcomes at each
fixed height. The rules extend Core 29.0 on regtest and use SLH-DSA with
flat policy commitments.

The transaction fixtures used Docker regtest without external Internet
access; relay fixtures connected nodes on an internal Docker bridge. The
first Core 29.0 stage patch checked P-521 ECDSA and OpenSSL
SLH-DSA-SHA2-128s against a flat policy with PQ-only, curve-only and
both-required branches. Spending revealed the whole policy. Fixed block
heights mark test stages. This first stage image placed the flat policy
in witness version 2 (\texttt{OP\_2}) and supplied Tables 10 and 13. The
reserved and narrowed integrated images use \texttt{OP\_7} for the flat
policy and \texttt{OP\_4} for a direct PQ key. The first direct-key
comparator used \texttt{OP\_3} for a PQ public key. Later recovery
images used \texttt{OP\_3} for a ticket commitment.

\begin{longtable}[]{@{}
  >{\raggedright\arraybackslash}p{(\linewidth - 4\tabcolsep) * \real{0.3333}}
  >{\raggedright\arraybackslash}p{(\linewidth - 4\tabcolsep) * \real{0.3333}}
  >{\raggedright\arraybackslash}p{(\linewidth - 4\tabcolsep) * \real{0.3333}}@{}}
\caption{Table 10. Outcomes on the isolated chain. Heights are
experimental parameters. Each migration or onward spend shown paid a
fixture fee of 10,000 satoshis.}\tabularnewline
\toprule\noalign{}
\begin{minipage}[b]{\linewidth}\raggedright
Candidate height
\end{minipage} & \begin{minipage}[b]{\linewidth}\raggedright
Rule exercised
\end{minipage} & \begin{minipage}[b]{\linewidth}\raggedright
Observed outcome
\end{minipage} \\
\midrule\noalign{}
\endfirsthead
\toprule\noalign{}
\begin{minipage}[b]{\linewidth}\raggedright
Candidate height
\end{minipage} & \begin{minipage}[b]{\linewidth}\raggedright
Rule exercised
\end{minipage} & \begin{minipage}[b]{\linewidth}\raggedright
Observed outcome
\end{minipage} \\
\midrule\noalign{}
\endhead
\bottomrule\noalign{}
\endlastfoot
104--105 & Patched-rule enablement, with a pre-activation fault & The
patched node rejected a native version-2 PQ-branch spend at 104, while
unmodified Core 29.0 accepted the same transaction shape on an
independent chain. This is a consensus compatibility fault. At 105 the
patch mined authorised spends through all three branch types. A wallet
policy omitting the curve-only branch rejected that choice. \\
114--115 & Disable curve-only branches & The same signed curve-only
spend passed admission for 114 and failed for 115. Block validation also
rejected it at 115. PQ-only and both-signature spends confirmed. Either
missing component failed the both-signature check. \\
119--120 & Restrict legacy P2WPKH spends to migration & A signed
legacy-to-legacy spend passed admission for 119 and failed for 120. At
120 the restored legacy wallet migrated a 1,000,000-satoshi input into a
990,000-satoshi upgraded output. \\
124--125 & Suspend ordinary P2WPKH spending & A correctly signed legacy
migration passed admission for 124 and failed both admission and block
validation for 125. The upgraded output created at 120 spent through its
PQ branch at 125, paying 980,000 satoshis to a fresh upgraded
destination. \\
\end{longtable}

\begin{longtable}[]{@{}
  >{\raggedright\arraybackslash}p{(\linewidth - 4\tabcolsep) * \real{0.3333}}
  >{\raggedright\arraybackslash}p{(\linewidth - 4\tabcolsep) * \real{0.3333}}
  >{\raggedright\arraybackslash}p{(\linewidth - 4\tabcolsep) * \real{0.3333}}@{}}
\caption{Table 10a. Experimental image map. Short labels omit the
\protect\texttt{btc-pq-} prefix; exact IDs and patches are in the dated
experiment records.}\tabularnewline
\toprule\noalign{}
\begin{minipage}[b]{\linewidth}\raggedright
Image label
\end{minipage} & \begin{minipage}[b]{\linewidth}\raggedright
Distinguishing rule or role
\end{minipage} & \begin{minipage}[b]{\linewidth}\raggedright
Used in
\end{minipage} \\
\midrule\noalign{}
\endfirsthead
\toprule\noalign{}
\begin{minipage}[b]{\linewidth}\raggedright
Image label
\end{minipage} & \begin{minipage}[b]{\linewidth}\raggedright
Distinguishing rule or role
\end{minipage} & \begin{minipage}[b]{\linewidth}\raggedright
Used in
\end{minipage} \\
\midrule\noalign{}
\endhead
\bottomrule\noalign{}
\endlastfoot
\texttt{stage-regtest} & Initial flat \texttt{OP\_2} policy and P2WPKH
cutoff. & 8.2, 8.4 \\
\texttt{qualified-regtest}; \texttt{preactivation-corrected} & Direct
\texttt{OP\_3} PQ key; then old-rule validity before activation. &
8.2.1, G.3.2 \\
\texttt{recovery-regtest}; \texttt{backup-regtest};
\texttt{inplace-regtest} & Legacy ticket; independent backup; paired
control rotation. & 8.3 \\
\texttt{integrated-comparator}; \texttt{integrated-reserved};
\texttt{integrated-narrow} & Combined stage and ticket; reserved
\texttt{OP\_2}; exact ticket dispatch. & 8.2--8.3, G.3 \\
\texttt{sighash-repair}; \texttt{mempool-repair};
\texttt{composed-repairs} & Bound signed context; revalidated queued
entries; combined both repairs. & 8.2, 8.2.1, G.3.2 \\
\texttt{enrolment-window} & Earlier ticket close. & 8.3 \\
\texttt{timelock-strict}; \texttt{timelock-grace} & Strict P2WSH cutoff;
temporary grace. & 8.5 \\
\texttt{integrated-narrow-asan}; \texttt{consensus-m-height};
\texttt{consensus-m-dest}; \texttt{consensus-m-auth} & Instrumented
parser and seeded rule faults. & 8.6, G.3.6 \\
Unmodified Core 29.0 & Old-rule validator and miner control. & 8.2,
8.5 \\
\end{longtable}

The height-120 prototype rule accepts any native version-2 destination
by syntax. Its failure mode was tested separately. A signed P2WPKH spend
to a version-2 output committed to a curve-only mask confirmed at height
120, after the curve-only branch had been disabled at 115. A subsequent
attempted spend from that new output failed with
\texttt{bad-pq-stage-curve-disabled}. The target still held 990,000
satoshis in the UTXO set. The Table 10 chain shows that one
wallet-selected PQ branch can be spent in this patch. The separate test
shows that the height-120 destination predicate admits an output whose
sole configured branch is already disabled. Confirmation of a transfer
is insufficient evidence of qualifying migration. In a Merkle-root
output, a validator seeing only the commitment cannot infer which leaves
or keys the wallet holds. Requiring public proof of the surviving policy
at creation could make destination eligibility checkable at the cost of
revealing policy information, although proof of a policy does not show
that the recipient possesses the necessary secret keys. Another
consensus design could tag a PQ-only type. Either route requires a new
specification and privacy review. Coverage estimates that treat all
version-2 receipts as safe would overcount migration.

The prototype checks destination type only when a transaction spends a
native P2WPKH input after its migration height. BIP 361 Phase A proposes
a broader restriction on creating vulnerable outputs. A transaction
spending an upgraded output can create classical change, and a coinbase
transaction creates reward outputs without spending a previous outpoint
{[}Bitcoin developer reference, undated{]}. Conversely, the direct-key
comparator\textquotesingle s \texttt{all\_of} test would reject a
migration transaction containing even a zero-value \texttt{OP\_RETURN}
output because that output is not its direct PQ type. Applying a blanket
output-type rule to coinbase transactions would also need to preserve
the SegWit witness-commitment output required in blocks carrying witness
data {[}Lombrozo et al. 2015{]}. The later reserved-version-2 fixture
confirms the two legacy-output creation routes in one block (Appendix
G.3.2); the zero-value \texttt{OP\_RETURN} case remains a static
consequence, not an executed test. A deployable Phase A rule must define
and test its treatment of value-bearing outputs, change, data outputs
and coinbase rewards across the applicable script classes. The BIP 361
draft does not specify a coinbase exception or an output-class predicate
precise enough to settle them {[}Lopp et al. 2026{]}.

On the Table 10 chain, two outstanding legacy outputs of 1,000,000
satoshis each remained in the final UTXO set. Their keys were available
to the restored wallet. The freeze changed the validity of a spend
without transferring or deleting the balance. As a signature control,
the node rejected an invalid PQ signature of the correct length before
confirming the corresponding valid spend. A second node running the same
build accepted all 125 archived blocks, reached the same tip and
reported the same two outstanding legacy outpoints. These observations
concern one affected legacy script class and a freeze without rescue.
Selecting an activation height, deciding entitlement and validating a
recovery protocol remain separate questions.

A separate scope fixture funded bare P2PK, P2PKH, nested P2SH-P2WPKH,
native P2WPKH and Taproot key-path outputs. At candidate height 125, the
signed native P2WPKH spend failed admission and direct candidate-block
validation with \texttt{bad-pq-stage-legacy-frozen}. Signed spends from
the other four classes were admitted and confirmed. The P2PK case used a
separate deterministic regtest-only key with
\texttt{signrawtransactionwithkey} after a retained first attempt showed
that the descriptor wallet did not sign the bare P2PK script with its
related key. That signing difference concerns the fixture wallet, not
consensus or the ownership of early coins. The prototype freeze applies
only to native P2WPKH; the other tested classical spending paths remain
valid.

The narrowed image also showed a block-template fault at its first
boundary. An unsigned ticket-shaped spend queued before height 105
stayed in the mempool when the new rule became active, and
\texttt{getblocktemplate} then failed. Our patch clears
Core\textquotesingle s relay-policy flag against unknown witness
versions for its own output shapes, which is how the spend entered the
mempool. In a separate test unmodified Core refused such spends under
that flag, so this is a fault of the prototype. A later image removes
the stale entry (Appendix G.3.2).

\subsubsection{8.2.1 Destination shape and signed-message
binding}\label{destination-shape-and-signed-message-binding}

The isolated Core 29.0 direct-key comparator requires every output of a
height-120 P2WPKH migration to have the experimental form
\texttt{OP\_3\ \textless{}32-byte\ SLH-DSA-SHA2-128s\ public\ key\textgreater{}}.
In the recorded regtest run, the rule rejected a payment to the
version-2 curve-only destination and accepted a payment of 990,000
satoshis to the direct PQ key output. The node rejected an onward spend
with a missing witness and one with an altered PQ signature, then
confirmed an onward spend signed under the matching PQ key. Direct
candidate-block checks also rejected the legacy-to-curve-only payment at
height 120 and an invalid PQ witness at height 121 without changing the
active tip. A signature valid for one PQ output failed when reused with
a changed destination or with a different outpoint under the same public
key, in both admission and candidate-block validation.

The fixture signs SHA-256 of the transaction serialisation without
witness, followed by the four-byte input index. This experimental digest
omits the amounts and \texttt{scriptPubKey}s of the outputs being spent
and has no specified domain tag or signature-hash (SIGHASH) modes. BIP
341 includes spent-output amounts and scripts in its signature message
partly so an offline signer can verify fees and the policy it is asked
to spend {[}Wuille et al. 2020{]}. A deployable proposal needs a
complete signed-message specification and tests across wallet
coordinators and hardware signers.

A further fixture on the narrowed \texttt{OP\_7} image tested the
consequences of that digest. It supplied a false input-amount claim
alongside an otherwise valid 1,000,000-satoshi hybrid spend paying
990,000 satoshis. The true fee was 10,000 satoshis; the false claim
implied 100 satoshis. The signature and the node\textquotesingle s
admission result did not change because the amount is absent from the
signed message. The false claim was harness metadata, not a display on a
tested hardware or offline signer. The same PQ signature was also
admitted under the PQ-only branch of the same output and transaction
after being produced for its hybrid branch. This shows that this
fixture\textquotesingle s signature does not bind a branch identity. It
is not, by itself, an unauthorised transfer, since both branches use the
same PQ key in the tested policy. A chain identifier is likewise absent
from the digest, but no second chain context or cross-chain replay was
executed. These tests narrow the signed-message gap without supplying
its replacement specification.

A separate candidate image replaces that message for \texttt{OP\_7} and
direct \texttt{OP\_4} spends with SHA-256 of the concatenation of the
21-byte ASCII tag \texttt{BTC-PQ-REGTEST-SIG-V1}, the transaction
without witnesses, the four-byte little-endian input index, one checked
branch byte, CompactSize of the input count and each spent
output\textquotesingle s serialised amount and \texttt{scriptPubKey} in
input order. The branch byte is 1, 2 or 3 for \texttt{OP\_7} and 4 for
\texttt{OP\_4}. The old image admitted and mined a PQ signature copied
from branch 3 to branch 1. The repaired image rejected that exact saved
raw transaction in admission and candidate-block validation. Five
correctly signed control spends confirmed on the repaired image, while
ten wrong-branch, wrong-amount, wrong-script or wrong-tag messages
failed in both checks. Mixed-input controls included changes to the
\emph{other} spent output\textquotesingle s amount or script. This is a
regtest-only candidate specification. A constant network tag does not
distinguish forks that share the same tag and UTXO context, and the
\texttt{OP\_3} ticket still uses the original message. The changed rule
also invalidates old-message signatures for the affected outputs, so it
would need a separate activation and compatibility design.

In the same image, a second valid P-521 signature under a controlled
hybrid key replaced the first while the PQ signature and unsigned
transaction stayed fixed. The node accepted both witnesses. Their
\texttt{txid} values were equal and their \texttt{wtxid} values
differed. A child signed against the parent \texttt{txid} before
replacement confirmed with the changed witness, so this test did not
find a failure for that kind of pre-signed child. Seven witnesses with a
stripped, empty, wrong-key or wrong-leaf component failed admission and
candidate-block validation. The image checks the two signature
components independently and specifies no sequential hybrid combiner.
The result establishes witness malleability under the stated key-control
condition, not an unauthorised destination change or a failure of every
\texttt{wtxid}-dependent protocol.

The same rule also accepted a payment to an \texttt{OP\_3} key that the
fixture wallet did not control. Its known PQ signer could not spend that
output. The comparator makes a PQ-only destination type visible to the
validator without proving recipient key possession or recoverability. It
exposes the public key and departs from the Merkle-root design of BIP
360 and the December proposal. At height 125, an independently funded
Taproot key-path output still spent, confirming that the patch did not
retire other classical paths. The comparator uses height-gated
experimental witness handling inherited from the regtest patch. The
original patch fails the pre-activation comparison above. This
direct-key comparator also used the original height gate. A visible
PQ-only type narrows the first prototype\textquotesingle s syntax fault;
deployment, wallet control and S5 remain separate tests.

\subsubsection{8.2.2 Synthetic first-movement
classification}\label{synthetic-first-movement-classification}

A regtest node with corrected pre-activation handling applied a public
script-shape rule to five labelled P2WPKH originals of 1,000,000
satoshis each. Each first spent at height 110. The rule credits a first
move only if every output has the direct \texttt{OP\_3} PQ-only type; it
rejects a split transaction with a Taproot output and leaves version-2
commitments unresolved. Two transactions had only direct PQ outputs, two
had hidden version-2 commitments and one split between PQ and Taproot.
On original input count and gross input value, the rule yields a 40 per
cent lower bound and an 80 per cent upper bound for the \emph{type-only,
all-destinations} predicate. It does not apportion the split
transaction\textquotesingle s value between PQ and Taproot outputs. The
illustrative 80 per cent BTC and 60 per cent output thresholds lie
within those bounds, so this syntax test has no positive cutoff finding.

The type-only lower bound is not a lower bound on E6 owner access. One
credited output paid to a PQ public key unavailable to the fixture
wallet, and its known signer failed to spend it. The other credited
output later moved into a Taproot key-path output. One hidden version-2
output was known to the fixture to contain only a curve branch that
became disabled at height 115, but the public classifier did not use
that opening. The exercise separates first-movement syntax, present
authorisation and owner-held signing material. A separate replay
invalidated the block containing all five first movements. At height 109
every original was unspent and both type-only bounds fell to zero;
reconsidering the block restored the height-120 tip and the
two-of-five/four-of-five bounds. Reports must anchor to the accepted
block hash and be recomputed after a reorganisation. This local fork
test estimates no reorganisation probability. Its \texttt{OP\_3}
PQ-output predicate applies to that isolated comparator; the later
combined comparator uses \texttt{OP\_3} for tickets and \texttt{OP\_4}
for direct PQ outputs. A future report must pin the actual output
semantics before comparing its bounds with E6.

\subsubsection{8.2.3 Controlled on-spend race and deadline fee
queue}\label{controlled-on-spend-race-and-deadline-fee-queue}

An isolated regtest fixture made the on-spend race observable without
assuming a quantum recovery time. The owner broadcast a P2WPKH migration
paying 2,000 satoshis in fees to a direct PQ output. The harness read
that raw transaction back from the node\textquotesingle s mempool,
extracted its witness public key and checked its hash against the funded
output before handing the attacker the matching private key. The
attacker then signed a conflicting migration to a distinct direct PQ
output with a 20,000-satoshi fee. Under this node\textquotesingle s
reported full-replacement policy, the attacker confirmed in both
early-handoff trials, while the owner confirmed first in both trials
whose scripted key handoff came after the miner\textquotesingle s
scheduled block call. The owner transactions used both
replacement-signalling and final sequence values; that choice did not
change the four observed winners under this local policy. The four
trials check the harness and the local replacement policy, because the
chosen handoff time, before or after the scheduled block, determines
which transaction can win. The key handoff is synthetic, and the saved
host-load records show concurrent processes during the trials. These are
functional outcomes under a controlled schedule, not measurements of
quantum key-recovery time, theft probability or network-wide replacement
behaviour.

A separate fixture asked whether fee competition near a fixed cutoff can
leave signed migrations behind. Two owners queued 2,000-satoshi-fee
P2WPKH migrations before heights 123 and 124. Forty attacker
transactions offered 20,000 satoshis each. With this
miner\textquotesingle s \texttt{-blockmaxweight=10000} policy, eight
attacker transactions confirmed across those two blocks, neither
migration confirmed and both original spends failed candidate-block
validation at the height-125 freeze. The attacker transactions paid
160,000 satoshis in gross confirmed fees, or 80,000 satoshis per
excluded output and per attacked block in this fixture. Both owners
confirmed at 123 when the same cap was used without attacker
transactions, and they also confirmed with the larger
4,000,000-weight-unit miner policy. Bitcoin Core 29.0 starts template
accounting with an 8,000-weight-unit reserved allowance and applies the
configured maximum to that estimate {[}Bitcoin Core miner 2025{]}. Only
about 2,000 estimated weight units remained for transaction selection in
the restricted run; its actual blocks weighed 2,712 weight units. This
is a toy miner-policy reserve and fee-selection effect, not a
near-full-block flood or an estimate of the cost of excluding real
Bitcoin owners. The 160,000 satoshis are fees confirmed on chain, not a
measured net attacker cost. Miner ownership, collusion, refunds, wider
fee demand and congestion of recovery tickets remain untested.

\subsection{8.3 Recovering an enrolled legacy output after the
cutoff}\label{recovering-an-enrolled-legacy-output-after-the-cutoff}

A timely, outpoint-specific ticket enabled recovery of a P2WPKH output
after the experimental cutoff. A rival with the compromised legacy key
also registered a valid PQ key and recovered in either ticket order. A
fixed earlier enrolment close excluded only rivals who registered after
it. Separately registered backup keys restored access after main PQ key
loss in the tested policies; control rotation revoked a compromised
backup on the accepted chain, subject to reorganisation. Table 11
separates these outcomes and their access conditions.

\begin{longtable}[]{@{}
  >{\raggedright\arraybackslash}p{(\linewidth - 4\tabcolsep) * \real{0.3333}}
  >{\raggedright\arraybackslash}p{(\linewidth - 4\tabcolsep) * \real{0.3333}}
  >{\raggedright\arraybackslash}p{(\linewidth - 4\tabcolsep) * \real{0.3333}}@{}}
\caption{Table 11. Recovery findings in the isolated regtest and
symbolic fixtures.}\tabularnewline
\toprule\noalign{}
\begin{minipage}[b]{\linewidth}\raggedright
Finding
\end{minipage} & \begin{minipage}[b]{\linewidth}\raggedright
Observed condition
\end{minipage} & \begin{minipage}[b]{\linewidth}\raggedright
Remaining boundary
\end{minipage} \\
\midrule\noalign{}
\endfirsthead
\toprule\noalign{}
\begin{minipage}[b]{\linewidth}\raggedright
Finding
\end{minipage} & \begin{minipage}[b]{\linewidth}\raggedright
Observed condition
\end{minipage} & \begin{minipage}[b]{\linewidth}\raggedright
Remaining boundary
\end{minipage} \\
\midrule\noalign{}
\endhead
\bottomrule\noalign{}
\endlastfoot
Enrolled legacy recovery & A timely ticket supported a post-cutoff spend
from its named P2WPKH outpoint. & Exclusive legacy-key control at
enrolment is assumed. \\
Competing tickets & An attacker claim confirmed in both ticket-order
fixtures. & A compromised old key cannot authenticate original
ownership. \\
Main PQ key loss & Independent backup registration recovered PQ-only and
hybrid targets. & Backup custody and any required curve co-signature
still matter. \\
Backup rotation & A confirmed successor control disabled the old claim
on that branch. & Reorganisation can restore it; control value lacks a
standalone reclaim. \\
\end{longtable}

The opt-in recovery exception registers a PQ key for one P2WPKH outpoint
by funding a separate ticket during heights 105--119. The ticket commits
to the outpoint, the legacy public key, the recovery public key and a
legacy signature authorising that binding. After the freeze, recovery
consumes both the target and ticket, verifies the ordinary legacy
signature and a signature under the registered PQ key, then pays a
PQ-only policy. The test assumes exclusive legacy-key control at
enrolment.

Three 1,000,000-satoshi legacy outputs were funded at height 102 under
the same legacy key. A genuine ticket for the first confirmed at 119.
The second had no ticket, and a genuine ticket for the third confirmed
at 120, one block too late. All three were still unspent at height 125.
The same owner-signed ordinary transaction that passed admission for 124
failed for 125. At 126 the enrolled owner consumed the first original
output and its 20,000-satoshi ticket. After a 10,000-satoshi fee, the
node confirmed 1,010,000 satoshis at the PQ-only destination. That exact
output spent using its post-quantum key at 127. A fresh node running the
recovery rules replayed the blocks and confirmed that the two remaining
legacy outpoints still held 2,000,000 satoshis between them.

The node rejected use of the timely ticket for the second outpoint
despite the shared legacy key. It also rejected the late ticket, a
timely commitment with an invalid owner enrolment signature, a claim
without the ordinary legacy authorisation and a destination permitting a
curve-only spend. An invalid signature under the registered post-quantum
key failed both admission and candidate-block validation. These controls
identify the evidence that mattered in this fixture. Possession of the
legacy key alone after the cutoff conferred no right to move even the
enrolled balance.

A node running the unconditional freeze from Section 8.2 accepted the
identical chain through 125 and rejected block 126. Adding this recovery
route after adopting an unconditional freeze would relax that consensus
rule. A freeze intended to preserve access for enrolled owners would
need its recovery exception specified and tested in the same consensus
change. Recovery recognises the holder who authorised the earlier
binding and can still satisfy both checks. It cannot identify a legal
owner, restore a lost key or establish entitlement for an owner who
never registered. Registration also consumes block space before the
cutoff. For an owner already able to migrate, a direct move avoids the
ticket and an additional transaction.

The ticket also holds BTC. The fixture\textquotesingle s late
registration funded a separate 20,000-satoshi ticket at height 120, but
the prototype\textquotesingle s recovery rule accepts tickets only from
heights 105--119. A fresh node running the narrowed one-image comparator
replayed the 127-block recovery chain to its exact tip and found that
late ticket still unspent. At candidate height 128 it rejected a
one-input standalone reclaim in both admission and candidate-block
validation with \texttt{bad-pq-recovery-inputs}, leaving the tip
unchanged. A separate declared fixture funded a genuine ticket on time,
then confirmed the target\textquotesingle s ordinary direct-PQ migration
at height 124. The ticket remained unspent. Admission and
candidate-block validation rejected its standalone reclaim at height 125
with the same reason, and the tip remained unchanged. In each case the
ticket\textquotesingle s 20,000 satoshis are separate from the
1,000,000-satoshi target principal. A deployable design needs a safe
ticket reclaim or compulsory joint-spend rule and must include ticket
value in its cost and residual accounting.

The earlier recovery argument assumes exclusive legacy-key control
during enrolment. The opposite condition was tested on two further
isolated chains using the narrowed stage-and-recovery image. The
attacker received the exact P2WPKH secret as a stand-in for a curve
break, then used it to sign a ticket binding the same target to an
independently generated attacker PQ key. The owner registered a separate
PQ key. The two tickets confirmed at heights 105 and 106, with their
order reversed between chains. At candidate height 126, both recovery
transactions passed admission when tested separately. The attacker
transaction confirmed first in each run, paid 1,010,000 satoshis to the
attacker\textquotesingle s PQ-only policy and was spent onward using
that PQ key at 127. The owner\textquotesingle s ticket remained unspent.
This is a counterexample to treating a legacy signature on an enrolment
as evidence of original ownership after that key has been compromised.
The rule gives no priority to the earlier ticket; either claimant can
spend the target if their conflicting transaction confirms first. The
experiment supplies neither a quantum key-recovery time nor a mainnet
outcome. An attacker with the legacy secret could also have spent the
target before the cutoff, while ordinary spending remained valid. An
earlier owner ticket did not prevent the attack. A defence would require
independent evidence established before compromise or a separate rule
for contested claims whose security is analysed on its own terms.

The limit is broader than this fixture. If a validator sees only an
outpoint, public keys, a ticket and a signature under a legacy key
already available to both claimants, either claimant can make a valid
binding to a chosen PQ key. Those fields contain no fact that identifies
the original holder. Giving the first confirmed ticket priority would
choose a winner, but it would not establish that the winner was the
owner if the attacker registered first. This is a statement about the
evidence available to the rule; an independently established pre-break
commitment or external adjudication would change that evidence set.

A fixed enrolment close was tested as a candidate restriction on this
failure. A separate regtest image changed only the ticket-height check,
requiring confirmation before height 115 instead of 120 while leaving
ordinary legacy spending valid until height 125. An owner ticket
confirmed at 105. When the attacker possessed the same legacy secret in
time to confirm a rival ticket at 114, both claims passed separate
admission checks at 126 and the attacker\textquotesingle s claim
confirmed. When the rival ticket confirmed at 116, after the new close,
the attacker claim failed in admission and candidate-block validation at
126 while the owner recovered. The same stolen key still produced an
admissible ordinary spend at candidate height 117. After the freeze,
both an ordinary spend and a claim based on a ticket confirmed at 126
failed in admission and candidate-block validation; the earlier owner
claim confirmed at 127. A fixed close narrows the period in which a
newly stolen key can support recovery, but does not authenticate
pre-close registration or stop theft during the gap before the
ordinary-spend freeze.

Two suggested contest rules were also evaluated against the saved
owner-first and attacker-first chains. This was an off-chain policy
calculation over disclosed ticket openings, not a new consensus
implementation. A rule that rejects recovery whenever two valid tickets
are known would deny the honest owner in both orders, allowing a
compromised-key adversary to grief the owner by registering a rival
ticket. A first-confirmed rule selects the owner in one chain and the
attacker in the other. Neither provides evidence of original ownership.
On both replayed chains the unspent ticket output was only a 32-byte
hash commitment. Its script contained neither the target outpoint nor
the registered PQ public key in clear. The attacker\textquotesingle s
opening became verifiable on chain only when its recovery spend
confirmed at 126; the owner\textquotesingle s ticket remained unopened.
The script observation does not rule out off-chain information or
funding heuristics, but it prevents a wallet from deriving a reliable
target-specific rival-ticket alert from the unopened output script
alone. A contest policy requiring prior detection needs another
disclosure or indexing mechanism and a separate griefing analysis.

\subsubsection{8.3.1 Losing the main post-quantum key after
enrolment}\label{losing-the-main-post-quantum-key-after-enrolment}

An owner who has migrated may subsequently lose the main PQ signing key.
The experimental regtest rule permits enrolment of a different PQ key
for that particular upgraded output. The main PQ key authorises the
binding before loss. For a both-required output, the existing P-521
co-signer must also authorise enrolment. At recovery the ticket and
target are consumed together. The registered backup key signs a fresh
transaction, and a hybrid target still needs its original curve
co-signer. The destination must commit to the same policy class. In
logical terms, the hybrid extension permits the curve signature together
with either the main PQ signature or a validly registered backup PQ
signature. This preserves the number and families of factors while
changing which PQ key can represent the owner.

A separate Tamarin theory verified 13 all-traces properties and three
existence properties. For a valid timely binding, the authorisation
result permits a fresh recovery only with the registered
backup\textquotesingle s approval, compromise of that key or compromise
enabling an unauthorised prior binding. A hybrid recovery additionally
needs curve approval or curve compromise. Honest traces for both policy
classes reach a destination chosen after main-key loss without
disclosing any key to the adversary. For a fresh destination, the
ordinary route is unavailable after loss of the main key unless its key
is compromised. If both PQ secrets become unavailable before that
destination is chosen, no fresh accepted spend is possible while both
remain uncompromised, even with access to the curve key. The PQ-only
recovery witness also works without a curve credential. The theory
abstracts a valid ticket opening as authenticated registration within a
binding window. The node checks the hash opening and enrolment
signatures at redemption. The symbolic results concern this abstraction
rather than a proof of the C++ verifier.

On a separate isolated chain, two target outputs of 1,000,000 satoshis
each were already funded when their tickets confirmed at height 105.
Ordinary spends using the same policies and main signers confirmed on
sibling outputs at 106. Both fixture main-key files were removed from
the signing environment at 120 and fresh destination keys were generated
afterwards. The PQ-only backup transaction confirmed at 125 and the
hybrid backup transaction at 127. Each consumed a 1,000,000-satoshi
ticket as well as its 1,000,000-satoshi target and created a
1,990,000-satoshi output after the 10,000-satoshi fee. The onward spends
of those exact outputs confirmed at 126 and 128 respectively. File
removal represents loss of access in the fixture. Recovery does not
depend on proving deletion to the network.

The extended run checked 23 rejected block candidates as well as
transaction admission. The node rejected a backup signature on the
ordinary main-key path, a timely ticket signed by the wrong enrolment
authority, a late ticket and a ticket presented for another output. A
hybrid recovery without its curve co-signature failed, as did an
attempted change from a hybrid target to a PQ-only destination. The
ordinary curve-only branch and the ordinary legacy P2WPKH route remained
disabled. A fresh validator replayed all 128 accepted blocks. A node
enforcing the previous stage rules agreed through block 124 and rejected
the first backup spend in block 125. The extension therefore requires an
explicit change to the accepted authorisations. Two unregistered sibling
outputs were still unspent at 1,000,000 satoshis each. These results
demonstrate eligibility and continued use of the recovered coins under
the experimental rules, rather than recovery of a lost secret.

The scope of the backup-key hedge matters. Both keys in the fixture use
SLH-DSA-SHA2-128s. Separate storage can protect against losing one
signing device, but it cannot restore unforgeability if the common
signature scheme fails. In the PQ-only policy, theft of a usable
recovery credential and access to its ticket opening also gives spending
authority. Hybrid custody retains the additional curve approval at the
price of depending on that signer for recovery. Once the curve scheme is
broken, that co-signature no longer supplies independent authorisation,
while the rule still requires an honest claimant to produce it. The
ticket and PQ signature then carry the effective cryptographic
authorisation, and the curve-dependent route cannot qualify for S5.
Section 8.3.2 tests the effect of replacing a registration.
Reorganisation of a registration block and the rate at which owners
would enrol remain open. A wallet offering this option should test
restoration of the backup and opening independently of the main device
before crediting the output as recoverable.

\subsubsection{8.3.2 Compromised backup keys and replacement by outpoint
rollover}\label{compromised-backup-keys-and-replacement-by-outpoint-rollover}

A second ticket can name a new backup key while an earlier ticket still
names the same unspent output. The consensus rule in Section 8.3.1
contains no register of the latest ticket. In an isolated regtest
control two timely tickets were funded for the same target and both
openings were kept. At candidate height 125 the node independently
admitted an otherwise valid recovery spend using either ticket. These
were alternative admission probes against the same unspent balance.
Under the PQ-only policy the old backup and its opening remain
sufficient once recovery is active. Under the hybrid policy both probes
required approval by the original curve co-signer. A wallet that merely
adds a ticket therefore leaves the old authority in place.

A replacement procedure was tested using the existing rules. The holder
kept a separate usable copy of the old backup signer in the fixture. At
height 106, while the main signing authority remained available, the
holder spent each enrolled target to a fresh output with the same policy
class and independently generated keys. The rollover moved 1,000,000
satoshis per target to 990,000 satoshis after fees. A ticket binding the
replacement backup to this exact successor confirmed at height 119, the
last eligible block. The successor main signing files were then removed
and fresh destinations were generated. At height 125 the node rejected
the old ticket against the successor despite a valid signature from the
retained old backup signer. It also rejected a late copy of the
successor ticket. For both the PQ-only and hybrid policies the new
recovery spend confirmed at 126 and the onward spend at 127. In each
case the 990,000-satoshi successor and its 1,000,000-satoshi ticket
yielded 1,980,000 satoshis after the recovery fee. A fresh node
validated all 127 blocks and checked the six rollover, recovery and
onward transfers. The ordinary legacy-spend restriction continued to
apply.

A compositional Tamarin model discloses the old backup secret to the
adversary and keeps the replacement backup, main and curve credentials
uncompromised. It treats authenticated ticket issuance as the
subprotocol analysed in Section 8.3.1. Tamarin verified eight all-traces
properties and six reachability properties. After confirmed rollover no
recovery of the spent target can coexist on the same linear history. The
old ticket cannot authorise the successor, whose recovery requires a
timely ticket bound to the new outpoint and approval by the replacement
PQ signer. The hybrid also requires curve approval. For each policy,
honest traces reach a fresh destination after disclosure, rollover,
replacement registration and subsequent main-key loss. Separate traces
show that both tickets remain alternatives when the owner adds a
registration without moving the funds.

The operational checkpoint is confirmation of \textbf{both} the rollover
and the successor registration on the accepted chain. Confirmation of
the first ends the old ticket\textquotesingle s claim over the balance.
Until the second confirms, the successor relies on its ordinary signing
policy. Closure of the enrolment window in that gap leaves the successor
without this recovery option. After recovery opens, a holder of a
compromised PQ-only credential and its ticket opening may act before the
owner\textquotesingle s rollover confirms. This study supplies no
priority guarantee or quantitative estimate of that race. A
reorganisation could also restore an original output and its ticket. The
enrolment itself must be confirmed on a history accepted before the
enrolment deadline and before the legacy signature becomes forgeable.
The owner should retain the main signing capability and monitor both
confirmations with a margin appropriate to the exposure.

The old ticket itself remained in the UTXO set and could not be spent
alone in the prototype. Its 1,000,000-satoshi fixture value per rotated
target was therefore stranded under these rules. Ticket value is
separate from the target principal and from transaction fees; the amount
used here is an experimental choice. Genuine in-place cancellation would
require a different consensus rule under which validators could
determine that an older registration has been superseded, including
after a reorganisation. Our experiment establishes replacement by moving
the funds, not erasure of the copied key or replacement of authority on
an unchanged outpoint.

\subsubsection{8.3.3 In-place backup
control}\label{in-place-backup-control}

A separate control-output variant kept the protected target intact while
replacing its backup key. The old backup failed after confirmed rotation
on the accepted branch, but a reorganisation restored the old control
and its recovery route. A normal spend of the target left 990,000
satoshis in a successor control without a standalone reclaim. The
fixture also admitted competing rotation and old-key recovery before
either confirmed; consensus could include either conflicting spend, not
both. The full rule and race record is in Appendix G.3.4.

\subsection{8.4 Costs after migration and node
readiness}\label{costs-after-migration-and-node-readiness}

A confirmed flat-policy PQ-branch spend occupied 2,136 vB, compared with
122 vB for the legacy migration that funded it. In the three-node
fixture, higher PQ spending shares increased measured input-check time
and two-hop acceptance time. Table 12 reports the complete transaction
shapes. The relay results use the first stage image. The 485-spend and
CPU-quota results use the later narrowed image, which spends from a
direct PQ key.

\Needspace{12\baselineskip}

\begin{longtable}[]{@{}
  >{\raggedright\arraybackslash}p{(\linewidth - 8\tabcolsep) * \real{0.2000}}
  >{\raggedleft\arraybackslash}p{(\linewidth - 8\tabcolsep) * \real{0.2000}}
  >{\raggedleft\arraybackslash}p{(\linewidth - 8\tabcolsep) * \real{0.2000}}
  >{\raggedleft\arraybackslash}p{(\linewidth - 8\tabcolsep) * \real{0.2000}}
  >{\raggedleft\arraybackslash}p{(\linewidth - 8\tabcolsep) * \real{0.2000}}@{}}
\caption{Table 12. Complete confirmed transactions in the regtest
fixtures. Each row identifies one transaction. The recovery row consumes
both the target and its registration ticket and excludes the earlier
cost of creating that ticket.}\tabularnewline
\toprule\noalign{}
\begin{minipage}[b]{\linewidth}\raggedright
Spending path
\end{minipage} & \begin{minipage}[b]{\linewidth}\raggedleft
Inputs / outputs
\end{minipage} & \begin{minipage}[b]{\linewidth}\raggedleft
Bytes
\end{minipage} & \begin{minipage}[b]{\linewidth}\raggedleft
Weight units
\end{minipage} & \begin{minipage}[b]{\linewidth}\raggedleft
Virtual bytes
\end{minipage} \\
\midrule\noalign{}
\endfirsthead
\toprule\noalign{}
\begin{minipage}[b]{\linewidth}\raggedright
Spending path
\end{minipage} & \begin{minipage}[b]{\linewidth}\raggedleft
Inputs / outputs
\end{minipage} & \begin{minipage}[b]{\linewidth}\raggedleft
Bytes
\end{minipage} & \begin{minipage}[b]{\linewidth}\raggedleft
Weight units
\end{minipage} & \begin{minipage}[b]{\linewidth}\raggedleft
Virtual bytes
\end{minipage} \\
\midrule\noalign{}
\endhead
\bottomrule\noalign{}
\endlastfoot
Legacy migration & 1 / 1 & 203 & 485 & 122 \\
Curve-only branch & 1 / 1 & 539 & 821 & 206 \\
PQ branch & 1 / 1 & 8,259 & 8,541 & 2,136 \\
Both-signature branch & 1 / 1 & 8,399 & 8,681 & 2,171 \\
Enrolled recovery & 2 / 1 & 8,545 & 8,950 & 2,238 \\
\end{longtable}

The confirmed regtest chains were replayed into fresh nodes and Bitcoin
Core\textquotesingle s reported size, weight and virtual size were used
for each transaction. Weight counts non-witness bytes four times and
witness bytes once; virtual size rounds weight divided by four upwards
{[}Lombrozo et al. 2015{]}.

The PQ onward spend of the precise output created by the 122-vB
migration occupied 2,136 vB. At a common fee rate those two transactions
cost different amounts, even though they move the same
owner\textquotesingle s funds. Pricing every legacy migration at the
onward-spend size would overstate its witness cost. Assuming that the
ordinary traffic competing with migration retains its previous size
could understate congestion as more wallets begin spending upgraded
outputs. The 109-vB input allowance in Section 5.3 includes assumed
batching. The single-input fixture is a distinct transaction shape. All
PQ measurements here use SLH-DSA and a flat policy commitment. Estimates
for SHRINCS require its own implementation and spending patterns.

Before S1, node implementers should identify which consensus limits
bound each new witness. Tapscript retains a 520-byte stack-element limit
{[}Wuille et al. 2020b{]}. A proposal using a larger single signature
element must specify its treatment under the new leaf version.
Validation must also cover historical blocks under the rules in effect
at their respective heights, including after a reorganisation. The test
node handles the PQ witness through a purpose-built rule. Verification
and relay are measured separately below; initial synchronisation remains
outside the fixture. Section 8.4.1 measures the first two outcomes on a
private network. Readiness evidence should include independent verifier
agreement on valid and invalid encodings, validation measurements on
representative hardware and block relay and synchronisation under stated
traffic conditions. The single-node replays in Table 12 establish byte
and weight accounting. The network experiment uses the same verifier
build on each peer.

\subsubsection{8.4.1 Block validation and two-hop relay during
coexistence}\label{block-validation-and-two-hop-relay-during-coexistence}

Three Docker nodes were connected in a line on an internal bridge. Only
the middle node connected the producer to the final receiver. Each node
ran the same patched Bitcoin Core 29.0 build on an Apple M3 Max host
with a shared Linux VM clock, a two-CPU quota, two script-check threads
and a 1 GiB memory limit. Each measured block contained 32 independent
one-input, one-output payments plus its coinbase. Native Taproot
key-path spends supplied the classical baseline. The experimental spends
used the PQ-only branch with SLH-DSA-SHA2-128s. All payments created the
same destination type. PQ share denotes the fraction of spends using the
new verifier. A wallet adoption percentage would give the same mix only
if the migrating wallets generated a corresponding share of payments.

After setup and two warm-up blocks, five complete rounds were mined.
Each round used a shuffled order of five PQ shares. In the full-block
run the two receivers had empty mempools and received whole blocks. In a
second run all three mempools were preloaded and their transaction IDs
were checked before each block was mined. Peers then used compact
blocks, for which short identifiers allow reconstruction from locally
held transactions {[}Corallo 2016{]}. The payment fee was 2,000 satoshis
in the first run. An initial preloaded pilot failed the relay floor on
its PQ warm-up. The fee was raised to 3,000 satoshis for all payments in
the preloaded run, with the same transaction sizes retained. Signing,
mempool preloading and block construction preceded the timed intervals.

The first receiver\textquotesingle s input-check time is
Core\textquotesingle s local benchmark interval from before the
transaction loop to completion of the parallel checks {[}Bitcoin Core
2025{]}. It includes input processing and signature checks. For two-hop
acceptance, elapsed time was measured from the
producer\textquotesingle s log of enqueuing the block-data message to
the final receiver\textquotesingle s update of its active tip. The time
at which each receiver processed the block message was also recorded.
This separates receipt from acceptance and avoids using a remote
procedure call (RPC) polling interval as a latency estimate. Peer
counters agreed with the logged block-data payload plus the 24-byte P2P
header on each hop. The design note named block connection and
tip-to-tip lag as the primary outcomes. The input-check and send-to-tip
measures in Table 13 were chosen after the logs had been inspected, and
the preloaded run was added after the first logs.

\Needspace{12\baselineskip}

\begin{longtable}[]{@{}
  >{\raggedright\arraybackslash}p{(\linewidth - 10\tabcolsep) * \real{0.1667}}
  >{\raggedleft\arraybackslash}p{(\linewidth - 10\tabcolsep) * \real{0.1667}}
  >{\raggedleft\arraybackslash}p{(\linewidth - 10\tabcolsep) * \real{0.1667}}
  >{\raggedleft\arraybackslash}p{(\linewidth - 10\tabcolsep) * \real{0.1667}}
  >{\raggedleft\arraybackslash}p{(\linewidth - 10\tabcolsep) * \real{0.1667}}
  >{\raggedleft\arraybackslash}p{(\linewidth - 10\tabcolsep) * \real{0.1667}}@{}}
\caption{Table 13. Medians over five blocks at each PQ spending share
for each relay mode. Block sizes include the coinbase. Both modes used
the same payment count and block sizes.}\tabularnewline
\toprule\noalign{}
\begin{minipage}[b]{\linewidth}\raggedright
PQ share
\end{minipage} & \begin{minipage}[b]{\linewidth}\raggedleft
Block bytes
\end{minipage} & \begin{minipage}[b]{\linewidth}\raggedleft
Input checks, full (ms)
\end{minipage} & \begin{minipage}[b]{\linewidth}\raggedleft
Input checks, compact (ms)
\end{minipage} & \begin{minipage}[b]{\linewidth}\raggedleft
Two-hop acceptance, full (ms)
\end{minipage} & \begin{minipage}[b]{\linewidth}\raggedleft
Two-hop acceptance, compact (ms)
\end{minipage} \\
\midrule\noalign{}
\endfirsthead
\toprule\noalign{}
\begin{minipage}[b]{\linewidth}\raggedright
PQ share
\end{minipage} & \begin{minipage}[b]{\linewidth}\raggedleft
Block bytes
\end{minipage} & \begin{minipage}[b]{\linewidth}\raggedleft
Input checks, full (ms)
\end{minipage} & \begin{minipage}[b]{\linewidth}\raggedleft
Input checks, compact (ms)
\end{minipage} & \begin{minipage}[b]{\linewidth}\raggedleft
Two-hop acceptance, full (ms)
\end{minipage} & \begin{minipage}[b]{\linewidth}\raggedleft
Two-hop acceptance, compact (ms)
\end{minipage} \\
\midrule\noalign{}
\endhead
\bottomrule\noalign{}
\endlastfoot
0\% & 5,446 & 0.55 & 0.06 & 2.24 & 0.74 \\
25\% & 70,230 & 2.14 & 1.98 & 5.83 & 2.74 \\
50\% & 135,014 & 4.05 & 3.76 & 10.04 & 4.71 \\
75\% & 199,798 & 5.93 & 5.56 & 14.48 & 6.59 \\
100\% & 264,582 & 7.75 & 7.35 & 19.29 & 8.42 \\
\end{longtable}

For full-block relay, the first-hop block-data message grew from 5,470
to 264,606 bytes. From the producer\textquotesingle s send event to
receipt of the message at the final peer, the median rose from 1.47 to
10.16 ms. That interval includes forwarding by the middle node. The
first-hop send-to-receive interval alone rose from 0.09 to 0.45 ms.
Median two-hop acceptance rose from 2.24 to 19.29 ms. At 100 per cent PQ
the interquartile interval for acceptance was 18.61--19.42 ms and one of
the five observations took 69.21 ms.

With complete mempool overlap, every measured compact-block message
occupied 488 bytes including its header. Median two-hop message arrival
stayed between 0.34 and 0.39 ms across the mixes. Yet median two-hop
acceptance rose from 0.74 to 8.42 ms. The prototype checks PQ witnesses
during input validation at block connection even if mempool admission
has already checked them. It has no PQ signature cache and also parses
two P-521 keys for each PQ input, whereas Core can reuse its cached
Taproot checks. The growth therefore does not estimate the cost of a
verifier with a cache. Timing one node's tip change against another's
would obscure this work because compact blocks can be forwarded before
local validation finishes. The initially specified tip-to-tip measure
illustrates this timing distinction. From producer tip to final receiver
tip the endpoint medians were 5.77 and 23.13 ms for full blocks, but
0.45 and 0.46 ms for compact blocks. The compact peers overlapped their
validation work. Total block connection at the first receiver, including
chainstate work, rose from 0.71 to 7.90 ms for full blocks and from 0.21
to 7.55 ms for compact blocks. Earlier transmission and admission of
transactions consume resources outside the compact-block timing
interval.

\begin{figure}
\centering
\pandocbounded{\includegraphics[keepaspectratio,alt={Figure 4. Input-check and two-hop acceptance times for 32 payments per block. Points show individual blocks and lines join within-mix medians. The full-block endpoint includes a 69.21 ms observation.}]{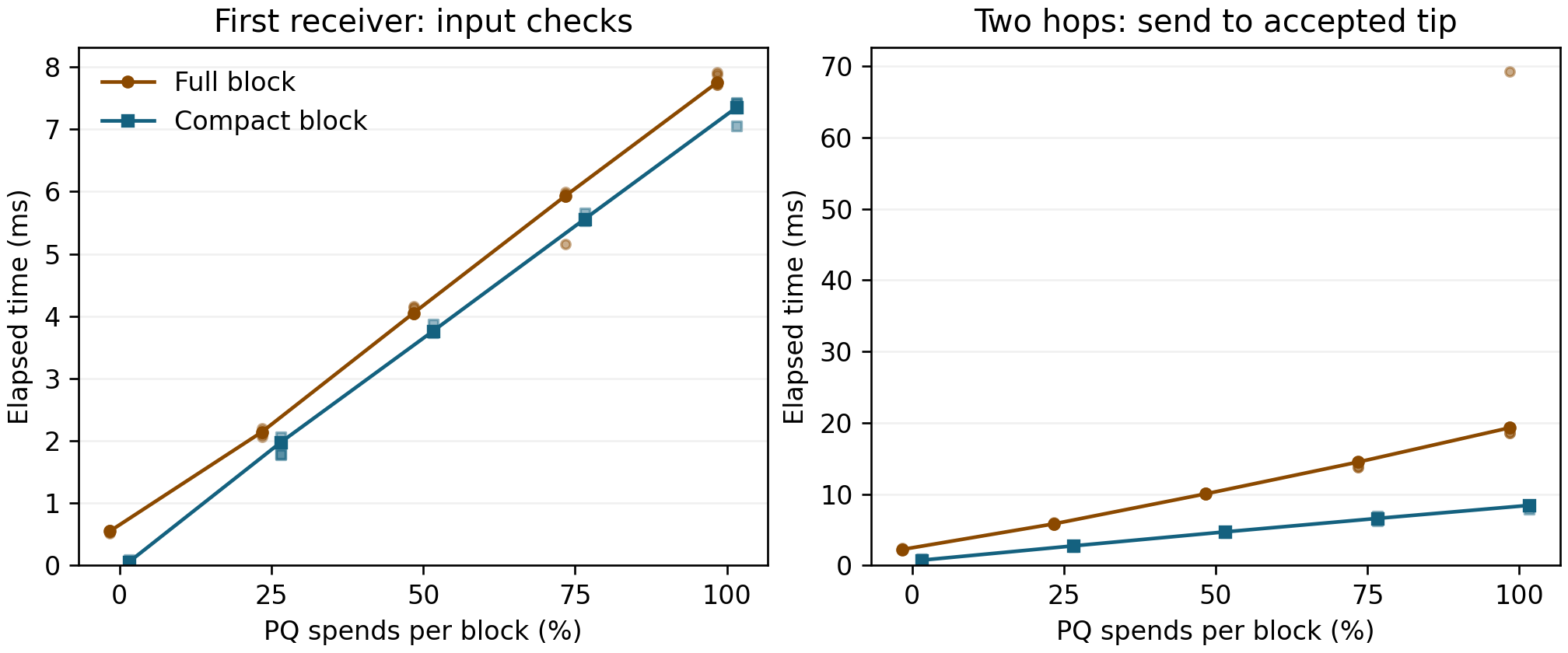}}
\caption{Figure 4. Input-check and two-hop acceptance times for 32
payments per block. Points show individual blocks and lines join
within-mix medians. The full-block endpoint includes a 69.21 ms
observation.}
\end{figure}

A further full-block run used 96 payments per block, three shuffled
rounds and PQ shares of 0, 50 and 100 per cent. Median input checks at
the first receiver took 1.44, 12.48 and 24.20 ms respectively. The
all-PQ blocks occupied 820,972 weight units, about 20.5 per cent of the
block limit. Two-hop acceptance medians were 4.54, 29.40 and 153.99 ms.
Individual all-PQ acceptance times were 55.27, 153.99 and 154.90 ms. In
the two slower observations, each hop spent about 51 ms between the
logged send and receive events. The traces locate this variation in
message delivery or scheduling but cannot determine its cause. With
three observations the median gives little guidance about tail latency.

Additional runs contain six 96-payment full blocks at 25 and 75 per cent
PQ and fifteen preloaded blocks across the five mixes. The full-block
cells were collected across two deployments, and the 100 per cent
full-block endpoint has only three observations; these data describe
feasibility and direction, not a stable tail-latency curve. The first
receiver\textquotesingle s median input-check times at 0, 25, 50, 75 and
100 per cent PQ were respectively 1.44, 5.90, 12.48, 17.97 and 24.20 ms
for full blocks. With preloading they were 0.12, 5.69, 11.05, 16.28 and
21.48 ms. Compact messages carried 872 bytes including the header on
each measured hop. At 100 per cent PQ the preloaded two-hop acceptance
median was 23.41 ms, against 153.99 ms in the earlier three full-block
observations. These measurements concern Taproot and PQ-only spends.

A separate near-limit feasibility probe used 450 payments per block and
empty receiver mempools on the same three-node internal network. After
unmeasured warm-ups, one measured all-PQ full block at height 133
weighed 3,844,848 weight units, 96.12 per cent of the block limit. Each
observed hop transferred 3,717,288 block-data bytes including the P2P
header. The middle and end receivers connected that block in 107.53 and
106.43 ms; the end receiver reached the active tip 374.458 ms after the
producer. The one measured classical endpoint weighed 200,748 weight
units, so the two endpoints do not provide an equal-weight latency
comparison. These single-block observations show that this patched build
relayed and accepted the near-limit valid fixture on this host.

A separate capacity fixture, with the direct-key output type and the
narrowed image, fitted 485 PQ spends into a 3,996,378-weight-unit block,
leaving 3,622 units. One more transaction of that fixture shape weighed
8,238 units and could not fit under the four-million-unit limit. A
separate 485-spend Taproot block weighed only 216,288 units. The middle
receiver\textquotesingle s \texttt{Verify\ 485\ txins} timer was 91.19
ms for the PQ block and 6.28 ms for the Taproot block; its
block-connection timers were 91.88 and 6.83 ms respectively. These were
one measured block per class after warm-ups on a shared host with
unrelated containers running. Their different weights and the small
sample preclude an equal-weight verifier comparison or a latency
distribution. The 485 count is a maximum for this transaction shape in
that fixture, not a worst-case maximum across Bitcoin scripts or PQ
policies.

The exact raw chain for the 485-spend block of 15 December was not
retained, so an exact throttled replay was blocked. A new 485-spend
block was generated with the same transaction shape, size and
3,996,378-unit weight but a different block hash. Its 130-block regtest
history was archived. An untimed fresh-node replay and twenty sequential
quota trials accepted the same new target block. Table 14 reports five
trials per Docker CPU setting. The node-log \texttt{Connect\ block}
interval is a wall-clock measure. Full replay includes the 129 largely
empty preceding blocks and client/RPC work. Container CPU also includes
\texttt{bitcoin-cli}, so it is not an isolated signature-verifier cost.

\Needspace{11\baselineskip}

\begin{longtable}[]{@{}
  >{\raggedleft\arraybackslash}p{(\linewidth - 4\tabcolsep) * \real{0.3333}}
  >{\raggedleft\arraybackslash}p{(\linewidth - 4\tabcolsep) * \real{0.3333}}
  >{\raggedleft\arraybackslash}p{(\linewidth - 4\tabcolsep) * \real{0.3333}}@{}}
\caption{Table 14. Median wall times for the new height-130, 485-spend
block under Docker CPU quotas. Five trials per condition accepted the
identical archived block. Every condition, including the unthrottled
one, used two script-check threads. The 0.25-CPU connection times ranged
from 402.40 to 707.46 ms.}\tabularnewline
\toprule\noalign{}
\begin{minipage}[b]{\linewidth}\raggedleft
Docker CPU quota
\end{minipage} & \begin{minipage}[b]{\linewidth}\raggedleft
Target \texttt{Connect\ block}
\end{minipage} & \begin{minipage}[b]{\linewidth}\raggedleft
Full 130-block replay
\end{minipage} \\
\midrule\noalign{}
\endfirsthead
\toprule\noalign{}
\begin{minipage}[b]{\linewidth}\raggedleft
Docker CPU quota
\end{minipage} & \begin{minipage}[b]{\linewidth}\raggedleft
Target \texttt{Connect\ block}
\end{minipage} & \begin{minipage}[b]{\linewidth}\raggedleft
Full 130-block replay
\end{minipage} \\
\midrule\noalign{}
\endhead
\bottomrule\noalign{}
\endlastfoot
Unthrottled & 90.26 ms & 5.543 s \\
1 CPU & 91.73 ms & 5.458 s \\
0.5 CPU & 202.81 ms & 5.814 s \\
0.25 CPU & 613.32 ms & 8.478 s \\
\end{longtable}

The first timing attempt was retained as an incomplete run. Its process
scheduler counter stayed at zero, and the operator interrupted its
fourth trial without a result. A recorded method change used process
ticks and cgroup counters in the completed twenty-trial protocol. The
one-CPU full-replay median was slightly below the unthrottled median, so
the observations are not strictly ordered by quota. One-minute host load
at target start ranged from 2.02 to 5.60, with an unidentified process
observed near full CPU use in one host snapshot. None of the measured
connection intervals approaches Bitcoin\textquotesingle s approximate
ten-minute target spacing, but a quota on this host is not a low-end
hardware model.

With transaction relay enabled and receiver mempools empty, a separate
128-PQ-spend block weighed 1,055,404 units. Each receiver obtained a
1,040-byte compact-block payload, sent a 161-byte \texttt{getblocktxn}
payload and received a 1,018,401-byte \texttt{blocktxn} payload.
Including the 24-byte P2P headers of the two received messages,
block-data receipt was 1,019,489 bytes per hop. Neither receiver
requested a full \texttt{block} message in the measured run. Nearly all
witness bytes still crossed each hop because the receivers did not have
those transactions. The classical warm-up block weighed 57,772 units, so
these two blocks are not an equal-weight propagation comparison. The
result identifies one compact-block recovery path under low mempool
overlap, rather than a general fallback or network propagation bound.

These timings qualify the node-readiness checkpoint E1. Implementers
should measure the verifier on the actual spending path and record how
much transaction data peers already hold. Compact relay can reduce the
incremental bandwidth at announcement, while adding a larger witness to
ordinary payments still consumes block weight and verification time. The
benchmark uses a stateless substitute for SHRINCS, a flat policy, shared
fixture keys and one Docker host without injected delay or loss. It
samples valid blocks under controlled load. An inference about
propagation across Bitcoin, initial synchronisation or a safe maximum
block load would require measurements on the corresponding networks,
hardware and implementations.

\subsection{8.5 Custody, payment channels and activation
evidence}\label{custody-payment-channels-and-activation-evidence}

\subsubsection{8.5.1 Custody and signed
proofs}\label{custody-and-signed-proofs}

Receiving to an upgraded address creates an obligation that may outlive
the device used to create it. A custodian should restore a backup onto a
replacement signer and complete a withdrawal under the proposed
post-disable rules. The offline signer must recognise the destination
and change policy, display the amount and fee and participate in the
surviving quorum after a device failure. BIP 174 specifies roles and
checks for partially signed Bitcoin transactions {[}Chow 2017{]}. A new
signature type also needs a supported encoding across coordinators and
signing devices. For stateful signing, test concurrent devices and
restoration of an older backup before offering the compact signing mode.
Our threshold enumeration concerns authorisation rules. The OpenSSL
fixtures supply no hardware-wallet or hardware security module (HSM)
interoperability result. Exchanges can report withdrawal readiness and
outstanding legacy balances separately from the number of deposits they
can accept. Before enabling deposits, an exchange should demonstrate
that a credited deposit can fund a withdrawal confirmed under the
surviving policy, including after cold-signer failover. Reconcile
customer liabilities against controlled holdings and classify any
balance that cannot support withdrawals under the new rules. Document
the treatment of pending deposits and withdrawals if the chain
reorganises or the service pauses. These are operational acceptance
criteria for each supported custody policy.

Off-chain proofs of control need their own migration. BIP 322 v2.1.0
specifies a signed-message and proof-of-funds format, but its current
upgradeable verification rules return `inconclusive' for SegWit witness
versions above 1 {[}Alm and Gugger 2026{]}. A version-2 P2MR payment
could therefore be valid on chain while a BIP 322 verifier could not yet
give an interoperable positive ownership result for that output. A
custodian\textquotesingle s successful withdrawal test should not be
reported as an application-level proof-of-funds test.

\subsubsection{8.5.2 Channels and
timelocks}\label{channels-and-timelocks}

A channel participant may already hold a signed commitment transaction
whose future validity matters more than the current
wallet\textquotesingle s ability to receive. Lightning\textquotesingle s
transaction specification describes the funding output, commitment
spends and conditional hashed timelock contract (HTLC) outputs
{[}Lightning developers, undated{]}. Before S3 or S4, both parties
should inventory which signatures and timelocks a unilateral close and
any subsequent sweep will require. Test the case in which the
counterparty is offline and confirmation occurs after the disabling
height. If unilateral settlement would cease to work, allow time for a
supported replacement funding arrangement or an orderly close while the
old path remains valid. Include the closure and sweep traffic in the
capacity assessment. A single funding output can represent several
contingent claims. Neither its count nor its face value proves those
claims will settle. Real Lightning operation, HTLC settlement,
force-close demand and watchtower behaviour remain outside the
experiments. A hand-built two-of-two and CSV surrogate is reported
below. A future Lightning acceptance test should carry an unresolved
HTLC through unilateral close, delayed sweep and any watchtower response
across the proposed cutoff. For other second layers the same criterion
applies to the actual exit dependency. Arkade, for example, documents an
exit that unrolls a chain of pre-signed transactions and then sweeps a
timelocked virtual output {[}Arkade developers, undated{]}. Test whether
that complete exit can confirm and mature before the applicable expiry
with the operator unavailable. If an exit needs a signature that will be
disabled, the operator must account for the time and block space needed
to settle or replace the affected positions before activation.

The hand-built CLTV, CSV and two-of-two surrogates confirmed mature
exits under the original image. A strict P2WSH cutoff rejected them; a
broad grace rule admitted them while retaining classical spending.
Appendix G.3.5 gives the fixture and its boundary.

The same separation applies to BTC represented on another ledger.
Liquid\textquotesingle s documentation describes BTC held by a
federation multisignature wallet on Bitcoin while users hold LBTC on the
sidechain {[}Liquid Network contributors, undated{]}. WBTC documents a
merchant and custodian redemption process across a host chain and
Bitcoin {[}WBTC documentation, undated{]}. A qualifying Bitcoin reserve
output does not by itself establish that the federation can peg out,
that the custodian can honour redemptions or that the other
ledger\textquotesingle s signatures remain secure. Before a cutoff,
operators should test a withdrawal with their ordinary and emergency
signing quorums, inventory outstanding claims against accessible
reserves and state what happens if an external chain or signer is
unavailable. This study tested neither withdrawal path.

For a channel or package using a new both-required hybrid path, the
signing specification must also state whether it merely checks two
independent signatures or combines them to resist witness malleability
when one scheme fails. Wuille describes a sequential combiner that
changes the second signed message to include the first signature
{[}Wuille 2026b{]}. The fixture in Section 8.2.1 checks two independent
components and observes a changed \texttt{wtxid} after P-521 re-signing,
while a child pre-signed against \texttt{txid} still confirms. This
paper implements no sequential combiner and has not tested relay or
contract dependencies on \texttt{wtxid}.

\subsubsection{8.5.3 Transport and node
resources}\label{transport-and-node-resources}

BIP 324\textquotesingle s deployed v2 Bitcoin peer transport exchanges
ephemeral secp256k1 public keys for elliptic-curve Diffie-Hellman (ECDH)
and permits a v1 fallback; its encryption is opportunistic rather than
peer-identity authenticated {[}Mehta et al. 2019{]}. Recovery of the
ephemeral secret from a recorded public key would undermine
confidentiality of a recorded session. BOLT 8 uses a long-term secp256k1
node identity and ECDH in its authenticated Lightning transport
{[}Lightning transport developers, undated{]}. Retiring curve-based
transaction signatures at S5 changes neither protocol. PQLN, an arXiv
preprint with a rust-lightning implementation, proposes hybrid
protection for selected Lightning gossip, transport, invoice, offer and
onion surfaces {[}Kurt et al. 2026{]}. Its on-chain channel signatures
remain outside its scope, and its trust-on-first-use pinning and key
rotation remain deployment limits. A claim about system-wide
post-quantum protection still needs separate Bitcoin peer-transport and
Lightning channel-exit evidence. We have not run those tests.

Block weight accounts for the bytes of a large witness. BIP 141 also
limits signature operations, while BIP 342 specifies a witness-based
signature-operation budget for tapscript {[}Lombrozo et al. 2015; Wuille
et al. 2020b{]}. A new leaf needs an explicit limit for encoded witness
elements and a deterministic charge for verification work across the
supported schemes and multi-signature paths. Consensus limits must bound
block validation consistently across implementations. Local admission
and relay limits serve a separate role in bounding the resources spent
on unconfirmed traffic. For E1, require independent implementations to
agree at the encoding and budget boundaries. On representative node
hardware, compare CPU time, peak memory and transmitted bytes with
declared budgets for block connection, initial synchronisation and
relay. Include cold caches and incomplete compact-block reconstruction.
Section 8.4.1 measured valid SLH-DSA fixture blocks on one host. A
separate six-case boundary check rejected absent, empty, short, long,
extra-item and altered-signature witnesses in both admission and
candidate-block validation, then confirmed a valid spend. Production
resource bounds and denial-of-service resistance remain open.

The experimental verifier delegates its SLH-DSA and P-521 signature
decisions to one OpenSSL build. A consensus proposal needs fixed
encodings, parameter choices and edge-case test vectors that independent
implementations can check, including malformed public keys and
signatures. A mismatch in accepted signatures would be a consensus fault
even if each implementation\textquotesingle s local unit tests passed.

Finite verifier controls admitted both high-S and low-S P-521 witnesses
and rejected selected malformed inputs. Short invalid-witness tests
exercised admission, ticket-shaped outputs could be created without
authenticated enrolment and three seeded consensus faults were detected.
Table 16 records the assurance boundaries; Appendix G.3.6 gives the
exact fixtures.

\subsubsection{8.5.4 Mining and
confirmation}\label{mining-and-confirmation}

Grover\textquotesingle s algorithm gives a quadratic query advantage for
unstructured search in the ideal model {[}Grover 1996{]}. Its
implications for Bitcoin\textquotesingle s proof of work are separate
from Shor\textquotesingle s implications for spending authorisation.
Query complexity supplies neither a mining rate nor a date for practical
advantage. A mining assessment needs the cost and speed of
fault-tolerant hash evaluation, competition from classical miners and
assumptions about block propagation. Sattath\textquotesingle s analysis
shows why competing-block rates may also change under quantum mining
{[}Sattath 2018{]}. A deployment review should state the chain stability
assumptions behind confirmation margins and assess whether longer
confirmation delays or more reorganisations would invalidate the
proposed enrolment, withdrawal and channel-exit windows.

\subsubsection{8.5.5 Legacy scripts and disputed
claims}\label{legacy-scripts-and-disputed-claims}

The recovery fixture establishes eligibility for an enrolled P2WPKH
outpoint. For a bare pay-to-public-key output with its key exposed and
no additional evidence recorded, the same signature check would accept a
signature from anyone able to recover the key. BIP 361 discusses an
Hourglass-style restriction for that class {[}Lopp et al. 2026{]}. A
rate limit changes how quickly coins can move. It leaves open which
person is entitled to move them. A recovery proposal based on seed
knowledge must specify which key derivations the proof supports, how it
binds the claim to the outpoint and what happens to owners who used
imported keys or lost their seed. BIP 361 suggests knowledge of a
hardened BIP 32 parent private key as possible evidence when an attacker
has recovered only a child key. That asymmetry depends on the proposed
proof ancestor remaining secret from the attacker. If its xpub is
disclosed, it reveals the public point and chain code; recovery of that
curve secret would give the attacker the parent private key and its
hardened descendants {[}Lopp et al. 2026; Wuille 2012{]}. The HD
extension in Section 6 models the disclosed-ancestor case, not a general
failure of hardened-parent rescue. An inventory for S4 should report
each such class separately, with its affected balance and count.

\subsubsection{8.5.6 Activation and
governance}\label{activation-and-governance}

Miners choose transactions and candidate blocks; nodes enforce the
consensus rules they run. BIP 9 specifies version-bit deployment states
and a threshold before a rule becomes active. SegWit\textquotesingle s
path also involved BIP 91\textquotesingle s reduced-threshold signalling
requirement and BIP 148\textquotesingle s mandatory-signalling rule
{[}Wuille et al. 2015; Hilliard 2017; Fry 2017{]}. Taproot later used a
Speedy Trial variant with a 90 per cent threshold in a 2,016-block
period and an activation height of 709,632. Bitcoin Core 0.21.1 could
pay to Taproot addresses but deferred direct wallet use. Its release
notes also warned that manually signalling miners still needed upgraded
nodes to validate the new rules {[}Bitcoin Core 2021{]}. A signal is
thus a deployment input, not proof that a wallet can recover or that
every signalling miner is enforcing. None of these historical mechanisms
has been selected for the proposed PQ rules.

The policy in Section 8.1 needs a separately published activation
proposal for S1, S3 and S4. Each proposal must state its signalling or
height condition, the last block evaluated under the old rule, the first
block evaluated under the new rule, failure handling and the effect of a
reorganisation across the boundary. It must name the output classes
changed and the count and BTC value still dependent on them. Before
adoption, independent implementations should agree on valid and invalid
boundary blocks, and wallets and custodians should rehearse a
withdrawal, restoration and service pause on a persistent split.
Participant adoption of enforcing software determines which consensus
rules they follow; a model threshold or reported custodian readiness
does not enact a fork. The fee model establishes neither miner strategy
nor a holder\textquotesingle s legal entitlement. The residual-rights
decision must state the consequences of both retaining and suspending
legacy spends, including owners who cannot meet a proposed recovery
proof.

The regtest counterexamples explain why this governance evidence has to
accompany the rule text. The original patch disagreed with unmodified
Core before its intended activation. The later comparator passes sampled
old/new checks, yet an old-rule-funded version-3 32-byte output loses an
unsigned route at activation. In a connected fixture, an old miner
accepted a height-105 block that two upgraded full nodes rejected, and
convergence followed manual recovery. In a separate follow-up on the
saved block, a headers-only client accepted its linked proof-of-work
headers (Appendix G.3.7). That is expected for any rule on transaction
contents, since headers carry no transactions. Independent block
validation, old-node replay, treatment of pre-existing outputs and a
wallet\textquotesingle s confirmation policy remain separate checks.

\subsubsection{8.5.7 Legal consequences and
privacy}\label{legal-consequences-and-privacy}

In the Section 8.2 fixture, the frozen outputs remained in the UTXO set
and the restriction prevented the tested spends. The ledger result
leaves title, beneficial ownership and contractual withdrawal
obligations open. In England, Wales and Northern Ireland, section 1 of
the Property (Digital Assets etc) Act 2025 makes clear that a digital
thing can qualify as an object of personal property rights even if it
falls outside the two traditional categories {[}UK Parliament 2025{]}.
Sections 1--2 supply no determination of who owns a particular balance
or how a protocol freeze affects a claim. In Australia, the enacted
Corporations Amendment (Digital Assets Framework) Act 2026 allows the
Australian Securities and Investments Commission to make asset-holding
standards for digital asset platforms and tokenised custody platforms,
covering matters such as safeguarding and reconciliation (Sch. 1, new s.
912BE). The Act commences on 8 April 2027 (s. 2) {[}Commonwealth of
Australia 2026{]}. Before a proposed restriction, record which custody
relationships and jurisdictions are affected, what notice and withdrawal
opportunity customers receive and where claims about title, insolvency
or inheritance would be heard. A recovery proof can establish the
protocol\textquotesingle s required evidence of prior control. Competing
legal claims require a separate determination.

A readiness report at each checkpoint should follow the cohort,
attribution and census rules of Section 4 and publish the block height
and hash, the cohort definition and the criteria for crediting a
migration. Draft BIP 362 provides deterministic exposure levels from
confirmed chain data and requires \texttt{UNDETERMINED} where the data
cannot establish a level {[}duncan0k 2026a{]}. Its \texttt{NOT\_EXPOSED}
level requires a PQ signature on every permitted path; it still admits a
both-required curve-plus-PQ path and therefore does not establish
E7\textquotesingle s curve-free access. It also cannot infer possession
of a private signing key or the contents of an unrevealed P2MR leaf. If
the proposed threshold falls between the movement bounds, public chain
data alone cannot establish eligibility. Recompute the report after a
chain reorganisation.

A registration recorded near the enrolment deadline may also need
sufficient confirmation margin to remain eligible on the accepted chain.
Wallets can test private descriptors locally. Publishing descriptors or
extended public keys can disclose keys, derivation information and
relationships between outputs. The direct-key comparator in Section
8.2.1 also reveals a PQ public key at funding, unlike a Merkle-root
output that keeps unused leaves hidden. P2MR has a different visible
trade-off. Its output type signals a script-tree commitment at funding,
whereas a P2TR key-path spend need not reveal whether a script tree was
committed {[}Beast et al. 2026{]}. Recovery itself publicly links the
ticket and target when they are spent together. Merkle proofs conceal
unused branches, while the spend can still reveal the selected policy or
distinguish a wallet by its witness format {[}Wuille et al. 2020{]}.
Common-input clustering can link outputs spent together {[}Meiklejohn et
al. 2013{]}. A coordinated migration window can also give observers a
timing signal. Before publishing a readiness report, check which links
are visible in enrolment, ordinary spending and recovery and whether
small reporting groups or repeated snapshots expose individual
customers. Aggregate reports should disclose their classification
uncertainty without releasing private descriptors or customer-level
mappings.

A five-output synthetic fixture linked repeated PQ public keys by exact
bytes; a ticket hash concealed its target until an opening was supplied
(Appendix G.3.8).

\subsubsection{8.5.8 Wallet inventory and early pay-to-public-key
coins}\label{wallet-inventory-and-early-pay-to-public-key-coins}

The migration operates on outputs and signing policies, not a universal
wallet account. A holder may control several script types, several
addresses derived from one seed, imported keys or co-signed custody
policies. Readiness requires a wallet inventory that connects each
unspent outpoint to an available signer, the policy needed to spend it
now and the policy needed to spend its proposed destination. A seed
backup alone does not show that imported keys, scripts, signer states or
enrolment openings are recoverable {[}Wuille 2012; Chow 2017{]}. A
custodian should separately test large batched withdrawals, change,
cold-signer failover and a unilateral spend without its counterparty.

\begin{longtable}[]{@{}
  >{\raggedright\arraybackslash}p{(\linewidth - 4\tabcolsep) * \real{0.3333}}
  >{\raggedright\arraybackslash}p{(\linewidth - 4\tabcolsep) * \real{0.3333}}
  >{\raggedright\arraybackslash}p{(\linewidth - 4\tabcolsep) * \real{0.3333}}@{}}
\caption{Table 15. Existing output classes and migration cases. The
action column is conditional on the owner retaining the necessary
signing material and on activation of a usable destination. It describes
a wallet or policy test, not a claim that every output of that class has
an identifiable owner.}\tabularnewline
\toprule\noalign{}
\begin{minipage}[b]{\linewidth}\raggedright
Existing output or policy
\end{minipage} & \begin{minipage}[b]{\linewidth}\raggedright
Exposure and migration test
\end{minipage} & \begin{minipage}[b]{\linewidth}\raggedright
Outstanding rule after a legacy sunset
\end{minipage} \\
\midrule\noalign{}
\endfirsthead
\toprule\noalign{}
\begin{minipage}[b]{\linewidth}\raggedright
Existing output or policy
\end{minipage} & \begin{minipage}[b]{\linewidth}\raggedright
Exposure and migration test
\end{minipage} & \begin{minipage}[b]{\linewidth}\raggedright
Outstanding rule after a legacy sunset
\end{minipage} \\
\midrule\noalign{}
\endhead
\bottomrule\noalign{}
\endlastfoot
Bare pay-to-public-key (P2PK), including early mining rewards & A valid
public key is visible before spend. Classify malformed or invalid-key
scripts separately, then test an ordinary move while its signature
remains trustworthy. & A quantum-derived signature is indistinguishable
at verification from one made with the original key. A post-break rescue
needs independent earlier evidence of entitlement. BIP 361 discusses
Hourglass-style restrictions for this class {[}Lopp et al. 2026{]}. \\
Pay-to-public-key-hash and native or nested SegWit key-hash & Key
exposure depends on reuse or disclosure. Inventory reused keys and test
fee-aware migration for each unspent outpoint. & The P2WPKH recovery
fixture covers only pre-enrolled owners under its experimental rule.
Other key-hash paths need their own proof and activation rule. \\
P2SH, P2WSH and multisignature scripts & Identify every signer and
script branch, including an offline or lost cosigner. Exercise the
surviving policy after curve-only checks are disabled. & An output count
cannot tell whether a quorum is available. Unknown scripts need separate
wallet and consensus analysis. \\
Taproot & The output key is visible. Inspect committed script paths,
retained openings and the signer for each leaf.
Ruffing\textquotesingle s quantum-random-oracle bounds support the
commitment after key-path retirement, assuming the specified
construction and honest randomness where required {[}Ruffing 2025{]}. &
A valid Schnorr key path remains exposed until disabled. The commitment
result neither creates a PQ leaf in an already funded output nor proves
the owner can exercise one {[}Wuille et al. 2020; Ruffing 2025{]}. \\
Lightning and other off-chain commitments & Inventory funding,
commitment, timeout and sweep transactions signed before the cutoff;
test unilateral settlement with the peer unavailable. & A channel may
have pre-signed claims that need classical verification later. Close or
replace it before a rule would invalidate those claims. \\
Upgraded hybrid and backup-controlled outputs & Exercise the PQ-only or
both-required leaf, the backup opening and restoration under the
proposed S3 rules. & A both-required leaf still needs a curve check
after curve-only leaves retire. S5 requires a new authorised policy or a
further move. \\
\end{longtable}

A published third-party UTXO census at block 975,019 reports 44,972 P2PK
outputs holding 1,714,618.81151705 BTC, alongside 53,016,095 Taproot
outputs holding 222,545.28090965 BTC {[}duncan0k 2026b{]}. It reports
100,367,587 outputs holding 7,164,754.11893473 BTC in its
disclosed-key-or-script class out of 163,658,747 outputs holding
20,109,207.36373994 BTC. Its P2PK script class includes 463 outputs
holding 165,097 satoshis whose key bytes fail the
scanner\textquotesingle s accepted \texttt{02/03/04} curve-key check.
The exposure class records disclosure under the
scanner\textquotesingle s rules, not successful key recovery, the number
of distinct owners or the amount an attacker could necessarily spend.
The method reports checksums and cross-checks, but we did not rerun its
mainnet snapshot. This census has a different height and population from
the 900,000-height balance vector in Section 7.1; its figures cannot be
substituted into that replay or treated as migration coverage.

For an E7 stock illustration, subtracting the invalid-under-that-check
subclass from the published P2PK total and cross-checking the
scanner\textquotesingle s direct accepted subclass gives 44,509 outputs
holding 1,714,618.80986608 BTC, or 8.5265 per cent of the BTC in that
dated UTXO set {[}duncan0k 2026b{]}. This is a subtotal under the
scanner\textquotesingle s \texttt{02/03/04} key rule, not an exact count
of every P2PK output with a consensus-valid key. The
publisher\textquotesingle s separate audit identifies one hybrid-encoded
P2PK key of 2,817 satoshis that this rule excludes, while Bitcoin
Core\textquotesingle s P2PK script tests accept a hybrid key without
\texttt{STRICTENC} {[}duncan0k 2026b; Bitcoin Core script tests 2025{]}.
Adding that audited output gives a broader publisher-key-test subtotal
of 44,510 outputs holding 1,714,618.80989425 BTC. Both subtotals inherit
the publisher\textquotesingle s script parser and key-acceptance
assumptions. They are dated evidence of possible curve-signature path
dependence, not a census of all consensus-spendable P2PK outputs or a
forecast of coins a future rule would freeze. If the outputs in that
broader subtotal were still unspent when a hypothetical S5 rule disabled
their curve-signature check and supplied no rescue, their ordinary
spending path would disappear. The calculation checks the
publisher\textquotesingle s checksum for the statistics file but does
not independently recreate the mainnet census.

For an exposed-key P2PK outpoint after a curve break, the original
holder and a key-recovery attacker can each sign a transaction spending
that outpoint. If a validator\textquotesingle s rule uses only the
outpoint, exposed public key, proposed transaction and validity of the
old signature, it has no evidence of which actor produced the signature.
A rule restricted to that evidence must treat both claimants alike.
Preserving the owner\textquotesingle s access while excluding the
forgery therefore requires independent evidence established before the
break or an explicit external adjudication assumption. This argument is
limited to that evidence set; it does not rule out richer recovery
proofs or prior registration {[}adiabat 2026{]}.

Coins widely called `Satoshi's coins' need careful wording. The Patoshi
pattern identifies an early miner from on-chain behaviour, and its
attribution to Satoshi Nakamoto remains an inference {[}Lerner 2020{]}.
A public ledger cannot establish who now holds the relevant private
keys, whether those keys were backed up or whether the owner is alive.
The relevant security class is every unspent P2PK output, since its
script publishes the key. If a capable attacker can derive the same
private key, an ordinary signature no longer distinguishes that attacker
from the original holder. Freezing that class prevents both theft
through the old path and an honest owner's ordinary spend. Leaving it
open preserves access but permits a recovered-key spend. A rate limit
changes the pace of spending without deciding ownership. Any independent
pre-break proof would need to be specified and evaluated before an
exception is activated. If an emergency freeze were adopted, outputs
without such proof could remain locked. This paper does not establish
that Bitcoin should adopt one, and such a freeze would not determine
that the coins are abandoned.

\subsection{8.6 Security coverage and outstanding proof
obligations}\label{security-coverage-and-outstanding-proof-obligations}

The word `safe' in this paper denotes a stated property under a stated
failure set. None of the experiments establishes that a signature
scheme, consensus patch or network is unbreakable. Table 16 maps the
security questions that materially change a stage decision to the
evidence available here. The categories in the rightmost column are
tests required before a proposed consensus rule could be considered for
deployment. An owner-authorisation proof, a working regtest spend and a
low median relay delay answer different questions.

No E1--E7 checkpoint is discharged for activation on Bitcoin by this
study. The models give bounded evidence for the spending-path and
leaf-disabling questions in E2 and E4, while the regtest fixtures expose
failures that a qualifying-destination rule, Phase A output rule and
recovery design would have to resolve before E5 or E6 could be treated
as satisfied. E1 still needs a specified and reviewed PQ verifier, E3
needs an activation decision independent of tripwire disclosure and E7
has no chain-wide implementation or access result. These open gates do
not negate the counterexamples or the results within their stated
models; they prevent those results from being read as deployment
assurance.

\begin{longtable}[]{@{}
  >{\raggedright\arraybackslash}p{(\linewidth - 4\tabcolsep) * \real{0.3333}}
  >{\raggedright\arraybackslash}p{(\linewidth - 4\tabcolsep) * \real{0.3333}}
  >{\raggedright\arraybackslash}p{(\linewidth - 4\tabcolsep) * \real{0.3333}}@{}}
\caption{Table 16. Assurance claims scoped to the tested system.
`Checked' means the listed model or recorded experiment passed its
stated condition, without implying a proof for a production
implementation.}\tabularnewline
\toprule\noalign{}
\begin{minipage}[b]{\linewidth}\raggedright
Security question
\end{minipage} & \begin{minipage}[b]{\linewidth}\raggedright
Evidence in this study
\end{minipage} & \begin{minipage}[b]{\linewidth}\raggedright
Deployment evidence still required
\end{minipage} \\
\midrule\noalign{}
\endfirsthead
\toprule\noalign{}
\begin{minipage}[b]{\linewidth}\raggedright
Security question
\end{minipage} & \begin{minipage}[b]{\linewidth}\raggedright
Evidence in this study
\end{minipage} & \begin{minipage}[b]{\linewidth}\raggedright
Deployment evidence still required
\end{minipage} \\
\midrule\noalign{}
\endhead
\bottomrule\noalign{}
\endlastfoot
Can a curve break unlock an alternative leaf? & Tamarin spending-path
and key-reuse models, including a time-ordered C2 shared-key trace,
C1/C3 authorisation lemmas and post-disable C2/C3 keyed-break
necessities; a separate four-lemma HD-ancestor model requires both
ancestor compromise and hybrid-leaf disclosure for its attack. A BIP 32
vector check reproduces the derivation consequence (Section 6). & Full
design-specific Script and descriptor review across wallet policies and
key derivations. The vector check supplies the ancestor scalar rather
than performing key recovery; the symbolic extension assumes known
indices and leaf structure. \\
Can a changed leaf rule weaken a signing threshold or freeze an owner? &
The bounded 378-policy check and a 42-case valid-signature matrix of the
original regtest mask, branch and cutoff-height switch. The matrix
matched 20 expected admissions and 22 rejections; PQ-only and
both-required spends confirmed at height 115 (Section 6 for the
enumeration; the matrix record is in
\path{experiments/2026-12-12-leaf-matrix}). & Independently authored
arbitrary Script/P2MR policies, multi-party signing flows, backups,
off-chain settlement and cross-implementation consensus tests. The
matrix covers only the fixture switch. \\
Can a cutoff distinguish a PQ-only destination type from a v2
commitment? & The initial regtest rule accepts a curve-only v2 receipt.
Isolated direct-key comparators reject it but accept an output whose key
the fixture wallet cannot use. The latest comparator also rejects three
tested split payments to an ineligible output while admitting a
two-PQ-output payment; selected split and mixed-input candidate-block
checks agree with admission (Section 8.2 and Appendix G.3.2). & A
specified, privacy-reviewed rule for qualifying destinations,
recipient-key handling and tests of unknown commitments, change and
batched payments. \\
Does a PQ signature bind the intended spend and signing context? & The
original image accepted a branch-3 PQ signature under branch 1. A
candidate digest binds a regtest tag, checked branch and every spent
amount and script; it rejects the identical raw transaction while five
correct controls confirm and ten altered-message controls fail. One
further image composes this repair with mempool revalidation for
selected transactions (Section 8.2.1 and Appendix G.3.2). & A
BIP-defined message and SIGHASH policy, independent signer display
tests, fork replay analysis and a compatibility rule for signatures made
under any earlier format. The repair remains separate from the enrolment
and backup-control candidates. \\
Does a hybrid spend retain the required witness identity when one
component breaks? & Re-signing the controlled P-521 component preserved
\texttt{txid} and changed \texttt{wtxid} while a child pre-signed
against \texttt{txid} still confirmed. Seven stripped, empty or
substituted witnesses failed in admission and candidate-block checks
(Section 8.2.1). The model still abstracts signature bytes. & Specify
any intended combiner guarantee, test \texttt{wtxid}-sensitive relay or
contract dependencies and analyse substitutions under the actual design.
The fixture\textquotesingle s two independent verifications are not a
general combiner. \\
Can a restored stateful PQ signer avoid one-time-key reuse? & A
chosen-digest Lamport surrogate forged after index reuse and a modelled
guard refused stale state; a separate stateless SLH-DSA signature
verified (Section 8.1). No SHRINCS signer was exercised. & Test the
actual SHRINCS stateful and stateless paths, durable counter updates,
stale restore and concurrent devices with the same committed output
policy. \\
Can the old backup redeem after rotation? & Linear-control Tamarin
proof, regtest rejection after control consumption and a local fee/order
race. The old recovery or owner rotation can confirm first, but both
cannot be valid in one block. A confirmed rotation rejects the old exact
recovery on that branch (Section 8.3.3). & Consensus review of all
permitted transaction shapes, realistic propagation and fee policies,
plus reorganisation depth. One local RPC race supplies no win
probability. \\
Can the owner recover after main-key loss? & Fresh-destination traces
and confirmed PQ-only and hybrid recovery after fixture key-file removal
(Sections 8.3.1 and 8.3.3). & Hardware signer restoration, independent
backup custody and loss of signing state under real operations. \\
Can a compromised legacy key create a rival recovery ticket? & Both
registration orders admitted attacker recovery. A fixed earlier ticket
close rejects a newly late rival but not a pre-close one, and ordinary
old-key spending remains valid until the separate freeze. Off-chain
contest calculations show that first-ticket priority can pick either
party and a reject-on-rival rule can grief the owner; unopened ticket
scripts hide the target and PQ key (Section 8.3). & Independent
pre-compromise entitlement evidence, a specified on-chain contest rule
with griefing and detectability analysis and an access path for honest
owners who miss enrolment. \\
Can a copied control or replacement key take authority? &
Outpoint-lineage checks and regtest rejections of an identical-script
control, repeated key, main key as backup and backup-only rotation
(Section 8.3.3). & Independent parser review, tests of pending target
spends and a reclaim path for control value when the target is spent
normally. \\
Can registration and control value be recovered if their target moves
without them? & The narrowed one-image comparator retains an unspent
late 20,000-satoshi ticket and rejects standalone reclaim in admission
and candidate-block validation. A second fixture confirms the
target\textquotesingle s ordinary pre-cutoff PQ migration at height 124,
then rejects standalone reclaim of its timely ticket at height 125
(Section 8.3). A separate in-place-control fixture leaves 990,000
satoshis after an ordinary target spend (Section 8.3.3). & Specify and
test reclaim or compulsory joint-spend rules for late registration,
ordinary target spending, pending conflicts and reorganisation, with
value accounting. \\
Does revocation survive a chain change? & Invalidate-block experiment
restored the old control and confirmed an old-key recovery on an
alternative history. A separate local race shows fee replacement can
select either conflicting transaction before confirmation (Section
8.3.3). & A stated confirmation policy, deeper reorganisation and
censorship tests and representative miner and relay behaviour. \\
Can the node validate and relay post-quantum traffic within resource
limits? & Three-node fixtures accepted one measured 485-spend direct-PQ
block at 3,996,378 weight units and one much lighter 485-spend Taproot
block; the comparison is not equal-weight. A new same-shape 485-spend
block connected in a median 90.26 ms unthrottled and 613.32 ms at 0.25
Docker CPU, five trials each on one host (Section 8.4.1). Short
direct-RPC bursts rejected 512 invalid witnesses, and low-overlap
compact relay fetched missing PQ witnesses through \texttt{blocktxn}. A
bounded AddressSanitizer and UndefinedBehaviorSanitizer (ASan/UBSan)
sample logged no diagnostic; leak detection was disabled and external
OpenSSL was not instrumented (Sections 8.4--8.5). & Specify a work
budget and cheap-rejection order across all input classes. Test
sustained P2P attack traffic, representative hardware, relay loss,
initial synchronisation, independent verifiers and wider sanitizer
paths. CPU quota is not a hardware-class or initial-block-download (IBD)
result. \\
Are P-521 signature encodings and nonces handled consistently? & Both
high-S and low-S variants passed on separate forks of the same spend;
five local encoding/range controls failed. Selected source-vector
transplants rejected but could not preserve their original message and
context. Twelve repeated fixture signatures used different \texttt{r}
values (Appendix G.3.6). & A normative low-S or malleability decision,
exact-message cross-implementation vectors and signer nonce generation
review. Distinct \texttt{r} values do not rule out bias. \\
Can invalid ticket-shaped outputs consume state cheaply? & Eleven
ticket-shaped outputs confirmed without authenticated enrolment;
per-output creation weight matched an ordinary same-length control.
Three forged redemption attempts failed in admission and candidate
blocks (Appendix G.3.6). & A UTXO-growth and fee analysis under public
relay policy, plus a reclaim rule for invalid or unused ticket value. \\
Does the fixture suite detect seeded consensus faults? & Three chosen
mutant images were killed by the selected admission fixtures. The height
and destination mutants also changed candidate-block validity; the
authentication mutant received no direct block probe (Appendix G.3.6). &
Broader mutations and independent consensus tests. Three detected seeded
faults are not a coverage estimate for all defects. \\
Can the owner afford migration or recovery? & The observed-balance
replay tests value and output-count first movement. A separate 2,136-vB
onward-cost check finds 38.252 per cent of original outputs individually
able to fund both moves at 0.5 sat/vB when the modelled first-movement
count crosses 60.183 per cent (Section 7.2). & The adopted signature
size, destination dust and relay rules, feasible same-owner batching or
subsidies, key possession and owner response to a deadline. The
calculation is economic, not an access proof. \\
Can a key-recovery race or fee queue defeat a timely migration? & A
controlled regtest handoff released the matching legacy key only after
observing the owner\textquotesingle s mempool witness. Early release let
a higher-fee conflict confirm; late release left the owner confirmed.
Under a separate toy miner policy, higher-fee attacker transactions
excluded two queued migrations until the experimental freeze (Section
8.2.3). & Realistic key-recovery distributions, network and miner
policies, fee competition and owner response. The queue blocks were not
near the consensus limit; their gross confirmed fees are not a net
attacker-cost estimate. \\
Can public evidence decide a value and count cutoff? & A five-output
synthetic script-shape classifier gives 40--80 per cent type-only
movement bounds yet credits an output whose key the fixture wallet
cannot use (Section 8.2.2). Draft BIP 362 specifies a separate secp256k1
exposure classifier {[}duncan0k 2026a{]}. A third-party census gives
dated exposure counts (Section 8.5.8), but no qualifying-movement bounds
or current-risk census under proposed cutoff rules are measured. &
Attribution for merged and split transfers, audit of ambiguous
destinations, a decision-height exposure census and a distinct
owner-access method. A type-only lower bound must not be treated as an
E6 access lower bound. \\
Can all accepted paths operate without classical signatures? & S5
symbolic checks show hybrid-only lockout and Q-only spending conditional
on key availability (Section 6.1). The regtest flat
policy\textquotesingle s mask-one path (Appendix A) checks only a PQ
signature but still parses and validates embedded P-521 public keys
(Appendix G.3.1). & An inventory by value and output count, a usable
path with no curve-signature check for each class, explicit treatment of
residual curve-key parsing, retirement of curve-dependent rescue and
tests across channel exits and independent verifiers. \\
What happens to old coins and channels at a cutoff? & P2WPKH freeze and
enrolled recovery fixtures. A five-class regtest check confirms that
P2PK, P2PKH, nested P2SH-P2WPKH and Taproot key-path spends remain valid
at height 125 (Sections 8.2--8.3). A separate strict P2WSH cutoff
surrogate freezes mature CLTV and CSV outputs (Section 8.5). & An
explicit rule and tests for every affected script class, plus an agreed
process for disputed ownership and legacy claims. The surrogate is not a
general Bitcoin sunset. \\
Can a channel, watchtower or other off-chain claimant exit across the
cutoff? & A hand-built two-of-two commitment confirmed before a strict
P2WSH surrogate cutoff, but its delayed sweep failed when it matured. A
broad grace surrogate permitted that sweep while retaining classical
spending (Section 8.5). External peg and wrapped-BTC paths remain
dependency analysis only. & Real Lightning force close with an
unresolved HTLC, revocation, watchtower and fee-bump path; closure-surge
capacity and redeemability of external BTC claims. No full channel
protocol or second-layer exit was tested. \\
Do peer transport and Lightning node identity remain curve-dependent? &
BIP 324 and BOLT 8 specify secp256k1-based key agreement or identity
{[}Mehta et al. 2019; Lightning transport developers, undated{]}. PQLN
reports an implemented hybrid upgrade for selected Lightning off-chain
surfaces {[}Kurt et al. 2026{]}. No transport migration is tested here.
& Bitcoin peer-transport upgrade, PQLN\textquotesingle s unresolved
pinning and classical channel claims, version-negotiation and downgrade
analysis and cross-implementation node tests. This is separate from
S5\textquotesingle s signature-verification criterion. \\
Can custodians honour withdrawals after signer loss or a cutoff? &
Custody acceptance criteria in Section 8.5. Current BIP 322
proof-of-funds verification is inconclusive for proposed
witness-version-2 outputs. No HSM, exchange or customer-liability test.
& Cold-signer restore, policy quorum, withdrawal and balance
reconciliation with customer claims; interoperable signed-message and
proof-of-funds tooling for the new output type. \\
Does activation preserve a common accepted chain? & The original patch
failed pre-activation validity. Later images passed selected exact-block
and accepted-chain replays, though a pre-existing version-3/32 output
loses its unsigned route. A connected old miner and two upgraded full
nodes split after an old-valid/new-invalid block; convergence required
manual action. A headers-only P2P client validated the old
miner\textquotesingle s linked proof-of-work headers, which cannot
reveal an invalid spend. The Phase A surrogate still permits new P2WPKH
outputs from a PQ input and coinbase (Sections 8.2--8.5). & Specify
activation signalling, treatment of pre-existing outputs and a general
output-creation rule. Replay historical blocks, test independent
implementations and state which full-node trust assumption a light
client requires. The split fixture measured assisted recovery, not its
natural duration. \\
Do last-height confirmations and queued transactions survive a rule
boundary? & Original last-height ticket and migration fixtures lost
eligibility under one-block reorganisations. A two-block wallet margin
survived the tested one-block branch but not a two-block branch. The old
image\textquotesingle s queued transaction broke
\texttt{getblocktemplate}; a separate repaired image omitted it and
produced a non-empty valid template, then readmitted it below activation
(Appendix G.3.2). & Define a risk-based confirmation policy with no
claim of absolute finality, prove template handling under the final
integrated rule and test large mempools, old/new nodes and any
tripwire-triggered transition. \\
Does changed mining capacity invalidate the confirmation assumptions? &
Qualitative Grover-search analysis (Section 8.5). No quantum-mining
experiment. & Quantified chain-stability and reorganisation assumptions
over enrolment and channel-exit windows. \\
Does migration expose wallet policy or ownership links? & A synthetic
regtest fixture linked three repeated direct-PQ keys into three
exact-key pairs. A ticket commitment did not reveal its target or key
until a separately supplied signed opening was disclosed (Section 8.5).
No common ownership or mainnet anonymity was measured. & Analysis of
actual commitment formats, witness fingerprints, batching and public
reporting at realistic scale, including realistic wallet populations. \\
Can a protocol recovery proof decide title or customer claims? & Regtest
tests spending eligibility only; Section 8.5 identifies the separate
legal question. & Jurisdiction-specific review of custody, inheritance,
insolvency and notice before a rule would lock disputed holdings. \\
Are the cryptographic assumptions adequate? & Formal models treat
signatures and hashes as ideal. The Docker prototype checks SLH-DSA and
P-521 signatures, but does not assess production signer behaviour. &
Public scrutiny of SHRINCS parameters, signer state and P-521 nonce
handling, independent cryptographic and code audits and a response plan
for hash or PQ-scheme failure. \\
\end{longtable}

Public chain data cannot reveal unused paths, stale wallet backups or an
exchange\textquotesingle s liabilities. E6 therefore needs
classification bounds, a current-UTXO exposure census and operational
attestations. The original regtest migration rule admitted a
disabled-only receipt, so output version alone cannot establish
qualifying movement. Table 16 identifies the remaining checks for
integration, activation and backward compatibility.

\section{9. Limits}\label{limits}

No tested image specifies activation on Bitcoin. The regtest verifier
uses SLH-DSA and a flat policy rather than the proposed SHRINCS and P2MR
rules. The images cover selected output shapes and old-script classes,
and no independent implementation has validated the combined consensus
rule. A migration rule must address historical compatibility,
pre-existing experimental witness-program shapes, every affected legacy
class, receipt eligibility, wallet control and a curve-free route where
continued access is promised. Table 16 separates the checked fixtures
from the remaining deployment evidence.

The symbolic theories assume ideal cryptographic operations and abstract
block timing, delivery, fees and Bitcoin Script. C1--C5 use two-leaf
policies and one owner. The HD extension models one disclosed-ancestor
case; the BIP 32 vector check supplies the root scalar rather than
recovering it. Threshold enumeration stops at six signers. These proofs
establish properties of their stated rules, not of a deployed wallet or
an arbitrary script. Several follow directly from how a rule was
written, including the post-disable freeze of C4 and C5, the S5 hybrid
lockout and the witness result for explicit hybrids. The Waystone checks
in Section 8.1.1 follow a forum post that gives no encoding. Their
disabling rule is our hypothetical and runs against the
authors\textquotesingle{} stated intention, their virtual sizes are
byte-count estimates and their theory omits timing, the secp256k1
variants and trees of more than two leaves. No regtest image implements
Waystone. The study makes no claim about a quantum
computer\textquotesingle s arrival date, on-spend key-recovery
probability or future miner behaviour.

The main migration replay uses a published height-900,000 balance vector
without a script-class or key-possession join. It includes zero-value
and potentially unspendable outputs. The rounded-band comparator in
Appendix D comes from a transcription without a retained primary
capture. Rescaling its synthetic balances to retain each band total can
place draws beyond nominal band edges, so within-band affordability
remains assumed. Both models use daily pooled capacity, specified
owner-readiness and dormancy schedules, fee budgets and a uniform
clearing-rate response. The demand curve leaves no unused capacity on
any day, so spare space in historical blocks is outside the replay. The
SegWit transaction, value-sent and unspent-output measures are imperfect
owner-action proxies. Each measure differs from the share of owners who
have moved, and SegWit offered a fee discount and had no deadline. The
replay leaves open whether a compulsory curve-leaf cutoff would increase
backup adoption or deter use of the new output type. The deadline
response is assumed. Zcash\textquotesingle s ZIP 2003, which disabled
version-4 transactions {[}Hopwood 2024{]}, supplies no measured Bitcoin
response curve (Appendix D.3). The model does not price a real
SHRINCS/P2MR spend, relay dust, wallet batching or every later payment.
Its first-movement and onward-fee percentages cannot establish owner
access.

The original patch fails a pre-activation validity comparison; later
comparators correct selected boundaries but remain separate from the
backup-control design. A direct-key destination rule excludes a
disabled-only policy yet accepts a key unavailable to the fixture
wallet. The narrowed cutoff still permits classical output creation from
other inputs and coinbase transactions. Backup tickets and controls can
retain value after their target moves. The original signing message
omits spent-output amounts and scripts; the later candidate repair has
no tested deployment compatibility rule. The Core source and patch are
hash checked in selected Dockerfiles, but base images and packages are
not fully pinned. Saved-image reruns and same-build node replays cannot
substitute for independent conformance, sustained hostile-load tests,
representative hardware or initial synchronisation measurements. No
general verifier-work budget has been established.

The economic and legal discussion concerns consequences of specified
rules. It estimates neither equilibrium miner fees nor the value of
disputed claims. No legal database or case-law survey was conducted. The
cited statutes do not resolve ownership or custody duties for a
particular balance. The illustrative 80/60 pair is a sensitivity test,
not a safe-cutoff theorem. Draft BIP 362 and one dated external census
describe exposure but provide neither a decision-height
qualifying-movement report nor a chain-wide S5 access test {[}duncan0k
2026a; duncan0k 2026b{]}.

\section{10. Related work}\label{related-work}

Giechaskiel, Cremers and Rasmussen analyse how partial and complete
breaks of Bitcoin\textquotesingle s cryptographic primitives affect
transaction and ledger security {[}Giechaskiel et al. 2016{]}. Their
discussion of contingency plans already identifies address reuse,
gradual moves to new key pairs, soft-fork introduction of new output
types and the decision whether to freeze spending after a break. Those
are prior migration concerns. Our narrower contribution tests the
spending conditions of current P2MR-style leaf proposals, records
specific regtest counterexamples and estimates conditional movement of a
dated UTXO cohort under a fee model. It does not establish a safe
response to every primitive break considered in their analysis.

Meng and Chen formalise a long-term blockchain scheme that renews block
hashes and transaction signature schemes across successive phases
{[}Meng and Chen 2021{]}. In their signature-renewal phase, users
transfer assets to stronger keys while the previous scheme is threatened
but still assumed secure, and their security model assumes trusted
verification data. Their analysis does not specify Bitcoin output-leaf
disabling, post-break claimant evidence or fee-constrained movement by
UTXO class. It establishes prior formal work on signature transition;
the present paper\textquotesingle s distinct subject is the safety and
access decision at each Bitcoin spending-rule change.

Taherdoost presents a published systems framework with hybrid,
transitional and full post-quantum phases, readiness dimensions for
wallets and governance and explicit treatment of Bitcoin UTXO
self-transfers, second layers and residual P2PK outputs {[}Taherdoost
2026{]}. Its proposed 80 per cent condition concerns \emph{transaction
economic weight}, and the article elsewhere describes economic weight as
the fraction of on-chain value controlled by quantum-capable wallets.
Our illustrative 80/60 pair uses original UTXO face value and original
output count, both measured against a fixed cohort. We claim neither
staged migration nor the choice of 80 per cent as new. The present work
tests specified Bitcoin leaf policies, records counterexamples in
patched regtest rules and replays a dated balance vector under declared
fee and owner assumptions. Those bounded tests do not establish
system-wide post-quantum assurance.

Fukuda and Matsuo\textquotesingle s four phases track the migration
period and the adversary\textquotesingle s ability to forge old
signatures. Our S0--S5 states instead track which spending rules
consensus accepts. In their Bitcoin-backbone model, Theorem 4.8 gives a
sufficient condition for on-spend migration liveness in a typical
execution under the honest-majority assumption. It requires an effective
forgery delay
\(\Delta_{\mathrm{eff}} \geq \lceil4/((1-\epsilon)f)\rceil\), with an
overwhelming guarantee when
\(f\Delta_{\mathrm{eff}}=\Omega(\log^2\kappa)\). Here \(f\) is honest
mining success probability per round, \(\epsilon\) a concentration
parameter and \(\kappa\) the security parameter. Below that threshold
the theorem gives no guarantee; it does not prove a successful attack.
Their Section 2.2 excludes at-rest vulnerable and unmigratable assets.
Their Section 5.2 treats migration robustness \(\ell_h\approx N/d\) as a
first approximation, where \(N\) is the count of addresses unmigrated at
the start of their Phase 2 and \(d\) is per-block migration capacity. It
leaves owner issuance timing, fee bidding and asset distribution outside
its analysis {[}Fukuda and Matsuo 2026{]}. Our Tamarin models check
authorisation and symbolic reachability for selected leaf policies,
while the UTXO replay explores conditional adoption and fee inputs.
Neither analysis instantiates their liveness theorem without a mapping
to its mining and forgery parameters.

Phunsa and Chomsiri analyse the distribution of on-spend key-recovery
time in a commit--delay--reveal race, with adversarial mining and a
fee-replacement contest {[}Phunsa and Chomsiri 2026{]}. Their unit of
analysis is a particular broadcast and its confirmation or
reorganisation; our replay follows the movement of a fixed UTXO cohort
over years under assumed owner readiness and fee budgets. We do not
derive theft probabilities from their race model, and our crossing days
do not meet its timing or security conditions by implication.

Ruffing\textquotesingle s Theorems 1 and 2 bound the binding and hiding
of Taproot\textquotesingle s tweaked-key commitment in the quantum
random oracle model for specified query depth and width. The hiding
argument assumes honestly generated commitment randomness {[}Ruffing
2025{]}. These results support retaining a previously committed script
path after Schnorr key-path spending is disabled. They do not establish
that an existing output commits to a PQ leaf, that its owner has kept
the opening or that the output is safe while the curve key path remains
valid. Our wallet and residual-population checks address those access
questions rather than improving the commitment proof. Boyd, Gjøsteen and
Wu\textquotesingle s Tamarin analysis of hash time lock contracts
provides a separate precedent for symbolic analysis of alternative
spending paths {[}Boyd et al. 2020{]}.

Design notes on the December proposal, published by Anthropic on 22
December 2026 after the runs reported in Section 6, state that an output
is only as safe as its weakest leaf. They tabulate the signatures each
leaf pair requires before and after disabling and give a cover condition
for contracts whose pre-signed transactions depend on a disabled leaf
{[}Anthropic 2026{]}. Their direct argument agrees with our C1 result
and with the need to check every accepted leaf. We did not check their
proofs. The symbolic traces, the 378-policy comparison and the regtest
fixtures are the separate evidence offered here.

Kiraz and Kardas separate credentials whose public key has been revealed
from those still hidden behind a hash. They argue that once a legacy
secret has been recovered, an independent rescue policy or a commitment
made earlier is needed to tell the owner from an attacker {[}Kiraz and
Kardas 2026{]}. Our rival-ticket fixture is an executed instance of that
limit for one ticket rule.

A November 2026 recovery framework distinguishes prepared from
unprepared recovery, accidental from essential secrets and the resulting
theft-versus-lockout dilemma {[}adiabat 2026{]}. Our pre-enrolled ticket
is a prepared-recovery instance of that broader idea. Its contribution
here is the tested outpoint-specific transition rule and its failure
cases, not the concept of preparing recovery before a curve break. The
framework also explains why a rule for early P2PK outputs cannot infer
entitlement from an exposed curve key alone.

Bishop\textquotesingle s December 2026 forum draft also proposes
pre-cutoff enrolment for a specific outpoint, with PQ keys for an owner,
heir or delegate and a pre-signed legacy transaction whose destination
and fee are constrained {[}Bishop 2026{]}. A role then announces under
PQ keys and waits through a cancellable delay before the original script
is satisfied. This shares the prepared-recovery premise of our legacy
ticket. Our P2WPKH fixture instead tests a fresh-destination ticket rule
in patched regtest and still requires a legacy signature at redemption;
unlike Bishop\textquotesingle s proposal, it cannot serve an heir who
holds only a pre-signed old transaction. Our in-place backup-control
experiment concerns already upgraded outputs. Bishop\textquotesingle s
draft leaves the continued verification of its legacy signature after a
cutoff unresolved; neither its proposal nor our fixtures settle recovery
for an unregistered exposed-key P2PK owner.

Schreck\textquotesingle s PQKB draft proposes a different form of
preparation for existing outputs {[}Schreck 2026{]}. Its unit of binding
is a Bitcoin key rather than an outpoint. The first accepted binding,
recorded before a fixed close height, attaches an ML-DSA key to that old
key without moving the output. Every later covered spend requires both
signatures, with a Taproot-annex carrier for several non-Taproot input
classes. The draft names P2PK, P2PKH, P2SH-P2WPKH, P2WPKH and Taproot as
covered and excludes multisignature and other scripts. It reports a Core
32.1 regtest validator and seven Lean theorems, which this study has not
reproduced. Its rule makes first binding final, so an owner who later
loses the PQ key cannot replace it and may lose access. Its author
explicitly conditions the binding\textquotesingle s protection on
confirmation before the old secret becomes computable; a post-compromise
claimant cannot be identified by an old-key signature alone.

Our legacy ticket binds one outpoint to a recovery key and is consumed
with that outpoint after a separate freeze. It does not require a PQ
co-signature on every ordinary spend before the freeze, and it admits
competing tickets rather than maintaining PQKB\textquotesingle s
first-binding set. The rival-ticket experiment tests the resulting
ambiguity, while the fixed-close and reorganisation fixtures expose
timing and branch risks that a pre-break binding rule also has to
address. These findings do not refute PQKB\textquotesingle s specified
first-binding consensus rule. Conversely, because PQKB requires the old
signature on every bound spend, it does not itself establish S5
curve-free access, even if its separate optional flag day freezes
unbound keys. Its final-binding choice also solves a different
backup-rotation problem from our opt-in control experiment. The two
designs should be compared on these access and activation properties
rather than treated as interchangeable `in-place migration'.

Two other December forum drafts address coins that nobody has moved. One
proposes an escrow and challenge rule that avoids a freeze
{[}jonathanbulkeley 2026{]}. The other would burn a coin claimed under
two conflicting signatures and pay part of its value to the challenger
{[}Foxhound 2026{]}. We have not reproduced or compared their rules.

Draft BIP 362 specifies four output-level secp256k1 exposure categories
from confirmed chain data, with a fail-closed \texttt{UNDETERMINED}
category, reference code and test vectors {[}duncan0k 2026a{]}. Its open
proposal changes no consensus rule and sets no migration threshold.
\texttt{NOT\_EXPOSED} means that each permitted path requires a PQ
signature, not that the owner retains a usable path after all curve
verification retires. P2MR under BIP 360 alone does not qualify for that
category because a hidden leaf may permit a spend without a PQ
signature. The BIP 362 v0.8.1 text still describes a depth-zero P2MR
tree as spendable without executing its script; BIP 360 v0.13.0 restored
execution for that case on 4 December 2026 {[}Beast et al. 2026{]}. The
depth-zero edge rule needs reconciliation before applying a future
PQ-leaf exception or crediting such an output at E6. BIP 360 currently
specifies no PQ signature check, so this version mismatch does not by
itself overturn BIP 362\textquotesingle s current baseline exposure
categories. Our E6 asks a different question about attributable movement
into qualifying destinations, and E7 adds a curve-free access condition.
Neither condition follows from an exposure label.

RFC 9955 distinguishes the security properties of hybrid signatures and
the requirements imposed by their construction {[}Bindel et al. 2026{]}.
Wuille discusses the choice of combiner alongside the proposal to use
separate leaf versions for curve-only and post-quantum policies
{[}Wuille 2026b{]}. A guarantee for a hybrid signature applies to the
leaf that verifies it. An authorisation claim for the output must
account for every leaf that the consensus rules still accept.

Capacity calculations range from about 76 days under the full-block
assumptions of Pont et al. to 305--568 days in the quarter-capacity
scenarios discussed by Chaincode Labs. Presidio Bitcoin also considers
prioritisation by value {[}Pont et al. 2024; Milton and Shikhelman 2025;
Presidio Bitcoin 2026{]}. Jin et al. analyse an Ethereum transition in
which owners can enrol replacement keys and correct compromised
enrolments through a proof-based recovery mechanism {[}Jin et al.
2026{]}. Our simulation concerns a fixed population of Bitcoin outputs
and uses separate assumptions about readiness and demand for block space
to examine how much value and how many outputs remain subject to legacy
rules. A forum study of 22 December 2026 computes minimum migration
times for exposed outputs at block 961,000. It reports that between 1.6
and 33.3 per cent of them can pay their own way across 216 fee scenarios
without sponsorship {[}BlockSavvy 2026{]}. It uses a different
population, transaction shapes and funding model, and we have not
reproduced it.

Owner response, which our replay assumes, has recently been measured.
Kumar and Sahay follow exposed keys month by month and find no increase
in moves to fresh keys that survives multiple-testing correction across
12 milestones from 2024 to 2026. They then report a fall of 878,277 BTC
in the exposed stock between 30 November and 13 December 2026, after a
US government advisory and developer statements {[}Kumar and Sahay
2026{]}. Yulin Liu finds no detectable increase in protective migration
after six quantum-risk events. The same study reports that a disclosure
specific enough for holders to tell whether their own wallets were
affected raised migration in that group about threefold {[}Y. Liu
2026{]}. Neither study measures movement into a post-quantum output
type. A long quiet period followed by a sharp fall suggests that a
smooth readiness schedule such as ours is a simplification.

Cautaerts et al. integrate HAWK-512 into Bitcoin Core as a witness
output type and compare it with ECDSA on a private 1,000-node network.
Full HAWK-512 blocks held 0.275 times as many transactions as full ECDSA
blocks, and the authors note that HAWK was withdrawn from the NIST
process in July 2026 {[}Cautaerts et al. 2026{]}. Our three-node runs
use another scheme and give no wide-area propagation result.

Sammo et al. study attacker-induced high-cost signature selection in
hybrid TLS and quantify the resulting CPU-cost asymmetry {[}Sammo et al.
2026{]}. The work-order issue in the regtest comparator (Appendix G.3.6)
concerns PQ verification before a later transaction rejection, rather
than TLS algorithm negotiation. The TLS measurements cannot establish a
Bitcoin invalid-traffic amplification factor, and the two-call admission
batches in that appendix do not measure one.

Liu\textquotesingle s September 2026 working article models a bounded
outreach campaign under uncertain quantum arrival and assumed holder
response as a finite-horizon scheduling problem {[}Liu 2026{]}. It is
grey literature rather than a peer-reviewed or validated Bitcoin
migration study. Its decision variable is whom a planner contacts; our
replay instead asks which outputs can clear a fee market under specified
balances, bids and readiness. Neither model measures future owner
behaviour or supplies a consensus rule for the replacement output.

NIST IR 8547 gives a risk-prioritised transition timeline for
quantum-vulnerable algorithms in the standards and systems within its
remit {[}Moody et al. 2026{]}. Its deprecation window is not a Bitcoin
activation rule. A later NIST statement of 3 December 2026 says that
NIST is assessing the adequacy of current quantum-vulnerable standards,
will soon release a more aggressive deprecation timeline and remains
confident in its PQ standards after recent cryptanalytic research
{[}NIST 2026c{]}. The statement names no practical break of
Bitcoin\textquotesingle s signature rules. For the present framework,
these documents motivate preparing verification and inventory before a
threat date can be fixed, while leaving the choice of Bitcoin consensus
rules to the protocol\textquotesingle s participants.

Mascelli and Rodden\textquotesingle s Federal Reserve staff paper uses
Bitcoin as an illustrative distributed ledger in an analysis of `harvest
now, decrypt later' privacy risks. Its abstract argues that protecting
future network integrity with PQ cryptography would not necessarily
protect data already recorded under quantum-vulnerable privacy
mechanisms {[}Mascelli and Rodden 2025{]}. That retrospective privacy
question differs from the authorisation and owner-access properties
tested here. A Bitcoin migration assessment must identify what data a
new output or witness reveals, while avoiding the implication that a new
signature verifier can erase earlier disclosures.

\subsection{10.1 Lessons from other ledger
transitions}\label{lessons-from-other-ledger-transitions}

Other networks supply examples of different migration objects, not a
common Bitcoin activation plan. NEP-645 lets an existing NEAR account
add an ML-DSA-65 access key and remove a classical access key while
retaining its account state. The specification leaves Ed25519 and
secp256k1 access keys available and excludes validator and block
signatures from its first milestone. It is marked Final and says that
the feature shipped in the neard 2.13 release, which we did not check
{[}Wierzbicki 2026{]}. The same visible account can therefore change one
signing authority without moving each asset to a new account. A Bitcoin
output instead fixes a spending condition when it is created. Section 7
follows each original output and charges for its movement even when one
wallet controls many.

\begin{longtable}[]{@{}
  >{\raggedright\arraybackslash}p{(\linewidth - 4\tabcolsep) * \real{0.3333}}
  >{\raggedright\arraybackslash}p{(\linewidth - 4\tabcolsep) * \real{0.3333}}
  >{\raggedright\arraybackslash}p{(\linewidth - 4\tabcolsep) * \real{0.3333}}@{}}
\caption{Table 17. Selected ledger transitions and the part of the
security system they change. Deployment statements attributed to network
operators were not independently audited for this study.}\tabularnewline
\toprule\noalign{}
\begin{minipage}[b]{\linewidth}\raggedright
Network and source
\end{minipage} & \begin{minipage}[b]{\linewidth}\raggedright
Reported or specified change
\end{minipage} & \begin{minipage}[b]{\linewidth}\raggedright
Boundary relevant to Bitcoin
\end{minipage} \\
\midrule\noalign{}
\endfirsthead
\toprule\noalign{}
\begin{minipage}[b]{\linewidth}\raggedright
Network and source
\end{minipage} & \begin{minipage}[b]{\linewidth}\raggedright
Reported or specified change
\end{minipage} & \begin{minipage}[b]{\linewidth}\raggedright
Boundary relevant to Bitcoin
\end{minipage} \\
\midrule\noalign{}
\endhead
\bottomrule\noalign{}
\endlastfoot
NEAR, NEP-645 {[}Wierzbicki 2026{]} & Opt-in ML-DSA-65 access key for an
existing account, reported as shipped in neard 2.13. & Classical account
keys remain available and consensus signing is outside that
milestone. \\
Algorand {[}Martins 2026{]} & The Foundation reports native Falcon-1024
accounts on mainnet from August 2026. & Consensus voting and its VRF
remain based on classical elliptic-curve operations under the cited
roadmap. \\
QRL {[}QRL 2017; QRL 2020{]} & Launched with stateful XMSS transaction
signatures and rejects reuse of a one-time index in consensus. &
Backups, concurrent signers and index recovery become part of wallet
safety. \\
IOTA, TIP-34 {[}Moser and Welz 2022{]} & Documents a migration away from
legacy W-OTS toward Ed25519 in its Chrysalis history. & Large
signatures, one-use addresses and growing spent-address state can make a
PQ design operationally costly. The TIP is now marked obsolete. \\
Zcash, ZIP 2005 and ZIP 258 {[}Hopwood and Grigg 2025; Hopwood 2026{]} &
Specify Ironwood recoverable notes and NU6.3 activation parameters. &
ZIP 2005 reserves a later recovery protocol and says the format alone
does not make Zcash quantum secure. \\
\end{longtable}

The QRL and IOTA cases point in different directions. A QRL project post
says an XMSS signature consumes a one-time index and that the network
rejects a reused index, while warning that a restored old wallet state
can put the signer at risk {[}QRL 2017{]}. IOTA\textquotesingle s
obsolete TIP-34 says the protocol moved away from W-OTS because of large
signatures, one-use addresses and ever-growing spent-address records
{[}Moser and Welz 2022{]}. Neither system implements SHRINCS for
Bitcoin, but both make the signer-state and validation-footprint
questions in E1 concrete.

Zcash\textquotesingle s Ironwood specification creates notes intended to
admit a later quantum recovery protocol. It explicitly says the present
change does not by itself make Zcash quantum secure, and the future
recovery protocol is not supplied by ZIP 2005 {[}Hopwood and Grigg
2025{]}. That separation resembles the distinction between adding a
Bitcoin output commitment and specifying its eventual authorised spend.
The ZIP\textquotesingle s security analysis assumes that the older
shielded protocols will later be switched off, which would leave any
funds remaining in those pools unspendable. That assumption illustrates
why a new recoverable format and a restriction on old funds require
separate evidence and an explicit residual decision. We did not
reproduce Zcash activation or measure its holders\textquotesingle{}
response.

The comparison does not support a universal claim that account ledgers
migrate easily, that every upgrade is opt-in or that an
operator\textquotesingle s roadmap protects consensus.
Algorand\textquotesingle s Foundation distinguishes Falcon accounts from
its classical VRF and participation signatures {[}Martins 2026{]}.
NEAR\textquotesingle s specification makes the same separation for
account access and validator signing {[}Wierzbicki 2026{]}. The
conditions for Bitcoin\textquotesingle s S1--S5 transitions apply to its
accepted output paths and owners\textquotesingle{} ability to use them;
a different chain\textquotesingle s wallet rollout cannot supply that
evidence.

PQLN addresses a different boundary with a rust-lightning implementation
of hybrid ML-DSA and Module-Lattice-Based Key-Encapsulation Mechanism
(ML-KEM) protection for five selected off-chain surfaces {[}Kurt et al.
2026{]}. The preprint leaves on-chain funding and settlement signatures
to a Bitcoin fork, retains classical \texttt{channel\_announcement}
signatures and identifies first-contact key pinning and pinned-key
rotation as limitations. Our hand-built two-of-two and delayed-sweep
fixture tests one channel-like exit under separate strict and grace
P2WSH cutoff surrogates (Section 8.5). It does not evaluate PQLN or
exercise a Lightning state machine, HTLC or watchtower.

A 12 December 2026 Lightning design sketch instead addresses proposed
P2MR funding, commitments, HTLCs and closing transactions with ECC and
SHRINCS leaves {[}roasbeef 2026{]}. Its author links a TLA+
state-machine model, Lean specifications and a Go prototype; we have not
independently checked those artefacts. The posted draft explicitly omits
a pure SHRINCS funding path and assumes that both a P2MR output and a
SHRINCS opcode will become available. Under the stated two-leaf funding
policy, a later S5 rule that retires every curve-signature check would
require the channel funds to move or a different committed path,
irrespective of whether its state machine works during coexistence. That
is a consequence of the posted leaf requirements, not a test of a
deployed Lightning channel. Our strict and grace P2WSH surrogates do not
exercise this proposal.

\section{11. Conclusion}\label{conclusion}

Bitcoin\textquotesingle s transition changes both who can authorise a
spend and whether an honest owner retains a valid path. The symbolic
models show that a hybrid broadcast can reveal the curve key for a
still-live curve-only leaf, and that distinct child keys need not be
independent when a disclosed derivation ancestor is compromised. Across
378 threshold policies, none of the three within-leaf disabling rules
discussed by Wuille matches the target policy we defined in every case.
As that discussion argues, retiring whole leaves avoids inferring policy
from signature checks, because the surviving policy is written directly
{[}Wuille 2026b{]}. Waystone has one leaf type with typed keys and plans
no disabling. A hybrid spend there still discloses a P-521 key shared
with a curve-only path, and a later restriction naming curve-only key
types could state the surviving policy directly but would leave no valid
spend for outputs without a post-quantum path. In the enumerated leaf
language and under the stated failure envelope, no fixed policy both
resists a joint curve break and leaves a usable signing set after loss
of its only PQ credential. Wallets must test the surviving policy and
the recoverability of its signing material before funding outputs.

The observed-balance replay separates movement of original outputs from
their later ability to pay for a PQ spend. Its baseline moves 45.20 per
cent of original outputs under the stated historical fees and 10 per
cent budget. A 25 per cent budget reaches the illustrative 80/60
first-movement target on day 3,244, when 60.183 per cent of originals
have moved; only 38.252 per cent can individually fund a later 2,136-vB
spend at 0.5 sat/vB. That crossing does not survive a reversed fee
record or a demand elasticity of 0.25, whereas the baseline miss and the
onward gap do. At sizes estimated from Waystone\textquotesingle s stated
signatures, every first-moved original at that crossing can fund a later
spend of up to 818 vB at that rate, while the share is 42.101 per cent
at the largest stateful SHRINCS signature and 39.611 per cent for a
stateless one. Neither measure records key possession or a surviving
policy. The residual rule must be judged against the unspent original
value and count, current exposure and the limits of public
classification.

Regtest runs of our own experimental rules found an admitted unspendable
migration, rival ticket recovery after legacy-key compromise and a
queued transaction that broke template construction at activation. Later
test images rejected the destination with a disabled leaf and removed
the stale transaction, while the ownership conflict remained. A combined
image also rejected a cross-leaf signature replay. Backup control
rotation revoked the old claim on its accepted branch, yet a
reorganisation restored it and an ordinary target spend left control
value without a reclaim path. The three-node fixture measured higher
validation and relay work as PQ spends increased. Each observation bears
on a different checkpoint; none fixes an activation height.

Retiring curve-only leaves in upgraded outputs, restricting legacy
spends and ending every remaining curve-signature check are separate
consensus decisions. Before any of them, implementers need a specified
rule and independent validation, wallets need tested access after the
change and participants need an explicit policy for outputs that remain.
The tests and counterexamples address selected decisions under stated
assumptions, while network-wide access and activation conditions remain
open.

\section{AI Use Declaration}\label{ai-use-declaration}

OpenAI Codex and Anthropic Claude assisted with literature searches,
manuscript drafting, coding, model execution, language editing,
structural revision, consistency checks and formatting. All analysis,
results and claims are my own, and I checked every change.

\section{Appendix A. Experimental consensus-rule
specification}\label{appendix-a.-experimental-consensus-rule-specification}

This appendix describes the later narrowed image. The first stage image,
used for Tables 10 and 13, placed the flat policy in witness version 2.
The narrowed comparator uses three local 34-byte witness-program shapes.
OP\_7 commits to a flat policy with a PQ-only branch, a P-521 curve-only
branch and a branch requiring both signatures. An optional mask byte in
the policy sets which branches it permits. Bit 1 is the PQ-only branch,
bit 2 the curve-only branch and bit 3 the both-signature branch, so a
mask-one policy permits only the PQ-only branch. OP\_4 carries a direct
SLH-DSA-SHA2-128s key. OP\_3 carries a recovery-ticket commitment. The
narrowed tests use candidate heights 105 (checks begin), 115 (the OP\_7
curve-only branch is disabled), 120 (native P2WPKH spends face a
destination restriction) and 125 (ordinary native P2WPKH spends are
disabled). These are fixture heights, not a proposed mainnet schedule.

The
\href{https://github.com/Salehin-Sammo/bitcoin-pq-transition-artifacts/blob/c24a1194fa324b450a8520386bd684f169d9fdbd/docs/experimental-consensus-rules.md}{full
experimental rule specification} records policy encodings, signature
messages, witness checks, ticket timing and the later signature and
mempool repairs {[}Bitcoin PQ artefacts 2026{]}. The comparator does not
implement P2MR, SHRINCS, a general legacy-output sunset or S5. The
enrolment-close and backup-control candidates remain separate.

\section{Appendix B. Formal models and retained proof
record}\label{appendix-b.-formal-models-and-retained-proof-record}

The
\href{https://github.com/Salehin-Sammo/bitcoin-pq-transition-artifacts/blob/c24a1194fa324b450a8520386bd684f169d9fdbd/docs/formal-lemma-catalogue.md}{full
lemma catalogue} maps 371 declarations in 18 Tamarin theory files to
source hashes and retained logs {[}Bitcoin PQ artefacts 2026{]}. It
distinguishes reported theories from superseded exploration and marks 38
declarations without a retained completion row. The 333 rows reporting
`verified' include archived warning-bearing runs and revised formulas.
They are not independent security properties. Appendix I reproduces the
five statements central to the paper\textquotesingle s authorisation and
S5 claims. The typed-key theories of Section 8.1.1 have 16 lemmas in
their first version and 19 in the second. They postdate the catalogue
and are not in it. The linked sources and logs permit inspection of each
rule and restriction; their presence does not constitute independent
verification.

\section{Appendix C. Data, provenance and reproduction
boundaries}\label{appendix-c.-data-provenance-and-reproduction-boundaries}

\subsection{C.1 UTXO balances and fee
observations}\label{c.1-utxo-balances-and-fee-observations}

The balance replay uses a fixed mainnet snapshot at height 900,000, not
a current UTXO census. The published Zenodo deposit by Baquero and
Menezes contains the replay value vector and a Bitcoin Core comparison
for that height {[}Baquero and Menezes 2026{]}. The archived
tarball\textquotesingle s recorded SHA-256 is
\texttt{ef98afd0\allowbreak{}00718eee\allowbreak{}fcfe1dba\allowbreak{}edaa824e\allowbreak{}602c6a5f\allowbreak{}6ce24809\allowbreak{}54d21a25\allowbreak{}2c3ec8a5}.
The extracted cohort file \texttt{utxo-height-900000-cohorts.csv.gz} has
SHA-256
\texttt{22713872\allowbreak{}e6754ac1\allowbreak{}4d6fe2b8\allowbreak{}d678597c\allowbreak{}3fb6db75\allowbreak{}328d5102\allowbreak{}f0947cda\allowbreak{}84b88dbc}.
The extractor groups exact satoshi values up to 100,000 and uses narrow
balance bands above that point. The resulting 101,633 nonempty cohorts
represent 169,857,136 outputs holding 1,987,478,209,074,494 satoshis,
including 15,196 zero-valued outputs. The extracted vector matched the
deposit\textquotesingle s count, satoshi total and sorted-value
checksum. The Zenodo record states CC BY 4.0 for the deposited data; the
independent Bitcoin Core snapshot used in the comparison is not bundled
here.

The long fee replay takes 3,393 complete UTC days of
Algoros\textquotesingle s reported daily virtual-size-weighted median
confirmed fee rates from 25 August 2017 through 8 December 2026
{[}Algoros 2026{]}. The retained \texttt{fees.csv} has SHA-256
\texttt{36ee42b2\allowbreak{}b9eb0e25\allowbreak{}1bafca27\allowbreak{}a3717c7f\allowbreak{}a26331fb\allowbreak{}3a11357c\allowbreak{}a14a7ecd\allowbreak{}411060d5}.
The source states that its medians are estimated from 25-per-cent-wide
fee-rate bands. The post-snapshot control uses only the 550 complete
days from 7 June 2025 to 8 December 2026. The lower-fee control instead
uses the mempool.space API\textquotesingle s daily average of
block-level 10th-percentile rates {[}mempool.space 2026{]}. Its
\texttt{low\_fees.csv} has SHA-256
\texttt{f5844819\allowbreak{}aff0bcf4\allowbreak{}86632132\allowbreak{}0835f74f\allowbreak{}58e481e6\allowbreak{}7a334820\allowbreak{}bd903b97\allowbreak{}c63d00e9}.
The mempool.space API\textquotesingle s whole-number output includes
reported zeros, which the sensitivity analysis handles as a
measurement-resolution problem rather than free block space.

The input manifests and extraction scripts are retained in
\path{experiments/2026-12-10-observed-inputs/}. The Algoros and
mempool.space provider records identify source URLs and retrieval dates.
Their data-redistribution licences have not been established in this
study, so a public artefact package would need to verify those terms or
distribute retrieval scripts and checksums instead of the raw snapshots.
A fresh download may differ from the retained response. The older
adoption replay uses the 0xB10C mainnet-observer daily files with exact
per-file hashes in
\path{experiments/2026-12-09-migration-time-model/data/SHA256SUMS}
{[}0xB10C 2026{]}. The rounded Galaxy balance bands have no retained
capture of the original thread and are kept as illustrative inputs, not
an independently verified mainnet dataset {[}Galaxy Research 2026{]}.

\subsection{C.2 Experimental record}\label{c.2-experimental-record}

The regtest experiments store an image identifier, source patch or
Dockerfile, raw or structured outputs, a checker and a hash manifest
where supplied. Most also store expected outcomes written before the
final run. The relay grid behind Table 13 has a design note without
predicted outcomes, and the size measurement behind Table 12 has no
recorded expectation. The original failed runs are retained alongside
corrected runs. For the 16 December enrolment-window candidate,
\texttt{result-01.jsonl} records a fixture-construction failure,
\texttt{result-02.jsonl} passes admission and confirmation checks, and
\texttt{result-03.jsonl} adds direct candidate-block rejection checks.
The final \texttt{result.jsonl} is a copy of the third run. The separate
ticket-contest analysis replays the two earlier attacker-win block
archives and applies candidate priority rules off chain. It is not
evidence that those priorities were implemented by Bitcoin consensus.

The selected Tamarin and migration-model reproduction script is
\texttt{scripts/reproduce\_all.sh}; run it with Bash. It copies
\texttt{experiments/} into a temporary working directory, reruns
selected theories and analyses, then compares their retained outputs.
The public lemma catalogue linked from Appendix B distinguishes theory
declarations from retained proof summaries. The Docker regtest fixtures
have separate commands and exact local image IDs in their experiment
directories. A passing saved-result checker verifies the stored evidence
structure; it does not rebuild every image or replace independent
implementation review. The Core 29.0 source tarball and patch are hash
checked in selected Dockerfiles, while some base images and apt packages
are not fully pinned. The signature and mempool repairs passed selected
checks in one composed image; the enrolment and backup-control rules
remain separate.

The onward-affordability extension in
\texttt{experiments/2026-12-16-onward-affordability/} imports the
original daily allocation rule, replays the fixed observed-balance and
fee inputs and requires its first-movement outputs to match the retained
earlier run. It records each later-fee scenario, a crossing-day snapshot
and two method changes made before their respective reruns. Its checker
compares unchanged first-movement rows across all three runs and
verifies the relative capacities of individual, pooled and subsidised
cases. This check does not validate a real aggregation transaction or a
recipient\textquotesingle s private signing material.

The throttled-validation experiment retains an explicit missing-archive
result for the earlier 485-spend block. Its replacement is a new chain
with a 3,996,378-weight-unit target at height 130, saved as 130 raw
blocks with a SHA-256 manifest. All completed quota trials replayed that
one archive; the first interrupted attempt and its counter diagnostic
remain alongside them. The composed-repairs directory separately pins
and checks an image with the signature and mempool patches applied
together. Neither artefact is a public Bitcoin node release or an
independent implementation.

The Waystone checks of 19 December 2026 are retained in
\path{experiments/2026-12-19-waystone/}. The folder holds a source
record with the post\textquotesingle s address, forum version and the
SHA-256 of its raw text, without the text itself. It also holds the
expectations and a hash file written before the first run, both versions
of the Tamarin theory with their logs, the threshold enumeration and the
size replays with their outputs. The files of the second automated
check, including its report and its own lemmas, are kept beside them,
with the method update written before the second run. These files are
included in the public snapshot described next.

The fee-order and elasticity controls in Table 6a were run on 23
December 2026, with expectations hashed beforehand. They are retained in
\path{experiments/2026-12-23-fee-order-elasticity/}. The
study\textquotesingle s original replay function returned the same
output shares and crossing results for the two reversed rows. It did not
recompute the last column. The two runs at elasticities of 0.37 and 0.44
were added afterwards without a recorded expectation. This folder
postdates the public snapshot and is not in it.

A
\href{https://github.com/Salehin-Sammo/bitcoin-pq-transition-artifacts/tree/c24a1194fa324b450a8520386bd684f169d9fdbd}{curated
public code snapshot} {[}Bitcoin PQ artefacts 2026{]} contains the
Tamarin theory sources and selected proof logs, migration-model code and
result tables, the attributed height-900,000 cohort, regtest patches and
synthetic fixtures. Its MIT code licence does not replace the
cohort\textquotesingle s CC BY 4.0 licence or Bitcoin
Core\textquotesingle s notice. A public runner rebuilt the narrow and
composed regtest images with new local hashes and passed four selected
cases and their checker. This gives readers inspectable source and a
bounded rerun path, not a bit-for-bit reconstruction of the original
images.

The public selection omits the original Algoros and mainnet-observer
daily downloads, full transient host logs and the
manuscript\textquotesingle s private research history. A 16 December
check found that fifteen of twenty mainnet-observer historical files
differed from the 9 December snapshot, although the paired-threshold
output on those changed files matched the retained 378-row CSV. The
exact earlier input is therefore unavailable from the present public
release. No single public archive contains every patched binary, raw run
record and data input used here. The PDF and code snapshot allow partial
inspection and reruns under the declared conditions; they do not
establish independent end-to-end reproduction of every experiment.

\section{Appendix D. Migration parameters and
sensitivity}\label{appendix-d.-migration-parameters-and-sensitivity}

The crossing-day tables in this appendix are outputs of specified
scenarios. A day is counted from availability of the proposed
destination, not from a calendar date on which Bitcoin has adopted it.
All BTC and output targets use the original cohort denominator. The full
machine-readable 42-pair-by-scenario sweep is retained as
\path{experiments/2026-12-09-migration-time-model/run_9.csv}, with the
four dormancy-and-budget variants in \texttt{run\_9\_sensitivity.csv}.
The tables below expose the parameter choices and the threshold
discontinuities most relevant to the proposed cutoff. They do not
establish a probability distribution for owner action.

\begin{longtable}[]{@{}
  >{\raggedright\arraybackslash}p{(\linewidth - 2\tabcolsep) * \real{0.5000}}
  >{\raggedright\arraybackslash}p{(\linewidth - 2\tabcolsep) * \real{0.5000}}@{}}
\caption{Table D.1. Model parameters. Differences between the rounded
and observed populations are stated explicitly because their
affordability ceilings cannot be transferred.}\tabularnewline
\toprule\noalign{}
\begin{minipage}[b]{\linewidth}\raggedright
Parameter
\end{minipage} & \begin{minipage}[b]{\linewidth}\raggedright
Values and interpretation
\end{minipage} \\
\midrule\noalign{}
\endfirsthead
\toprule\noalign{}
\begin{minipage}[b]{\linewidth}\raggedright
Parameter
\end{minipage} & \begin{minipage}[b]{\linewidth}\raggedright
Values and interpretation
\end{minipage} \\
\midrule\noalign{}
\endhead
\bottomrule\noalign{}
\endlastfoot
Rounded starting cohort & 159.6 million modelled outputs and 20.12
million BTC from rounded bands at block 978,754, with values distributed
log-uniformly within each band. \\
Observed starting cohort & 169,857,136 outputs and 19,874,782.09074494
BTC at block 900,000. \\
Daily capacity & 144 million virtual bytes, approximating four million
weight units in each of about 144 blocks. \\
Migration footprint & 109 vB per input; the observed replay also tests
200 vB. Neither value covers every PQ onward spend. \\
Dormancy & 18 per cent uniform baseline, with balance-dependent
controls. This is assumed non-participation, not measured lost keys. \\
Fee budget & 10 per cent of input value baseline; the observed replay
also tests 25 and 50 per cent. Each input pays its own fee unless
specified otherwise. \\
Rounded-band ordinary demand & \(0.75C(f/2)^{-0.5}\) at fee \(f\) in
sat/vB, with elasticity 0.5 and a 99-per-cent-fill stress case. \\
Observed ordinary demand & \(C(r_t/f)^{0.5}\) using each
day\textquotesingle s retained confirmed-fee benchmark \(r_t\). This
response to added migration traffic is assumed. \\
Readiness & Planned size-class midpoints of 90, 180 and 365 days;
emergency midpoints of 7, 30 and 90 days. Balance is a holder proxy. \\
Historical proxy & SegWit transaction, sent-value or unspent-output
shares in the rounded replay; the observed analysis also uses
transaction share. The transaction and sent-value shares use centred
30-day averages; the unspent-output share is used as recorded. The
running maximum of each series gives the ready fraction of active
outputs. \\
Notice response & Notice begins on day 1,111, with an assumed response
midpoint about 180 days later for those still undecided. \\
Horizon & 3,393 daily steps retrospectively or 550 complete days after
the observed snapshot. No calendar activation date is inferred. \\
\end{longtable}

\subsection{D.2 Complete paired-threshold
sweep}\label{d.2-complete-paired-threshold-sweep}

Tables D.2a--D.2r contain all 378 combinations of the six original-BTC
and seven original-output targets across the nine retained rounded-band
scenarios. A numeral is the first crossing day. `A' means above the
scenario\textquotesingle s self-funded-fee affordability ceiling, `D'
means above its permanent-activity ceiling and `H' means not reached
within the 3,393-day observation horizon even though no analytic ceiling
was assigned. An `H' cell is not proof that the target is impossible.
The CSV retains the exact residual BTC and output count at each crossing
or at the horizon for non-crossing cells.

\Needspace{13\baselineskip}

\begin{longtable}[]{@{}
  >{\raggedleft\arraybackslash}p{(\linewidth - 8\tabcolsep) * \real{0.2000}}
  >{\raggedleft\arraybackslash}p{(\linewidth - 8\tabcolsep) * \real{0.2000}}
  >{\raggedleft\arraybackslash}p{(\linewidth - 8\tabcolsep) * \real{0.2000}}
  >{\raggedleft\arraybackslash}p{(\linewidth - 8\tabcolsep) * \real{0.2000}}
  >{\raggedleft\arraybackslash}p{(\linewidth - 8\tabcolsep) * \real{0.2000}}@{}}
\caption{Table D.2a. First crossing day or status for the planned
owner-readiness schedule scenario, output targets 25--55 per
cent.}\tabularnewline
\toprule\noalign{}
\begin{minipage}[b]{\linewidth}\raggedleft
Original BTC target
\end{minipage} & \begin{minipage}[b]{\linewidth}\raggedleft
25\%
\end{minipage} & \begin{minipage}[b]{\linewidth}\raggedleft
40\%
\end{minipage} & \begin{minipage}[b]{\linewidth}\raggedleft
50\%
\end{minipage} & \begin{minipage}[b]{\linewidth}\raggedleft
55\%
\end{minipage} \\
\midrule\noalign{}
\endfirsthead
\toprule\noalign{}
\begin{minipage}[b]{\linewidth}\raggedleft
Original BTC target
\end{minipage} & \begin{minipage}[b]{\linewidth}\raggedleft
25\%
\end{minipage} & \begin{minipage}[b]{\linewidth}\raggedleft
40\%
\end{minipage} & \begin{minipage}[b]{\linewidth}\raggedleft
50\%
\end{minipage} & \begin{minipage}[b]{\linewidth}\raggedleft
55\%
\end{minipage} \\
\midrule\noalign{}
\endhead
\bottomrule\noalign{}
\endlastfoot
50\% & 345 & 450 & 551 & 630 \\
70\% & 345 & 450 & 551 & 630 \\
75\% & 345 & 450 & 551 & 630 \\
80\% & 345 & 450 & 551 & 630 \\
90\% & D & D & D & D \\
95\% & D & D & D & D \\
\end{longtable}

\Needspace{13\baselineskip}

\begin{longtable}[]{@{}
  >{\raggedleft\arraybackslash}p{(\linewidth - 6\tabcolsep) * \real{0.2500}}
  >{\raggedleft\arraybackslash}p{(\linewidth - 6\tabcolsep) * \real{0.2500}}
  >{\raggedleft\arraybackslash}p{(\linewidth - 6\tabcolsep) * \real{0.2500}}
  >{\raggedleft\arraybackslash}p{(\linewidth - 6\tabcolsep) * \real{0.2500}}@{}}
\caption{Table D.2b. First crossing day or status for the planned
owner-readiness schedule scenario, output targets 60--90 per
cent.}\tabularnewline
\toprule\noalign{}
\begin{minipage}[b]{\linewidth}\raggedleft
Original BTC target
\end{minipage} & \begin{minipage}[b]{\linewidth}\raggedleft
60\%
\end{minipage} & \begin{minipage}[b]{\linewidth}\raggedleft
75\%
\end{minipage} & \begin{minipage}[b]{\linewidth}\raggedleft
90\%
\end{minipage} \\
\midrule\noalign{}
\endfirsthead
\toprule\noalign{}
\begin{minipage}[b]{\linewidth}\raggedleft
Original BTC target
\end{minipage} & \begin{minipage}[b]{\linewidth}\raggedleft
60\%
\end{minipage} & \begin{minipage}[b]{\linewidth}\raggedleft
75\%
\end{minipage} & \begin{minipage}[b]{\linewidth}\raggedleft
90\%
\end{minipage} \\
\midrule\noalign{}
\endhead
\bottomrule\noalign{}
\endlastfoot
50\% & A & A & D \\
70\% & A & A & D \\
75\% & A & A & D \\
80\% & A & A & D \\
90\% & D & D & D \\
95\% & D & D & D \\
\end{longtable}

\Needspace{13\baselineskip}

\begin{longtable}[]{@{}
  >{\raggedleft\arraybackslash}p{(\linewidth - 8\tabcolsep) * \real{0.2000}}
  >{\raggedleft\arraybackslash}p{(\linewidth - 8\tabcolsep) * \real{0.2000}}
  >{\raggedleft\arraybackslash}p{(\linewidth - 8\tabcolsep) * \real{0.2000}}
  >{\raggedleft\arraybackslash}p{(\linewidth - 8\tabcolsep) * \real{0.2000}}
  >{\raggedleft\arraybackslash}p{(\linewidth - 8\tabcolsep) * \real{0.2000}}@{}}
\caption{Table D.2c. First crossing day or status for the emergency
owner-readiness schedule scenario, output targets 25--55 per
cent.}\tabularnewline
\toprule\noalign{}
\begin{minipage}[b]{\linewidth}\raggedleft
Original BTC target
\end{minipage} & \begin{minipage}[b]{\linewidth}\raggedleft
25\%
\end{minipage} & \begin{minipage}[b]{\linewidth}\raggedleft
40\%
\end{minipage} & \begin{minipage}[b]{\linewidth}\raggedleft
50\%
\end{minipage} & \begin{minipage}[b]{\linewidth}\raggedleft
55\%
\end{minipage} \\
\midrule\noalign{}
\endfirsthead
\toprule\noalign{}
\begin{minipage}[b]{\linewidth}\raggedleft
Original BTC target
\end{minipage} & \begin{minipage}[b]{\linewidth}\raggedleft
25\%
\end{minipage} & \begin{minipage}[b]{\linewidth}\raggedleft
40\%
\end{minipage} & \begin{minipage}[b]{\linewidth}\raggedleft
50\%
\end{minipage} & \begin{minipage}[b]{\linewidth}\raggedleft
55\%
\end{minipage} \\
\midrule\noalign{}
\endhead
\bottomrule\noalign{}
\endlastfoot
50\% & 96 & 134 & 172 & 209 \\
70\% & 96 & 134 & 172 & 209 \\
75\% & 96 & 134 & 172 & 209 \\
80\% & 96 & 134 & 172 & 209 \\
90\% & D & D & D & D \\
95\% & D & D & D & D \\
\end{longtable}

\Needspace{13\baselineskip}

\begin{longtable}[]{@{}
  >{\raggedleft\arraybackslash}p{(\linewidth - 6\tabcolsep) * \real{0.2500}}
  >{\raggedleft\arraybackslash}p{(\linewidth - 6\tabcolsep) * \real{0.2500}}
  >{\raggedleft\arraybackslash}p{(\linewidth - 6\tabcolsep) * \real{0.2500}}
  >{\raggedleft\arraybackslash}p{(\linewidth - 6\tabcolsep) * \real{0.2500}}@{}}
\caption{Table D.2d. First crossing day or status for the emergency
owner-readiness schedule scenario, output targets 60--90 per
cent.}\tabularnewline
\toprule\noalign{}
\begin{minipage}[b]{\linewidth}\raggedleft
Original BTC target
\end{minipage} & \begin{minipage}[b]{\linewidth}\raggedleft
60\%
\end{minipage} & \begin{minipage}[b]{\linewidth}\raggedleft
75\%
\end{minipage} & \begin{minipage}[b]{\linewidth}\raggedleft
90\%
\end{minipage} \\
\midrule\noalign{}
\endfirsthead
\toprule\noalign{}
\begin{minipage}[b]{\linewidth}\raggedleft
Original BTC target
\end{minipage} & \begin{minipage}[b]{\linewidth}\raggedleft
60\%
\end{minipage} & \begin{minipage}[b]{\linewidth}\raggedleft
75\%
\end{minipage} & \begin{minipage}[b]{\linewidth}\raggedleft
90\%
\end{minipage} \\
\midrule\noalign{}
\endhead
\bottomrule\noalign{}
\endlastfoot
50\% & A & A & D \\
70\% & A & A & D \\
75\% & A & A & D \\
80\% & A & A & D \\
90\% & D & D & D \\
95\% & D & D & D \\
\end{longtable}

\Needspace{13\baselineskip}

\begin{longtable}[]{@{}
  >{\raggedleft\arraybackslash}p{(\linewidth - 8\tabcolsep) * \real{0.2000}}
  >{\raggedleft\arraybackslash}p{(\linewidth - 8\tabcolsep) * \real{0.2000}}
  >{\raggedleft\arraybackslash}p{(\linewidth - 8\tabcolsep) * \real{0.2000}}
  >{\raggedleft\arraybackslash}p{(\linewidth - 8\tabcolsep) * \real{0.2000}}
  >{\raggedleft\arraybackslash}p{(\linewidth - 8\tabcolsep) * \real{0.2000}}@{}}
\caption{Table D.2e. First crossing day or status for the historical
SegWit transaction-share readiness scenario, output targets 25--55 per
cent.}\tabularnewline
\toprule\noalign{}
\begin{minipage}[b]{\linewidth}\raggedleft
Original BTC target
\end{minipage} & \begin{minipage}[b]{\linewidth}\raggedleft
25\%
\end{minipage} & \begin{minipage}[b]{\linewidth}\raggedleft
40\%
\end{minipage} & \begin{minipage}[b]{\linewidth}\raggedleft
50\%
\end{minipage} & \begin{minipage}[b]{\linewidth}\raggedleft
55\%
\end{minipage} \\
\midrule\noalign{}
\endfirsthead
\toprule\noalign{}
\begin{minipage}[b]{\linewidth}\raggedleft
Original BTC target
\end{minipage} & \begin{minipage}[b]{\linewidth}\raggedleft
25\%
\end{minipage} & \begin{minipage}[b]{\linewidth}\raggedleft
40\%
\end{minipage} & \begin{minipage}[b]{\linewidth}\raggedleft
50\%
\end{minipage} & \begin{minipage}[b]{\linewidth}\raggedleft
55\%
\end{minipage} \\
\midrule\noalign{}
\endhead
\bottomrule\noalign{}
\endlastfoot
50\% & 1383 & 1402 & 2040 & 2299 \\
70\% & 1949 & 1949 & 2040 & 2299 \\
75\% & 2075 & 2075 & 2075 & 2299 \\
80\% & 3300 & 3300 & 3300 & 3300 \\
90\% & D & D & D & D \\
95\% & D & D & D & D \\
\end{longtable}

\Needspace{13\baselineskip}

\begin{longtable}[]{@{}
  >{\raggedleft\arraybackslash}p{(\linewidth - 6\tabcolsep) * \real{0.2500}}
  >{\raggedleft\arraybackslash}p{(\linewidth - 6\tabcolsep) * \real{0.2500}}
  >{\raggedleft\arraybackslash}p{(\linewidth - 6\tabcolsep) * \real{0.2500}}
  >{\raggedleft\arraybackslash}p{(\linewidth - 6\tabcolsep) * \real{0.2500}}@{}}
\caption{Table D.2f. First crossing day or status for the historical
SegWit transaction-share readiness scenario, output targets 60--90 per
cent.}\tabularnewline
\toprule\noalign{}
\begin{minipage}[b]{\linewidth}\raggedleft
Original BTC target
\end{minipage} & \begin{minipage}[b]{\linewidth}\raggedleft
60\%
\end{minipage} & \begin{minipage}[b]{\linewidth}\raggedleft
75\%
\end{minipage} & \begin{minipage}[b]{\linewidth}\raggedleft
90\%
\end{minipage} \\
\midrule\noalign{}
\endfirsthead
\toprule\noalign{}
\begin{minipage}[b]{\linewidth}\raggedleft
Original BTC target
\end{minipage} & \begin{minipage}[b]{\linewidth}\raggedleft
60\%
\end{minipage} & \begin{minipage}[b]{\linewidth}\raggedleft
75\%
\end{minipage} & \begin{minipage}[b]{\linewidth}\raggedleft
90\%
\end{minipage} \\
\midrule\noalign{}
\endhead
\bottomrule\noalign{}
\endlastfoot
50\% & A & A & D \\
70\% & A & A & D \\
75\% & A & A & D \\
80\% & A & A & D \\
90\% & D & D & D \\
95\% & D & D & D \\
\end{longtable}

\Needspace{13\baselineskip}

\begin{longtable}[]{@{}
  >{\raggedleft\arraybackslash}p{(\linewidth - 8\tabcolsep) * \real{0.2000}}
  >{\raggedleft\arraybackslash}p{(\linewidth - 8\tabcolsep) * \real{0.2000}}
  >{\raggedleft\arraybackslash}p{(\linewidth - 8\tabcolsep) * \real{0.2000}}
  >{\raggedleft\arraybackslash}p{(\linewidth - 8\tabcolsep) * \real{0.2000}}
  >{\raggedleft\arraybackslash}p{(\linewidth - 8\tabcolsep) * \real{0.2000}}@{}}
\caption{Table D.2g. First crossing day or status for the historical
native-SegWit sent-value readiness scenario, output targets 25--55 per
cent.}\tabularnewline
\toprule\noalign{}
\begin{minipage}[b]{\linewidth}\raggedleft
Original BTC target
\end{minipage} & \begin{minipage}[b]{\linewidth}\raggedleft
25\%
\end{minipage} & \begin{minipage}[b]{\linewidth}\raggedleft
40\%
\end{minipage} & \begin{minipage}[b]{\linewidth}\raggedleft
50\%
\end{minipage} & \begin{minipage}[b]{\linewidth}\raggedleft
55\%
\end{minipage} \\
\midrule\noalign{}
\endfirsthead
\toprule\noalign{}
\begin{minipage}[b]{\linewidth}\raggedleft
Original BTC target
\end{minipage} & \begin{minipage}[b]{\linewidth}\raggedleft
25\%
\end{minipage} & \begin{minipage}[b]{\linewidth}\raggedleft
40\%
\end{minipage} & \begin{minipage}[b]{\linewidth}\raggedleft
50\%
\end{minipage} & \begin{minipage}[b]{\linewidth}\raggedleft
55\%
\end{minipage} \\
\midrule\noalign{}
\endhead
\bottomrule\noalign{}
\endlastfoot
50\% & 2517 & 2943 & H & H \\
70\% & H & H & H & H \\
75\% & H & H & H & H \\
80\% & H & H & H & H \\
90\% & D & D & D & D \\
95\% & D & D & D & D \\
\end{longtable}

\Needspace{13\baselineskip}

\begin{longtable}[]{@{}
  >{\raggedleft\arraybackslash}p{(\linewidth - 6\tabcolsep) * \real{0.2500}}
  >{\raggedleft\arraybackslash}p{(\linewidth - 6\tabcolsep) * \real{0.2500}}
  >{\raggedleft\arraybackslash}p{(\linewidth - 6\tabcolsep) * \real{0.2500}}
  >{\raggedleft\arraybackslash}p{(\linewidth - 6\tabcolsep) * \real{0.2500}}@{}}
\caption{Table D.2h. First crossing day or status for the historical
native-SegWit sent-value readiness scenario, output targets 60--90 per
cent.}\tabularnewline
\toprule\noalign{}
\begin{minipage}[b]{\linewidth}\raggedleft
Original BTC target
\end{minipage} & \begin{minipage}[b]{\linewidth}\raggedleft
60\%
\end{minipage} & \begin{minipage}[b]{\linewidth}\raggedleft
75\%
\end{minipage} & \begin{minipage}[b]{\linewidth}\raggedleft
90\%
\end{minipage} \\
\midrule\noalign{}
\endfirsthead
\toprule\noalign{}
\begin{minipage}[b]{\linewidth}\raggedleft
Original BTC target
\end{minipage} & \begin{minipage}[b]{\linewidth}\raggedleft
60\%
\end{minipage} & \begin{minipage}[b]{\linewidth}\raggedleft
75\%
\end{minipage} & \begin{minipage}[b]{\linewidth}\raggedleft
90\%
\end{minipage} \\
\midrule\noalign{}
\endhead
\bottomrule\noalign{}
\endlastfoot
50\% & A & A & D \\
70\% & A & A & D \\
75\% & A & A & D \\
80\% & A & A & D \\
90\% & D & D & D \\
95\% & D & D & D \\
\end{longtable}

\Needspace{13\baselineskip}

\begin{longtable}[]{@{}
  >{\raggedleft\arraybackslash}p{(\linewidth - 8\tabcolsep) * \real{0.2000}}
  >{\raggedleft\arraybackslash}p{(\linewidth - 8\tabcolsep) * \real{0.2000}}
  >{\raggedleft\arraybackslash}p{(\linewidth - 8\tabcolsep) * \real{0.2000}}
  >{\raggedleft\arraybackslash}p{(\linewidth - 8\tabcolsep) * \real{0.2000}}
  >{\raggedleft\arraybackslash}p{(\linewidth - 8\tabcolsep) * \real{0.2000}}@{}}
\caption{Table D.2i. First crossing day or status for the historical
native-SegWit unspent-output-share readiness scenario, output targets
25--55 per cent.}\tabularnewline
\toprule\noalign{}
\begin{minipage}[b]{\linewidth}\raggedleft
Original BTC target
\end{minipage} & \begin{minipage}[b]{\linewidth}\raggedleft
25\%
\end{minipage} & \begin{minipage}[b]{\linewidth}\raggedleft
40\%
\end{minipage} & \begin{minipage}[b]{\linewidth}\raggedleft
50\%
\end{minipage} & \begin{minipage}[b]{\linewidth}\raggedleft
55\%
\end{minipage} \\
\midrule\noalign{}
\endfirsthead
\toprule\noalign{}
\begin{minipage}[b]{\linewidth}\raggedleft
Original BTC target
\end{minipage} & \begin{minipage}[b]{\linewidth}\raggedleft
25\%
\end{minipage} & \begin{minipage}[b]{\linewidth}\raggedleft
40\%
\end{minipage} & \begin{minipage}[b]{\linewidth}\raggedleft
50\%
\end{minipage} & \begin{minipage}[b]{\linewidth}\raggedleft
55\%
\end{minipage} \\
\midrule\noalign{}
\endhead
\bottomrule\noalign{}
\endlastfoot
50\% & H & H & H & H \\
70\% & H & H & H & H \\
75\% & H & H & H & H \\
80\% & H & H & H & H \\
90\% & D & D & D & D \\
95\% & D & D & D & D \\
\end{longtable}

\Needspace{13\baselineskip}

\begin{longtable}[]{@{}
  >{\raggedleft\arraybackslash}p{(\linewidth - 6\tabcolsep) * \real{0.2500}}
  >{\raggedleft\arraybackslash}p{(\linewidth - 6\tabcolsep) * \real{0.2500}}
  >{\raggedleft\arraybackslash}p{(\linewidth - 6\tabcolsep) * \real{0.2500}}
  >{\raggedleft\arraybackslash}p{(\linewidth - 6\tabcolsep) * \real{0.2500}}@{}}
\caption{Table D.2j. First crossing day or status for the historical
native-SegWit unspent-output-share readiness scenario, output targets
60--90 per cent.}\tabularnewline
\toprule\noalign{}
\begin{minipage}[b]{\linewidth}\raggedleft
Original BTC target
\end{minipage} & \begin{minipage}[b]{\linewidth}\raggedleft
60\%
\end{minipage} & \begin{minipage}[b]{\linewidth}\raggedleft
75\%
\end{minipage} & \begin{minipage}[b]{\linewidth}\raggedleft
90\%
\end{minipage} \\
\midrule\noalign{}
\endfirsthead
\toprule\noalign{}
\begin{minipage}[b]{\linewidth}\raggedleft
Original BTC target
\end{minipage} & \begin{minipage}[b]{\linewidth}\raggedleft
60\%
\end{minipage} & \begin{minipage}[b]{\linewidth}\raggedleft
75\%
\end{minipage} & \begin{minipage}[b]{\linewidth}\raggedleft
90\%
\end{minipage} \\
\midrule\noalign{}
\endhead
\bottomrule\noalign{}
\endlastfoot
50\% & A & A & D \\
70\% & A & A & D \\
75\% & A & A & D \\
80\% & A & A & D \\
90\% & D & D & D \\
95\% & D & D & D \\
\end{longtable}

\Needspace{13\baselineskip}

\begin{longtable}[]{@{}
  >{\raggedleft\arraybackslash}p{(\linewidth - 8\tabcolsep) * \real{0.2000}}
  >{\raggedleft\arraybackslash}p{(\linewidth - 8\tabcolsep) * \real{0.2000}}
  >{\raggedleft\arraybackslash}p{(\linewidth - 8\tabcolsep) * \real{0.2000}}
  >{\raggedleft\arraybackslash}p{(\linewidth - 8\tabcolsep) * \real{0.2000}}
  >{\raggedleft\arraybackslash}p{(\linewidth - 8\tabcolsep) * \real{0.2000}}@{}}
\caption{Table D.2k. First crossing day or status for the
transaction-share readiness with assumed deadline response scenario,
output targets 25--55 per cent.}\tabularnewline
\toprule\noalign{}
\begin{minipage}[b]{\linewidth}\raggedleft
Original BTC target
\end{minipage} & \begin{minipage}[b]{\linewidth}\raggedleft
25\%
\end{minipage} & \begin{minipage}[b]{\linewidth}\raggedleft
40\%
\end{minipage} & \begin{minipage}[b]{\linewidth}\raggedleft
50\%
\end{minipage} & \begin{minipage}[b]{\linewidth}\raggedleft
55\%
\end{minipage} \\
\midrule\noalign{}
\endfirsthead
\toprule\noalign{}
\begin{minipage}[b]{\linewidth}\raggedleft
Original BTC target
\end{minipage} & \begin{minipage}[b]{\linewidth}\raggedleft
25\%
\end{minipage} & \begin{minipage}[b]{\linewidth}\raggedleft
40\%
\end{minipage} & \begin{minipage}[b]{\linewidth}\raggedleft
50\%
\end{minipage} & \begin{minipage}[b]{\linewidth}\raggedleft
55\%
\end{minipage} \\
\midrule\noalign{}
\endhead
\bottomrule\noalign{}
\endlastfoot
50\% & 1211 & 1262 & 1336 & 1397 \\
70\% & 1321 & 1321 & 1336 & 1397 \\
75\% & 1350 & 1350 & 1350 & 1397 \\
80\% & 1408 & 1408 & 1408 & 1408 \\
90\% & D & D & D & D \\
95\% & D & D & D & D \\
\end{longtable}

\Needspace{13\baselineskip}

\begin{longtable}[]{@{}
  >{\raggedleft\arraybackslash}p{(\linewidth - 6\tabcolsep) * \real{0.2500}}
  >{\raggedleft\arraybackslash}p{(\linewidth - 6\tabcolsep) * \real{0.2500}}
  >{\raggedleft\arraybackslash}p{(\linewidth - 6\tabcolsep) * \real{0.2500}}
  >{\raggedleft\arraybackslash}p{(\linewidth - 6\tabcolsep) * \real{0.2500}}@{}}
\caption{Table D.2l. First crossing day or status for the
transaction-share readiness with assumed deadline response scenario,
output targets 60--90 per cent.}\tabularnewline
\toprule\noalign{}
\begin{minipage}[b]{\linewidth}\raggedleft
Original BTC target
\end{minipage} & \begin{minipage}[b]{\linewidth}\raggedleft
60\%
\end{minipage} & \begin{minipage}[b]{\linewidth}\raggedleft
75\%
\end{minipage} & \begin{minipage}[b]{\linewidth}\raggedleft
90\%
\end{minipage} \\
\midrule\noalign{}
\endfirsthead
\toprule\noalign{}
\begin{minipage}[b]{\linewidth}\raggedleft
Original BTC target
\end{minipage} & \begin{minipage}[b]{\linewidth}\raggedleft
60\%
\end{minipage} & \begin{minipage}[b]{\linewidth}\raggedleft
75\%
\end{minipage} & \begin{minipage}[b]{\linewidth}\raggedleft
90\%
\end{minipage} \\
\midrule\noalign{}
\endhead
\bottomrule\noalign{}
\endlastfoot
50\% & A & A & D \\
70\% & A & A & D \\
75\% & A & A & D \\
80\% & A & A & D \\
90\% & D & D & D \\
95\% & D & D & D \\
\end{longtable}

\Needspace{13\baselineskip}

\begin{longtable}[]{@{}
  >{\raggedleft\arraybackslash}p{(\linewidth - 8\tabcolsep) * \real{0.2000}}
  >{\raggedleft\arraybackslash}p{(\linewidth - 8\tabcolsep) * \real{0.2000}}
  >{\raggedleft\arraybackslash}p{(\linewidth - 8\tabcolsep) * \real{0.2000}}
  >{\raggedleft\arraybackslash}p{(\linewidth - 8\tabcolsep) * \real{0.2000}}
  >{\raggedleft\arraybackslash}p{(\linewidth - 8\tabcolsep) * \real{0.2000}}@{}}
\caption{Table D.2m. First crossing day or status for the emergency with
99 per cent ordinary block-space fill scenario, output targets 25--55
per cent.}\tabularnewline
\toprule\noalign{}
\begin{minipage}[b]{\linewidth}\raggedleft
Original BTC target
\end{minipage} & \begin{minipage}[b]{\linewidth}\raggedleft
25\%
\end{minipage} & \begin{minipage}[b]{\linewidth}\raggedleft
40\%
\end{minipage} & \begin{minipage}[b]{\linewidth}\raggedleft
50\%
\end{minipage} & \begin{minipage}[b]{\linewidth}\raggedleft
55\%
\end{minipage} \\
\midrule\noalign{}
\endfirsthead
\toprule\noalign{}
\begin{minipage}[b]{\linewidth}\raggedleft
Original BTC target
\end{minipage} & \begin{minipage}[b]{\linewidth}\raggedleft
25\%
\end{minipage} & \begin{minipage}[b]{\linewidth}\raggedleft
40\%
\end{minipage} & \begin{minipage}[b]{\linewidth}\raggedleft
50\%
\end{minipage} & \begin{minipage}[b]{\linewidth}\raggedleft
55\%
\end{minipage} \\
\midrule\noalign{}
\endhead
\bottomrule\noalign{}
\endlastfoot
50\% & 3021 & H & H & H \\
70\% & 3021 & H & H & H \\
75\% & 3021 & H & H & H \\
80\% & 3021 & H & H & H \\
90\% & D & D & D & D \\
95\% & D & D & D & D \\
\end{longtable}

\Needspace{13\baselineskip}

\begin{longtable}[]{@{}
  >{\raggedleft\arraybackslash}p{(\linewidth - 6\tabcolsep) * \real{0.2500}}
  >{\raggedleft\arraybackslash}p{(\linewidth - 6\tabcolsep) * \real{0.2500}}
  >{\raggedleft\arraybackslash}p{(\linewidth - 6\tabcolsep) * \real{0.2500}}
  >{\raggedleft\arraybackslash}p{(\linewidth - 6\tabcolsep) * \real{0.2500}}@{}}
\caption{Table D.2n. First crossing day or status for the emergency with
99 per cent ordinary block-space fill scenario, output targets 60--90
per cent.}\tabularnewline
\toprule\noalign{}
\begin{minipage}[b]{\linewidth}\raggedleft
Original BTC target
\end{minipage} & \begin{minipage}[b]{\linewidth}\raggedleft
60\%
\end{minipage} & \begin{minipage}[b]{\linewidth}\raggedleft
75\%
\end{minipage} & \begin{minipage}[b]{\linewidth}\raggedleft
90\%
\end{minipage} \\
\midrule\noalign{}
\endfirsthead
\toprule\noalign{}
\begin{minipage}[b]{\linewidth}\raggedleft
Original BTC target
\end{minipage} & \begin{minipage}[b]{\linewidth}\raggedleft
60\%
\end{minipage} & \begin{minipage}[b]{\linewidth}\raggedleft
75\%
\end{minipage} & \begin{minipage}[b]{\linewidth}\raggedleft
90\%
\end{minipage} \\
\midrule\noalign{}
\endhead
\bottomrule\noalign{}
\endlastfoot
50\% & H & H & D \\
70\% & H & H & D \\
75\% & H & H & D \\
80\% & H & H & D \\
90\% & D & D & D \\
95\% & D & D & D \\
\end{longtable}

\Needspace{13\baselineskip}

\begin{longtable}[]{@{}
  >{\raggedleft\arraybackslash}p{(\linewidth - 8\tabcolsep) * \real{0.2000}}
  >{\raggedleft\arraybackslash}p{(\linewidth - 8\tabcolsep) * \real{0.2000}}
  >{\raggedleft\arraybackslash}p{(\linewidth - 8\tabcolsep) * \real{0.2000}}
  >{\raggedleft\arraybackslash}p{(\linewidth - 8\tabcolsep) * \real{0.2000}}
  >{\raggedleft\arraybackslash}p{(\linewidth - 8\tabcolsep) * \real{0.2000}}@{}}
\caption{Table D.2o. First crossing day or status for the same fill with
200-vB migrated input scenario, output targets 25--55 per
cent.}\tabularnewline
\toprule\noalign{}
\begin{minipage}[b]{\linewidth}\raggedleft
Original BTC target
\end{minipage} & \begin{minipage}[b]{\linewidth}\raggedleft
25\%
\end{minipage} & \begin{minipage}[b]{\linewidth}\raggedleft
40\%
\end{minipage} & \begin{minipage}[b]{\linewidth}\raggedleft
50\%
\end{minipage} & \begin{minipage}[b]{\linewidth}\raggedleft
55\%
\end{minipage} \\
\midrule\noalign{}
\endfirsthead
\toprule\noalign{}
\begin{minipage}[b]{\linewidth}\raggedleft
Original BTC target
\end{minipage} & \begin{minipage}[b]{\linewidth}\raggedleft
25\%
\end{minipage} & \begin{minipage}[b]{\linewidth}\raggedleft
40\%
\end{minipage} & \begin{minipage}[b]{\linewidth}\raggedleft
50\%
\end{minipage} & \begin{minipage}[b]{\linewidth}\raggedleft
55\%
\end{minipage} \\
\midrule\noalign{}
\endhead
\bottomrule\noalign{}
\endlastfoot
50\% & H & H & H & H \\
70\% & H & H & H & H \\
75\% & H & H & H & H \\
80\% & H & H & H & H \\
90\% & D & D & D & D \\
95\% & D & D & D & D \\
\end{longtable}

\Needspace{13\baselineskip}

\begin{longtable}[]{@{}
  >{\raggedleft\arraybackslash}p{(\linewidth - 6\tabcolsep) * \real{0.2500}}
  >{\raggedleft\arraybackslash}p{(\linewidth - 6\tabcolsep) * \real{0.2500}}
  >{\raggedleft\arraybackslash}p{(\linewidth - 6\tabcolsep) * \real{0.2500}}
  >{\raggedleft\arraybackslash}p{(\linewidth - 6\tabcolsep) * \real{0.2500}}@{}}
\caption{Table D.2p. First crossing day or status for the same fill with
200-vB migrated input scenario, output targets 60--90 per
cent.}\tabularnewline
\toprule\noalign{}
\begin{minipage}[b]{\linewidth}\raggedleft
Original BTC target
\end{minipage} & \begin{minipage}[b]{\linewidth}\raggedleft
60\%
\end{minipage} & \begin{minipage}[b]{\linewidth}\raggedleft
75\%
\end{minipage} & \begin{minipage}[b]{\linewidth}\raggedleft
90\%
\end{minipage} \\
\midrule\noalign{}
\endfirsthead
\toprule\noalign{}
\begin{minipage}[b]{\linewidth}\raggedleft
Original BTC target
\end{minipage} & \begin{minipage}[b]{\linewidth}\raggedleft
60\%
\end{minipage} & \begin{minipage}[b]{\linewidth}\raggedleft
75\%
\end{minipage} & \begin{minipage}[b]{\linewidth}\raggedleft
90\%
\end{minipage} \\
\midrule\noalign{}
\endhead
\bottomrule\noalign{}
\endlastfoot
50\% & H & H & D \\
70\% & H & H & D \\
75\% & H & H & D \\
80\% & H & H & D \\
90\% & D & D & D \\
95\% & D & D & D \\
\end{longtable}

\Needspace{13\baselineskip}

\begin{longtable}[]{@{}
  >{\raggedleft\arraybackslash}p{(\linewidth - 8\tabcolsep) * \real{0.2000}}
  >{\raggedleft\arraybackslash}p{(\linewidth - 8\tabcolsep) * \real{0.2000}}
  >{\raggedleft\arraybackslash}p{(\linewidth - 8\tabcolsep) * \real{0.2000}}
  >{\raggedleft\arraybackslash}p{(\linewidth - 8\tabcolsep) * \real{0.2000}}
  >{\raggedleft\arraybackslash}p{(\linewidth - 8\tabcolsep) * \real{0.2000}}@{}}
\caption{Table D.2q. First crossing day or status for the planned with
0.1 per cent fee budget scenario, output targets 25--55 per
cent.}\tabularnewline
\toprule\noalign{}
\begin{minipage}[b]{\linewidth}\raggedleft
Original BTC target
\end{minipage} & \begin{minipage}[b]{\linewidth}\raggedleft
25\%
\end{minipage} & \begin{minipage}[b]{\linewidth}\raggedleft
40\%
\end{minipage} & \begin{minipage}[b]{\linewidth}\raggedleft
50\%
\end{minipage} & \begin{minipage}[b]{\linewidth}\raggedleft
55\%
\end{minipage} \\
\midrule\noalign{}
\endfirsthead
\toprule\noalign{}
\begin{minipage}[b]{\linewidth}\raggedleft
Original BTC target
\end{minipage} & \begin{minipage}[b]{\linewidth}\raggedleft
25\%
\end{minipage} & \begin{minipage}[b]{\linewidth}\raggedleft
40\%
\end{minipage} & \begin{minipage}[b]{\linewidth}\raggedleft
50\%
\end{minipage} & \begin{minipage}[b]{\linewidth}\raggedleft
55\%
\end{minipage} \\
\midrule\noalign{}
\endhead
\bottomrule\noalign{}
\endlastfoot
50\% & A & A & A & A \\
70\% & A & A & A & A \\
75\% & A & A & A & A \\
80\% & A & A & A & A \\
90\% & D & D & D & D \\
95\% & D & D & D & D \\
\end{longtable}

\Needspace{13\baselineskip}

\begin{longtable}[]{@{}
  >{\raggedleft\arraybackslash}p{(\linewidth - 6\tabcolsep) * \real{0.2500}}
  >{\raggedleft\arraybackslash}p{(\linewidth - 6\tabcolsep) * \real{0.2500}}
  >{\raggedleft\arraybackslash}p{(\linewidth - 6\tabcolsep) * \real{0.2500}}
  >{\raggedleft\arraybackslash}p{(\linewidth - 6\tabcolsep) * \real{0.2500}}@{}}
\caption{Table D.2r. First crossing day or status for the planned with
0.1 per cent fee budget scenario, output targets 60--90 per
cent.}\tabularnewline
\toprule\noalign{}
\begin{minipage}[b]{\linewidth}\raggedleft
Original BTC target
\end{minipage} & \begin{minipage}[b]{\linewidth}\raggedleft
60\%
\end{minipage} & \begin{minipage}[b]{\linewidth}\raggedleft
75\%
\end{minipage} & \begin{minipage}[b]{\linewidth}\raggedleft
90\%
\end{minipage} \\
\midrule\noalign{}
\endfirsthead
\toprule\noalign{}
\begin{minipage}[b]{\linewidth}\raggedleft
Original BTC target
\end{minipage} & \begin{minipage}[b]{\linewidth}\raggedleft
60\%
\end{minipage} & \begin{minipage}[b]{\linewidth}\raggedleft
75\%
\end{minipage} & \begin{minipage}[b]{\linewidth}\raggedleft
90\%
\end{minipage} \\
\midrule\noalign{}
\endhead
\bottomrule\noalign{}
\endlastfoot
50\% & A & A & D \\
70\% & A & A & D \\
75\% & A & A & D \\
80\% & A & A & D \\
90\% & D & D & D \\
95\% & D & D & D \\
\end{longtable}

The complete grid makes two different limits visible. A hard ceiling
arises from the stipulated permanent dormancy or per-input fee budget. A
horizon failure reflects only the simulated 3,393 days. The same target
can therefore change status when owner readiness, budget, transaction
size or competing demand changes. Neither status is a decision about
which real Bitcoin owner may be locked out.

\Needspace{11\baselineskip}

\begin{longtable}[]{@{}
  >{\raggedleft\arraybackslash}p{(\linewidth - 8\tabcolsep) * \real{0.2000}}
  >{\raggedleft\arraybackslash}p{(\linewidth - 8\tabcolsep) * \real{0.2000}}
  >{\raggedleft\arraybackslash}p{(\linewidth - 8\tabcolsep) * \real{0.2000}}
  >{\raggedleft\arraybackslash}p{(\linewidth - 8\tabcolsep) * \real{0.2000}}
  >{\raggedleft\arraybackslash}p{(\linewidth - 8\tabcolsep) * \real{0.2000}}@{}}
\caption{Table D.3. Crossing days under the four rounded-band dormancy
and budget controls. `A' and `D' have the meanings defined for Tables
D.2a--D.2r. A 100-per-cent fee budget is a limiting sensitivity and does
not describe an economically usable transfer.}\tabularnewline
\toprule\noalign{}
\begin{minipage}[b]{\linewidth}\raggedleft
Dormant share
\end{minipage} & \begin{minipage}[b]{\linewidth}\raggedleft
Fee budget
\end{minipage} & \begin{minipage}[b]{\linewidth}\raggedleft
80\% BTC / 60\% outputs
\end{minipage} & \begin{minipage}[b]{\linewidth}\raggedleft
80\% / 75\%
\end{minipage} & \begin{minipage}[b]{\linewidth}\raggedleft
90\% / 90\%
\end{minipage} \\
\midrule\noalign{}
\endfirsthead
\toprule\noalign{}
\begin{minipage}[b]{\linewidth}\raggedleft
Dormant share
\end{minipage} & \begin{minipage}[b]{\linewidth}\raggedleft
Fee budget
\end{minipage} & \begin{minipage}[b]{\linewidth}\raggedleft
80\% BTC / 60\% outputs
\end{minipage} & \begin{minipage}[b]{\linewidth}\raggedleft
80\% / 75\%
\end{minipage} & \begin{minipage}[b]{\linewidth}\raggedleft
90\% / 90\%
\end{minipage} \\
\midrule\noalign{}
\endhead
\bottomrule\noalign{}
\endlastfoot
18\% & 10\% & A & A & D \\
18\% & 100\% & 446 & 561 & D \\
5\% & 10\% & 585 & A & A \\
5\% & 100\% & 411 & 473 & 604 \\
\end{longtable}

The 80/60 result moves from impossible in the first row of Table D.3 (18
per cent dormancy, 10 per cent budget) to reachable under either lower
assumed dormancy or a much higher bid. This is a sensitivity of that
model, not an estimate of how many current holders would pay. The
observed-balance replay tests the same target against a more resolved
value vector and a historical daily fee sequence.

\Needspace{14\baselineskip}

\begin{longtable}[]{@{}
  >{\raggedright\arraybackslash}p{(\linewidth - 6\tabcolsep) * \real{0.3500}}
  >{\raggedleft\arraybackslash}p{(\linewidth - 6\tabcolsep) * \real{0.2300}}
  >{\raggedleft\arraybackslash}p{(\linewidth - 6\tabcolsep) * \real{0.2700}}
  >{\raggedleft\arraybackslash}p{(\linewidth - 6\tabcolsep) * \real{0.1500}}@{}}
\caption{Table D.4. Observed-balance planned-rollout sensitivity after
3,393 retrospective daily fee steps. Each percentage pair is BTC/output
count in that order. The scenario gives the dormancy share of the high-,
middle- and low-balance tiers (in that order), the fee budget and the
migrated-input size. A dash means the 80/60 pair was not reached within
the series. Values retain the rounding in
\protect\texttt{experiments/2026-12-12-migration-sensitivity/results.csv}.}\tabularnewline
\toprule\noalign{}
\begin{minipage}[b]{\linewidth}\raggedright
Dormancy; budget; input vB
\end{minipage} & \begin{minipage}[b]{\linewidth}\raggedleft
Active ceiling BTC/count
\end{minipage} & \begin{minipage}[b]{\linewidth}\raggedleft
Final moved BTC/count
\end{minipage} & \begin{minipage}[b]{\linewidth}\raggedleft
80/60 day
\end{minipage} \\
\midrule\noalign{}
\endfirsthead
\toprule\noalign{}
\begin{minipage}[b]{\linewidth}\raggedright
Dormancy; budget; input vB
\end{minipage} & \begin{minipage}[b]{\linewidth}\raggedleft
Active ceiling BTC/count
\end{minipage} & \begin{minipage}[b]{\linewidth}\raggedleft
Final moved BTC/count
\end{minipage} & \begin{minipage}[b]{\linewidth}\raggedleft
80/60 day
\end{minipage} \\
\midrule\noalign{}
\endhead
\bottomrule\noalign{}
\endlastfoot
18/18/18\%; 10\%; 109 & 82.000/82.000\% & 81.999/45.200\% & --- \\
5/18/40\%; 10\%; 109 & 91.905/60.692\% & 91.904/34.877\% & --- \\
40/18/5\%; 10\%; 109 & 64.692/94.576\% & 64.690/51.333\% & --- \\
18/18/18\%; 25\%; 109 & 82.000/82.000\% & 82.000/70.221\% & 3,244 \\
5/18/40\%; 25\%; 109 & 91.905/60.692\% & 91.905/54.512\% & --- \\
40/18/5\%; 25\%; 109 & 64.692/94.576\% & 64.691/77.193\% & --- \\
18/18/18\%; 25\%; 200 & 82.000/82.000\% & 81.999/45.635\% & --- \\
\end{longtable}

The high-balance-dormant case never approaches the value target even
when its output count rises. The small-balance-dormant case retains the
opposite problem. The larger-input case loses output coverage despite
the higher bid. These are deliberately unobserved dormancy assignments
and transaction shapes. They show that a paired public threshold cannot
certify individual owner access or an adequate recovery rule.

\Needspace{15\baselineskip}

\begin{longtable}[]{@{}
  >{\raggedleft\arraybackslash}p{(\linewidth - 10\tabcolsep) * \real{0.1667}}
  >{\raggedleft\arraybackslash}p{(\linewidth - 10\tabcolsep) * \real{0.1667}}
  >{\raggedleft\arraybackslash}p{(\linewidth - 10\tabcolsep) * \real{0.1667}}
  >{\raggedleft\arraybackslash}p{(\linewidth - 10\tabcolsep) * \real{0.1667}}
  >{\raggedleft\arraybackslash}p{(\linewidth - 10\tabcolsep) * \real{0.1667}}
  >{\raggedleft\arraybackslash}p{(\linewidth - 10\tabcolsep) * \real{0.1667}}@{}}
\caption{Table D.5. Conditional onward-spend output-count sensitivity at
simulated day 3,393. Every denominator is the original output count.
`Pool 100' shares a later fee across 100 same-balance inputs without
constructing a transaction. The subsidy column assumes one external
later fee per moved original; it is a total cost in BTC. The
25-per-cent-budget first-movement crossing itself occurs earlier, on day
3,244, and is reported in Table 7.}\tabularnewline
\toprule\noalign{}
\begin{minipage}[b]{\linewidth}\raggedleft
Initial fee budget
\end{minipage} & \begin{minipage}[b]{\linewidth}\raggedleft
Later rate
\end{minipage} & \begin{minipage}[b]{\linewidth}\raggedleft
First moved
\end{minipage} & \begin{minipage}[b]{\linewidth}\raggedleft
Individually fee-capable
\end{minipage} & \begin{minipage}[b]{\linewidth}\raggedleft
Pool 100, optimistic
\end{minipage} & \begin{minipage}[b]{\linewidth}\raggedleft
External later fees
\end{minipage} \\
\midrule\noalign{}
\endfirsthead
\toprule\noalign{}
\begin{minipage}[b]{\linewidth}\raggedleft
Initial fee budget
\end{minipage} & \begin{minipage}[b]{\linewidth}\raggedleft
Later rate
\end{minipage} & \begin{minipage}[b]{\linewidth}\raggedleft
First moved
\end{minipage} & \begin{minipage}[b]{\linewidth}\raggedleft
Individually fee-capable
\end{minipage} & \begin{minipage}[b]{\linewidth}\raggedleft
Pool 100, optimistic
\end{minipage} & \begin{minipage}[b]{\linewidth}\raggedleft
External later fees
\end{minipage} \\
\midrule\noalign{}
\endhead
\bottomrule\noalign{}
\endlastfoot
10\% & 0.1 sat/vB & 45.200\% & 45.200\% & 45.200\% & 164.299 BTC \\
10\% & 0.5 sat/vB & 45.200\% & 39.222\% & 45.200\% & 819.958 BTC \\
10\% & 1 sat/vB & 45.200\% & 36.779\% & 45.200\% & 1,639.916 BTC \\
10\% & 2 sat/vB & 45.200\% & 34.477\% & 45.200\% & 3,279.831 BTC \\
25\% & 0.1 sat/vB & 70.221\% & 70.221\% & 70.221\% & 255.248 BTC \\
25\% & 0.5 sat/vB & 70.221\% & 38.252\% & 70.221\% & 1,273.855 BTC \\
25\% & 1 sat/vB & 70.221\% & 36.184\% & 70.221\% & 2,547.710 BTC \\
25\% & 2 sat/vB & 70.221\% & 33.910\% & 70.221\% & 5,095.419 BTC \\
\end{longtable}

The table exposes a change in who bears the later fee, not a
demonstrated wallet construction. The small-output population drives the
gap between first movement and individual onward capacity. Results at
the initial crossing and full-precision values for every cell are
retained in
\texttt{experiments/2026-12-16-onward-affordability/result.jsonl}.

\subsection{D.3 Rounded-band scenario
illustrations}\label{d.3-rounded-band-scenario-illustrations}

Under emergency adoption, 90 per cent of active BTC migrates by day 32
with baseline demand. Reserving 99 per cent of block capacity for
price-insensitive ordinary traffic delays that milestone to day 67.
Raising the mean migration footprint from 109 to 200 virtual bytes per
input in the same congestion scenario delays it to day 121. The model
gives larger outputs higher bids, so their owners generally clear the
queue sooner.

Table D.6 gives the time to a value milestone and the stock still on
legacy scripts at day 1,841. The milestone uses the active denominator
to describe owners assumed able to move. The two residual columns use
the full starting population that a sunset would affect. They include
the assumed dormant 3.6216 million BTC and 28.728 million outputs. No
scenario reaches 90 per cent of active outputs by the end of the
3,393-day record. An illustrative joint threshold of 90 per cent of both
active measures therefore has no qualifying day within the record. A 90
per cent target on either \textbf{original} measure is unreachable under
the assumed permanent 18 per cent dormancy, even if every active owner
migrates.

\Needspace{16\baselineskip}

\begin{longtable}[]{@{}
  >{\raggedright\arraybackslash}p{(\linewidth - 6\tabcolsep) * \real{0.4000}}
  >{\raggedleft\arraybackslash}p{(\linewidth - 6\tabcolsep) * \real{0.1800}}
  >{\raggedleft\arraybackslash}p{(\linewidth - 6\tabcolsep) * \real{0.2100}}
  >{\raggedleft\arraybackslash}p{(\linewidth - 6\tabcolsep) * \real{0.2100}}@{}}
\caption{Table D.6. Fee-constrained migration of the starting
population. Residual stocks include dormant holdings and are rounded.
Days run from availability of the new output type.}\tabularnewline
\toprule\noalign{}
\begin{minipage}[b]{\linewidth}\raggedright
Scenario
\end{minipage} & \begin{minipage}[b]{\linewidth}\raggedleft
Days to 90\% of active BTC
\end{minipage} & \begin{minipage}[b]{\linewidth}\raggedleft
Original BTC remaining (millions)
\end{minipage} & \begin{minipage}[b]{\linewidth}\raggedleft
Original outputs remaining (millions)
\end{minipage} \\
\midrule\noalign{}
\endfirsthead
\toprule\noalign{}
\begin{minipage}[b]{\linewidth}\raggedright
Scenario
\end{minipage} & \begin{minipage}[b]{\linewidth}\raggedleft
Days to 90\% of active BTC
\end{minipage} & \begin{minipage}[b]{\linewidth}\raggedleft
Original BTC remaining (millions)
\end{minipage} & \begin{minipage}[b]{\linewidth}\raggedleft
Original outputs remaining (millions)
\end{minipage} \\
\midrule\noalign{}
\endhead
\bottomrule\noalign{}
\endlastfoot
Emergency & 32 & 3.622 & 68.01 \\
Planned & 194 & 3.622 & 68.01 \\
SegWit transactions & 2069 & 6.235 & 82.51 \\
Native SegWit value sent & \textgreater3,393 & 14.238 & 126.94 \\
Native SegWit output count & \textgreater3,393 & 16.802 & 141.18 \\
SegWit transactions with deadline response & 1342 & 3.622 & 68.01 \\
Emergency, 99\% ordinary traffic & 67 & 3.640 & 135.28 \\
Same congestion, 200 vB per input & 121 & 3.695 & 146.34 \\
Planned, fee budget 0.1\% & 194 & 3.632 & 130.52 \\
\end{longtable}

The planned rollout and the lower fee-budget variant both reach 90 per
cent of active BTC by day 194. The latter leaves a further 62.52 million
outputs outstanding at day 1,841. Conversely, adding the assumed
deadline response to the transaction-share replay reduces active BTC
outstanding on that day from 2.61 million to about 254 BTC. The original
balance still outstanding includes the dormant holdings in both cases.
Zcash ZIP 2003 disabled version-4 transactions at NU7 and thereby
disabled Sprout spends, while leaving any remaining Sprout balance
issued and a future recovery rule open {[}Hopwood 2024{]}. This
establishes a spending-restriction precedent, not an observed
deadline-response curve for Bitcoin.

\subsubsection{D.3.1 Paired thresholds and the legacy balance at
cutoff}\label{d.3.1-paired-thresholds-and-the-legacy-balance-at-cutoff}

All 42 pairings of six BTC-value targets (50, 70, 75, 80, 90 and 95 per
cent) and seven output-count targets (25, 40, 50, 55, 60, 75 and 90 per
cent) were evaluated under each of the nine scenarios. Both denominators
are fixed at activation. For each pair the later of the two
first-crossing days is taken. In these scenarios every moved original
output reaches a qualifying destination, so the complement is the
original balance and count still on legacy scripts at that day. When a
pair stays unmet the residual at the end of observation is recorded.

\Needspace{11\baselineskip}

\begin{longtable}[]{@{}
  >{\raggedright\arraybackslash}p{(\linewidth - 10\tabcolsep) * \real{0.1600}}
  >{\raggedleft\arraybackslash}p{(\linewidth - 10\tabcolsep) * \real{0.1500}}
  >{\raggedleft\arraybackslash}p{(\linewidth - 10\tabcolsep) * \real{0.1400}}
  >{\raggedleft\arraybackslash}p{(\linewidth - 10\tabcolsep) * \real{0.1900}}
  >{\raggedleft\arraybackslash}p{(\linewidth - 10\tabcolsep) * \real{0.1700}}
  >{\raggedleft\arraybackslash}p{(\linewidth - 10\tabcolsep) * \real{0.1900}}@{}}
\caption{Table D.7. Selected paired thresholds. Days run from
availability of the new output type. Residual BTC and output counts in
the last two columns apply to the planned rollout at its crossing day.
The transaction replay uses the historical share of transactions
spending SegWit.}\tabularnewline
\toprule\noalign{}
\begin{minipage}[b]{\linewidth}\raggedright
BTC / outputs
\end{minipage} & \begin{minipage}[b]{\linewidth}\raggedleft
Emergency (days)
\end{minipage} & \begin{minipage}[b]{\linewidth}\raggedleft
Planned (days)
\end{minipage} & \begin{minipage}[b]{\linewidth}\raggedleft
Transaction replay (days)
\end{minipage} & \begin{minipage}[b]{\linewidth}\raggedleft
BTC left (millions)
\end{minipage} & \begin{minipage}[b]{\linewidth}\raggedleft
Outputs left (millions)
\end{minipage} \\
\midrule\noalign{}
\endfirsthead
\toprule\noalign{}
\begin{minipage}[b]{\linewidth}\raggedright
BTC / outputs
\end{minipage} & \begin{minipage}[b]{\linewidth}\raggedleft
Emergency (days)
\end{minipage} & \begin{minipage}[b]{\linewidth}\raggedleft
Planned (days)
\end{minipage} & \begin{minipage}[b]{\linewidth}\raggedleft
Transaction replay (days)
\end{minipage} & \begin{minipage}[b]{\linewidth}\raggedleft
BTC left (millions)
\end{minipage} & \begin{minipage}[b]{\linewidth}\raggedleft
Outputs left (millions)
\end{minipage} \\
\midrule\noalign{}
\endhead
\bottomrule\noalign{}
\endlastfoot
50\% / 25\% & 96 & 345 & 1,383 & 3.888 & 119.68 \\
70\% / 40\% & 134 & 450 & 1,949 & 3.727 & 95.74 \\
75\% / 50\% & 172 & 551 & 2,075 & 3.659 & 79.71 \\
80\% / 55\% & 209 & 630 & 3,300 & 3.637 & 71.74 \\
\end{longtable}

The 80/55 pair in Table D.7 and Figure D.1 is an exploratory point from
the rounded-band threshold sweep. Section 7.1 uses 80/60 as a more
demanding output-count stress test against the observed balance vector.
Neither pair is a derived safety threshold or a sufficient condition for
restricting legacy spends.

\begin{figure}
\centering
\pandocbounded{\includegraphics[keepaspectratio,alt={Figure D.1. Cumulative migration of original BTC and outputs. The dotted line marks the first day both 80 per cent of value and 55 per cent of outputs have moved.}]{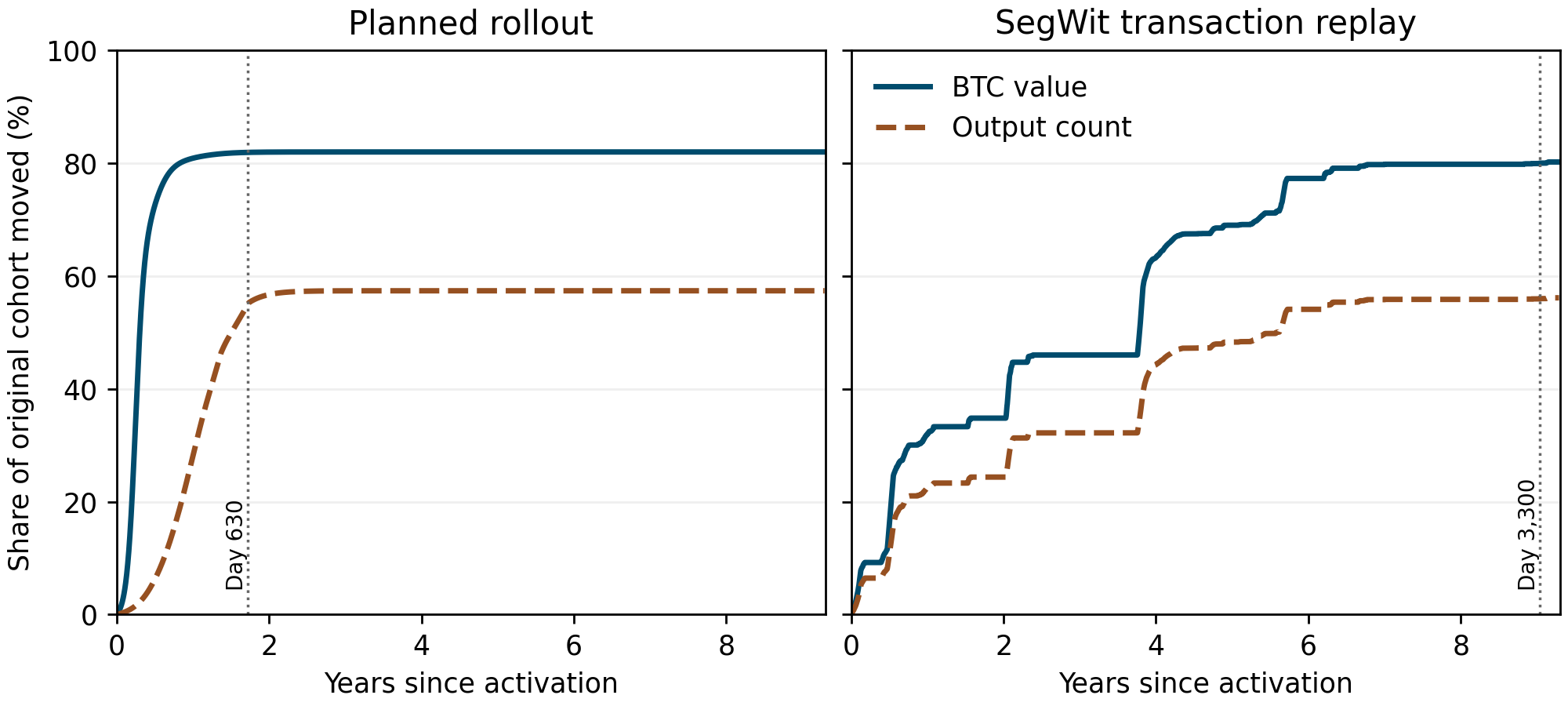}}
\caption{Figure D.1. Cumulative migration of original BTC and outputs.
The dotted line marks the first day both 80 per cent of value and 55 per
cent of outputs have moved.}
\end{figure}

The 80/55 crossing moves from day 3,300 to day 1,408 when the
transaction replay includes the assumed deadline response. Replaying the
share of value sent to native SegWit outputs reaches 50/25 on day 2,517
and stays below 80/55 through day 3,393. Replaying the native share of
the unspent output count stays below even 50/25 over that interval. A
policy that ties enforcement to measured coverage would therefore react
differently to the three histories.

Some targets fail even if the observation period is extended. Let C
denote daily capacity in virtual bytes and f the fee rate in sat/vB.
Baseline ordinary demand is \(0.75 C (f/2)^{-0.5}\). Setting demand
equal to C gives a minimum clearing rate of 1.125 sat/vB. In the
continuous, batched-capacity model, 109 vB at that rate costs 122.625
satoshis, so a 10 per cent fee budget first covers it at an integer
input value of 1,227 satoshis. A standalone Bitcoin transaction paying
an integer fee would need at least 123 satoshis and therefore a
1,230-satoshi input under the same strict budget. The 1,227-satoshi
boundary and subsequent ceiling are model-level quantities; batching and
fee allocation can change the per-input threshold. Summing the active
inputs able to pay gives a ceiling of 57.39 per cent of the original
output count, falling to 18.22 per cent when the fee budget falls from
10 per cent to 0.1 per cent of input value. Separately, permanent
dormancy caps both original measures at 82 per cent. These ceilings
depend on the fee policy, the estimated distribution within each value
band and whether a wallet can subsidise small inputs. Physical
throughput can delay a feasible threshold too. When price-insensitive
ordinary traffic fills 99 per cent of blocks, only 1.44 million vB per
day remain for migration. Over 3,393 days this can accommodate at most
28.1 per cent of the original outputs at 109 vB each, even if every
owner is ready. The emergency rollout in that scenario reaches 50/25 on
day 3,021.

The 57.39 per cent ceiling depends on how the simulation fills the
smallest value band. The rounded-band input, transcribed from a Galaxy
Research thread without a retained source capture, puts 95.8 million
outputs and approximately 2,012 BTC below 10,000 satoshis {[}Galaxy
Research 2026{]}. The following range is conditional on that unverified
transcription rather than an independently reproduced mainnet
distribution. At the continuous-model 1,227-satoshi affordability
threshold, even assigning 1,226 satoshis to every ineligible output and
9,999 to every eligible one requires about 9.55 million eligible outputs
in that band to account for its value. The same aggregates also allow
every output in the band to be eligible. Including the 63.8 million
larger outputs and applying the uniform active share gives possible
affordable shares from about 37.7 to 82 per cent of all original
outputs. Thus the aggregate data alone cannot decide whether Bitcoin
could reach a 60 per cent count target at this fee rate. That conclusion
requires finer balance data and evidence about fee budgets.

To test whether the high thresholds are excluded by the assumptions
themselves (Table D.3), the planned rollout was repeated at two
permanent dormancy shares (18 and 5 per cent) and two maximum fee
budgets (10 and 100 per cent of input value). With 5 per cent dormancy
alone, at most 66.49 per cent of original outputs can pay the baseline
clearing rate. Raising the budget alone makes 80/75 reachable on day 561
but retains the 82 per cent dormancy ceiling. Changing both assumptions
makes 90/90 reachable on day 604, with 1.030 million BTC and 15.89
million original outputs outstanding. A budget equal to the entire input
is a limiting case for willingness to pay. Counting gross input value
can credit a migration that leaves little value after fees, and the
model omits minimum destination amounts. This control demonstrates
dependence on participation and affordability.

At the planned 80/55 crossing, the remaining 71.74 million outputs
comprise 28.73 million assumed dormant and 43.01 million active. Of the
latter, 37.95 million outputs worth about 237 BTC have owners ready to
migrate but are still queued. Keeping legacy spends valid preserves a
route for those owners while retaining exposure to a future signature
break. Disabling legacy spends without an alternative would lock the
entire 3.637 million BTC then outstanding. If a rescue path were
introduced, only owners who could satisfy its proof would recover
access. The simulation assigns neither rescue eligibility nor a
probability of theft. It measures the population to which the chosen
rule would apply.

\Needspace{9\baselineskip}

\begin{longtable}[]{@{}
  >{\raggedright\arraybackslash}p{(\linewidth - 8\tabcolsep) * \real{0.2000}}
  >{\raggedleft\arraybackslash}p{(\linewidth - 8\tabcolsep) * \real{0.2000}}
  >{\raggedleft\arraybackslash}p{(\linewidth - 8\tabcolsep) * \real{0.2000}}
  >{\raggedleft\arraybackslash}p{(\linewidth - 8\tabcolsep) * \real{0.2000}}
  >{\raggedleft\arraybackslash}p{(\linewidth - 8\tabcolsep) * \real{0.2000}}@{}}
\caption{Table D.8. Illustrative rounded-band comparator under fixed and
historical-median fees. The first-movement target is 80 per cent of
original BTC and 60 per cent of original outputs.}\tabularnewline
\toprule\noalign{}
\begin{minipage}[b]{\linewidth}\raggedright
Fee benchmark
\end{minipage} & \begin{minipage}[b]{\linewidth}\raggedleft
Days
\end{minipage} & \begin{minipage}[b]{\linewidth}\raggedleft
Budget
\end{minipage} & \begin{minipage}[b]{\linewidth}\raggedleft
Outputs moved
\end{minipage} & \begin{minipage}[b]{\linewidth}\raggedleft
Crossing day
\end{minipage} \\
\midrule\noalign{}
\endfirsthead
\toprule\noalign{}
\begin{minipage}[b]{\linewidth}\raggedright
Fee benchmark
\end{minipage} & \begin{minipage}[b]{\linewidth}\raggedleft
Days
\end{minipage} & \begin{minipage}[b]{\linewidth}\raggedleft
Budget
\end{minipage} & \begin{minipage}[b]{\linewidth}\raggedleft
Outputs moved
\end{minipage} & \begin{minipage}[b]{\linewidth}\raggedleft
Crossing day
\end{minipage} \\
\midrule\noalign{}
\endhead
\bottomrule\noalign{}
\endlastfoot
Fixed & 3,393 & 10\% & 57.39\% & Unreached \\
Daily median & 3,393 & 10\% & 65.88\% & 3,138 \\
\end{longtable}

The rounded-band fixed-fee ceiling of 57.39 per cent does not transfer
to the observed cohort. The populations differ in both snapshot height
and balance resolution. Under the retained historical-fee replay, the
rounded comparator passes the illustrative 80/60 target while the
observed baseline does not. These rows are illustrative because the
rounded-band input has no retained primary capture.

\section{Appendix E. Operational decisions by output and
actor}\label{appendix-e.-operational-decisions-by-output-and-actor}

The procedure below assumes a specified and activated replacement
verifier. The regtest images establish no such Bitcoin mainnet rule. The
procedure neither identifies the rightful owner of a legacy output from
public chain data nor replaces the holder\textquotesingle s own custody
policy.

\subsection{E.1 An output-level decision
procedure}\label{e.1-an-output-level-decision-procedure}

For each unspent output under a wallet\textquotesingle s control, first
record its outpoint, value, script type, known disclosure of its public
keys or scripts, available signers, timelocks and the descriptor or
other information needed to rebuild its spending path. An output count
is not an owner count. If the output is bare P2PK, the key is public in
the output script. A Taproot output also exposes its tweaked output key.
Either can be attacked at rest under the paper\textquotesingle s assumed
practical curve break. If the output is a hash-committed P2PKH, P2SH,
P2WPKH or P2WSH type, a public key or script may remain hidden until
spend, but reuse, a prior spend or disclosure elsewhere can remove that
condition. The inventory should record the actual exposure evidence
rather than treating the address prefix as sufficient {[}Milton and
Shikhelman 2025; duncan0k 2026a{]}.

Second, determine whether the output has a \emph{currently valid} path
that the holder can satisfy and whether that path remains valid under
the proposed S3, S4 and S5 rules. For a multisignature, timelocked or
channel output, include each participant and the latest height at which
a unilateral exit and delayed sweep can confirm. A backup that is merely
recorded but has never been restored and used is not evidence of access.
A P2MR or December-style commitment may conceal unused leaves, so a
public observer cannot supply this inventory for the owner. A newly
issued upgraded output must be checked against the activated verifier.
Funding an unknown witness version before activation does not create PQ
protection.

Third, where a valid PQ destination is available, construct and sign a
migration that preserves the intended ownership or custody threshold.
Verify the actual spent amounts, scripts, leaf and change outputs at the
signer. Confirm that the resulting policy has a usable path after the
relevant disable step. A both-required hybrid path can protect one leaf
during coexistence but remains curve-dependent at S5. A Q-only emergency
path can preserve access after curve retirement but needs a separately
assessed response to compromise of its PQ key. For the December design,
do not reuse a curve secret between a live curve-only leaf and a hybrid
leaf and inspect exposed common derivation ancestors. Under Waystone the
same rule applies to a curve-only key and a hybrid key. Test restoration
from the material the wallet will really retain before crediting the
output as recoverable.

Finally, treat a transaction near a cutoff as pending until its block
and confirmation margin are on the accepted chain. A local two-block
margin survived the tested one-block reorganisation and failed under a
two-block one. It is not finality. If the legacy output has no usable
key, or if its owner missed a required enrolment, the ledger balance
alone cannot authorise a later claim. The residual rule and its
consequences for those coins remain an explicit S4 decision. A holder
should not fund an experimental ticket or witness output on Bitcoin
mainnet on the strength of this paper\textquotesingle s regtest code.

\subsection{E.2 Acceptance evidence for the affected
actors}\label{e.2-acceptance-evidence-for-the-affected-actors}

\textbf{Wallet developers.} A wallet release should inventory every
output it controls, regenerate the committed PQ policy from a fresh
restore and complete a spend under the intended post-disable rule. It
should reject a funding policy without a surviving branch, warn about
shared curve keys or exposed derivation ancestors, sign a message that
binds the spent outputs and selected leaf and verify change and fees at
the signer. Where stateful signing is offered, crash, replacement,
concurrent-device and stale-backup tests must prevent index rollback.
The release should distinguish a signed, broadcast, confirmed and
sufficiently deep migration in its status display.

\textbf{Exchanges and custodians.} An operator should reconcile
liabilities against output-level holdings before claiming migration
coverage. It should execute a withdrawal with the cold quorum after
device loss, with the backup path and across each proposed cutoff on a
regtest implementation of the \emph{same} final rule. It should test
pending deposits, fee bumps, proof-of-funds tooling, an offline
co-signer and a reorganisation of a recovery or rotation block.
Aggregate public coverage can be reported without publishing customer
descriptors. If customer access would be suspended, notice, claim
handling and applicable law need separate review.

\textbf{Miners and pools.} A pool should show that its block-template
builder omits transactions invalid at the next height, that it validates
its own proposed block under the activated rule and that an
old-valid/new-invalid block is handled as specified. Signalling alone
does not establish those checks. Test the most expensive valid and
invalid witness shapes against a stated work budget and measure full and
compact-block relay, low mempool overlap and initial synchronisation on
representative nodes. Reorganisation and fee-selection tests must
include the final old-rule block and first new-rule block.

\textbf{Individual holders.} A holder needs to know the actual output
types and whether the wallet can still sign for each one, rather than
treating a displayed total balance as a migration record. Before paying
to a new format, the holder should use software that recognises the
active rule and verify a recoverable PQ backup through the
wallet\textquotesingle s supported process. A direct movement may be
preferable to a separate funded ticket where ordinary authorisation
remains sound. If the holder cannot sign or has a contested old key,
this study supplies no right to spend and no automatic recovery route.
Any future deadline should be assessed against the
holder\textquotesingle s timelocks, fees and confirmation margin.

\section{Appendix F. Open questions at the transition
gates}\label{appendix-f.-open-questions-at-the-transition-gates}

The following questions delimit the evidence still needed before a
Bitcoin activation decision. They are grouped by the condition they
affect. Some require a consensus specification, some require independent
cryptographic analysis and others require observations that this
paper\textquotesingle s isolated chains cannot supply.

\begin{enumerate}
\def\labelenumi{\arabic{enumi}.}
\tightlist
\item
  \textbf{E1, replacement primitive.} Which PQ signature algorithm,
  parameters and security assumptions will the final Bitcoin verifier
  adopt, and what independent cryptanalysis supports them?
\item
  \textbf{E1, bytes and consensus.} Which exact public-key, signature
  and witness encodings are accepted at every boundary, and do
  independent implementations agree on malformed cases?
\item
  \textbf{E1, signed message.} How will the final digest bind all spent
  amounts, scripts, selected leaf, outputs, input index and chain or
  fork context without invalidating existing signed transactions
  unexpectedly?
\item
  \textbf{E1, verification budget.} What is the worst accepted
  verification work per block and per unconfirmed byte on representative
  hardware, including mixtures of PQ, hybrid and invalid witnesses?
\item
  \textbf{E1, signer state.} If a stateful PQ mode is offered, how will
  wallets preserve monotonic state across crashes, restores, parallel
  devices, abandoned transactions and reorganisations?
\item
  \textbf{E1, hash dependence.} Which commitment and signature
  properties survive the relevant quantum-query model, and what is the
  response if an underlying hash function weakens?
\item
  \textbf{E2, P2MR semantics.} Which scripts and leaf versions are
  actually permitted, and can a no-signature or curve-only path bypass
  an intended PQ condition?
\item
  \textbf{E2, key independence.} Can a funded wallet demonstrate that
  curve-only and hybrid leaves use independent secrets with no exposed
  derivation ancestor, including imported descriptors?
\item
  \textbf{E2, restore.} Can cold and watch-only systems regenerate the
  exact PQ key, script root, signer state and backups without relying on
  unavailable public derivation?
\item
  \textbf{E2, recipient control.} What evidence, if any, can establish
  that a syntactically qualified destination is spendable by its
  intended recipient without exposing its private policy?
\item
  \textbf{E3, trigger.} What public evidence and deliberation process
  would justify disabling curve-only leaves if no voluntary tripwire has
  fired?
\item
  \textbf{E3--E4, activation.} Which signalling or height rule,
  compatibility policy for pre-existing witness programs and
  boundary-block tests would be adopted by independent nodes?
\item
  \textbf{E4, policy preservation.} For every script admitted by the
  final leaf language, does disabling a complete leaf preserve the
  intended post-disable authorisation threshold and an honest route?
\item
  \textbf{E5, old-output scope.} Which legacy script classes, coinbase
  outputs, timelocks and second-layer exits fall under each proposed
  restriction, and what is the full affected BTC value and output count
  at a decision height?
\item
  \textbf{E5, entitlement.} What evidence distinguishes an owner from an
  adversary holding a broken old key before enrolment, especially for
  publicly exposed P2PK outputs?
\item
  \textbf{E5, contested registration.} Can a priority or cancellation
  rule resolve rival tickets without letting an adversary freeze the
  legitimate claimant, and how can a wallet detect a hidden rival
  commitment in time?
\item
  \textbf{E5, ticket lifecycle.} How can a valid or invalid unused
  ticket reclaim its own BTC after a late registration, normal target
  spend or recovery-window closure?
\item
  \textbf{E5, backup race.} Under real relay and mining policies, how
  often can a compromised backup recover before a rotation confirms, and
  how should a wallet communicate that risk after a reorganisation?
\item
  \textbf{E6, measurement.} How can public data produce lower and upper
  bounds on genuinely qualifying movement in both BTC and outputs while
  disclosing the unresolved class and avoiding owner-count claims?
\item
  \textbf{E6, owner response.} What empirical evidence supports a
  deadline-response curve, fee budget, dormancy pattern or subsidy
  policy for small outputs rather than a SegWit analogy alone?
\item
  \textbf{E6, capacity.} What block-space and fee dynamics follow when
  migrated outputs later spend with large PQ witnesses, custodians batch
  at scale and channels close under a deadline?
\item
  \textbf{E7, final curve retirement.} Which surviving hybrids, legacy
  rescues, channel settlements and application proofs still need a
  classical signature, and what access is lost if each is disabled?
\item
  \textbf{Beyond E7, network security.} What separate upgrades, if any,
  are needed for peer transport, Lightning identity, proof of work and
  external BTC claims before `fully quantum secure' is an accurate
  system-level description?
\item
  \textbf{Governance and rights.} What notice, custody duties and
  contested-claim procedures apply when a consensus rule leaves a
  still-recorded output unspendable? The answer depends on jurisdiction
  and cannot be inferred from a regtest acceptance rule.
\item
  \textbf{E2--E3, Waystone.} If curve-only key types are later
  restricted, will the rule name key types, and how will it treat
  outputs that hold no post-quantum path and hybrids emulated in script?
\end{enumerate}

The list is a research agenda, not an assertion that solving every item
is sufficient for safety. In particular, no finite test set can
establish the absence of all security flaws. The immediate publication
claim is narrower. The staged framework makes the conditions and failure
cases inspectable, while the current proof and regtest results test
selected conditions and expose decisions still missing from the proposed
Bitcoin transition.

\section{Appendix G. Pre-run expectations and
departures}\label{appendix-g.-pre-run-expectations-and-departures}

The fifteen-case adversarial sweep recorded predictions in dated
\texttt{EXPECTED\_BEFORE\_RUN} files within its 15 December experiment
directories. Several follow-up fixtures recorded amendments before a
rerun. The short record here states where observation departed from the
prior expectation or where the prediction was deliberately conditional.
A predicted counterexample that occurs is evidence of a defect in the
\emph{tested candidate rule}, not a passing security property. A blocked
test remains blocked even if a related symbolic model exists.

\subsection{G.1 Fifteen-case sweep}\label{g.1-fifteen-case-sweep}

\begin{enumerate}
\def\labelenumi{\arabic{enumi}.}
\tightlist
\item
  \textbf{Competing enrolment.} The prediction was that both ticket
  orders would admit rival claims when the attacker held the actual old
  secret. Both separate admissions succeeded, and the attacker confirmed
  recovery and onward spending in each order. The test did not time a
  quantum attack.
\item
  \textbf{On-spend race.} The prediction was conditional on the attacker
  receiving the key and replacing the owner\textquotesingle s
  transaction before mining. Two early-release trials confirmed the
  attacker and two late-release trials confirmed the owner. Local
  process scheduling and host load prevent a network-wide timing
  inference.
\item
  \textbf{Deadline congestion.} The initial 6,000-weight-unit miner
  policy failed during fixture funding, before the intended attack could
  be tested. The recorded amendment raised the policy cap to 10,000
  units and limited setup outputs per funding block. In that amended
  trial, higher-fee transactions excluded both migrations through the
  last two candidate blocks. The 160,000-satoshi figure is gross
  confirmed fees, not net attacker cost.
\item
  \textbf{Deadline reorganisation.} The predicted unchanged ticket and
  migration became invalid when a reorganisation moved them from the
  last eligible block to the first ineligible block. Both rejections
  occurred in admission and candidate-block checks; the target inputs
  remained unspent on the replacement branch.
\item
  \textbf{Queued transaction at activation.} The expectation
  deliberately did not predict mempool eviction, retention or template
  construction. The old-valid raw transaction remained queued, and
  \texttt{getblocktemplate} failed at the new rule height. It confirmed
  after a reorganisation below activation. The later candidate repair in
  Appendix G.3.2 removes that specific stale entry.
\item
  \textbf{Signature message.} The prior inspection predicted that a
  false spent-amount claim would not change the digest and that the same
  PQ signature could pass in two leaves of one output. Both occurred.
  The false amount was harness metadata, not a hardware-signer display.
  A genuine second-chain replay was not run.
\item
  \textbf{Hybrid witness.} The prediction was that a fresh valid P-521
  signature would change \texttt{wtxid} without changing \texttt{txid},
  while selected missing or substituted signatures would fail. The
  tested variants behaved that way. A pre-signed \texttt{txid} child
  still confirmed, so this fixture did not demonstrate a broken child
  transaction.
\item
  \textbf{Stateful reuse.} The prior file specified a Lamport
  chosen-digest surrogate, not SHRINCS. Two signatures made with a
  reused one-time index exposed enough values to construct a third
  signature in that surrogate. An atomic-index control and a
  stale-restore refusal behaved as predicted. No actual SHRINCS signer
  or Bitcoin stateful spend was tested.
\item
  \textbf{Invalid traffic and near-limit block.} The prediction expected
  more work for a near-limit PQ block than a same-count Taproot block
  without specifying a ratio. One block of each class showed that
  direction under unequal weights. Short invalid-witness RPC bursts and
  one-message P2P controls bounded local responses, but neither measured
  a sustained remote denial-of-service rate.
\item
  \textbf{Differential admission and blocks.} The prediction of
  pre-activation admission parity failed in 41 of 64 cases because
  Core\textquotesingle s non-mandatory relay policy differed for unknown
  witness versions. Four exact pre-activation blocks were accepted by
  both nodes, and a later added positive PQ block control avoided a
  vacuous post-activation admission comparison. Admission policy
  divergence was not relabelled a consensus fault.
\item
  \textbf{Timelocked outputs.} The strict P2WSH cutoff was predicted to
  reject mature CLTV and CSV spends. It did. The broad grace admitted
  them but preserved classical signing temporarily. These are
  candidate-surrogate outcomes, not a tested Bitcoin sunset.
\item
  \textbf{Channel-like exit.} The prediction was that a commitment
  confirmed before the strict cutoff would leave its delayed sweep
  trapped once mature. That occurred for the hand-built two-of-two and
  CSV fixture; the broad grace admitted the sweep. No Lightning node,
  HTLC or watchtower ran.
\item
  \textbf{Mixed old/new nodes.} The old miner\textquotesingle s
  old-valid block reached and was rejected by both upgraded nodes as
  predicted. A later common-valid block did not produce an observed
  automatic resolution in the first run because the peers remained
  disconnected. A second run converged only after deliberate
  invalidation, reconnection and new mining. The recorded interval is
  not a natural split duration.
\item
  \textbf{Tripwire timing.} No Docker timing result was predicted. The
  selected image has no trigger-dependent consensus transition. The
  symbolic non-disclosure result does not define the missing transaction
  encoding, effective height or reorganisation rule.
\item
  \textbf{Privacy linkage.} Exact reuse of a direct PQ public key linked
  three synthetic outputs into three pairs as predicted. An unopened
  ticket script concealed its target and key until an opening was
  supplied. These observations do not measure anonymity or identify the
  human holder.
\end{enumerate}

\subsection{G.2 Follow-up repair and adequacy
runs}\label{g.2-follow-up-repair-and-adequacy-runs}

The 16 December runs retain their own pre-run files, failure logs and
final checkers. The signature-message candidate rejected the earlier
cross-leaf raw transaction in admission and a candidate block while
accepting five signed controls. The mempool candidate removed the stale
raw spend and built a non-empty valid template. A two-block wallet
margin preserved eligibility under the tested one-block reorganisation
and lost it under a two-block reorganisation. The fixed ticket-enrolment
close rejected a rival ticket after its deadline but still let an
earlier rival recover; it also left ordinary legacy spending available
until the separate freeze. The first enrolment-window fixture run failed
during transaction construction because the general Bitcoin signer
marked an experimental ticket input unsigned; the correction extracted
the successfully signed ordinary input and added the ticket witness
separately. A later recorded method update added candidate-block
rejection checks. These changes did not alter the predicted security
outcome.

The P-521 verification fixture observed both high-S and low-S variants
accepted, bounded malformed-vector rejections and twelve distinct nonce
\texttt{r} values without establishing nonce quality. Eleven
ticket-shaped outputs were created without valid enrolment, while three
attempted forged claims failed at redemption. The ticket-spam follow-up
had a retained failed control caused by an ineligible migration
destination; its corrected run kept the same ticket-creation question.
The backup-rotation race showed that the owner and old backup compete
for one control input, with the first accepted mempool transaction
winning at equal fee and a higher-fee second transaction replacing it
under the tested policy. Three deliberately mutated consensus images
were detected by the bounded fixture set, though the authentication
mutant was checked only in admission. A headers-only P2P client
validated the old miner\textquotesingle s header chain while upgraded
full nodes rejected its invalid spend block; no actual light wallet was
tested. The onward-affordability replay matched the original movement
results, then added a day-3,244 cost snapshot through two pre-recorded
method additions. A composed regtest image retained the selected
signature and mempool repairs, while old-message signatures became
invalid. The exact old 485-spend archive was absent; a new same-shape
block supported twenty CPU-quota trials after an initial interrupted run
and a recorded counter change. These results test specified faults and
controls; they do not establish the absence of other faults or compose
every candidate rule.

\subsection{G.3 Experimental image and fixture
record}\label{g.3-experimental-image-and-fixture-record}

\subsubsection{G.3.1 Integrated stage and recovery
image}\label{g.3.1-integrated-stage-and-recovery-image}

The integrated Core 29.0 regtest variant places the stage and
pre-enrolled legacy-recovery rules in one implementation with distinct
output versions. It assigns
\texttt{OP\_2\ \textless{}32\ bytes\textgreater{}} to the original
flat-policy commitment,
\texttt{OP\_3\ \textless{}32\ bytes\textgreater{}} to an
outpoint-specific ticket and
\texttt{OP\_4\ \textless{}32\ bytes\textgreater{}} to a direct SLH-DSA
public key. Before height 105 these unknown witness versions retain the
tested old-node validity. The node applies the new rules at 105,
restricts ordinary P2WPKH migration destinations to \texttt{OP\_4} at
120 and suspends ordinary P2WPKH spending at 125. The pre-enrolled
exception still consumes a matching ticket and original P2WPKH input and
pays to a revealed PQ-only flat policy. This is a separate experimental
format, not BIP 360 or the December design.

On a fresh chain, unsigned spends of versions 2, 3 and 4 confirmed at
height 104. At 105 the new node rejected unsigned spends of all three
versions and confirmed signed version-2 and version-4 spends. At 120 it
rejected an ordinary migration to an already disabled curve-only
version-2 policy and to a ticket-shaped version-3 output. It confirmed a
payment to version 4 and an onward spend by the matching PQ key at 121.
It also accepted a version-4 output whose private key the fixture wallet
did not hold. The ordinary legacy spend failed at 125. The stage fixture
retained 124 accepted blocks. An unmodified Core 29.0 node replayed them
to the same tip; on a fork at height 105 it accepted an unsigned
version-2 spend block that the new node rejected.

The older recovery fixture first stopped at its ordinary pre-freeze
probe, which still paid to version 2. That failure was retained. A
generated copy changed only that probe\textquotesingle s destination to
version 4, matching the combined rule. The adapted fixture then
confirmed timely enrolment, post-cutoff recovery at height 126 and an
onward PQ spend at 127 under the same patched image. Two unregistered or
late-registered legacy targets remained unspent. Unmodified Core
replayed the 127-block recovery chain to its exact tip. Fresh nodes
running the new image also replayed the 124-block stage and 127-block
recovery archives to their respective tips; that is same-implementation
consistency. These are two separately generated chains under one patched
rule set and sampled old/new validity checks. The recovery destination
remains a revealed version-2 PQ-only flat policy, whereas ordinary
migration uses direct version 4. Its mask-one spending branch checks
only a PQ signature, but the flat-policy parser still validates two
embedded P-521 public keys before that check. This parsing requirement
is separate from reliance on an ECDLP signature, which is the narrow S5
criterion. The onward spend is no test of a verifier with all curve
processing removed. A live coverage rule would need to classify both
destinations rather than treating a witness version alone as a security
predicate.

\subsubsection{G.3.2 Reserved output shapes, deadlines and composed
repairs}\label{g.3.2-reserved-output-shapes-deadlines-and-composed-repairs}

\paragraph{Pre-activation compatibility
comparisons}\label{pre-activation-compatibility-comparisons}

A direct candidate-block comparison exposed the pre-activation fault. At
height 104, the patched node rejected a native version-2 PQ-branch spend
with \texttt{bad-pq-stage-v2-inactive}. An independently built,
unmodified Core 29.0 node confirmed the same transaction shape at height
104 on a separate fresh regtest chain. The keys, transaction IDs and
block hashes differed, so this is a validity comparison rather than
byte-identical block replay. BIP 141 leaves as-yet-unassigned witness
versions without further program or stack interpretation until a later
extension {[}Lombrozo et al. 2015{]}. The patch\textquotesingle s early
rejection is therefore inconsistent with the pre-activation consensus
treatment of this version-2 spend. Mempool policy was not used to infer
block validity. One height and shape suffice to refute this
patch\textquotesingle s claimed pre-activation compatibility. Section
8.2.1 reports a separate corrected variant.

A separately built variant changed the pre-activation treatment of
experimental version-2 and version-3 witness spends. Direct blocks
confirmed unsigned spends of both types at height 104. At height 105,
the variant rejected those unsigned shapes and confirmed correctly
PQ-signed spends of both types. Its later cutoff regression still
rejected the curve-only destination, confirmed a PQ-only onward spend,
accepted a wrong-key output and permitted a Taproot key-path spend at
height 125. This repairs the original patch\textquotesingle s specific
pre-activation fault for the tested shapes. Before activation, either
unknown-version output remains spendable without a PQ signature under
the old rules and must not be treated by a wallet as PQ-protected
{[}Lombrozo et al. 2015{]}. The variant has no deployment signalling,
mainnet historical-block replay, recipient-key-possession guarantee,
P2MR destination qualification or rule retiring other classical scripts.

A cross-version fixture replayed all 105 blocks of the corrected
variant\textquotesingle s regtest chain on unmodified Core 29.0, which
reached the same tip. On a fork from height 104, unmodified Core
confirmed an unsigned version-2 spend in a height-105 block. The
corrected node rejected that exact block with
\texttt{bad-pq-stage-witness} and remained at height 104. This is one
sampled validity relation expected of a soft fork restriction. The old
node accepted the corrected node\textquotesingle s chain and also
accepted a block the corrected node rejected. It tests neither
deployment signalling nor miner adoption, reorganisation policy, mainnet
history or all transaction shapes.

\paragraph{Reserved shapes and boundary
fixtures}\label{reserved-shapes-and-boundary-fixtures}

The preceding combined image still assigned witness version 2 to its
flat-policy mock, although BIP 360 proposes that shape for P2MR with
different validation semantics {[}Beast et al. 2026{]}. The
reserved-version-2 image moves only the mock to experimental version 7.
Tickets remain version 3, direct PQ keys remain version 4 and version 2
is left uninterpreted. This removes the mock\textquotesingle s use of
BIP 360\textquotesingle s proposed output shape; it does not implement
or activate BIP 360. A version-2 output remains spendable without a
signature under the tested unknown-version rules, so no wallet should
fund it expecting P2MR protection.

On the follow-up chain, unsigned version-7, -3, -4 and -2 spends
confirmed before the experimental activation at height 104. Those
outputs cannot be advertised as protected before their respective
verifiers activate. At height 105 unsigned versions 7, 3 and 4 were
rejected under their respective new rules, while an unsigned version-2
spend still confirmed as a negative control. Signed version-7
flat-policy and version-4 direct-PQ spends confirmed. At 120, ordinary
P2WPKH payments to a disabled curve-only version-7 policy, a version-3
ticket or an uninterpreted version-2 output were rejected. A direct
version-4 migration and onward PQ spend confirmed; the wrong-key
version-4 destination was still admitted. Ordinary legacy spending
failed at 125. The same image also passed the adapted enrolled-recovery
fixture with post-cutoff redemption at 126 and onward spending at 127.
Recovery paid to a revealed PQ-only version-7 flat policy, while
ordinary migration paid to direct version 4.

The synthetic chain funded version-3, -4 and -7 outputs before height
105. Their old-rule unsigned spending route was available at 104 but not
under the new validation at 105. A real soft fork using previously
uninterpreted witness versions must inventory outputs already funded
under those versions and specify how they are treated. An owner who did
not commit to the newly required witness might lose access if the rule
applies retroactively; exempting earlier outputs would retain their old
anyone-can-spend semantics and needs its own analysis. This study has no
independently reproduced, decision-height census of those mainnet output
types. Version 2 is deliberately left under its old unknown-version rule
in this image, so an unsigned version-2 spend remains valid after height
105 and cannot be counted as PQ-protected.

An exploratory check of a third-party UTXO histogram at block 975,019
found one already funded version-3 output with a 32-byte program holding
20,000 satoshis; that dated file listed no version-2, -4 or -7 outputs
with 32-byte programs {[}duncan0k 2026c{]}. The downloaded file matched
the publisher\textquotesingle s SHA-256 manifest, but we did not rerun
the scanner or inspect the output\textquotesingle s later history. The
one version-3 output demonstrates that the proposed experimental ticket
shape was not empty in that snapshot. It supplies neither a current
count nor evidence that its holder could satisfy the new ticket rule. An
activation review must repeat this inventory at its own decision height.

A separate preregistered candidate-block probe found an avoidable
overmatch in the same image. Its ticket predicate names only a 32-byte
version-3 program, but its recovery dispatcher routes \emph{every}
native version-3 program of length 2--40 through ticket recovery. A
version-3 20-byte output funded at height 102 could be spent unsigned at
height 104. From the same height-104 parent, unmodified Core 29.0
accepted an unsigned spend in a height-105 block; the upgraded image
rejected that exact block with \texttt{bad-pq-recovery-inactive} and
left its tip unchanged. Rejecting an old-valid block can be intentional
in a soft fork, but this rejection falls outside the declared 32-byte
ticket shape and may remove the prior spend route from other version-3
outputs. The same dated publisher histogram lists one version-3 20-byte
output with zero satoshis at block 975,019 {[}duncan0k 2026c{]}. It
supplies no decision-height count or proof of owner lockout. The
dispatcher needs an exact-shape rule and fresh boundary checks before
this image can be treated as a faithful ticket prototype.

The corrected image restricts the recovery dispatcher to the exact
version-3 32-byte ticket predicate. On a shared height-104 parent,
unmodified Core mined an unsigned version-3 20-byte spend at height 105
and the corrected image accepted that exact block to the same tip. An
unsigned 32-byte ticket spend still failed under the ticket rules. A
separate exact-block fixture funded a version-3 32-byte output before
activation. From a shared height-104 parent, unmodified Core accepted
its unsigned spend in a height-105 block, while the corrected image
rejected that same block with \texttt{bad-pq-recovery-inactive} and
retained its old tip. This is the intended restriction on the ticket
shape, but an output funded under the old unknown-version rule loses
that unsigned route at activation. The corrected image also passed the
stage and adapted recovery fixtures, both old-node and fresh same-image
replays of their 124- and 127-block chains and the selected split, Phase
A, block-validation and local reorganisation controls. The exact-shape
variant preserves the tested old-valid 20-byte spend and restricts the
32-byte ticket shape.

A separately declared admission control tested split legacy payments
with one direct-PQ output and one version-2, version-3 or Taproot
output. All three were rejected by the all-destinations rule; a payment
with two direct-PQ outputs passed. In a mixed-input control, an invalid
full-size PQ signature with an ineligible Taproot destination failed the
destination test before PQ verification. Changing the destination to
direct PQ reached and failed the signature check. These finite controls
show the exercised shape and rejection order.

Direct candidate-block controls repeated selected cases at height 120. A
split direct-PQ and reserved-version-2 migration and the mixed-input
transaction with an ineligible destination failed for the destination
rule. With an eligible destination, the mixed-input candidate instead
failed for its invalid PQ signature. Each rejected block left the
height-119 tip unchanged; a valid two-direct-PQ-output migration
confirmed. The selected admission and block results agree for those
shapes and rejection order.

A further preregistered height-120 fixture tested the breadth of the
Phase A-like restriction. The node rejected a native P2WPKH input paying
to P2WPKH under its migration-only rule. It then admitted and confirmed
a version-4 PQ input paying to P2WPKH, while the same
block\textquotesingle s coinbase also paid to P2WPKH. The saved block
hash and both new outpoints establish a counterexample to treating this
prototype as a ban on all newly created curve-dependent outputs. The
result covers those two routes and one legacy script class under the
experimental image.

Unmodified Core 29.0 replayed the 124-block stage and 127-block recovery
chains to their exact tips. On a height-105 fork it accepted an unsigned
version-7 spend block that the new node rejected. Fresh nodes using the
new image also replayed both accepted archives to their recorded tips;
that repeats one implementation. The result is a narrower
output-namespace and sampled activation check.

One additional local reorganisation check replayed the 124-block stage
chain on a fresh upgraded node, invalidated its height-105 activation
block and observed the tip return to height 104. The node rejected an
old-valid unsigned version-7 candidate at the new candidate height 105
without changing its tip. Reconsidering the original activation block
restored the exact height-124 tip. This checks the chosen rule at one
branch boundary. It estimates no reorganisation probability and supplies
no signalling, finality or multi-implementation evidence.

Further fixtures on the narrowed image moved an unchanged transaction
across each deadline. A recovery ticket first confirmed at the last
eligible height, 119, was reorganised out and reconfirmed at 120. Its
previously valid recovery transaction then failed admission and
candidate-block validation at 126 with
\texttt{bad-pq-recovery-ticket-height}; the target and ticket remained
unspent. A P2WPKH migration first confirmed at 124 was reorganised out
and rejected at candidate height 125 with
\texttt{bad-pq-stage-legacy-frozen}. The legacy input remained unspent.
These one-block examples show that confirmation on the final eligible
block does not preserve eligibility on a replacement chain. They
establish no reorganisation distribution or universally safe
confirmation depth.

A separate activation-boundary fixture queued an unsigned version-3
32-byte spend while candidate height 104 still permitted it. The
transaction remained in the mempool after an empty block advanced the
node to candidate height 105. In that state, \texttt{getblocktemplate}
failed with \texttt{bad-pq-recovery-inactive} instead of omitting the
invalid transaction. A fresh node on the same accepted prefix rejected
the raw transaction on admission and produced an empty valid template;
an explicit empty block also crossed the boundary on the original node.
After a reorganisation below activation, the queued transaction remained
in the pool and confirmed at height 104. The stale-pool
\texttt{testmempoolaccept} response was \texttt{txn-already-in-mempool},
not a fresh validity verdict. This is a mempool/template fault of the
experimental image, not evidence that every miner would stop producing
blocks. No tripwire-triggered version of this test was run because that
image has only fixed-height rules.

Two further fixtures tested a wallet policy requiring the ticket or
migration to confirm at least two blocks before its cutoff. In the
original narrowed image, a ticket at height 118 and a migration at 123
remained in common ancestry after a one-block reorganisation of the last
eligible block. The unchanged ticket still supported recovery at 126 and
the migrated output remained on the accepted chain. A two-block
reorganisation removed the earlier transactions. Reconfirming the
identical ticket bytes at 120 made recovery fail with
\texttt{bad-pq-recovery-ticket-height}, while the identical migration
bytes failed at candidate height 125 with
\texttt{bad-pq-stage-legacy-frozen}. Fresh-node replays also reproduced
the earlier last-height failures. For a cutoff at height \(B\), a
transaction confirmed at or before \(B-k\) remains before the cutoff
only if a reorganisation removes fewer than \(k\) blocks of its
confirming history and the transaction is not otherwise displaced. This
is a conditional margin rule. No finite \(k\) guarantees access against
an arbitrary deeper reorganisation, and neither fixture estimates the
frequency of such a branch.

The mempool-repair image filters queued transactions against next-height
consensus rules after an ordinary regtest tip change. The old image
reproduced the stale-entry template failure with the retained raw
transaction. On the repaired image that transaction left the mempool at
candidate height 105, and direct candidate-block validation still
rejected it. A fresh \texttt{getblocktemplate} response at the same
boundary included one independently signed valid transaction and
excluded the invalid one; the valid transaction confirmed. After a
reorganisation below the boundary, the old raw transaction was admitted
again and confirmed at height 104. These tests show a functioning
template in the selected state without weakening the post-activation
consensus check. The patch rechecks the whole mempool on each tested tip
change. Its cost for a large pool, behaviour under more complex
reorganisation and miner implementations beyond this image remain
unmeasured. The mempool repair and deadline policy were tested
separately from the signature and enrolment candidates.

The composed regtest image combines the narrowed stage/recovery
comparator, the signature-message repair and the mempool revalidation
change. The three pinned patches applied without fuzz. The composed node
rejected the saved cross-leaf transaction and the same old-message
hybrid spend in both admission and candidate-block validation. Fresh
OP\_7 and OP\_4 signatures under the new message, together with a valid
P2WPKH transaction, appeared in a non-empty height-105 template and
confirmed. The queued old-valid version-3 spend was evicted after the
height-104 tip change, rejected at candidate 105, then readmitted and
confirmed at height 104 after a reorganisation. Separately prepared
old-message OP\_7 and OP\_4 spends confirmed on the earlier image but
failed under the composed image after activation. These controls show
that the two technical repairs coexist for the tested transactions. They
also expose an old-signature compatibility problem that any real
activation must resolve. The composed image excludes the insufficient
enrolment-close candidate, backup-control rules, P2MR semantics and a
full S4/S5 transition. Its accepted height-104 PQ-shaped spends are
pre-activation unknown-version spends, not evidence of PQ verification
at that height.

A fixed-seed differential probe added 64 transaction-admission cases
before the experimental activation and 64 after it. Before activation,
41 cases were admitted by the patched node but rejected by unmodified
Core under the latter\textquotesingle s non-mandatory policy
discouraging unknown witness versions. This defeats an admission-parity
expectation, not a consensus-validity claim. In four sampled exact
blocks at height 104 both nodes accepted the old Core block. At height
105 the upgraded node rejected three old-valid experimental witness
shapes and accepted a reserved version-2 shape, as its chosen rules
prescribe. A separately replayed PQ-signed height-105 block was accepted
by both nodes at the same tip. None of the random post-activation
admission candidates was allowed by either node, so the admission
implication was vacuous in that sample; the accepted block supplies a
non-vacuous, still finite check. These comparisons do not establish
old/new consensus agreement for arbitrary scripts or blocks.

For the initial reserved-version-2 image, the stage, adapted recovery,
old-node and same-image replays, negative admission and block controls,
Phase A counterexample, activation reorganisation and dated namespace
calculation were rerun from a disposable copy against that same locally
built image. This establishes repeatability of the selected fixture
outcomes on that binary.

\subsubsection{G.3.3 Recovery image
lineage}\label{g.3.3-recovery-image-lineage}

The original recovery, backup and in-place-control images in this
section layer their rules on the first stage patch. They retain its
pre-activation version-2 rejection. The earlier corrected direct-key
comparator in Section 8.2.1 did not include recovery and assigned
\texttt{OP\_3\ \textless{}32\ bytes\textgreater{}} to a PQ key,
colliding with the ticket\textquotesingle s use of that shape. Appendix
G.3.1 reports a later one-image comparator that resolves this specific
collision for stage and pre-enrolled legacy recovery and passes sampled
pre-activation checks. Appendix G.3.2 reports a further image that also
removes the mock flat policy from BIP 360\textquotesingle s proposed
version-2 output shape, while leaving version 2 unimplemented. The
backup and in-place-control images remain separate and inherit the
original fault. The in-place-control patch also height-gates its
experimental version-5 and version-6 paths before activation, for which
no old/new block-validity comparison was run. The recovery results in
Section 8.3 are from the original recovery image unless the one-image
comparator is named explicitly; matching post-activation outcomes do not
turn the separate backup and control rules into a composed Bitcoin
upgrade.

\subsubsection{G.3.4 In-place backup control and race
fixtures}\label{g.3.4-in-place-backup-control-and-race-fixtures}

The rollover in Section 8.3.2 retires the old backup by spending the
protected output. The test here used a different consensus rule that
keeps the protected output intact while replacing a unique control
output. A newly funded opt-in output pairs a version-6 target at output
index zero with a version-5 control at index one of the same funding
transaction. Both commit to the target policy and initial backup public
key. A rotation transaction spends the current control, creates one
successor control for a distinct backup key and leaves the target
unspent. The main PQ key authorises the update. The hybrid policy also
requires its existing P-521 co-signer. The transaction pays its fee from
the control value.

Recovery after height 125 consumes both the original target and the
then-current control. For the initial control, the node requires the
matching funding outpoint. For the one replacement supported by the
prototype, the node checks that the control is the output of a canonical
rotation of the initial control. The old control is unavailable once a
rotation spends it on the accepted chain. A lookalike output with
identical script and value but a different parent transaction fails the
lineage check. The backup signs the recovery transaction, the hybrid
co-signer retains its approval role and the destination must keep the
target policy class. This is a new, regtest-only rule for outputs
created under the opt-in format. An ordinary P2MR output cannot acquire
such a control without a change in its commitment and validation rules.

The Tamarin model represents each control as a linear ledger fact. It
checks that the main authority approved a rotation, that only one
successor can consume the current control and that a prior control
cannot redeem the target on a history containing its confirmed
replacement. Successor recovery requires the replacement key and
matching control. Both PQ-only and hybrid owners have honest traces in
which the old backup is compromised, the control rotates, the main key
is subsequently lost and a fresh recovery succeeds. Seventeen lemmas
verified in Tamarin 1.12.0, comprising twelve all-traces and five
reachability properties with no wellformedness warning. One added lemma
explicitly gives the adversary the old backup secret before rotation and
proves that the spent old control cannot redeem the target afterward on
the same history. A matching trace permits old-key redemption while that
control remains live. The symbolic proof covers a canonical, one-step
history with ideal signatures and commitments. An additional lemma
requires the protected output to remain unspent at a rotation, matching
the target-liveness check added to the node, described below.

The Docker test used two target outputs of 1,000,000 satoshis, one
PQ-only and one hybrid. Each rotation confirmed with a 10,000-satoshi
fee from its 1,000,000-satoshi control, leaving a 990,000-satoshi
successor. Before rotation, the same signed old-key recovery candidate
passed admission for height 125 without being broadcast. After
confirmation, that candidate failed because it tried to spend the
consumed old control. The target\textquotesingle s outpoint, value and
script were unchanged. A retained old-backup signer could sign a new
recovery attempt, but its signature failed against the successor
control. An independently funded output with exactly the
successor\textquotesingle s script and value was rejected as a
replacement control. On the tested accepted chain, the replacement
backup spent the original target after the fixture removed the main
signing file and selected a fresh destination. A competing history
restored the old control and allowed the old backup to redeem. Hybrid
recovery without curve approval or with a weaker destination was
rejected. A second validator replayed all 130 accepted blocks and
observed the resulting spends.

A reorganisation can reverse that outcome. Each confirmed rotation block
was invalidated on a fresh replay node. The original control reappeared,
and the previously signed old-key recovery confirmed in an alternative
block at the same height. Invalidating that alternative and
reconsidering the rotation restored the replacement control and the
original unspent target. The test demonstrates revocation relative to
the \textbf{accepted chain history}. A first confirmation gives the
owner evidence that the new key controls recovery on that branch. It
gives no guarantee that the old key will remain revoked across a
reorganisation. The wallet should track the rotation outpoint and its
confirmation depth, retain the main key until it has a chosen
confirmation margin and warn while a competing old-key recovery remains
possible. No fixed number of confirmations removes reorganisation risk,
and this experiment does not estimate that risk or the outcome of a
fee-bidding race.

The first regtest patch had two implementation problems. First, the node
accepted a rotation after the protected output had already been spent
through its normal path. The control then paid a fee to create a
recovery entitlement with no target. A target-UTXO liveness check was
added and rejection with that spent target was then observed. Second,
the initial liveness check gave different answers in mempool admission
and candidate-block validation because admission had not loaded the
paired target before switching its UTXO view to a dummy backend.
Admission was changed to fetch that target while the backend was
available. The repaired node then completed both
policies\textquotesingle{} migration, rotation and post-cutoff recovery
fixtures, with 22 expected block rejections and 8 confirmed fixture
transfers. These findings concern access and consistent consensus
enforcement. A control-value problem remained. If the target is spent
normally after a valid control rotation, the successor control remains
unspent but cannot be spent alone under the prototype. In the fixture,
990,000 satoshis remained in that output. The node also admitted a
control rotation while a normal target spend was pending in its mempool,
although the order of block inclusion determines which operation remains
useful. The liveness check handles a target already spent on chain; it
does not supply a release path for a control after a later normal spend.
Any deployable design needs a rule for reclaiming the control or a rule
that couples ordinary target spending to its control. Both would require
new consensus and wallet tests. The present prototype leaves this case
unresolved.

The prototype supports one rotation per opt-in original outpoint. It
imposes a separate control UTXO and a registration fee, and recovery
spends two inputs. Unlimited renewal would require a more general
lineage rule or an authenticated state mechanism and new tests for its
storage and validation cost. A compromised old key and ticket opening
can still race the owner before the rotation confirms. The owner must
have the main authority, plus the hybrid co-signer where applicable, to
rotate at all.

That race was tested on a fresh regtest chain using the same
in-place-control image. At candidate height 125, the
owner\textquotesingle s rotation and the compromised old
backup\textquotesingle s recovery each passed admission against an empty
mempool because both referenced the live original control. An explicit
candidate block containing both transactions failed with
\texttt{bad-txns-inputs-missingorspent} in either order. The height-124
tip remained unchanged. Consensus therefore permits either conflicting
single transaction, but cannot include both. An equal-fee second
submission was refused by this node\textquotesingle s mempool
replacement policy; the first submitted transaction confirmed when
mined. In one simultaneous local-RPC sample the old recovery won. When
the second transaction instead paid a 110,000-satoshi fee, it replaced
the first in either direction under this Core 29.0 policy.

After a rotation confirmed, the old exact recovery lacked its spent
control input, and an old-backup signature against the successor control
failed its authorisation check in admission and candidate-block
validation. The replacement backup recovered the still-unspent
1,000,000-satoshi target at 126, paying to an owner output of 1,980,000
satoshis after combining it with the 990,000-satoshi successor control
and a 10,000-satoshi fee. On the separate old-recovery branch, the
owner\textquotesingle s later rotation was impossible because the
original control had been spent, and the attacker spent the recovered
output onward. Fee replacement is local relay policy, while the block
result follows the confirmed UTXO conflict. A reorganisation can restore
either earlier control state. A wallet cannot rely on revocation until
its rotation is on the accepted chain with a chosen confirmation margin,
and no fixed margin removes all branch risk.

\subsubsection{G.3.5 Timelock and channel-like
surrogate}\label{g.3.5-timelock-and-channel-like-surrogate}

The current stage patch freezes native P2WPKH only, so it cannot test a
P2WSH timelock or channel exit. Two separately labelled regtest
surrogates were built for that question. A strict rule rejects every
native P2WSH spend from candidate height 125. A grace rule instead
permits outputs confirmed before 125 to spend through candidate height
134 and ends that exception at 135. In the fixture, CLTV and CSV P2WSH
outputs confirmed at 123 could not spend at 125 and matured at 127. A
hand-built two-of-two funding output produced a commitment confirmed at
124; its CSV-delayed sweep matured at 128 {[}Todd 2014; Friedenbach et
al. 2015; BtcDrak et al. 2015{]}. The baseline image confirmed the
mature spends. The strict surrogate rejected both timelocked spends and
the delayed sweep in admission and candidate-block validation. The grace
surrogate confirmed them, rejected a P2WSH output created at the cutoff
and rejected an older spare output once grace ended. This is a
counterexample to the strict \emph{candidate} rule\textquotesingle s
continued-access claim. The grace variant retains classical signing for
pre-cutoff P2WSH outputs during its window, so its passing fixtures do
not make it a safe exemption. No Lightning node, HTLC, revocation,
watchtower or fee-bump path was exercised.

\subsubsection{G.3.6 Verifier, invalid-witness and ticket
controls}\label{g.3.6-verifier-invalid-witness-and-ticket-controls}

A P-521 verification fixture on the narrowed image found that both a
valid \texttt{(r,s)} ECDSA signature and its \texttt{(r,n-s)}
transformation passed admission and candidate-block validation on
separate height-105 forks of the same input. The original happened to be
high-S and the transformed signature low-S. The two witnesses preserved
\texttt{txid} but changed \texttt{wtxid}; the patch has no explicit
low-S rule. Five malformed DER or range controls failed in both paths.
Three selected Wycheproof P-521 cases and two selected NIST SLH-DSA
cases also failed when transplanted into transaction witnesses {[}C2SP
Wycheproof 2026; NIST ACVP 2026{]}, but the source
vectors\textquotesingle{} messages could not be passed through the
transaction-derived digest, and the NIST cases carried contexts this
patch does not support. Only the invalid zero-value P-521 and
wrong-length SLH-DSA outcomes are independent of that mismatch. Twelve
signatures made by the fixture signer on the same message used twelve
different ECDSA \texttt{r} values. That observation is consistent with
random nonce generation but neither measures bias nor establishes nonce
security. A production proposal must choose its accepted encoding and
malleability rule, then publish conformance vectors for the exact
consensus message and verifier.

In the earlier corrected regtest comparator, the new PQ verifier runs
inside \texttt{CheckTxInputs}, before Core\textquotesingle s ordinary
script-check stage. That patch checked whether a legacy
migration\textquotesingle s destinations had the required form only
after its input loop, which could already have performed PQ verification
on another input. The latest reserved-version-2 comparator moves this
destination-shape check ahead of its PQ verifier. Its mixed-input
control rejects an ineligible Taproot destination before an invalid
full-size PQ signature, while an eligible destination reaches the
signature check (Appendix G.3.2). This establishes the exercised
rejection order, not a timing gain. The experimental code still has no
PQ signature-verification cache or specified per-block verification-work
charge, and it can verify a PQ input before a later ordinary-script
failure. The saved invalid-witness pilots do not quantify adversarial
throughput or establish that this order is safe under sustained load.

A bounded admission fixture made the ordering observable on the
public-key comparator at candidate height 120. Each of two transactions
per width carried 1, 8, 24 or 48 valid PQ-input signatures, one P2WPKH
input with an empty witness and a Taproot destination. The node rejected
the full-witness cases at the late
\texttt{bad-pq-stage-legacy-migration-only} check. Controls with an
extra item in the first PQ witness failed earlier at
\texttt{bad-pq-qualified-witness}. For two-call batches, container CPU
was 2.176 ms on the early path versus 3.377 ms on the late path at width
one, and 16.196 versus 33.728 ms at width 48. A fresh run of the same
fixture exited successfully and repeated the reject classes and CPU
ordering at all four widths; at width 48 the early and late batches used
16.385 and 31.762 ms. The legacy input was also unsigned, so neither
class was a valid migration transaction. The late case needed valid
signatures for funded PQ inputs and transmitted large witnesses; its
cost to an adversary and any amplification were not measured. These CPU
deltas include shell, RPC and parsing work and have only two calls per
cell in each run. The result confirms the exercised rejection order but
gives no isolated verifier cost or remote denial-of-service rate.

An isolated invalid-witness admission pilot used the experimental
direct-key output on one patched Bitcoin Core 29.0 regtest node. Each
witness class had 64 distinct inputs. Per-transaction host medians of
38.268, 38.118 and 37.843 ms for valid, full-length invalid-signature
and comparable-size invalid-shape witnesses were dominated by client and
container startup. The follow-up sent eight JSON-RPC batches of eight
independent one-transaction calls per class. Median container cgroup CPU
deltas per batch were 4.088, 4.045 and 2.521 ms in the same order. All
valid transactions were admitted and all invalid transactions rejected.
The CPU delta includes shell, RPC and daemon work; it is not isolated
verifier time. This network-isolated pilot measures neither sustained
attacker throughput nor peak memory, near-limit blocks or network relay.
It cannot establish a safe denial-of-service budget.

A further network-isolated admission fixture used the same direct-key
comparator with a two-CPU quota and 1 GiB container limit. In each of
two rounds, eight concurrent JSON-RPC batch clients submitted 128
full-size invalid-signature candidates and 128 similarly sized
candidates rejected by the witness-shape check. Class order was reversed
in the second round. All 512 invalid candidates were rejected for their
expected reasons, and a valid PQ candidate passed admission after each
round. The signature-invalid class used 311.971 and 318.484 ms of total
container CPU across the two rounds, compared with 290.121 and 280.106
ms for the shape-invalid class. Each class sent about 1.02 MB of raw
transaction data per round. The cumulative container memory peak was
128,118,784 bytes; it cannot be attributed to either class. The measured
CPU differences include client, RPC, parsing and daemon work. Two short
rounds on one patched node establish neither verifier cost in isolation
nor a remote attack rate, saturation point, sustained stability or
production denial-of-service amplification.

A later run on the narrowed image again rejected 512 invalid direct-RPC
candidates in two short rounds and admitted a valid control after each.
Its target-container CPU per JSON request-body byte ranged from 0.144723
to 0.159418 microseconds across the four class-round cells. That
denominator counts JSON bodies, not transport headers or the
attacker\textquotesingle s total work; the target cgroup includes helper
and RPC processes. It is a bounded CPU-per-byte observation, not the
relative cryptographic amplification factor defined for the earlier TLS
study {[}Sammo et al. 2026{]}. In separate P2P controls, one invalid
transaction from each fresh peer caused the node to disconnect and
discourage that peer; \texttt{listbanned} remained empty. A ten-shape
input and rejection-order matrix matched this
prototype\textquotesingle s expected admission reasons, but covers
neither every Bitcoin script nor all cheap-failure paths.

The same patch was built separately with address and undefined-behaviour
sanitizers. On that instrumented image, 64 fixed-seed direct-PQ witness
mutations produced 60 admission rejections and four RPC parse errors.
Eight negative candidate blocks were rejected without moving the tip,
and a known-valid PQ block was accepted. The saved node log contains no
sanitizer diagnostic.

The ticket rule has a separate state-growth surface. In a fresh
narrowed-image fixture, 11
\texttt{OP\_3\ \textless{}32\ bytes\textgreater{}} ticket-shaped outputs
were created without a victim-signed enrolment. Creation passed
admission and candidate-block validation because the
ticket\textquotesingle s opening is checked at recovery, not funding. A
one-output transaction weighed 616 units and paid 308 satoshis at the
selected 2 sat/vB fee; a ten-output transaction weighed 2,164 units and
paid 1,082 satoshis. The nine additional outputs added 172 weight units
and 86 satoshis each at that rate, matching same-length P2TR controls on
paired regtest forks. Each ticket also held 20,000 satoshis of value,
separate from the creation fee. All 11 remained unspent and visible
through \texttt{gettxout}. The fixture\textquotesingle s
\texttt{gettxoutsetinfo} timings include Docker and RPC startup, so they
do not isolate index or storage overhead. A random-program ticket, an
attacker-owned opening for an unrelated target and a false enrolment
signature were all rejected at redemption in admission and
candidate-block validation. These controls show that cheap creation does
not grant a valid claim under the tested rule, but they do not bound
UTXO growth, fee floors or sustained spam on the public network. A
ticket-reclaim rule must account for created but never valid openings.

To check whether the selected consensus fixtures detect obvious code
regressions, three separate mutated images were built. One flipped the
recovery-ticket height comparison, one removed a legacy destination
check and one removed an enrolment-authentication check. The fixed
fixture set killed all three chosen mutants. The height and destination
mutants changed admission verdicts and admitted candidate blocks that
the baseline rejected. The authentication mutant made the existing
wrong-signer admission control pass; that case did not receive a direct
candidate-block probe in the mutation run. Mutations of signature
parsing, witness-size budgets, old/new activation and mempool state
remain untested.

\subsubsection{G.3.7 Mixed-network and headers-only
fork}\label{g.3.7-mixed-network-and-headers-only-fork}

A connected mixed-network fixture made the disagreement between old-rule
and upgraded validators observable. One unmodified Core 29.0 miner and
two upgraded full nodes shared the exact height-104 parent. The old
miner produced an unsigned version-7 spend in block 105. Both upgraded
nodes received it over the internal peer network, rejected it with
\texttt{bad-pq-stage-witness}, retained the height-104 tip and
disconnected and discouraged the old peer; the old miner accepted its
own block. In one run the split persisted after the old miner abandoned
the block because the peers remained disconnected. A later run converged
after the old miner explicitly invalidated that block, the upgraded
nodes manually reconnected and the old miner mined a common-valid
replacement. The recorded roughly seven-second interval includes a
deliberate wait and these recovery actions. That fixture ran no light
client.

A separate follow-up used a genuine headers-only P2P client against the
saved split block and the same old and upgraded node images. The old
node accepted the height-105 block. Two upgraded full nodes rejected its
unchanged bytes with \texttt{bad-pq-stage-witness} and stayed at height
104. The client received 105 linked proof-of-work-valid headers from the
old node and 104 from an upgraded node, without requesting a block or
transaction body. It could check header linkage and regtest proof of
work but could not detect the invalid PQ spend from those headers. This
is a header-validation limit in the tested fork, not an observation of a
particular light wallet\textquotesingle s chain-selection rule or a
measured mainnet eclipse attack. A system that presents confirmations
from headers alone needs an explicit trust or full-node validation
assumption for a new signature rule.

\subsubsection{G.3.8 Synthetic privacy
fixture}\label{g.3.8-synthetic-privacy-fixture}

A separate synthetic regtest fixture funded five direct PQ outputs,
three under identical SLH-DSA public-key bytes and two under distinct
keys. Exact-byte matching produced three linked pairs among the
repeated-key outputs; it did not identify a common human owner. A
separate flat-policy output and a ticket exposed only commitment hashes
at funding. The ticket\textquotesingle s outpoint and PQ key became
linkable when a signed opening was supplied separately and checked
against its commitment, before either the target or ticket was spent.
Thus the hash-only ticket did not disclose that mapping by itself;
disclosure of the opening did.

\section{Appendix H. Glossary and
notation}\label{appendix-h.-glossary-and-notation}

The same word can denote a consensus-valid path, a wallet-held key or a
confirmed transaction. The distinctions below are used throughout the
analysis and prevent a coverage number from being read as proof of
access.

\begin{longtable}[]{@{}
  >{\raggedright\arraybackslash}p{(\linewidth - 2\tabcolsep) * \real{0.5000}}
  >{\raggedright\arraybackslash}p{(\linewidth - 2\tabcolsep) * \real{0.5000}}@{}}
\caption{Table H.1. Transition states and conditions.}\tabularnewline
\toprule\noalign{}
\begin{minipage}[b]{\linewidth}\raggedright
Term
\end{minipage} & \begin{minipage}[b]{\linewidth}\raggedright
Meaning in this report
\end{minipage} \\
\midrule\noalign{}
\endfirsthead
\toprule\noalign{}
\begin{minipage}[b]{\linewidth}\raggedright
Term
\end{minipage} & \begin{minipage}[b]{\linewidth}\raggedright
Meaning in this report
\end{minipage} \\
\midrule\noalign{}
\endhead
\bottomrule\noalign{}
\endlastfoot
S0 & Existing Bitcoin spending rules in scope, before an activated PQ
verifier. \\
S1 & A new output type has an activated, specified PQ verifier. \\
S2 & New and old spending paths coexist while wallets may move
outputs. \\
S3 & Curve-only leaves of the new type are disabled as complete leaves.
Waystone has one leaf type and plans no such step (Section 8.1.1). \\
S4 & Spending from specified legacy output classes is restricted under a
separately adopted rule. \\
S5 & No newly accepted spend path verifies an elliptic-curve signature;
historical validation still uses the rules of each old block. \\
E1 & Cryptographic and implementation review of the new verifier, signer
and work budget. \\
E2 & Key independence, disclosure, restoration and a surviving PQ
spending path for upgraded outputs. \\
E3 & Evidence and an activation decision for disabling a curve-only leaf
independently of voluntary tripwire disclosure. \\
E4 & Authorisation threshold and owner access after the leaf rule
changes. \\
E5 & Explicit treatment of legacy outputs and evidence of claimant
entitlement. \\
E6 & Separate BTC-value and output-count measurements of first movement,
costed onward-spend capacity, unresolved classifications and current
exposure. \\
E7 & Curve-free access, or an explicitly recorded loss of access, for
every outstanding class affected by final curve retirement. \\
\end{longtable}

E1--E7 are proposed tests, not consensus flags or reported success
states. The finer E2a--E2d labels in Table 2 separate reuse, cross-leaf
key sharing, wallet restoration and public derivation. States S3 and S4
affect different output populations. A both-required hybrid may survive
S3 while still requiring a curve signature, which is why S5 has its own
condition.

\begin{longtable}[]{@{}
  >{\raggedright\arraybackslash}p{(\linewidth - 2\tabcolsep) * \real{0.5000}}
  >{\raggedright\arraybackslash}p{(\linewidth - 2\tabcolsep) * \real{0.5000}}@{}}
\caption{Table H.2. Model and ledger notation.}\tabularnewline
\toprule\noalign{}
\begin{minipage}[b]{\linewidth}\raggedright
Term
\end{minipage} & \begin{minipage}[b]{\linewidth}\raggedright
Meaning in this report
\end{minipage} \\
\midrule\noalign{}
\endfirsthead
\toprule\noalign{}
\begin{minipage}[b]{\linewidth}\raggedright
Term
\end{minipage} & \begin{minipage}[b]{\linewidth}\raggedright
Meaning in this report
\end{minipage} \\
\midrule\noalign{}
\endhead
\bottomrule\noalign{}
\endlastfoot
C1 & One curve-only leaf and an independent PQ-only leaf in the two-leaf
model. \\
C2 & A curve-only leaf and a hybrid leaf sharing the same curve key. \\
C3 & A curve-only leaf and a hybrid leaf using separate curve keys,
subject to the derivation-independence assumption. \\
C4 & Only a curve-only leaf. \\
C5 & Only a hybrid leaf whose curve check is disabled at opcode level in
the comparator model. \\
S, K, Q & P-521, secp256k1 and the PQ signer family in the finite
leaf-language analysis. This S is a signer symbol, not a state label. \\
V₀, N₀ & Face value and count of the original outputs at the cohort
height (Section 4). \\
Vₘ(t), Nₘ(t) & Value and count of original outputs moved to a qualifying
destination by day t, each counted once. \\
α, β & Illustrative thresholds on the moved value fraction and the moved
count fraction, for example the 80/60 pair. \\
Original cohort & UTXOs fixed at the chosen snapshot height and used as
the denominator for historical movement. \\
Active cohort & The stipulated subset whose owners may act within the
simulation. Its size is an assumption. \\
Qualifying movement & A first spend of an original output into a
destination that satisfies a stated classifier. A script-shape
classifier alone cannot establish private-key possession. \\
Current exposure & The outstanding UTXOs whose presently accepted paths
depend on a curve key, under a stated classification method. This
differs from historical movement. \\
Candidate height & The height at which a proposed transaction or block
would next be evaluated on the node\textquotesingle s current tip. \\
\texttt{txid} and \texttt{wtxid} & Transaction identifiers without and
with witness data, respectively, under SegWit serialisation {[}Lombrozo
et al. 2015{]}. \\
Prepared recovery & A claimant has registered independent evidence
before an old signing key is assumed forgeable. Registration timing and
exclusive control remain assumptions to test. \\
Typed key & A public key whose prefix byte selects its signature scheme
or an explicit hybrid, as Waystone proposes. The typed rule of Section
8.1.1 is this paper\textquotesingle s hypothetical restriction under
which a check against a curve-only key type cannot succeed.
Waystone\textquotesingle s authors do not propose it. \\
Tripwire & A proposed on-chain signal intended to make future curve-leaf
disabling expected. It need not reveal a break held privately by an
adversary. The 17 December revision drops it {[}Wuille 2026c{]}. \\
Waystone & The revision of the December design posted by its authors on
17 December 2026, with one leaf type and typed keys {[}Wuille
2026c{]}. \\
\end{longtable}

`Spendability' in Sections 5--6 means the existence of an authorised
symbolic path when its required keys are available. It does not mean a
wallet can restore that path, pay its fee or confirm it before a
deadline. `Recovery' in Section 8.3 means a transaction admitted by a
specified experimental exception on an accepted regtest chain. It does
not establish legal ownership or a route for every legacy output. `Safe'
is used only with a named failure set and a stated property; no finite
test suite proves the absence of all security flaws.

\section{Appendix I. Load-bearing symbolic
statements}\label{appendix-i.-load-bearing-symbolic-statements}

The public lemma catalogue linked from Appendix B lists names and
retained proof verdicts. This appendix gives the formulas that carry the
paper\textquotesingle s central authorisation and S5 claims, with line
breaks changed for readability. In these theories, \texttt{Created(i,C)}
records a modelled output configuration, \texttt{Auth(i,d)} an
owner\textquotesingle s authorisation event and \texttt{Spend(i,d)} an
accepted symbolic spend to destination \texttt{d}. \texttt{UseHYB} and
\texttt{UseECC} record an honest broadcast through the respective leaf;
\texttt{BrokenECKey(e)} and \texttt{BrokenPQ()} record adversary
capabilities. \texttt{DisableEC()} changes the model\textquotesingle s
accepted curve-only leaf. \texttt{UsesE(i,e)} and \texttt{UsesQ(i,q)}
bind an output to its curve and PQ keys, and \texttt{BrokenPQKey(q)}
records the break of one PQ key. In the S5 theory, \texttt{Created}
carries ten fields. The first seven mark which of the leaves S, K, S+K,
Q, S+Q, K+Q and S+K+Q the output installs, and the last three mark
whether the owner can sign with the S, K and Q credentials.
\texttt{Accept(i,d,l,p)} records an accepted spend through leaf
\texttt{l} in phase \texttt{p}, \texttt{Authorised(i,d)} the
owner\textquotesingle s authorisation and \texttt{Failed(i,f)} the
compromise of the family-\texttt{f} key. A Tamarin \texttt{exists-trace}
verdict constructs one execution under the rules. An \texttt{all-traces}
verdict quantifies over executions of that theory; neither quantifies
over Bitcoin implementations.

The shared-key attack is represented by the derivative lemma
\path{C2_shared_key_attack_after_hybrid_broadcast} in
\texttt{temporal\_auth.spthy}. It asks for an accepted spend of a C2
output without prior authorisation of that destination, following the
owner\textquotesingle s hybrid broadcast and a break of that
output\textquotesingle s curve key. The formula excludes an honest
curve-leaf broadcast, a PQ break and curve-key reuse across outputs. The
recorded run verified this existence trace in 17 proof steps.

\begin{Shaded}
\begin{Highlighting}[]
\NormalTok{  "Ex id d e \#c \#u \#b \#s. Created(id, \textquotesingle{}C2\textquotesingle{})@c \&}
\NormalTok{     UsesE(id,e)@c \& UseHYB(id)@u \& u \textless{} s \&}
\NormalTok{     BrokenECKey(e)@b \& b \textless{} s \& Spend(id,d)@s \&}
\NormalTok{     not (Ex \#a. Auth(id,d)@a) \&}
\NormalTok{     not (Ex \#v. UseECC(id)@v) \&}
\NormalTok{     not (Ex \#q. BrokenPQ()@q) \&}
\NormalTok{     (All id2 e2 \#x \#y. UsesE(id,e2)@x \&}
\NormalTok{         UsesE(id2,e2)@y ==\textgreater{} id2 = id)"}
\end{Highlighting}
\end{Shaded}

The corresponding C3 condition makes the two curve secrets independent
in the model. It excludes any honest curve-leaf broadcast, a PQ break
and reuse of this output\textquotesingle s curve key in another output.
The verified all-traces statement requires an owner-authorisation event
strictly before each accepted spend under those premises. It does not
state that distinct \emph{public-key bytes} imply independent secrets in
an HD wallet.

\begin{Shaded}
\begin{Highlighting}[]
\NormalTok{lemma C3\_hybrid\_spend\_safe\_prior:}
\NormalTok{  "All id d \#c \#s. Created(id, \textquotesingle{}C3\textquotesingle{})@c \&}
\NormalTok{     Spend(id, d)@s \&}
\NormalTok{     not (Ex \#u. UseECC(id)@u) \&}
\NormalTok{     not (Ex \#b. BrokenPQ()@b) \&}
\NormalTok{     (All id2 e \#x \#y. UsesE(id, e)@x \&}
\NormalTok{         UsesE(id2, e)@y ==\textgreater{} id2 = id)}
\NormalTok{   ==\textgreater{} (Ex \#a. Auth(id, d)@a \& a \textless{} s)"}
\end{Highlighting}
\end{Shaded}

After a modelled disable event, the ordered keyed C2 derivative requires
either prior authorisation or compromise of both this
output\textquotesingle s curve and PQ keys before an accepted spend. The
C3 derivative has the same conclusion with C3 creation. Their recorded
proof step counts are 507 and 508. The other two ordered checks took 27
steps for C3 and 59 for C1. The C2, C1 and post-disable checks were
added after the first C3 run, with expectations recorded before their
own executions. These two statements do not encode how a Bitcoin node
reaches the disable height, whether a real wallet retains the keys or
whether a spend confirms.

\begin{Shaded}
\begin{Highlighting}[]
\NormalTok{lemma C2\_after\_disable\_keyed\_prior:}
\NormalTok{  "All id d \#c \#s \#t. Created(id, \textquotesingle{}C2\textquotesingle{})@c \&}
\NormalTok{     Spend(id,d)@s \& DisableEC()@t \& t \textless{} s ==\textgreater{}}
\NormalTok{       (Ex \#a. Auth(id,d)@a \& a \textless{} s)}
\NormalTok{     | (Ex e q \#u \#v \#b1 \#b2.}
\NormalTok{          UsesE(id,e)@u \& UsesQ(id,q)@v \&}
\NormalTok{          BrokenECKey(e)@b1 \& BrokenPQKey(q)@b2 \&}
\NormalTok{          b1 \textless{} s \& b2 \textless{} s)"}
\end{Highlighting}
\end{Shaded}

The S5 theory models retirement of all curve-signature checks as a
separate phase. Its hybrid-only formula has \texttt{F} as the
conclusion, meaning no accepted spend of that encoded policy may occur
after the phase change. The PQ-only control supplies an honest reachable
spend. The first lemma holds by construction in 4 proof steps, because
only the Q-only leaf has an acceptance rule in this phase. The second
confirms that the Q-only rule can fire. Neither proves that the holder
of any live Bitcoin output has the corresponding PQ key.

\begin{Shaded}
\begin{Highlighting}[]
\NormalTok{lemma hybrid\_only\_has\_no\_full\_pq\_spend: all{-}traces}
\NormalTok{  "All i d l \#c \#s.}
\NormalTok{     Created(i,\textless{}\textquotesingle{}no\textquotesingle{},\textquotesingle{}no\textquotesingle{},\textquotesingle{}no\textquotesingle{},\textquotesingle{}no\textquotesingle{},\textquotesingle{}yes\textquotesingle{},}
\NormalTok{                \textquotesingle{}no\textquotesingle{},\textquotesingle{}no\textquotesingle{},\textquotesingle{}yes\textquotesingle{},\textquotesingle{}yes\textquotesingle{},\textquotesingle{}yes\textquotesingle{}\textgreater{})@c \&}
\NormalTok{     Accept(i,d,l,\textquotesingle{}all\_curve\_checks\_retired\textquotesingle{})@s ==\textgreater{} F"}

\NormalTok{lemma pq\_only\_honest\_spend: exists{-}trace}
\NormalTok{  "Ex i d \#c \#s.}
\NormalTok{     Created(i,\textless{}\textquotesingle{}no\textquotesingle{},\textquotesingle{}no\textquotesingle{},\textquotesingle{}no\textquotesingle{},\textquotesingle{}yes\textquotesingle{},\textquotesingle{}no\textquotesingle{},}
\NormalTok{                \textquotesingle{}no\textquotesingle{},\textquotesingle{}no\textquotesingle{},\textquotesingle{}no\textquotesingle{},\textquotesingle{}no\textquotesingle{},\textquotesingle{}yes\textquotesingle{}\textgreater{})@c \&}
\NormalTok{     Accept(i,d,\textquotesingle{}Q\textquotesingle{},\textquotesingle{}all\_curve\_checks\_retired\textquotesingle{})@s \&}
\NormalTok{     (Ex \#a. Authorised(i,d)@a \& a\textless{}s) \&}
\NormalTok{     not (Ex f \#b. Failed(i,f)@b)"}
\end{Highlighting}
\end{Shaded}

All five statements rely on the model\textquotesingle s ideal signature
and hash equations and the stated output-creation and failure rules. The
two-leaf model has no miners, fee market, witness bytes or Script
interpreter. The S5 policy model treats signer-family compromise
separately from the owner\textquotesingle s unavailability of a
credential. The HD-ancestor extension deliberately relaxes
C3\textquotesingle s independence premise for one disclosed ancestor but
does not implement BIP 32 inside Tamarin. The public lemma catalogue
linked from Appendix B indexes exact theory sources, hashes, proof logs
and unrecorded predecessor lemmas. Readers can inspect the rules and
restrictions in the pinned code snapshot, though the release does not
supply an independent human audit.

\section{References}\label{references}

\small\raggedright\setlength{\parskip}{3pt plus 1pt}

{[}Akshima et al. 2026{]} Akshima, Renas Bacho, Yu-Hsuan Huang, Eike
Kiltz, Aysan Nishaburi, Samin Nooripoor, Noah Tittelbach, Emiel Wiedijk.
\textquotesingle A Subexponential Time Algorithm for Elliptic Curve
Discrete Logarithm\textquotesingle. Cryptology ePrint Archive, Paper
2026/3187, received 3 December 2026.
\url{https://eprint.iacr.org/2026/3187}.

{[}Bitcoin Optech 2026{]} Bitcoin Optech. \textquotesingle Bitcoin
Optech Newsletter \#434\textquotesingle. 4 December 2026.
\url{https://bitcoinops.org/en/newsletters/2026/12/04/}.

{[}Kudinov 2026{]} Mikhail Kudinov. \textquotesingle SHRINCS: Shrunken
SPHINCS+ Security analysis\textquotesingle. Discussion draft, 18
November 2026. PDF pinned to SHRINCS/Security-Analysis commit
1507370cb408d53e527c4411de88079adf7f2972.
\url{https://github.com/SHRINCS/Security-Analysis/blob/1507370cb408d53e527c4411de88079adf7f2972/SHRINCS-Security-Analysis.pdf}.

{[}Lerner 2020{]} Sergio Demian Lerner. \textquotesingle A New Mystery
in Patoshi Timestamps\textquotesingle. Bitslog, 22 June 2020.
\url{https://bitslog.com/2020/06/22/a-new-mystery-in-patoshi-timestamps/}.

{[}adiabat 2026{]} adiabat. \textquotesingle Post Quantum Recovery
Framework\textquotesingle. Delving Bitcoin, 20 November 2026.
\url{https://delvingbitcoin.org/t/post-quantum-recovery-framework/3099}.

{[}Wuille 2012{]} Pieter Wuille. \textquotesingle BIP 32: Hierarchical
Deterministic Wallets\textquotesingle. \url{https://bips.dev/32/}.

{[}Bitcoin Core 2025{]} Bitcoin Core developers. Bitcoin Core 29.0,
validation and block connection timers.
\url{https://github.com/bitcoin/bitcoin/blob/v29.0/src/validation.cpp}.

{[}Bitcoin Core miner 2025{]} Bitcoin Core developers. Bitcoin Core
29.0, default block reserved weight and block-template package
selection.
\url{https://github.com/bitcoin/bitcoin/blob/v29.0/src/policy/policy.h}
and
\url{https://github.com/bitcoin/bitcoin/blob/v29.0/src/node/miner.cpp}.

{[}Bitcoin Core consensus 2025{]} Bitcoin Core developers. Bitcoin Core
29.0, transaction input checks and coinbase maturity.
\url{https://github.com/bitcoin/bitcoin/blob/v29.0/src/consensus/tx_verify.cpp}.

{[}Bitcoin Core script tests 2025{]} Bitcoin Core developers. Bitcoin
Core 29.0, script tests including \textquotesingle P2PK with hybrid
pubkey but no STRICTENC\textquotesingle.
\url{https://github.com/bitcoin/bitcoin/blob/v29.0/src/test/script_tests.cpp}.

{[}Bitcoin Core 2021{]} Bitcoin Core developers.
\textquotesingle Bitcoin Core 0.21.1 Release Notes\textquotesingle.
Taproot Speedy Trial activation, with taproot wallet features deferred
to later releases. \url{https://bitcoincore.org/en/releases/0.21.1/}.

{[}Bitcoin developer reference, undated{]} Bitcoin developer
documentation contributors.
\textquotesingle Transactions\textquotesingle, Bitcoin Developer
Reference. Read 13 December 2026.
\url{https://developer.bitcoin.org/reference/transactions.html}.

{[}Bitcoin Core release 28.3 2025{]} Bitcoin Core developers.
\textquotesingle Bitcoin Core 28.3 Release Notes\textquotesingle.
Released 17 October 2025.
\url{https://bitcoincore.org/en/releases/28.3/}.

{[}Corallo 2016{]} Matt Corallo. \textquotesingle BIP 152: Compact Block
Relay\textquotesingle. \url{https://bips.dev/152/}.

{[}Aggarwal et al. 2018{]} Divesh Aggarwal et al.
\textquotesingle Quantum Attacks on Bitcoin, and How to Protect Against
Them\textquotesingle. Ledger. DOI 10.5195/ledger.2018.127.

{[}Chow 2017{]} Ava Chow. \textquotesingle BIP 174: Partially Signed
Bitcoin Transaction Format\textquotesingle. \url{https://bips.dev/174/}.

{[}Lightning developers, undated{]} Lightning specification
contributors. \textquotesingle BOLT 3: Bitcoin Transaction and Script
Formats\textquotesingle.
\url{https://github.com/lightning/bolts/blob/master/03-transactions.md}.

{[}Lightning transport developers, undated{]} Lightning specification
contributors. \textquotesingle BOLT 8: Encrypted and Authenticated
Transport\textquotesingle. Read 12 December 2026.
\url{https://github.com/lightning/bolts/blob/master/08-transport.md}.

{[}Liquid Network contributors, undated{]} Liquid Network documentation
contributors. \textquotesingle Peg-in and Peg-out\textquotesingle.
Checked 13 December 2026.
\url{https://docs.liquid.net/docs/advanced-pegin-pegout}.

{[}Lombrozo et al. 2015{]} Eric Lombrozo, Johnson Lau and Pieter Wuille.
\textquotesingle BIP 141: Segregated Witness (Consensus
layer)\textquotesingle. \url{https://bips.dev/141/}.

{[}Nick et al. 2022{]} Jonas Nick et al. \textquotesingle BIP 327:
MuSig2 for BIP340-compatible Multi-Signatures\textquotesingle.
\url{https://bips.dev/327/}.

{[}Wierzbicki 2026{]} Adam Wierzbicki. \textquotesingle NEP-645:
ML-DSA-65 Post-Quantum Transaction Signatures\textquotesingle.
\url{https://github.com/near/NEPs/blob/master/neps/nep-0645.md}.

{[}Wuille et al. 2015{]} Pieter Wuille et al. \textquotesingle BIP 9:
Version bits with timeout and delay\textquotesingle.
\url{https://bips.dev/9/}.

{[}Wuille et al. 2020b{]} Pieter Wuille et al. \textquotesingle BIP 342:
Validation of Taproot Scripts\textquotesingle.
\url{https://bips.dev/342/}.

{[}Algoros 2026{]} Algoros. \textquotesingle Median Fee
Rate\textquotesingle. Daily confirmed Bitcoin fee rates and methodology.
Retrieved 10 December 2026.
\url{https://algoros.ai/metrics/median-fee-rate/}.

{[}Alm and Gugger 2026{]} Karl-Johan Alm and Oliver Gugger.
\textquotesingle BIP 322: Generic Signed Message Format\textquotesingle.
Version 2.1.0, status Complete as read 13 December 2026.
\url{https://bips.dev/322/}.

{[}Baquero and Menezes 2026{]} Carlos Baquero and Raquel Menezes.
\textquotesingle Bitcoin UTXO Values Are Heavy-Tailed but Not Power-Law
Distributed: data, analysis outputs and code\textquotesingle. Version
1.1.0. Zenodo. \url{https://doi.org/10.5281/zenodo.23018409}.

{[}mempool.space 2026{]} mempool.space. Historical daily averages of
block fee-rate percentiles. Retrieved 10 December 2026.
\url{https://mempool.space/api/v1/mining/blocks/fee-rates/all}.

{[}Anthropic and OpenAI 2026{]} Anthropic and OpenAI.
\textquotesingle Joint statement from Anthropic and OpenAI on recent
advances in cryptography\textquotesingle. 5 December 2026.
\url{https://www.anthropic.com/news/joint-statement-cryptography}.

{[}Babbush et al. 2026{]} Ryan Babbush, Adam Zalcman, Craig Gidney,
Michael Broughton, Tanuj Khattar, Hartmut Neven, Thiago Bergamaschi,
Justin Drake, Dan Boneh. \textquotesingle Securing Elliptic Curve
Cryptocurrencies against Quantum Vulnerabilities: Resource Estimates and
Mitigations\textquotesingle. PRX Quantum 7(3), article 031001, published
21 August 2026. DOI 10.1103/j3xf-bw18.

{[}Beast et al. 2026{]} Hunter Beast, Ethan Heilman, Isabel Foxen Duke.
\textquotesingle BIP 360: Pay-to-Merkle-Root (P2MR)\textquotesingle.
Assigned 18 December 2024; version 0.13.0 and status Draft as checked 16
December 2026. bitcoin/bips repository, file pinned to commit
c383715916d7c25d3840c9689b9c03eb00cfbfe4.
\url{https://raw.githubusercontent.com/bitcoin/bips/c383715916d7c25d3840c9689b9c03eb00cfbfe4/bip-0360.mediawiki}.

{[}duncan0k 2026a{]} duncan0k. \textquotesingle BIP 362: Output Public
Key Exposure Classification\textquotesingle. Version 0.8.1, draft
Informational BIP, assigned 2 November 2026. Proposed in open
bitcoin/bips pull request 2294 as checked 16 December 2026. Source file
pinned to commit 735bb6fc7022ef3f644e7b27fe92083ddb5e60b7.
\url{https://github.com/duncan0k/pubkey-exposure-classification/blob/735bb6fc7022ef3f644e7b27fe92083ddb5e60b7/bip-0362.md};
\url{https://github.com/bitcoin/bips/pull/2294}.

{[}duncan0k 2026b{]} duncan0k. \textquotesingle Results at block
975,019\textquotesingle. UTXO census and cross-checks,
btc-exposure-index, retained \texttt{utxo-census-stats.json} and
methods, November 2026.
\url{https://raw.githubusercontent.com/duncan0k/btc-exposure-index/main/results/975019/utxo-census-stats.json};
\url{https://raw.githubusercontent.com/duncan0k/btc-exposure-index/main/results/975019/utxo-census-audit-structural-keys.json};
\url{https://github.com/duncan0k/btc-exposure-index/blob/main/results/975019/README.md}.

{[}duncan0k 2026c{]} duncan0k. Witness-program histogram at block
975,019 (\texttt{witness-program-histogram.json}). btc-exposure-index,
publisher result and method notes, checked 13 December 2026.
\url{https://raw.githubusercontent.com/duncan0k/btc-exposure-index/main/results/975019/witness-program-histogram.json};
\url{https://github.com/duncan0k/btc-exposure-index/blob/main/results/975019/README.md}.

{[}Bindel et al. 2026{]} N. Bindel, B. Hale, D. Connolly, F. Driscoll.
\textquotesingle Hybrid Signature Spectrums\textquotesingle. RFC 9955,
Internet Engineering Task Force, Informational, July 2026.
\url{https://www.rfc-editor.org/rfc/rfc9955.txt}.

{[}Bishop 2026{]} Louise Bishop. \textquotesingle Post-quantum
succession for outputs that cannot migrate: heirs, delegates and the
BIP-361 cutoff\textquotesingle. Delving Bitcoin, protocol-design draft
posted 6 December 2026 and revised 8 December 2026. Unnumbered draft,
not an adopted Bitcoin rule.
\url{https://delvingbitcoin.org/t/post-quantum-succession-for-outputs-that-cannot-migrate-heirs-delegates-and-the-bip-361-cutoff/3261}.

{[}Boyd et al. 2020{]} Colin Boyd, Kristian Gjøsteen, Shuang Wu.
\textquotesingle A Blockchain Model in Tamarin and Formal Analysis of
Hash Time Lock Contract\textquotesingle. FMBC 2020, OASIcs 84. DOI
10.4230/OASIcs.FMBC.2020.5.

{[}conduition et al. 2026{]} conduition, Ethan Heilman, Mikhail Kudinov,
Oleksandr Kurbatov, Jonas Nick, remix7531. \textquotesingle BIP 363:
SHRINCS: A Compact Hash-Based Signature Scheme\textquotesingle. Assigned
15 December 2026; version 0.2.0 and status Draft as checked 16 December
2026. SHRINCS/shrincs-bip repository, file pinned to commit
c0cccc61c02ab0973f7e33aa88db2a12091b5439.
\url{https://raw.githubusercontent.com/SHRINCS/shrincs-bip/c0cccc61c02ab0973f7e33aa88db2a12091b5439/SHRINCS.md}.

{[}Fukuda and Matsuo 2026{]} Kigen Fukuda, Shin\textquotesingle ichiro
Matsuo. \textquotesingle Formalizing PQC Signature Transition: Case of
PoW Blockchain Against On-Spend Attack\textquotesingle. IACR Cryptology
ePrint Archive, Paper 2026/952, received 13 May 2026 and revised 5
November 2026; the ePrint page records publication at the 10th
International Workshop on Cryptocurrencies and Blockchain Technology
(CBT 2026, held with ESORICS 2026).
\url{https://eprint.iacr.org/2026/952}.

{[}Giechaskiel et al. 2016{]} Ilias Giechaskiel, Cas Cremers, Kasper B.
Rasmussen. \textquotesingle On Bitcoin Security in the Presence of
Broken Cryptographic Primitives\textquotesingle. ESORICS 2016, pp.
201--222. DOI 10.1007/978-3-319-45741-3\_11. Author manuscript:
\url{https://ilias.giechaskiel.com/papers/2016_1_bitcoin_esorics.pdf}.

{[}Galaxy Research 2026{]} Galaxy Research (account, no named author).
Thread beginning \textquotesingle How long would it take to move every
bitcoin into post-quantum outputs?\textquotesingle. 4 December 2026. X.
\url{https://x.com/glxyresearch/status/2128875255062020601}.

{[}Hopwood 2024{]} Daira-Emma Hopwood. \textquotesingle ZIP 2003:
Disallow version 4 transactions\textquotesingle. Created 31 October
2024; status Final. Zcash Improvement Proposals.
\url{https://zips.z.cash/zip-2003}.

{[}Jin et al. 2026{]} X. Jin, M. Liao, H. Chen, Y. N. Li, J. Liu.
\textquotesingle Correctable Enrollment and One-Transaction Seed Proofs
for Ethereum\textquotesingle s Post-Quantum Migration\textquotesingle.
2026. arXiv preprint, version 2. arXiv:2611.25663,
\url{https://arxiv.org/abs/2611.25663}.

{[}Khattar et al. 2026{]} Tanuj Khattar, Adam Zalcman, Martin Ekerå,
Ryan Babbush, Craig Gidney. \textquotesingle Quantum attacks on elliptic
curve cryptography within the block times of most
cryptocurrencies\textquotesingle. arXiv:2612.13694, 8 December 2026.
\url{https://arxiv.org/abs/2612.13694}.

{[}Kumar 2026{]} Saurabh Kumar. \textquotesingle Who Sets
Bitcoin\textquotesingle s Mempool Policy? Evidence from Blocks and Node
Snapshots, 2024--2026\textquotesingle. arXiv preprint 2611.39760v1, 29
November 2026. \url{https://arxiv.org/html/2611.39760v1}.

{[}Kurt et al. 2026{]} Ahmet Kurt, Abdul-Salem Beibitkhan, Yacoub Hanna,
Abdullah Aydeger. \textquotesingle PQLN: Post-Quantum Security for the
Bitcoin Lightning Network\textquotesingle s Off-Chain
Surfaces\textquotesingle. arXiv preprint 2609.13781v1, 12 September
2026. \url{https://arxiv.org/html/2609.13781v1}.

{[}Lopp et al. 2026{]} Jameson Lopp, Christian Papathanasiou, Ian Smith,
Joe Ross, Steve Vaile, Pierre-Luc Dallaire-Demers. \textquotesingle BIP
361: Post Quantum Migration and Legacy Signature Sunset\textquotesingle.
Assigned 11 February 2026; status Draft; type Informational.
bitcoin/bips repository text checked 16 December 2026, file pinned to
commit da7cc678d522c7ff09d3d4e3b5de1a1ccc1e90c9.
\url{https://raw.githubusercontent.com/bitcoin/bips/da7cc678d522c7ff09d3d4e3b5de1a1ccc1e90c9/bip-0361.mediawiki}.

{[}Liu 2026{]} Jung-Hua Liu. \textquotesingle Who Migrates First?
Scheduling Bitcoin\textquotesingle s Post-Quantum Transition under
Quantum-Arrival Uncertainty\textquotesingle. Medium working article, 10
September 2026.
\url{https://medium.com/@gwrx2005/who-migrates-first-scheduling-bitcoins-post-quantum-transition-under-quantum-arrival-uncertainty-72aaf7556596}.

{[}Milton and Shikhelman 2025{]} Anthony Milton, Clara Shikhelman.
\textquotesingle Bitcoin and Quantum Computing: Current Status and
Future Directions\textquotesingle. May 2025. Chaincode Labs research
report. \url{https://chaincode.com/bitcoin-post-quantum.pdf}.

{[}NIST 2024a{]} National Institute of Standards and Technology.
\textquotesingle Module-Lattice-Based Digital Signature
Standard\textquotesingle. 13 August 2024. FIPS 204. DOI
10.6028/NIST.FIPS.204,
\url{https://nvlpubs.nist.gov/nistpubs/FIPS/NIST.FIPS.204.pdf}.

{[}NIST 2024b{]} National Institute of Standards and Technology.
\textquotesingle Stateless Hash-Based Digital Signature
Standard\textquotesingle. 13 August 2024. FIPS 205. DOI
10.6028/NIST.FIPS.205,
\url{https://nvlpubs.nist.gov/nistpubs/FIPS/NIST.FIPS.205.pdf}.

{[}Poinsot 2026a{]} Antoine Poinsot. Reply in \textquotesingle Design
for a Bitcoin cryptography upgrade\textquotesingle. Delving Bitcoin
forum, topic 3338, post 65, 9 December 2026 (03:39 UTC).
\url{https://delvingbitcoin.org/t/design-for-a-bitcoin-cryptography-upgrade/3338/65}.

{[}Poinsot 2026b{]} Antoine Poinsot. Reply in \textquotesingle PQC
output type discussion\textquotesingle. Delving Bitcoin forum, topic
2749, post 50, 8 December 2026 (17:19 UTC).
\url{https://delvingbitcoin.org/t/pqc-output-type-discussion/2749/50}.

{[}Poinsot et al. 2026{]} Antoine Poinsot, presenting a design developed
with nine named collaborators. \textquotesingle Design for a Bitcoin
cryptography upgrade\textquotesingle. Delving Bitcoin, opening post, 7
December 2026, edited 8 December 2026 to add secp256k1 hybrid options.
\url{https://delvingbitcoin.org/t/design-for-a-bitcoin-cryptography-upgrade/3338}
(accessed 16 December 2026).

{[}Pont et al. 2024{]} Jamie J. Pont, Joseph J. Kearney, Jack Moyler,
Carlos A. Perez-Delgado. \textquotesingle Downtime Required for Bitcoin
Quantum-Safety\textquotesingle. 2024 (version 1, 22 October 2024). arXiv
preprint. arXiv:2410.16965, \url{https://arxiv.org/abs/2410.16965}.

{[}Phunsa and Chomsiri 2026{]} Suwichai Phunsa, Thawatchai Chomsiri.
\textquotesingle Point Estimates Understate Quantum Theft Risk in
Bitcoin: A Distributional Race Model for
Commit--Delay--Reveal\textquotesingle. Journal of Cybersecurity and
Privacy 6(5), article 162, published 15 September 2026. DOI
10.3390/jcp6050162. \url{https://www.mdpi.com/2624-800x/6/5/162}.

{[}Presidio Bitcoin 2026{]} Presidio Bitcoin (no named authors).
\textquotesingle Bitcoin\textquotesingle s Quantum Readiness: Exposure,
Mitigations, and Upgrade Paths\textquotesingle. Version 1, April 2026.
GitHub repository presidiobtc/bitcoin-quantum.
\url{https://github.com/presidiobtc/bitcoin-quantum}.

{[}PuTTY Project 2024{]} PuTTY Project. \textquotesingle PuTTY
vulnerability: NIST P521 private keys are exposed by biased signature
generation\textquotesingle. Security advisory, last revised 15 April
2024; CVE-2024-31497.
\url{https://www.chiark.greenend.org.uk/~sgtatham/putty/wishlist/vuln-p521-bias.html}.

{[}Roetteler et al. 2017{]} Martin Roetteler, Michael Naehrig, Krysta M.
Svore, Kristin Lauter. \textquotesingle Quantum resource estimates for
computing elliptic curve discrete logarithms\textquotesingle. 2017.
ASIACRYPT 2017 (venue as given in the arXiv comment). DOI
10.1007/978-3-319-70697-9\_9. arXiv:1706.06752,
\url{https://arxiv.org/abs/1706.06752}.

{[}Ruffing 2025{]} Tim Ruffing. \textquotesingle The Post-Quantum
Security of Bitcoin\textquotesingle s Taproot as a Commitment
Scheme\textquotesingle. Cryptology ePrint Archive, Paper 2025/1307, 17
July 2025. \url{https://eprint.iacr.org/2025/1307}; full-text mirror
\url{https://opencryptology.org/2025/1307.pdf}.

{[}Shor 1997{]} Peter W. Shor. \textquotesingle Polynomial-Time
Algorithms for Prime Factorization and Discrete Logarithms on a Quantum
Computer\textquotesingle. SIAM Journal on Computing 26(5), 1484--1509,
1997. DOI 10.1137/S0097539795293172.
\url{https://arxiv.org/abs/quant-ph/9508027}.

{[}Towns and Wuille 2026{]} Anthony Towns, Pieter Wuille. Posts 5 and 6
in \textquotesingle Public key recovery for EC leaves in P2MR (BIP
360)\textquotesingle. Delving Bitcoin forum, topic 2603, June 2026.
\url{https://delvingbitcoin.org/t/public-key-recovery-for-ec-leaves-in-p2mr-bip-360/2603/5}
and
\url{https://delvingbitcoin.org/t/public-key-recovery-for-ec-leaves-in-p2mr-bip-360/2603/6}.

{[}Taherdoost 2026{]} Hamed Taherdoost. \textquotesingle Architecting
Quantum-Resilient Blockchains: A Systems Framework for Post-Quantum
Security, Governance, and Migration\textquotesingle. Cryptography 10(4),
article 53, published 1 August 2026. DOI 10.3390/cryptography10040053.
\url{https://www.mdpi.com/2410-387x/10/4/53}.

{[}Wuille et al. 2020{]} Pieter Wuille, Jonas Nick, Anthony Towns.
\textquotesingle BIP 341: Taproot: SegWit version 1 spending
rules\textquotesingle. Assigned 19 January 2020. bitcoin/bips
repository.
\url{https://github.com/bitcoin/bips/blob/master/bip-0341.mediawiki}.

{[}Wuille 2026a{]} Pieter Wuille (opener), with replies by jeanpablojp,
Antoine Poinsot, conduition, Zaenus and others. \textquotesingle PQC
output type discussion\textquotesingle. Opened 27 July 2026; 48 posts,
the last on 9 December 2026. Delving Bitcoin forum.
\url{https://delvingbitcoin.org/t/pqc-output-type-discussion/2749}.

{[}Wuille 2026b{]} Pieter Wuille and repliers. \textquotesingle Separate
leaf types for ECC and PQC scripts\textquotesingle. Delving Bitcoin
forum, topic 3288, 6 December 2026.
\url{https://delvingbitcoin.org/t/separate-leaf-types-for-ecc-and-pqc-scripts/3288}.

{[}AdamISZ 2026{]} AdamISZ. Reply 41 in \textquotesingle Design for a
Bitcoin cryptography upgrade\textquotesingle. Delving Bitcoin forum,
topic 3338, 8 December 2026.
\url{https://delvingbitcoin.org/t/design-for-a-bitcoin-cryptography-upgrade/3338/41}
(accessed 23 December 2026).

{[}Anthropic 2026{]} Anthropic. \textquotesingle Notes on a design for a
Bitcoin cryptography upgrade\textquotesingle. Crypto-notes 000011,
bylined \textquotesingle By Claude\textquotesingle, 22 December 2026,
commit a9d52cd52f43.
\url{https://github.com/anthropics/crypto-notes/tree/a9d52cd52f43/notes/000011-bitcoin-upgrade}
(accessed 23 December 2026).

{[}BlockSavvy 2026{]} BlockSavvy. \textquotesingle Exact blockspace
lower bounds for mainnet P2MR migration (block 961,000
census)\textquotesingle. Delving Bitcoin forum, topic 3951, 22 December
2026.
\url{https://delvingbitcoin.org/t/exact-blockspace-lower-bounds-for-mainnet-p2mr-migration-block-961-000-census/3951}
(accessed 23 December 2026).

{[}Cautaerts et al. 2026{]} Vincent Cautaerts, Kevin Bogner, Varesh
Mishra, Tom Van Cutsem, Bart Preneel. \textquotesingle Measuring the
Network Cost of Post-Quantum Signatures in Bitcoin Core\textquotesingle.
arXiv preprint 2612.28210, 17 December 2026.
\url{https://arxiv.org/abs/2612.28210}.

{[}Foxhound 2026{]} Foxhound. \textquotesingle Contested Recovery:
Protecting Vulnerable Bitcoin Without Freezing It\textquotesingle.
Delving Bitcoin forum, topic 3374, 8 December 2026.
\url{https://delvingbitcoin.org/t/contested-recovery-protecting-vulnerable-bitcoin-without-freezing-it/3374}
(accessed 23 December 2026).

{[}jkczyz 2026{]} jkczyz, quoting Luke Childs. Reply 204 in
\textquotesingle Design for a Bitcoin cryptography
upgrade\textquotesingle. Delving Bitcoin forum, topic 3338, 11 December
2026.
\url{https://delvingbitcoin.org/t/design-for-a-bitcoin-cryptography-upgrade/3338/204}
(accessed 23 December 2026).

{[}jonathanbulkeley 2026{]} jonathanbulkeley.
\textquotesingle Evidence-graded settlement: handling quantum-vulnerable
coins without a freeze (spec, prototype, second
implementation)\textquotesingle. Delving Bitcoin forum, topic 3615, 12
December 2026.
\url{https://delvingbitcoin.org/t/evidence-graded-settlement-handling-quantum-vulnerable-coins-without-a-freeze-spec-prototype-second-implementation/3615}
(accessed 23 December 2026).

{[}Kiraz and Kardas 2026{]} Mehmet Sabir Kiraz, Suleyman Kardas.
\textquotesingle Post-Quantum Migration for Bitcoin and Ethereum:
Hidden-Key Proofs, Finalization, and Enforcement\textquotesingle.
Cryptology ePrint Archive, Paper 2026/352.
\url{https://eprint.iacr.org/2026/352}.

{[}Kumar and Sahay 2026{]} Saurabh Kumar, Marisha Sahay.
\textquotesingle Do Bitcoin Holders Move Quantum-Exposed Coins? Evidence
from Key-Level Exposure and Flows, 2009-2026\textquotesingle. arXiv
preprint 2612.26891, 16 December 2026.
\url{https://arxiv.org/abs/2612.26891}.

{[}shafemtol 2026{]} shafemtol. \textquotesingle Stonehedge: secp256k1
on Waystone with spend-time-optional Tripwire\textquotesingle. Delving
Bitcoin forum, topic 3838, 20 December 2026.
\url{https://delvingbitcoin.org/t/stonehedge-secp256k1-on-waystone-with-spend-time-optional-tripwire/3838}
(accessed 23 December 2026).

{[}Y. Liu 2026{]} Yulin Liu. \textquotesingle Public warnings elicit
little precaution against Bitcoin\textquotesingle s quantum
vulnerability\textquotesingle. arXiv preprint 2612.23015, 7 October
2026. \url{https://arxiv.org/abs/2612.23015}.

{[}Zhang 2026{]} Kaiyi Zhang. \textquotesingle Elliptic Curve Discrete
Logarithms in L{[}1/2{]} Time\textquotesingle. Research preprint,
version 1, 16 December 2026. Repository at commit 35a9c81.
\url{https://github.com/kzoacn/math/tree/35a9c813a692d6082cd4529753c92be8271028f2/preprints/Elliptic-Curve-Discrete-Logarithms-in-L-half-Time-December-16-2026}
(accessed 23 December 2026).

{[}Wuille 2026c{]} Pieter Wuille, posting for the authors of the
December design. \textquotesingle Waystone: Bitcoin cryptography upgrade
proposal\textquotesingle. Delving Bitcoin forum, topic 3789, opening
post, 17 December 2026.
\url{https://delvingbitcoin.org/t/waystone-bitcoin-cryptography-upgrade-proposal/3789}
(accessed 18 December 2026).

{[}0xB10C 2026{]} 0xB10C. mainnet-observer, Bitcoin blockchain
statistics: daily data files \texttt{date}, \texttt{transactions\_sum},
\texttt{tx\_spending\_segwit\_sum}, \texttt{tx\_spending\_taproot\_sum},
\texttt{outputs\_*\_sum}, \texttt{inputs\_*\_sum} and
\texttt{outputs\_*\_amount\_sum}. Downloaded 9 December 2026 (server
last-modified 9 December 2026). \url{https://mainnet.observer/} ; code
at \url{https://github.com/0xB10C/mainnet-observer} (MIT License).

{[}Arkade developers, undated{]} Arkade SDK contributors.
\textquotesingle UnilateralExit\textquotesingle. Arkade TypeScript SDK
documentation.
\url{https://arkade-os.github.io/ts-sdk/variables/UnilateralExit.html}.

{[}Commonwealth of Australia 2026{]} Commonwealth of Australia.
Corporations Amendment (Digital Assets Framework) Act 2026 (Cth), No.
38, s. 2 and Sch. 1.
\url{https://www.legislation.gov.au/C2026A00038/asmade/2026-04-08/text/original/epub/OEBPS/document_1/document_1.html}.

{[}Grover 1996{]} Lov K. Grover. \textquotesingle A fast quantum
mechanical algorithm for database search\textquotesingle. Proceedings of
the 28th Annual ACM Symposium on Theory of Computing, 212--219.
\url{https://arxiv.org/abs/quant-ph/9605043}.

{[}Meiklejohn et al. 2013{]} Sarah Meiklejohn et al. \textquotesingle A
Fistful of Bitcoins: Characterizing Payments Among Men with No
Names\textquotesingle. Proceedings of the 2013 Internet Measurement
Conference. DOI 10.1145/2504730.2504747.
\url{https://conferences.sigcomm.org/imc/2013/papers/imc182-meiklejohnA.pdf}.

{[}Mehta et al. 2019{]} Dhruv Mehta, Tim Ruffing, Jonas Schnelli, Pieter
Wuille. \textquotesingle BIP 324: Version 2 P2P Encrypted Transport
Protocol\textquotesingle. Assigned 8 March 2019; version 1.0.2, status
Deployed as read 12 December 2026. \url{https://bips.dev/324/}.

{[}pyth 2026{]} pyth. \textquotesingle A two phases approach to the
potential cryptography upgrade\textquotesingle. Delving Bitcoin forum
design sketch, posted 10 December 2026.
\url{https://delvingbitcoin.org/t/a-two-phases-approach-to-the-potential-cryptography-upgrade/3495}.

{[}Meng and Chen 2021{]} Long Meng, Liqun Chen. \textquotesingle An
Enhanced Long-term Blockchain Scheme Against Compromise of
Cryptography\textquotesingle. Cryptology ePrint Archive, Paper
2021/1606. \url{https://eprint.iacr.org/2021/1606}; full-text mirror
\url{https://opencryptology.org/2021/1606/versions/20240114T061328Z.pdf}.

{[}Sattath 2018{]} Or Sattath. \textquotesingle On the insecurity of
quantum Bitcoin mining\textquotesingle. arXiv:1804.08118.
\url{https://arxiv.org/abs/1804.08118}.

{[}Sammo et al. 2026{]} Nazmus Salehin Sammo, Sariya Akhter Lura, Raza
Nowrozy, Savitri Bevinakoppa. \textquotesingle Cryptographic DoS
Amplification in Hybrid Post-Quantum Deployments: Adversarial Algorithm
Substitution and Its Countermeasures\textquotesingle. Electronics
15(15), article 3250, published 23 July 2026. DOI
10.3390/electronics15153250.
\url{https://www.mdpi.com/2079-9292/15/15/3250}.

{[}UK Parliament 2025{]} UK Parliament. Property (Digital Assets etc)
Act 2025, c. 29, ss. 1--2.
\url{https://www.legislation.gov.uk/ukpga/2025/29/contents}.

{[}WBTC documentation, undated{]} WBTC.
\textquotesingle FAQ\textquotesingle. Checked 13 December 2026.
\url{https://docs.wbtc.network/overview/faq}.

{[}Todd 2014{]} Peter Todd. \textquotesingle BIP 65:
OP\_CHECKLOCKTIMEVERIFY\textquotesingle. Assigned 1 October 2014, status
Deployed. \url{https://bips.dev/65/}.

{[}Friedenbach et al. 2015{]} Mark Friedenbach, BtcDrak, Nicolas Dorier,
kinoshitajona. \textquotesingle BIP 68: Relative lock-time using
consensus-enforced sequence numbers\textquotesingle. Assigned 28 May
2015, status Deployed. \url{https://bips.dev/68/}.

{[}BtcDrak et al. 2015{]} BtcDrak, Mark Friedenbach, Eric Lombrozo.
\textquotesingle BIP 112: CHECKSEQUENCEVERIFY\textquotesingle. Assigned
10 August 2015, status Deployed. \url{https://bips.dev/112/}.

{[}Beast and Casey, undated{]} Hunter Beast, Michael Casey.
\textquotesingle Hourglass spending rules\textquotesingle. Unnumbered
Version 2 draft BIP, checked 16 December 2026.
\url{https://raw.githubusercontent.com/cryptoquick/bips/hourglass-v2/bip-hourglass-v2.mediawiki}.

{[}Dryja 2025{]} Tadge Dryja. \textquotesingle Post-Quantum commit /
reveal Fawkescoin variant as a soft fork\textquotesingle. Bitcoin
development mailing list, 28 May 2025.
\url{https://gnusha.org/pi/bitcoindev/cc2f8908-f6fa-45aa-93d7-6f926f9ba627n@googlegroups.com/}.

{[}Heilman and Sabouri 2023{]} Ethan Heilman, Armin Sabouri.
\textquotesingle BIP 347: OP\_CAT in Tapscript\textquotesingle. Assigned
11 December 2023, version 1.0.0. \url{https://bips.dev/347/}.

{[}Sattath and Wyborski 2024{]} Or Sattath, Shai Wyborski.
\textquotesingle Protecting Quantum Procrastinators with Signature
Lifting: A Case Study in Cryptocurrencies\textquotesingle.
arXiv:2303.06754v2, revised 23 July 2024.
\url{https://arxiv.org/abs/2303.06754}.

{[}Hilliard 2017{]} James Hilliard. \textquotesingle BIP 91: Reduced
threshold Segwit MASF\textquotesingle. Assigned 22 May 2017.
\url{https://bips.dev/91/}.

{[}Fry 2017{]} Shaolin Fry. \textquotesingle BIP 148: Mandatory
activation of segwit deployment\textquotesingle. Assigned 12 March 2017.
\url{https://bips.dev/148/}.

{[}Martins 2026{]} Bruno Martins. \textquotesingle Algorand targets
broad quantum resilience by 2027\textquotesingle. Algorand Foundation,
18 June 2026, updated 4 September 2026.
\url{https://algorand.co/blog/algorand-targets-broad-quantum-resilience-by-2027}.

{[}QRL 2017{]} Peter Waterland. \textquotesingle Statefulness and
security\textquotesingle. QRL Foundation, 14 December 2017.
\url{https://www.theqrl.org/blog/statefulness-and-security/}.

{[}QRL 2020{]} Jack Matier. \textquotesingle Happy two year QRL
anniversary!\textquotesingle{} QRL Foundation, 26 June 2020.
\url{https://www.theqrl.org/blog/happy-two-year-qrl-anniversary/}.

{[}Moser and Welz 2022{]} Luca Moser, Wolfgang Welz.
\textquotesingle TIP-34: Wotsicide (Stardust)\textquotesingle. IOTA
TIPs, created 21 April 2022, status Obsolete as read 16 December 2026.
\url{https://github.com/iotaledger/tips/blob/main/tips/TIP-0034/tip-0034.md}.

{[}Hopwood and Grigg 2025{]} Daira-Emma Hopwood, Jack Grigg.
\textquotesingle ZIP 2005: Ironwood Quantum
Recoverability\textquotesingle. Created 31 March 2025, status Final as
read 16 December 2026. \url{https://zips.z.cash/zip-2005}.

{[}Hopwood 2026{]} Daira-Emma Hopwood. \textquotesingle ZIP 258:
Deployment of the NU6.3 Network Upgrade\textquotesingle. Created 19 June
2026, status Final as read 16 December 2026.
\url{https://zips.z.cash/zip-0258}.

{[}C2SP Wycheproof 2026{]} C2SP. \textquotesingle Wycheproof ECDSA
secp521r1 SHA-512 test vectors\textquotesingle. Repository file pinned
to commit 878e536, checked 16 December 2026.
\url{https://github.com/C2SP/wycheproof/blob/878e5366008753df2064d40c49f8e2f50f9c6af7/testvectors_v1/ecdsa_secp521r1_sha512_test.json}.

{[}NIST ACVP 2026{]} National Institute of Standards and Technology.
\textquotesingle SLH-DSA sigVer FIPS 205 internalProjection test
vectors\textquotesingle. ACVP-Server repository file pinned to commit
c719d09, checked 16 December 2026.
\url{https://github.com/usnistgov/ACVP-Server/blob/c719d09ba78c58c8a2083f0967c23fafb2e088bc/gen-val/json-files/SLH-DSA-sigVer-FIPS205/internalProjection.json}.

{[}Moody et al. 2026{]} Dustin Moody, Ray Perlner, Andrew Regenscheid,
Angela Robinson, David Cooper. \textquotesingle Transition to
Post-Quantum Cryptography Standards\textquotesingle. NIST IR 8547,
published 27 October 2026. DOI 10.6028/NIST.IR.8547.
\url{https://www.nist.gov/publications/transition-post-quantum-cryptography-standards}.

{[}NIST 2026c{]} National Institute of Standards and Technology.
\textquotesingle NIST Statement on Implications of Recent Research on
Cryptographic Security\textquotesingle. 3 December 2026.
\url{https://www.nist.gov/pqc/nist-statement-implications-recent-research-cryptographic-security}.

{[}Mascelli and Rodden 2025{]} Jillian Mascelli, Megan Rodden.
\textquotesingle Harvest Now Decrypt Later: Examining Post-Quantum
Cryptography and the Data Privacy Risks for Distributed Ledger
Networks\textquotesingle. Federal Reserve Finance and Economics
Discussion Series 2025-093, September 2025. DOI 10.17016/FEDS.2025.093.
\url{https://www.federalreserve.gov/econres/feds/harvest-now-decrypt-later-examining-post-quantum-cryptography-and-the-data-privacy-risks-for-distributed-ledger-networks.htm}.

{[}roasbeef 2026{]} roasbeef. \textquotesingle Hybrid Post Quantum
Lightning Channels\textquotesingle. Delving Bitcoin protocol-design
sketch, posted 12 December 2026.
\url{https://delvingbitcoin.org/t/hybrid-post-quantum-lightning-channels/3575}.

{[}Bitcoin PQ artefacts 2026{]} \textquotesingle Bitcoin post-quantum
transition experiments\textquotesingle. Public GitHub research artefact
repository, release commit c24a1194fa324b450a8520386bd684f169d9fdbd.
\url{https://github.com/Salehin-Sammo/bitcoin-pq-transition-artifacts/tree/c24a1194fa324b450a8520386bd684f169d9fdbd}.

{[}Schreck 2026{]} Shane Schreck. \textquotesingle Binding Post-Quantum
Keys to Bitcoin Keys in Place\textquotesingle. ALEETH PQKB draft 0.4, 13
December 2026, 16 pages. Author-hosted PDF SHA-256
c0ede9b60353a484635a7d72573774c29450c7184339bd5e8e5a8fb0a3482f9c.
\url{https://aleeth.com/publications/binding-post-quantum-keys-to-bitcoin/};
\url{https://media.aleeth.com/papers/2026-12-13/ALEETH-PQKB-Bitcoin-Binding-Paper-0.4-2026-12-13.pdf}.

\end{document}